\documentclass[aps,prx,reprint,superscriptaddress,amsmath,amssymb,longbibliography,floatfix,notitlepage]{revtex4-2}
\usepackage[T1]{fontenc}
\usepackage[utf8]{inputenc}
\usepackage{lmodern}
\usepackage{graphicx,booktabs,bm,xcolor,microtype}
\usepackage[colorlinks=true,linkcolor=blue!55!black,citecolor=blue!55!black,urlcolor=blue!55!black]{hyperref}
\newcommand{\RR}{\mathbb R}
\newcommand{\CC}{\mathbb C}
\newcommand{\FF}{\mathbb F}
\newcommand{\id}{\mathbb I}
\DeclareMathOperator{\Tr}{tr}
\DeclareMathOperator{\sgn}{sgn}
\DeclareMathOperator{\Sp}{Sp}

\newcommand{\otherlabel}[2]{\expandafter\def\csname CvRother@#1\endcsname{#2}}
\DeclareRobustCommand{\otherref}[1]{%
  \ifcsname CvRother@#1\endcsname\csname CvRother@#1\endcsname
  \else\PackageError{CvR}{Unknown companion label #1}{Refresh the reference files}\fi}
\DeclareRobustCommand{\othereqref}[1]{\textup{(\otherref{#1})}}

\hypersetup{pdfsubject={CvR manuscript v18, 30 December 2026},pdftitle={Tight and unbounded separations between real and complex quantum networks},pdfauthor={Josep Batle, Tomasz Białecki, Tomasz Rybotycki, Jakub Tworzydło, and Adam Bednorz}}
\otherlabel{app:clifford-orbit}{M}
\otherlabel{app:exact-certificate}{A\,4}
\otherlabel{app:experiment}{F}
\otherlabel{app:experiment-quarters}{F\,5}
\otherlabel{app:f3}{B}
\otherlabel{app:f3-attainment}{B\,2}
\otherlabel{app:f3-structural}{B\,3}
\otherlabel{app:f6-amplification}{E\,7}
\otherlabel{app:f6-fixed}{E\,9}
\otherlabel{app:f6-unsigned}{E\,8}
\otherlabel{app:multicopy-obstructions}{E\,6}
\otherlabel{app:physical-moments}{A\,3}
\otherlabel{app:product-theorem}{E\,5}
\otherlabel{app:ratio-cert}{K}
\otherlabel{app:ratio-sim}{I}
\otherlabel{app:ratio-strict}{L}
\otherlabel{app:ratio-weyl}{J}
\otherlabel{app:s6}{D}
\otherlabel{app:seed-attainment}{E\,4}
\otherlabel{app:seed-certificate}{E\,3}
\otherlabel{app:seed-fourth-input}{E\,1}
\otherlabel{app:seed-reduction}{E\,2}
\otherlabel{app:skew}{A\,2}
\otherlabel{app:sp-1}{H\,1}
\otherlabel{app:sp-12}{H\,12}
\otherlabel{app:sp-16}{H\,16}
\otherlabel{app:sp-2}{H\,2}
\otherlabel{app:sp-white-noise}{H\,18}
\otherlabel{app:symplectic}{H}
\otherlabel{app:t-attainment}{C\,4}
\otherlabel{app:t-prep}{C\,1}
\otherlabel{app:t-sampling}{C\,6}
\otherlabel{app:t-unrestricted}{C\,2}
\otherlabel{app:t-witness}{C}
\otherlabel{app:two-pair}{G}
\otherlabel{app:two-pair-loss}{G\,2}
\otherlabel{app:two-pair-marginals}{G\,1}
\otherlabel{eq:e-f3-power-values}{E37}
\otherlabel{eq:e-restricted-f3-seed}{E1}
\otherlabel{eq:f3-four-observables}{B7}
\otherlabel{eq:f3-frame-traces}{B9}
\otherlabel{eq:f6-controlled-povm}{E60}
\otherlabel{eq:f6-opposite-scores}{E59}
\otherlabel{eq:f6-outer-limit}{E61}
\otherlabel{eq:pm-outer-tuples}{E44}
\otherlabel{eq:pm-real-value}{E46}
\otherlabel{eq:sp-overlap}{H24}
\otherlabel{eq:sp-white-opt}{H26}
\otherlabel{eq:t-real-alice}{C20}
\otherlabel{eq:t-witness-attaining-pvm}{C22}
\otherlabel{ratio:sec:Fd}{J\,1\,a}
\otherlabel{ratio:sec:haarrate}{L\,1}
\otherlabel{ratio:sec:interior}{L\,3}
\otherlabel{ratio:sec:orbitsettings}{M\,1}
\otherlabel{ratio:sec:strict}{L\,2}
\otherlabel{tab:two-pair-inputs}{G1}
\otherlabel{tab:verification-entrypoints}{A1}

\begin{document}
\title{Tight and unbounded separations between real and complex quantum networks}
\author{Josep Batle}
\affiliation{CRISP -- Centre de Recerca Independent de sa Pobla, 07420 sa Pobla,
Balearic Islands, Spain}
\author{Tomasz Bia\l{}ecki}
\affiliation{Faculty of Physics, University of Warsaw,
ul. Pasteura 5, PL-02-093 Warsaw, Poland}
\affiliation{Faculty of Physics and Applied Informatics, University of Lodz,
ul. Pomorska 149/153, PL-90-236 Lodz, Poland}
\author{Tomasz Rybotycki}
\affiliation{Systems Research Institute, Polish Academy of Sciences,
ul. Newelska 6, 01-447 Warsaw, Poland}
\affiliation{Nicolaus Copernicus Astronomical Center, Polish Academy of Sciences,
ul. Bartycka 18, 00-716 Warsaw, Poland}
\affiliation{Center of Excellence in Artificial Intelligence, AGH University,
al. Mickiewicza 30, 30-059 Cracow, Poland}
\author{Jakub Tworzyd\l{}o}
\affiliation{Faculty of Physics, University of Warsaw,
ul. Pasteura 5, PL-02-093 Warsaw, Poland}
\author{Adam Bednorz}
\email{abednorz@fuw.edu.pl}
\affiliation{Faculty of Physics, University of Warsaw,
ul. Pasteura 5, PL-02-093 Warsaw, Poland}

\begin{abstract}
How much can complex numbers increase the correlations attainable in a quantum network? Two independent sources connect a central observer to two outer observers with binary outcomes. Each trial scores the product of those outcomes, weighted by the inputs and the central outcome. For every finite test of this form with a positive real maximum, the ratio of the complex to the real maximum is strictly below $\pi/2$. We construct two sequences approaching this limit, one with explicit settings generated by Clifford rotations. For the test of Renou \emph{et al.}\ [Nature \textbf{600}, 625 (2021)] we prove that the real maximum is $4\sqrt3$, compared with $6\sqrt2$ in complex theory. For a family based on $n$-qubit Pauli measurements we determine both maxima and the minimum ranks of the outer states needed to attain the real maximum. The ratio increases with $n$ from $\sqrt{3/2}$ towards $\sqrt2$. We implemented the two-qubit test on eight superconducting qubits. After a planning pilot, three runs gave $11.98$, $11.85$, and $12.09$ without readout correction or postselection. All three exceed $3\sqrt{15}\simeq11.62$, the real bound for independent sources and fixed local measurements. With fresh sources and distinct outer observers in each repetition, the ratio can grow without bound. Two families of tests repeated $k$ times give exact ratios $(\sqrt{3/2})^k$ and $(2/\sqrt3)^k$, even if the central observer measures all systems jointly.
\end{abstract}
\maketitle
\raggedbottom

\section{Introduction}\label{sec:introduction}

Are complex numbers necessary in quantum theory? For a single system, real matrices of twice the size suffice to reproduce all probabilities. Distant observers can also reproduce the complex predictions if they share an additional real state~\cite{McKague2009}. In entanglement swapping~\cite{Branciard2010}, one source connects Alice to Bob and a second connects Bob to Charlie. Preparing the additional state across the two sources would violate their independence.

Renou \emph{et al.}~\cite{Renou2021} turned this observation into an experimental test. A witness is a score defined by a linear combination of measured probabilities. A score above the real maximum of the witness rules out the real model under the assumptions of the test. The witness $T$ of Ref.~\cite{Renou2021} combines three Clauser--Horne--Shimony--Holt (CHSH) expressions~\cite{CHSH1969}. It has been measured with superconducting qubits and photons~\cite{Chen2022,Wu2022,LancasterPalladino2025}. Another photonic experiment used a different witness~\cite{Li2022}. Bednorz and Batle~\cite{BednorzBatle2022} reduced the number of settings. Yao \emph{et al.}~\cite{Yao2024} optimized the coefficients in these smaller scenarios under causal independence of the sources. In our previous work~\cite{Batle2025} we gave Bob six settings, one for each permutation of the three measurements at each end. For this witness, denoted by $F_3$, we obtained the complex maximum $18$ and the real upper bound $6\sqrt6$.

We ask three questions. How large can the ratio of the complex to the real maximum be with two sources? Which of the known real bounds are tight, and what dimensions are needed to attain them? Can repetition increase the ratio without limit if Bob can measure all his systems jointly? Table~\ref{tab:summary} groups the results into single tests, sequences approaching the largest ratio, and repetitions. Several real upper bounds use computer-assisted proofs.

\begin{table*}[t]
\caption{Real and complex optima $\beta_{\RR}$ and $\beta_{\CC}$ and their ratio C/R. Arrows indicate limits and inequalities give bounds. Two copies of $F_6$ use four sources, allowing $5/3>\pi/2$. For $\mathcal F_n$, $d=2^n$ and $r_d=\sqrt{(d+2)/[2(d+1)]}$. Up to outcome labels $\mathcal F_1=F_3/6$, and $\mathcal F_2=F_6$. The last columns point to proofs in the Supplementary Material (SM) and to archives with exact certificates, verification programs or supporting derivations (Table~\otherref{tab:verification-entrypoints}). Archive~03 includes the finite checks for $\mathcal F_n$. The one-copy $F_6$ bound can also be checked by hand in SM~\otherref{app:sp-2}. Archives 06 and 07 include auxiliary derivations.}
\label{tab:summary}
\renewcommand{\arraystretch}{1.15}
\centering
\begin{tabular*}{\textwidth}{@{\extracolsep{\fill}}llcccc ll@{}}
\toprule
Witness & Section & Sources & $\beta_{\RR}$ & $\beta_{\CC}$ & C/R & Proof in SM & Archive\\
\midrule
$F_3$ & \ref{sec:f3} & 2 & $6\sqrt6$ & $18$ & $\sqrt{3/2}$ & \otherref{app:f3} & \\
$T$ & \ref{sec:t-witness} & 2 & $4\sqrt3$ & $6\sqrt2$ & $\sqrt{3/2}$ & \otherref{app:t-witness} & 02\\
$\mathcal F_n$, $n\geq1$ & \ref{sec:sp} & 2 & $(d^2-1)r_d$ & $d^2-1$ & $1/r_d\to\sqrt2$ & \otherref{app:symplectic} & 03\\
$F_6$ & \ref{sec:s6-special} & 2 & $3\sqrt{15}$ & $15$ & $\sqrt{5/3}$ & \otherref{app:s6}, \otherref{app:sp-2} & 03\\
$F_6^\pm$ & \ref{sec:f6-repetition} & 2 & $5\sqrt6$ & $15$ & $\sqrt{3/2}$ & \otherref{app:f6-amplification} & 06\\
\midrule
$F_d^{\mathrm{Weyl}}$, even $d\to\infty$ & \ref{sec:weyl} & 2 & $\to2/\pi$ & $1$ & $\to\pi/2$ & \otherref{app:ratio-sim}--\otherref{app:ratio-cert} & 08\\
$\mathcal O_r$, $r\to\infty$ & \ref{sec:weyl} & 2 & $\to2/\pi$ & $1$ & $\to\pi/2$ & \otherref{app:ratio-sim}--\otherref{app:ratio-cert}, \otherref{app:clifford-orbit} & 08\\
\midrule
$F_6^{\otimes 2}$ & \ref{sec:f6-repetition} & 4 & $135$ & $225$ & $5/3$ & \otherref{app:two-pair} & 07\\
$F_6^{\otimes k}$ & \ref{sec:f6-repetition} & $2k$ & $<(5\sqrt6)^k$ & $15^k$ & $>(\sqrt{3/2})^k$ & \otherref{app:product-theorem}, \otherref{app:f6-amplification}--8 & 06\\
$(F_6^\pm)^{\otimes k}$ & \ref{sec:f6-repetition} & $2k$ & $(5\sqrt6)^k$ & $15^k$ & $(\sqrt{3/2})^k$ & \otherref{app:product-theorem}, \otherref{app:f6-amplification} & 06\\
$\mathcal W_k$ & \ref{sec:unbounded} & $2k$ & $(\sqrt3/2)^k$ & $1$ & $(2/\sqrt3)^k$ & \otherref{app:seed-reduction}--5 & 04\\
\bottomrule
\end{tabular*}
\end{table*}

\emph{The largest ratio.} Alice and Charlie each report $+1$ or $-1$. We consider witnesses linear in the correlations of these outcomes, with weights depending on all inputs and Bob's outcome. There is no additive constant or term involving Bob alone. For a positive real bound the ratio is always smaller than $\pi/2$. To see where this constant comes from, replace Alice's outcome by a fair coin with probability $1-2/\pi$. A real experiment can then reproduce the entire distribution, including the unchanged joint statistics of Bob and Charlie.

Two sequences of finite tests approach $\pi/2$. One uses weighted lists of settings that reproduce certain averages over uniformly random measurements. The other gives every setting explicitly by applying Clifford rotations to a single observable. In any sequence approaching $\pi/2$, the numbers of settings at both ends must diverge. For a star with $m$ independent sources, the ratio for full correlations of all $m$ binary outer outcomes is at most $(\pi/2)^{m-1}$.

\emph{Exact maxima and dimensions.} The real maximum of $T$ was an open problem~\cite{Trillo2023}. We prove that it is $4\sqrt3$. For $F_3$ we show that $6\sqrt6$ is attainable even if one outer system has dimension one. We determine the real maxima of $T$ and $F_3$ for every pair of outer dimensions, with no restriction on Bob. Independent results on the attaining strategies are discussed in the \hyperref[note:independent]{Note added}.

The construction that gives the two sequences approaching $\pi/2$ also yields a family $\mathcal F_n$ based on $n$-qubit Pauli measurements. The ratio increases towards $\sqrt2$. When uniform white noise is added to the ideal Pauli statistics, no linear witness of the same data detects a separation at a higher noise level than $\mathcal F_n$. Already at $n=3$, the real maximum requires the state of one outer party to have rank at least $2^{21}$. In complex theory rank eight suffices at both ends. We write $F_6=\mathcal F_2$ for the two-qubit member. The subscript six counts the vertices in Sec.~\ref{sec:s6-special}. For the one-copy bounds on $F_3$ and $F_6$, invariance of the outer state under partial transposition suffices in place of source independence.

\emph{Experiment.} We tested $F_6$ on eight qubits of \texttt{ibm\_kingston}. The pilot gave $11.96$. The three subsequent runs gave $11.98$, $11.85$ and $12.09$ without postselection or readout correction. All exceed $3\sqrt{15}\simeq11.62$. The differences between runs exceed the sampling errors, so we report the runs separately. The interpretation relies on assumptions about the preparation and the local measurements on a single processor.

\emph{Repetition.} Each of the $k$ repetitions has its own two sources and two outer parties. Bob can coordinate all his outputs through a joint measurement, so the one-copy ratios need not multiply. For $F_3$ and $T$ the ratio never exceeds $3/2$. Giving Bob an extra sign with which to reverse the score of $F_6$ yields a witness $F_6^\pm$ whose ratio grows exactly as $(\sqrt{3/2})^k$. The original $F_6$ has a strictly larger ratio at each finite $k$, with the same exponential growth rate. At $k=2$ its ratio is exactly $5/3$. A second family $\mathcal W_k$ needs only four settings per outer party and gives $(2/\sqrt3)^k$. A previous construction gives unbounded ratios under additional constraints on the observed statistics~\cite{Sarkar2026}. Our results hold over the full source model of Sec.~\ref{sec:model}.

We use the ordinary tensor product over the chosen field. The sources may share classical randomness, but in each component the source states must form a product over that field. In the real model each of these states must itself be real. This assumption is central to the debate over operational and product-state independence~\cite{HoffreumonWoodsIndependence2026,HoffreumonWoodsClarifications2026}. Other real formulations change the composition rule or the allowed states~\cite{BarriosHita2026,HoffreumonWoodsLocality2026,Ying2026}, or introduce a shared real quantum bit~\cite{Aleksandrova2013}. For historical background see Ref.~\cite{MoradiKalarde2026} and for partially independent sources see Ref.~\cite{Weilenmann2025}.

Section~\ref{sec:model} defines the model and the certificate method. Section~\ref{sec:sharp-ratio} gives the sharp ratio and the two sequences. Sections~\ref{sec:finite} and~\ref{sec:s6} treat $F_3$, $T$, the Pauli family and the weaker source assumption. Section~\ref{sec:experiment} describes the experiment, Sec.~\ref{sec:unbounded} treats repetition and Sec.~\ref{sec:conclusions} lists open questions.

We cite the Supplementary Material (SM)~\cite{Supplemental} by section letter and subsection number. Table~\otherref{tab:verification-entrypoints} lists the data, certificates and verification programs in Ref.~\cite{ZenodoRepository}. For the signed and repeated $F_6$ bounds, the SM also identifies the derivations supplied in archives 06 and 07.

\section{Common model, notation, and certificates}\label{sec:model}

For a single system, define the real representation
\[
\mathcal R(M)=\begin{pmatrix}
 \operatorname{Re}M&-\operatorname{Im}M\\
 \operatorname{Im}M& \operatorname{Re}M
\end{pmatrix}.
\]
It preserves products and doubles the trace of a Hermitian matrix. A measurement outcome is represented by an effect $0\preceq M\preceq\id$. Its probability in a state $\rho$ is $\Tr(\rho M)=\tfrac12\Tr[\mathcal R(\rho)\mathcal R(M)]$. In a network the real representation must also respect the separation of sources and measurements~\cite{McKague2009}.

\subsection{Sources, measurements, and probabilities}\label{sec:preparation}

\begin{figure*}[t]
\centering
\includegraphics[width=\textwidth]{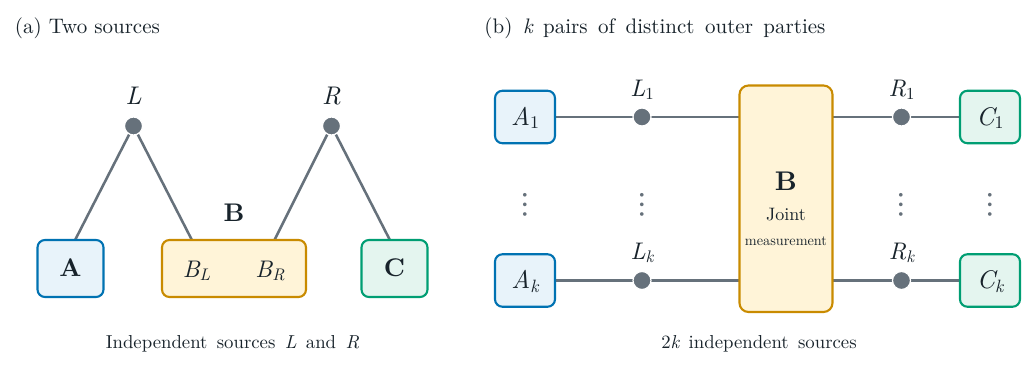}
\caption{Network for one product component of Eq.~\eqref{eq:sources}. (a) The basic network, $k=1$. Source $L$ distributes systems to $A$ and $B_L$, and source $R$ to $B_R$ and $C$. Bob may measure $B_LB_R$ jointly. (b) The network for $k$ repetitions, with $2k$ sources $L_j,R_j$ and distinct outer parties $A_j,C_j$. Bob receives the central inputs of all blocks and may perform one joint measurement on all $2k$ systems.}
\label{fig:networks}
\end{figure*}

In the basic network, two sources $L$ and $R$ connect two outer parties, Alice and Charlie, to a central party, Bob [Fig.~\ref{fig:networks}(a)]. We also call the outer parties the endpoints. Source $L$ distributes systems to Alice ($A$) and Bob ($B_L$), and source $R$ distributes systems to Bob ($B_R$) and Charlie ($C$). To study repetition we use $k$ blocks of this form. The outer parties $A_j,C_j$ with $j=1,\ldots,k$ are all distinct. Source $L_j$ connects $A_j$ to $B_{L,j}$ and source $R_j$ connects $B_{R,j}$ to $C_j$. A single Bob holds all $2k$ central systems [Fig.~\ref{fig:networks}(b)]. The basic network is the case $k=1$, for which we omit the block index.

We compare two models, labeled by $\FF=\RR$ and $\FF=\CC$. In the model $\FF$, a system of dimension $d$ has the Hilbert space $\FF^d$ with a fixed orthonormal basis, and systems are combined by the ordinary tensor product over $\FF$. States and measurement operators are Hermitian matrices with entries in $\FF$, so for $\FF=\RR$ they are real symmetric.

We write $M^{\mathsf T}$, $\overline M$, and $M^\dagger=\overline M^{\mathsf T}$ for the transpose, complex conjugate, and adjoint in the fixed basis, and $\id$ for the identity. The Pauli matrices are
\begin{equation*}
X=\begin{pmatrix}0&1\\1&0\end{pmatrix},\quad
Y=\begin{pmatrix}0&-i\\i&0\end{pmatrix},\quad
Z=\begin{pmatrix}1&0\\0&-1\end{pmatrix}.
\end{equation*}
In either model the maximally entangled vector and its trace identity are
\begin{align*}
|\Phi_d\rangle&=\frac1{\sqrt d}\sum_{r=0}^{d-1}|r,r\rangle,\\
\langle\Phi_d|M\otimes N|\Phi_d\rangle&=\frac1d\Tr(M^{\mathsf T}N).
\end{align*}

The sources prepare
\begin{equation}
\Omega_{\FF}=\sum_{\ell}q_\ell
\bigotimes_{j=1}^{k}
\left(\rho^{(\ell)}_{A_jB_{L,j}}
\otimes\rho^{(\ell)}_{B_{R,j}C_j}\right),
\label{eq:sources}
\end{equation}
where $q_\ell\geq0$, $\sum_\ell q_\ell=1$, and each $\rho^{(\ell)}$ is a state of the model $\FF$, that is, a positive semidefinite matrix over $\FF$ with trace one. A single term describes independent sources. The sum allows a common classical variable independent of the inputs. All spaces are finite dimensional, with no common upper bound on their dimensions unless one is specified.

For $\FF=\RR$, each source state in \emph{every} summand must be real symmetric. Requiring only that the mixture be real and separable over $\CC$ would change the model. For example, put $P_\pm=(\id\pm Y)/2$. The state
\[
\tfrac14(\id\otimes\id+Y\otimes Y)
=\tfrac12(P_+\otimes P_++P_-\otimes P_-)
\]
is real and separable over $\CC$. Transposing one factor changes the sign of $Y\otimes Y$, whereas every mixture of real product states is invariant.

The distinction affects the attainable scores. Take a complex two-source product state $\rho$ and give each party one ancillary qubit, assigning Bob's to the left source. With the factors reordered by party, set
\begin{align*}
\widetilde\rho&=\tfrac12\big(\rho\otimes P_+^{\otimes3}
                   +\overline\rho\otimes P_-^{\otimes3}\big),\\
\widetilde M&=M\otimes P_++\overline M\otimes P_-
\end{align*}
for each local effect $M$. The state and effects are real because conjugation exchanges the projectors. Each state summand is a product of the two sources over $\CC$. Orthogonality of $P_+$ and $P_-$ gives $(p+\overline p)/2=p$ for every probability. The weaker requirement would thus allow even the complex score $F_3=18$ of Eq.~\eqref{eq:f3} in a real simulation.

The parties receive classical inputs and return classical outputs. Party $A_j$ receives $x_j$ and returns $a_j$ using a positive operator-valued measure (POVM) $\{M^{A_j}_{a_j|x_j}\}_{a_j}$, and party $C_j$ receives $z_j$ and returns $c_j$ using $\{M^{C_j}_{c_j|z_j}\}_{c_j}$. Bob receives $y$ and returns $b$ using a POVM $\{E_{b|y}\}_b$ that may act jointly on all his systems. The set of allowed outputs $b$ may depend on $y$. The POVM elements, called effects, satisfy
\begin{equation}
\begin{aligned}
M^{A_j}_{a_j|x_j}&\succeq0,&
\sum_{a_j}M^{A_j}_{a_j|x_j}&=\id_{A_j},\\
E_{b|y}&\succeq0,&\sum_b E_{b|y}&=\id_B,
\end{aligned}
\label{eq:povms}
\end{equation}
with the analogous conditions at $C_j$. Here $B$ denotes all of Bob's systems. We assume that the inputs are independent of the preparation, that the measurement of a party depends only on its own input, and that the parties do not communicate after the inputs arrive.

Write $\mathbf a=(a_1,\ldots,a_k)$ and $\mathbf x=(x_1,\ldots,x_k)$, and similarly for $\mathbf c,\mathbf z$. With the tensor factors ordered as all Alice systems, then all Bob systems, then all Charlie systems, define
\begin{align}
M^A_{\mathbf a|\mathbf x}&=\bigotimes_{j=1}^k M^{A_j}_{a_j|x_j},&
M^C_{\mathbf c|\mathbf z}&=\bigotimes_{j=1}^k M^{C_j}_{c_j|z_j}.
\end{align}
After the factors of Eq.~\eqref{eq:sources} are reordered accordingly, the probabilities are
\begin{align}
&p(\mathbf a,b,\mathbf c\mid\mathbf x,y,\mathbf z)\nonumber\\
&\qquad=\Tr\!\left[\Omega_{\FF}
\left(M^A_{\mathbf a|\mathbf x}\otimes E_{b|y}
\otimes M^C_{\mathbf c|\mathbf z}\right)\right].
\label{eq:born}
\end{align}
For $k=1$ we write $p(a,b,c|x,y,z)$. If Bob has only one input, we omit $y$.

\subsection{Witnesses and their maxima}\label{sec:scores}

A tuple of inputs $(\mathbf x,y,\mathbf z)$ is called a context. A linear witness assigns a score
\begin{equation}
\mathcal X[p]=
\sum_{\substack{\mathbf a,b,\mathbf c\\\mathbf x,y,\mathbf z}}
w_{\mathbf a b\mathbf c|\mathbf x y\mathbf z}
\,p(\mathbf a,b,\mathbf c|\mathbf x,y,\mathbf z)
\label{eq:general-witness}
\end{equation}
to the observed probabilities. The real coefficients $w$ include any input weights and normalization. A context is scored if at least one of its output tuples has a nonzero coefficient. The number of sources and the input and output alphabets are part of the definition. We often write $\mathcal X$ for $\mathcal X[p]$. The optimal value in the model $\FF$ is
\begin{equation}
\beta_{\FF}(\mathcal X)=\sup_{p\text{ obeying Eqs.~\eqref{eq:sources}--\eqref{eq:born}}}\mathcal X[p],
\label{eq:optimum}
\end{equation}
where the supremum includes all finite dimensions. Each exact finite value in Table~\ref{tab:summary} is attained. Arrows and strict inequalities describe limits and bounds. Since $\mathcal X$ is linear in $\Omega_{\FF}$, a mixture in Eq.~\eqref{eq:sources} cannot score more than its best component. Upper bounds can therefore be proved for independent sources, and all our attaining strategies use independent sources. We compare the models through the ratio
\begin{equation*}
\mathrm{C/R}=\beta_{\CC}(\mathcal X)/\beta_{\RR}(\mathcal X),
\end{equation*}
defined for a positive real bound and invariant under positive rescaling. The algebraic maximum allows an arbitrary output distribution at each input tuple. It is the sum, over contexts, of the largest coefficient available in each context.

In all our witnesses the outer outputs are binary, $a_j,c_j\in\{+1,-1\}$. For one block we combine the two effects into the observables
\begin{equation*}
A_x=M^A_{+1|x}-M^A_{-1|x},\qquad C_z=M^C_{+1|z}-M^C_{-1|z}.
\end{equation*}
An observable of this form is Hermitian with eigenvalues in $[-1,1]$, that is, a Hermitian contraction. Conversely, every Hermitian contraction $A_x$ defines a binary POVM with effects $(\id\pm A_x)/2$. If $A_x^2=\id$, the measurement is projective and we call $A_x$ a reflection. This includes the deterministic cases $A_x=\pm\id$. A subscript on an observable is an input, whereas a subscript on a party is a block index. When both are needed we write $A^{(j)}_x$ and $C^{(j)}_z$.

\begin{table}[!tbp]
\caption{One-block witnesses with specified setting counts. See Sec.~\ref{sec:weyl} for the Weyl family and the Clifford orbit $\mathcal O_r$. The columns give the number of inputs of Alice, Charlie, and Bob, the number of Bob's outputs for each input, the number of scored contexts, and the algebraic maximum. For $\mathcal F_n$, $N=4^n-1$ and $G_n=\Sp(2n,2)$.}
\label{tab:witness-list}
\centering
\setlength{\tabcolsep}{3.5pt}
\begin{tabular}{@{}llcccccc@{}}
\toprule
 & Ref. & $x$ & $z$ & $y$ & $b$ & Contexts & Max.\\
\midrule
$F_3$ & \eqref{eq:f3} & $3$ & $3$ & $6$ & $4$ & $18$ & $18$\\[2pt]
$T$ & \eqref{eq:t-witness} & $3$ & $6$ & $1$ & $4$ & $12$ & $12$\\[2pt]
$\mathcal F_n$ & \eqref{eq:sp-witness} & $N$ & $N$ & $|G_n|$ & $4^n$ & $N|G_n|$ & $N$\\[2pt]
$F_6$ & \eqref{eq:f6} & $15$ & $15$ & $720$ & $16$ & $10\,800$ & $15$\\[2pt]
$F_6^\pm$ & \eqref{eq:f6-signed} & $15$ & $15$ & $720$ & $32$ & $10\,800$ & $15$\\[2pt]
$V$ & \eqref{eq:seed} & $4$ & $4$ & $6$ & $8$ & $24$ & $1$\\
\bottomrule
\end{tabular}
\end{table}

The scores are built from the correlators
\begin{align}
\langle A_x E_{b|y} C_z\rangle
&=\sum_{a,c=\pm1} ac\,p(a,b,c|x,y,z)\nonumber\\
&=\Tr\!\left[\Omega_{\FF}(A_x\otimes E_{b|y}\otimes C_z)\right].
\label{eq:correlator}
\end{align}
A \emph{correlation witness} is a real linear combination of these correlators alone,
\[
 F=\sum_{x,y,z,b} w_{xyzb}\langle A_x E_{b|y} C_z\rangle .
\]
There is no offset or term involving Bob alone. In a repetition the product $ac$ becomes $\prod_{j=1}^k a_jc_j$. These correlators include the probability of Bob's outcome $b$. Every outcome of Bob contributes to the scores, so there is no postselection. With all other operators fixed, a score is affine in each observable. At fixed dimensions we may thus optimize over reflections, the extreme points of the Hermitian contractions.

Table~\ref{tab:witness-list} lists the one-block witnesses used in the finite comparisons. The $k$-fold repetition $\mathcal X^{\otimes k}$ of such a witness is defined in the network with $k$ blocks. Bob receives $y=(y_1,\ldots,y_k)$ and returns $b=(b_1,\ldots,b_k)$, and the coefficients are
\begin{equation}
w^{(k)}_{\mathbf a b\mathbf c|\mathbf x y\mathbf z}
=\prod_{j=1}^k w_{a_jb_jc_j|x_jy_jz_j}.
\label{eq:repetition}
\end{equation}
In particular, the family of Sec.~\ref{sec:unbounded} is $\mathcal W_k=V^{\otimes k}$. The score $\mathcal X^{\otimes k}[p]$ is linear in the joint distribution of all $2k+1$ parties and should not be confused with the power $\mathcal X[p]^k$ of a score for one block. Using an optimal strategy independently in every block gives $\beta_{\FF}(\mathcal X^{\otimes k})\geq\beta_{\FF}(\mathcal X)^k$. The inequality can be strict because Bob may measure all his systems jointly and coordinate his outputs. When equality holds for every $k$, we say that the maximum obeys a product rule. The exponential rate of the separation is the limit, when it exists, of $[\beta_{\CC}(\mathcal X^{\otimes k})/\beta_{\RR}(\mathcal X^{\otimes k})]^{1/k}$ for $k\to\infty$.

\emph{Pauli labels and Clifford rotations.} For $n$ qubits write $v=(x_v,z_v)\in\mathcal L_n=\FF_2^{2n}$ and define
\begin{align*}
 P_v&=i^{\,\sum_j x_{v,j}z_{v,j}}\bigotimes_{j=1}^n X^{x_{v,j}}Z^{z_{v,j}},\\
 [u,v]&=x_u\cdot z_v+z_u\cdot x_v\pmod 2 .
\end{align*}
The exponent of $i$ is an integer sum. These Hermitian reflections satisfy $P_uP_v=(-1)^{[u,v]}P_vP_u$ and $P_v^{\mathsf T}=\vartheta(v)P_v$, where $\vartheta(v)=(-1)^{x_v\cdot z_v}$. The symplectic group $G_n=\Sp(2n,2)$ consists of linear maps preserving $[u,v]$. Each $g\in G_n$ has a unitary Clifford lift~\cite{DehaeneDeMoor2003,Zhu2017} such that
\[
 U_g P_v U_g^\dagger=\mu_g(v) P_{gv},\qquad \mu_g(v)=\pm1.
\]
Up to overall phases, the $U_gP_t$ form the Clifford group. Replacing $U_g$ by $U_gP_t$ multiplies $\mu_g(v)$ by the character $\chi_t(v)=(-1)^{[t,v]}$.

\subsection{Outer dimensions}

We also ask which outer dimensions a real strategy needs. For one block, let $\beta_{\RR}(\mathcal X;d_A,d_C)$ be the supremum in Eq.~\eqref{eq:optimum} when the dimensions of $A$ and $C$ are at most $d_A$ and $d_C$, while the dimensions of $B_L$ and $B_R$ remain arbitrary. It cannot decrease when $d_A$ or $d_C$ increases. By the real dimension frontier of $\mathcal X$ we mean this function of $(d_A,d_C)$. A strategy has supports $(d_A,d_{B_L},d_{B_R},d_C)$ if these are the ranks of its reduced states on $A$, $B_L$, $B_R$, and $C$. A one-dimensional outer system has only scalar effects. In each product component its output distribution depends only on its input. Deterministic outputs, repeated measurements and zero effects are allowed.

\subsection{How independent real sources limit the score}\label{sec:real-sources}

For one block, Bob's outcome $b$ leaves the outer parties in the unnormalized conditional state
\begin{equation*}
\sigma_{b|y}=\Tr_B\!\left[\Omega_{\FF}\,(\id_A\otimes E_{b|y}\otimes\id_C)\right]\succeq0,
\end{equation*}
where $\Tr_B$ is the partial trace over Bob's systems. In terms of these states the correlator in Eq.~\eqref{eq:correlator} is $\Tr[\sigma_{b|y}(A_x\otimes C_z)]$. Because Bob's effects sum to the identity, the sum of the conditional states does not depend on $y$ and is fixed by the sources,
\begin{equation*}
\sum_b\sigma_{b|y}=\rho_{AC}=\sum_\ell q_\ell\,\rho^{(\ell)}_A\otimes\rho^{(\ell)}_C .
\end{equation*}
An individual $\sigma_{b|y}$ may be entangled through entanglement swapping. The sum $\rho_{AC}$ is separable over $\FF$.

In the real model each $\rho^{(\ell)}_A$ is a symmetric matrix. Hence $\rho_{AC}$ does not change when only Alice's factor is transposed, and for all real matrices $U$ on $A$ and $W$ on $C$
\begin{equation*}
\Tr[\rho_{AC}(U\otimes W)]=\Tr[\rho_{AC}(U^{\mathsf T}\otimes W)].
\end{equation*}
If $U=A_{x_1}\cdots A_{x_r}$ is a product of real observables, then $U^{\mathsf T}=A_{x_r}\cdots A_{x_1}$ is the same product in reversed order. After summation over Bob's outcomes, the order of Alice's observables can thus be reversed independently of Charlie's. This need not hold in the complex model, where a density matrix and its transpose generally differ. It also need not hold for an individual $\sigma_{b|y}$, even in the real model. The unrestricted one-copy real bounds for $F_3$ and $F_6$ use the source assumption only through this reversal identity. The simulation of Sec.~\ref{sec:sharp-ratio}, the general proof for $\mathcal F_n$, the proofs for $T$, $V$, $F_6^\pm$ and the repetition results retain the product structure in each component of Eq.~\eqref{eq:sources}.

\subsection{From numerical searches to exact certificates}

Each proof of an exact value has two parts. An explicit strategy gives a lower bound, and a certificate gives the matching upper bound. For several witnesses we find certificates using semidefinite programming (SDP) relaxations based on moments~\cite{NPA2007,NPA2008,Pironio2010,Tavakoli2024}. A word $u$ is a product of outer observables, and $\Tr(\sigma_{b|y}u)$ is one of its moments. We suppress identity factors on the other systems. For any list of words $u_1,\ldots,u_n$ the Gram matrix
\begin{equation*}
G_{rs}=\Tr(\sigma_{b|y}u_r^\dagger u_s)
\end{equation*}
is positive semidefinite, because $\sum_{rs}\overline{\alpha_r}G_{rs}\alpha_s=\Tr(\sigma_{b|y}u^\dagger u)\geq0$ for $u=\sum_r\alpha_ru_r$. The score is linear in the moments. The aim is to express the proposed upper bound minus the score as a sum of nonnegative terms.

Let $m$ denote the vector of all moments that enter a proof. In the simplest case a certificate for the bound $\beta$ is an identity
\begin{align}
\beta-\mathcal X(m)
={}&\sum_j\Tr\!\left[Q_jG_j(m)\right]\nonumber\\
&+\sum_t u_t f_t(m)+\sum_s v_s e_s(m).
\label{eq:certificate}
\end{align}
Here $\mathcal X(m)$ is the score expressed through the moments, $G_j(m)\succeq0$ are Gram matrices, $f_t(m)\geq0$ are scalar inequalities, and $e_s(m)=0$ are equalities such as the reversal identity of Sec.~\ref{sec:real-sources}. These expressions are linear in the chosen coordinates, including a constant coordinate. The relations must hold for every strategy retained after simplifying the states and measurements without decreasing the score (SM~\otherref{app:physical-moments} and~\otherref{app:exact-certificate}). The certificate consists of the matrices $Q_j\succeq0$, the numbers $u_t\geq0$, and the numbers $v_s$ of either sign. The right side is then nonnegative and $\mathcal X\leq\beta$. A familiar example is the CHSH expression~\cite{CHSH1969}. For reflections with every $A_x$ commuting with every $C_z$,
\begin{align*}
&2\sqrt2\,\id-\left(A_1C_1+A_1C_2+A_2C_1-A_2C_2\right)\nonumber\\
&\ =\frac1{\sqrt2}\left[\left(A_1-\frac{C_1+C_2}{\sqrt2}\right)^{\!2}
+\left(A_2-\frac{C_1-C_2}{\sqrt2}\right)^{\!2}\right],
\end{align*}
which proves the quantum bound $2\sqrt2$ in both models.

A numerical solver suggests the coefficients. Exact arithmetic verifies the identity and the required signs. For $T$, some equalities express stationarity at an optimum. SM~\otherref{app:t-witness} justifies this reduction before using the equalities. For $F_6^\pm$ the identity leaves a residual of indefinite sign. SM~\otherref{app:f6-amplification} bounds this residual and the positive form using the same moments.

\section{The sharp two-source ratio}\label{sec:sharp-ratio}

\subsection{Universal bound}

Consider a correlation witness as defined in Sec.~\ref{sec:scores}, with two sources and binary outer outcomes. All input and output sets are finite. Bob may choose a different joint measurement for each input. Neither model has a dimension cap.

\noindent\textbf{Theorem (sharp ratio).} For every such witness,
\[
 \beta_{\RR}(F)\geq \frac{2}{\pi}\,\beta_{\CC}(F),\qquad
 \sup_{F:\,\beta_{\RR}(F)>0}
 \frac{\beta_{\CC}(F)}{\beta_{\RR}(F)}=\frac{\pi}{2}.
\]
No finite correlation witness with positive real bound attains the supremum (SM~\otherref{ratio:sec:strict}).

The restriction on the score matters. Equation~\eqref{eq:general-witness} also allows a constant shift. Subtracting $\beta_{\RR}(F)-\epsilon$ from a separating score makes its real bound $\epsilon$ while preserving the positive difference between the two bounds. Such ratios are unbounded as $\epsilon\downarrow0$.

Let $p$ be any complex behavior. Replace Alice's outcome by a fair coin with probability $1-\lambda_A$. Her visibility $\lambda_A$ (denoted by $V$ in SM~\otherref{app:ratio-sim} and~\otherref{app:ratio-strict}) gives
\begin{align*}
p_{\lambda_A}(a,b,c|x,y,z)
={}&\lambda_A p(a,b,c|x,y,z)\\
 &+\tfrac{1-\lambda_A}{2}p(b,c|y,z).
\end{align*}
Bob and Charlie retain their joint distribution. At $\lambda_A=v=2/\pi$ the full distribution $p_v$ has a real simulation. The coin term cancels in Eq.~\eqref{eq:correlator}, so $F[p_v]=vF[p]$. Taking suprema proves the bound. The same argument applies to any linear score odd in Alice's binary outcome, even for an arbitrary finite output at Charlie.

The construction in SM~\otherref{app:ratio-sim} first gives arbitrarily accurate simulations for each product component of Eq.~\eqref{eq:sources}. Bob's measurement prepares conditional operators on the outer systems that sum to a product of marginals. We enlarge Alice's system and choose a basis in which her marginal and all her new measurements are real. Doubling at Charlie then gives real conditional operators with a product sum, which Bob can realize by measuring purifications from the two sources.

To see the origin of the constant, consider an unbiased reflection $D$ at Alice, i.e., $\Tr(\rho_A D)=0$. In the chosen basis the real part $(D+\bar D)/2$ has absolute eigenvalues $|\cos(\theta/2)|$, where $e^{i\theta}$ ranges over the spectrum of $D\bar D$. The construction makes the phase distribution in the enlarged state approach the uniform law. Taking the sign of the real part retains the fraction
\[
 \frac{1}{2\pi}\int_0^{2\pi}|\cos(\theta/2)|\,d\theta
 =\frac{2}{\pi}.
\]
A bias-dependent function gives the same fraction for biased reflections. The approximation suffices for the bound on scores. SM~\otherref{ratio:sec:interior} proves exact simulation for each fixed strategy.

\subsection{Finite witnesses approaching the bound}\label{sec:weyl}

\emph{The overlap rule.} Weight each correlation by the overlap of Alice's observable with Charlie's after the rotation specified by Bob's input and output. Let $d\geq2$ be even. Alice and Charlie receive independent traceless Hermitian reflections $D,E$ on $\CC^d$. Bob receives an independent unitary $U$ and returns $\ell=(p,q)\in\mathbb Z_d^2$. Define $W_{pq}|j\rangle=e^{2\pi iqj/d}|j+p\bmod d\rangle$, $V_\ell=UW_{pq}$ and $\tau_d(X)=\Tr(X)/d$. Writing $B_{\ell|U}$ for Bob's effect to distinguish it from the input $E$, set
\begin{align*}
 F_d^{\mathrm{Weyl}}
  &=(d^2-1)\mathbb E_{D,E,U}\sum_\ell
   t_\ell\langle A_D B_{\ell|U} C_E\rangle,\\
 t_\ell&=\tau_d(DV_\ell E V_\ell^\dagger).
\end{align*}
In the overlap rule we may replace the Weyl operators by any basis of $d^2$ unitary matrices $W_i$ satisfying $\tau_d(W_i^\dagger W_j)=\delta_{ij}$.

\emph{Finite Weyl settings.} How do we choose the settings in this average? For a qubit, imagine measuring spin along a direction chosen uniformly on the Bloch sphere. In any even dimension the analogous choice is
\[
 D=R\,\operatorname{diag}(\id_{d/2},-\id_{d/2})\,R^\dagger ,
\]
where $R$ is a uniformly random unitary (Haar measure). Thus no basis is preferred.

Only finitely many settings are needed. Alice and Charlie draw independently from the same weighted list. The list reproduces the uniform average of $D\otimes D$ exactly. The error in the average of a real function $f$ is at most $1/d$ whenever $|f(D)-f(D')|\leq\|D-D'\|_{\mathrm{op}}$. The right side is the largest change in the expectation value that switching from $D$ to $D'$ can produce in any given state.

Bob draws $U$ independently from a second finite list. Its weights reproduce the Haar average of every product of up to $d$ matrix elements of $U$ and up to $d$ complex conjugate elements. SM~\otherref{ratio:sec:Fd} gives the explicit averages and proves that such lists exist. For any such lists, as $d$ runs through the even integers,
\[
 \beta_{\CC}(F_d^{\mathrm{Weyl}})=1,\qquad
 \lim_{\substack{d\to\infty\\d\ {\rm even}}}
 \beta_{\RR}(F_d^{\mathrm{Weyl}})=\frac{2}{\pi}.
\]

Two maximally entangled pairs and a joint measurement in a maximally entangled basis prepare the outer states $(V_\ell\otimes\id)|\Phi_d\rangle$ with probabilities $1/d^2$. Measuring $D$ and $E^{\mathsf T}$ gives the conditional correlation $t_\ell$. The second moment gives score one. Bessel's inequality applied to the coefficients of the outer observables gives the matching upper bound.

The upper bound must hold uniformly over real strategies of arbitrarily large dimension. SM~\otherref{app:ratio-weyl} reduces the problem to two auxiliary matrices, one at each endpoint. The three cases depend on how much spectral weight these matrices have on negative eigenvalues and near $+1$. SM~\otherref{app:ratio-cert} resolves one case analytically and two with 30 rational certificates (archive~08), verifying positivity of $6\,675$ matrices and $27\,000$ scalar inequalities. The simulation gives the matching lower limit.

\emph{An explicit Clifford orbit.} We can also specify every setting by a finite group action. Set $n=2^r-1$ for $r=1,2,\ldots$ and $d=2^n$. Label the $n$ qubits by the nonzero binary strings of length $r$, in increasing binary order. With the dot product taken modulo two, put
\[
 Q_a=X_a\!\!\prod_{\substack{c<a\\a\cdot c=1}} Z_c,\qquad
 D_*=\sgn\!\left(\sum_a Q_a\right).
\]
Here $X_a$ and $Z_a$ are single-qubit Pauli matrices. The sum has no zero eigenvalue and its positive and negative spectral subspaces have equal dimension (SM~\otherref{ratio:sec:orbitsettings}). Its sign assigns them outcomes $+1$ and $-1$, respectively.

Alice and Charlie independently choose $D=RD_*R^\dagger$ and $E=SD_*S^\dagger$, with $R,S$ uniform over the Clifford group modulo overall phases. Bob receives a uniform symplectic map $g$ and reports a Pauli label $b$. In the overlap rule use $V_b=U_gP_b$, with the Clifford lift $U_g$ and Pauli string $P_b$ of Sec.~\ref{sec:scores}. Each endpoint has $d^2|G_n|$ Clifford labels. Bob has $|G_n|$ inputs and $d^2$ outputs. Different labels can give the same observable and some overlaps vanish, so the label counts alone do not determine the number of scored contexts. Denote the score by $\mathcal O_r$. Then
\[
 \beta_{\CC}(\mathcal O_r)=1,\qquad
 \lim_{r\to\infty}\beta_{\RR}(\mathcal O_r)=\frac{2}{\pi}.
\]
Thus an explicit sequence of finite lists approaches the sharp ratio. The orbit has the required second moment, but the full Haar conditions above fail at large $r$. SM~\otherref{app:clifford-orbit} instead estimates the products of observables that enter the proof. It uses the same rational certificates as the Weyl construction.

At $r=1$ the orbit consists of the six signed Pauli axes. Absorbing signs into the binary outcomes and merging repeated settings gives $F_3/18$ up to output labels (SM~\otherref{ratio:sec:orbitsettings}). This is also the starting point of the normalized Pauli family in Sec.~\ref{sec:sp}. The two families then differ in the choice of endpoint observables.

\subsection{Strictness and visibility}

SM~\otherref{ratio:sec:strict} shows that for each $s$ there is a $\delta_s>0$ such that
\[
 \beta_{\RR}(F)\geq(v+\delta_s)\beta_{\CC}(F)
\]
whenever either endpoint has at most $s$ inputs. This is uniform in the dimensions and in the remaining alphabets. Thus both endpoint input counts must diverge along any sequence approaching $\pi/2$. For the Weyl family an explicit real strategy gives the additional bound
\[
 \beta_{\RR}(F_d^{\mathrm{Weyl}})\geq a_d,\qquad
 a_d=\frac2\pi+\frac{1}{2d}
       +O\!\left(\frac{\log d}{d^2}\right).
\]
Here $a_d$ is the Haar mean of $\tau_d|\operatorname{Re}D|$. A basis rotation achieves at least this mean for the finite law. The expansion describes this strategy and leaves the optimal rate open (SM~\otherref{ratio:sec:haarrate}).

For each fixed finite-dimensional complex strategy there is even a $\lambda_A>v$ allowing an exact real simulation of $p_{\lambda_A}$ (SM~\otherref{ratio:sec:interior}). No such improvement works uniformly. At any fixed $\lambda_A>v$, the ideal Weyl score after randomization equals $\lambda_A$, exceeding the real bound for sufficiently large even $d$.

The common visibility $\nu$ of Eqs.~\eqref{eq:t-visibility} and~\eqref{eq:f6-visibility} scales all scored correlators without specifying the full distribution. The white-noise threshold in Sec.~\ref{sec:sp} instead refers to mixing a specified probability distribution with uniformly random outputs.

\subsection{Stars with more than two sources}\label{sec:star-bound}

Let $m$ independent sources each connect a binary outer party to Bob. For full correlations, i.e., linear combinations of products of all $m$ outer outcomes weighted by Bob's outcome and the inputs, the same construction gives
\[
 \beta_{\CC}(F)\leq(\pi/2)^{m-1}\beta_{\RR}(F).
\]
We apply the simulation at $m-1$ endpoints and double at the last one. The conditional operators still sum to a product, and each simulated endpoint contributes a factor $v$ (SM~\otherref{app:ratio-sim}). This bounds the ratio at fixed $m$. Repetition in Sec.~\ref{sec:unbounded} uses $m=2k$ sources. For example, the ratio $5/3>\pi/2$ for two copies of $F_6$ uses four sources.

\section{Sharp values and dimension frontiers}\label{sec:finite}

\subsection{The permutation witness \texorpdfstring{$F_3$}{F3}}\label{sec:f3}

Alice and Charlie have inputs $x,z\in\{1,2,3\}$. Bob receives a permutation $\pi\in S_3$ and has four outcomes $b\in\{0,1,2,3\}$. In the normalization of Ref.~\cite{Batle2025},
\begin{equation}
F_3[p]=\sum_{\pi\in S_3}\sum_{b=0}^3\sum_{z=1}^3
\sgn(\pi)(-1)^{\delta_{bz}+\delta_{b0}}
\langle A_{\pi(z)}E_{b|\pi}C_z\rangle.
\label{eq:f3}
\end{equation}
The input relation $x=\pi(z)$ selects eighteen scored contexts. The coefficients in Eq.~\eqref{eq:general-witness} are thus the displayed signs times $ac$, with zero coefficient for the remaining contexts.

The exact values are
\begin{equation}
\beta_{\RR}(F_3)=6\sqrt6,\qquad
\beta_{\CC}(F_3)=18.
\label{eq:f3-values}
\end{equation}
The upper bound of Ref.~\cite{Batle2025} is tight. The construction in SM~\otherref{app:f3-attainment} reaches it with supports $(1,1,4,4)$ or $(4,4,1,1)$. Only one source then carries an entangled state. For the complex maximum, use two Bell pairs and measure $(P_1,P_2,P_3)=(X,Y,Z)$ at both ends. Bob jointly measures the three commuting products $P_{\pi(z)}^{\mathsf T}\otimes P_z^{\mathsf T}$ and labels their eigenvalues as in SM~\otherref{app:multicopy-obstructions}. All eighteen scored contexts then contribute one, giving Eq.~\othereqref{eq:e-f3-power-values} at $k=1$.

\begin{table}[!tbp]
\caption{Real outer dimension frontier $\beta_{\RR}(F_3;d_A,d_C)$ for dimension caps $d_A,d_C$, with arbitrary finite Bob dimensions. The table applies to general binary POVMs. Every entry is attained with product sources.}
\label{tab:f3-dimensions}
\centering
\setlength{\tabcolsep}{6pt}
\begin{tabular}{@{}c|ccc@{}}
\toprule
$d_A\backslash d_C$ & $1$ & $2,3$ & $\geq4$\\
\midrule
$1$ & $12$ & $6(1+\sqrt2)$ & $6\sqrt6$\\[4pt]
$2,3$ & $6(1+\sqrt2)$ & $6(1+\sqrt2)$ & $6\sqrt6$\\[4pt]
$\geq4$ & $6\sqrt6$ & $6\sqrt6$ & $6\sqrt6$\\
\bottomrule
\end{tabular}
\end{table}

As Table~\ref{tab:f3-dimensions} shows, dimension four at one end is necessary and sufficient for the unrestricted maximum. When both dimensions are at most three, the maximum is $6(1+\sqrt2)$ unless both systems have dimension one, in which case it is $12$. Supports $(1,1,2,2)$ or $(2,2,1,1)$ suffice for $6(1+\sqrt2)$.

SM~\otherref{app:f3} gives the strategies, the symmetry exchanging the ends and the proof. In any dimension, $F_3\leq6(1+\sqrt2)$ if each of the six outer binary measurements has an effect of rank at most one. Preserving this rank constraint when passing to reflections requires a separate argument (SM~\otherref{app:f3-structural}, archive~01).

\begin{table}[!tbp]
\caption{Real outer dimension frontier $\beta_{\RR}(T;d_A,d_C)$. The asymmetry reflects the different sets of measurements at Alice and Charlie. In the middle column, Alice may have any finite dimension at least two. Bob's dimensions are unrestricted.}
\label{tab:t-witness-dimensions}
\centering
\setlength{\tabcolsep}{8pt}
\begin{tabular}{@{}c|ccc@{}}
\toprule
$d_A\backslash d_C$ & $1$ & $2,3$ & $\geq4$\\
\midrule
$1$ & $6$ & $6$ & $6$\\[4pt]
$\geq2$ & $6$ & $4+2\sqrt2$ & $4\sqrt3$\\
\bottomrule
\end{tabular}
\end{table}

\subsection{The witness \texorpdfstring{$T$}{T}}\label{sec:t-witness}

The witness of Ref.~\cite{Renou2021} uses Alice inputs $i\in\{1,2,3\}$ and Charlie inputs $z\in\{1,\ldots,6\}$. Bob has one fixed measurement and four outcomes $b=(b_1,b_2)\in\{0,1\}^2$. Define
\begin{align}
\bm\sigma(b)&=\left((-1)^{b_2},\,(-1)^{b_1},\,-(-1)^{b_1+b_2}\right),\nonumber\\
\Lambda&=\begin{pmatrix}
1&1&1&1&0&0\\
1&-1&0&0&1&1\\
0&0&1&-1&1&-1
\end{pmatrix}.
\label{eq:t-witness-coefficients}
\end{align}
The three signs satisfy $\sigma_1\sigma_2\sigma_3=-1$. Suppressing Bob's fixed input, the score is
\begin{equation}
T[p]=\sum_{b,i,z}\sigma_i(b)\Lambda_{iz}
\langle A_iE_bC_z\rangle.
\label{eq:t-witness}
\end{equation}
For each fixed $b$, the twelve nonzero terms form three CHSH expressions~\cite{CHSH1969}.

Its exact real and complex maxima are
\begin{equation}
\beta_{\RR}(T)=4\sqrt3,\qquad
\beta_{\CC}(T)=6\sqrt2.
\label{eq:t-witness-values}
\end{equation}
The unrestricted real upper bound follows from SM~\otherref{app:t-prep} and~\otherref{app:t-unrestricted}. The strategy in SM~\otherref{app:t-attainment} attains it with supports $(2,2,4,4)$. For each outcome of Bob, the three CHSH expressions on the conditional outer state are each bounded by $2\sqrt2$. Averaging over outcomes gives $T\leq6\sqrt2$. Two Bell pairs and a Bell measurement by Bob attain all three bounds simultaneously (SM~\otherref{app:t-attainment}). The complex-to-real ratio is $\sqrt{3/2}$.

For $d_A\geq2$ and $d_C\in\{2,3\}$, the exact real value is $4+2\sqrt2$, attained with supports $(2,2,2,2)$. If either outer party has dimension one, the value is $6$ (Table~\ref{tab:t-witness-dimensions}). These statements cover arbitrary binary POVMs.

SM~\otherref{app:t-witness} derives the stationarity conditions used in both certificates. The manuscript sources include the operator rows and equations in \path{analysis/T_rows_and_equations.txt}, with the unrestricted dual matrices in Sec.~4 of that file. Archive~02 supplies the larger dual for $d_C\leq3$ and the verification programs for both bounds.

The sharper benchmark has a direct noise interpretation. If every scored correlator of the ideal complex strategy is multiplied by a common visibility $\nu$, then $T=6\sqrt2\,\nu$ and the threshold is
\begin{equation}
\nu>\frac{4\sqrt3}{6\sqrt2}=\sqrt{\frac23}\simeq0.8165.
\label{eq:t-visibility}
\end{equation}
Here $\nu$ describes the combined effect of noise on the scored correlations.

Chen et al. reported $T=8.09(1)$ after readout correction~\cite{Chen2022}, about $1.162$ above $4\sqrt3$. The same benchmark applies to the photonic experiment~\cite{Wu2022} and to the full sampling scores of Lancaster and Palladino~\cite{LancasterPalladino2025,LancasterPalladinoData}. Their reduced estimator requires extra assumptions about the observables (SM~\otherref{app:t-sampling}). In Sec.~\ref{sec:experiment} we evaluate $F_6$ directly from raw frequencies.

\section{Symplectic Pauli witnesses}\label{sec:s6}

\subsection{Exact values for all numbers of qubits}\label{sec:sp}

For $n\geq1$ let $d=2^n$ and $N=d^2-1$. Use the Pauli labels and Clifford lifts of Sec.~\ref{sec:scores}. Each outer party has $N$ binary observables indexed by the nonzero labels in $\mathcal L_n$. Bob receives $g\in G_n$ and reports $t\in\mathcal L_n$. With $\chi_t(v)=(-1)^{[t,v]}$, define
\begin{equation}
 \mathcal F_n[p]=\frac1{|G_n|}
 \sum_{\substack{g\in G_n,\ t\in\mathcal L_n\\v\in\mathcal L_n\setminus\{0\}}}
 \mu_g(v)\chi_t(v)\langle A_{gv}E_{t|g} C_v\rangle .
 \label{eq:sp-witness}
\end{equation}
Changing a lift translates Bob's output at that setting. The devices may use any measurements and dimensions allowed by Sec.~\ref{sec:model}.

\emph{Relation to the overlap rule.} Choose $D=P_x$ and $E=P_z$ independently and uniformly from the $N$ nonidentity Pauli strings. Use the same Clifford lifts and tensor-product Pauli operators as for $\mathcal O_r$. With $V_t=U_gP_t$, the overlap is
\[
 s(x,g,z,t)=\tau_d(P_x V_t P_z V_t^\dagger)
 =\delta_{x,gz}\,\mu_g(z)\chi_t(z).
\]
The two endpoint averages contribute $1/N^2$ and the prefactor in Sec.~\ref{sec:weyl} contributes $N$. For uniform $g$ the score is therefore exactly $\mathcal F_n/N$. For $n>1$ the Pauli basis differs from the cyclic Weyl basis in dimension $d$. In particular the experimental $F_6$ has 16 central outcomes, whereas $F_6^{\mathrm{Weyl}}$ has 36.

\emph{Ideal Pauli strategy.} Each source emits $|\Phi_d\rangle$. Alice and Charlie measure Pauli observables, and Bob projects onto an orthonormal basis of $B_LB_R$,
\begin{equation}
\begin{aligned}
 A_x&=P_x^{\mathsf T},\qquad C_z=P_z,\\
 |\beta_{g,t}\rangle&=(U_gP_t\otimes\id)|\Phi_d\rangle,\qquad
 E_{t|g}=|\beta_{g,t}\rangle\langle\beta_{g,t}|.
\end{aligned}
\label{eq:sp-ideal}
\end{equation}
Each $t$ occurs with probability $1/d^2$ and leaves the outer systems in $(\overline{V_t}\otimes\id)|\Phi_d\rangle$. The trace identity of Sec.~\ref{sec:preparation} gives
\[
 \langle A_x E_{t|g} C_z\rangle_*=\frac{s(x,g,z,t)}{d^2}.
\]
For $x=gz$, each signed term in Eq.~\eqref{eq:sp-witness} thus contributes $1/d^2$ before averaging over $g$. Their sum over $t$ is one, the largest possible value since the magnitude of a correlator cannot exceed the probability of $t$. Summing over the $N$ labels $z$ attains the algebraic maximum $N$ (SM~\otherref{app:sp-1}).

\emph{Exact values.} In the model of Eq.~\eqref{eq:sources},
\[
 \begin{aligned}
 \beta_{\CC}(\mathcal F_n)&=d^2-1,\\
 \beta_{\RR}(\mathcal F_n)&=(d-1)\sqrt{(d+1)(d+2)/2}.
 \end{aligned}
\]
The real maximum divided by $N$ is $r_d=\sqrt{(d+2)/(2(d+1))}$. Its square is the fraction of nonidentity Pauli strings that are symmetric under transposition. Thus the ratio $1/r_d$ increases strictly to $\sqrt2$ at fixed party number.

\emph{Optimality against white noise.} Let $p_*$ be the distribution of Eq.~\eqref{eq:sp-ideal} and $p_{\mathrm u}$ the uniform distribution of the output triple at every input. Both binary marginals conditional on $t$ are unbiased. Hence $p_\nu=\nu p_*+(1-\nu)p_{\mathrm u}$ is given for all $x,z$, including $x\ne gz$, by
\[
 p_\nu(a,t,c\mid x,g,z)=\frac{1+\nu ac\,s(x,g,z,t)}{4d^2}.
\]
For $0\leq\nu\leq1$ this distribution has a real realization if and only if $\nu\leq r_d$. For $\nu>r_d$ the score $N\nu$ exceeds the real maximum. At the threshold, independent random Pauli relabelings turn an attaining real strategy into exactly $p_{r_d}$. Randomizing Alice's output gives the smaller visibilities (SM~\otherref{app:sp-white-noise}, Eqs.~\othereqref{eq:sp-overlap}--\othereqref{eq:sp-white-opt}). Every linear score $W$ with $W[p_{\mathrm u}]=0$ and $W[p_*]=1$ therefore has $\beta_{\RR}(W)\geq r_d$, with equality for $\mathcal F_n/N$. This statement fixes the ideal distribution and noise model. Attenuation of the scored correlations alone need not specify the full distribution.

\emph{Dimensions at equality.} The complex strategy in Eq.~\eqref{eq:sp-ideal} uses outer ranks $(d,d)$. The smallest real outer marginal ranks attainable together, up to exchange, are
\[
 \begin{cases}
 (1,4) & n=1,\\
 (8,16) & n=2,\\
 (2d,\,d\,2^{d(d+1)/4}) & n\geq3 .
 \end{cases}
\]
For example, at $n=3$ the minimum pair is $(16,2^{21})$. For $n\geq2$ each rank is a multiple of the corresponding entry after ordering the endpoints by their roles in the proof. In a classical mixture these requirements hold separately in every attaining product component, with the exchange allowed in each component.

SM~\otherref{app:symplectic} proves the real bound, with the rank argument in SM~\otherref{app:sp-12}--\otherref{app:sp-16}. For a word whose labels sum to zero, the product of the characters is one at every outcome of Bob. Summing over the outcomes then removes Bob's measurement. For product sources, group averaging factors each such moment into two endpoint averages. The transfer operator in SM~\otherref{app:sp-2} acts on vectors indexed by Pauli labels. At each label it takes an operator-weighted average over the labels whose Pauli strings anticommute with that string. This constrains the moments at high scores. At equality for $n\geq2$ one endpoint realizes the Pauli commutation relations on its marginal support. The relations induced at the other endpoint force the larger rank.

At $n=1$ the three nonzero labels are permuted by $S_3$. Flipping Alice's output and relabeling Bob's outcomes identifies $\mathcal F_1$ with $F_3/6$. At $n=2$ the conventions below give $\mathcal F_2=F_6$ exactly. In $F_6$ the subscript counts the six vertices in the description below. We use this notation for the experiment and the repetition results.

\subsection{The two-qubit witness and its signs}\label{sec:s6-special}

For the measured witness use Sec.~\ref{sec:scores} with $n=2$. Write $\mathcal L=\mathcal L_2=\FF_2^4$ in the coordinate order $v=(x_1,x_2,z_1,z_2)$. The fifteen nonzero labels give the nonidentity two-qubit Pauli observables.

The group $G=\Sp(4,2)$ has $720$ elements and is isomorphic to $S_6$. The Clifford quotient and the exceptional isomorphism are discussed in Refs.~\cite{Zhu2017,Cameron2000}. SM~\otherref{app:s6} identifies these Paulis with the fifteen edges on six vertices via the even-weight subspace of $\FF_2^6$. Two distinct edges sharing a vertex correspond to anticommuting Paulis.

We choose a Clifford lift $U_g$ for each $g$ separately, without imposing a representation law. For $F_6$ we fix the signs $\mu_g(v)$ as in SM~\otherref{app:s6}.

Flipping an outer output as a function of its local input also preserves the optimum. Such flips multiply the coefficients by $\alpha(gv)\gamma(v)$ for arbitrary sign functions $\alpha,\gamma$. We fix the output labels in SM~\otherref{app:s6}, where the signs take the form
\begin{equation}
\mu_g(v)=\nu_g(v)\,\vartheta(v)^{p(g)},\qquad
\vartheta(v)=(-1)^{n_Y(v)},
\label{eq:mu-nu}
\end{equation}
where $\nu_g(v)$ denotes an edge orientation sign, distinct from the visibility $\nu$. Here $p(g)$ is the permutation parity. Each $Y$ factor of $P_v$ corresponds to $x_j=z_j=1$, so their number satisfies $n_Y(v)\equiv x_v\cdot z_v\pmod2$. This gives the transpose sign of Sec.~\ref{sec:scores}. For odd $g$ the factor $\vartheta(v)$ is not a character of $\mathcal L$, so no unitary lift has signs $\nu_g$. They correspond to the antiunitary $U_gK$, with $K$ complex conjugation. Even allowing all three parties to relabel outputs cannot turn $\nu_g$ into $\mu_g$ at fixed inputs. SM~\otherref{app:s6} proves this inequivalence. Both arrays nevertheless have the same real maximum $3\sqrt{15}$. Different pairings cancel the remainder terms in the two proofs.

Both outer parties have fifteen inputs, labeled by $\mathcal L\setminus\{0\}$, and binary outputs. Bob receives $g\in G$ and has sixteen outcomes $t\in \mathcal L$. Define the normalized witness
\begin{equation}
F_6[p]=\frac{1}{720}\sum_{g\in G}\sum_{v\ne0}\sum_{t\in \mathcal L}
\mu_g(v)(-1)^{[t,v]}
\langle A_{gv}E_{t|g}C_v\rangle.
\label{eq:f6}
\end{equation}
There are $720\times15=10\,800$ scored contexts. The factor $1/720$ makes the algebraic maximum $15$. Equivalently, if $(g,v)$ is sampled uniformly, $F_6$ is fifteen times the mean of the signed outcome
\begin{equation}
q=ac\,\mu_g(v)(-1)^{[t,v]}\in\{+1,-1\}.
\label{eq:f6-score}
\end{equation}
The measured signs are fixed by the witness. The devices may implement any strategy allowed by Sec.~\ref{sec:model}.

The exact values are
\begin{equation}
\beta_{\RR}(F_6)=3\sqrt{15},\qquad
\beta_{\CC}(F_6)=15,
\label{eq:f6-values}
\end{equation}
giving C/R $=\sqrt{5/3}$. The real construction with supports $(16,16,8,8)$ achieves both minimum outer ranks of Sec.~\ref{sec:sp}.

In the ideal two-qubit strategy each source emits $|\Phi_4\rangle$. In the computational basis, Bob's ideal measurement in Eq.~\eqref{eq:sp-ideal} projects onto the vectors
\begin{equation}
|\beta_{g,t}\rangle=\frac12\sum_{r,s=0}^3
(U_gP_t)_{rs}|r\rangle_{B_L}|s\rangle_{B_R}.
\label{eq:bob-basis}
\end{equation}
It gives
\begin{equation}
\langle A_{gv}E_{t|g}C_v\rangle
=\frac1{16}\mu_g(v)(-1)^{[t,v]},
\end{equation}
so all scored terms contribute with the required sign and $F_6=15$. This uses supports $(4,4,4,4)$, or eight qubits in total. With $\nu_g$ in place of $\mu_g$, the same strategy gives $15$ for even settings and $9-6=3$ for odd settings, since six labels have an odd number of $Y$ factors. The average is $9$. This calculation concerns the specified strategy and leaves the complex optimum of the modified array undetermined.

The real upper bound follows from a sum of squares. Reversal and the group average cancel the remaining words. SM~\otherref{app:s6} gives all $24$ seeds and the attaining real strategies for both sign choices. For the measured signs, SM~\otherref{app:sp-2} rearranges the same certificate into a form that can be checked by hand on the six vertices. Archive~03 verifies the original witness.

Under the common visibility model of Eq.~\eqref{eq:t-visibility}, the ideal complex score becomes $15\nu$. The threshold for beating the real bound is
\begin{equation}
\nu>\frac{3\sqrt{15}}{15}=\sqrt{3/5}\simeq0.7746 .
\label{eq:f6-visibility}
\end{equation}
The corresponding threshold is $\sqrt{2/3}\simeq0.8165$ for $F_3$, $T$, and the signed witness of Sec.~\ref{sec:f6-repetition}.

\subsection{A weaker source assumption for the two smallest cases}\label{sec:sp-weak}

Consider an arbitrary real state on $A,B,C$ with fixed local POVMs for each input. Let $\rho_{AC}$ be its outer marginal. Both $F_3\leq6\sqrt6$ and $F_6\leq3\sqrt{15}$ hold whenever $\rho_{AC}^{T_A}=\rho_{AC}$, regardless of Bob's correlations with the outer parties. The same product strategies attain equality in this larger class.

More generally, define
\begin{equation}
\varepsilon_{AC}=\max_{J_A,J_C}
\left|\Tr[\rho_{AC}(J_A\otimes J_C)]\right|,
\label{eq:skew-size}
\end{equation}
where the $J$'s are real skew-symmetric matrices of operator norm at most one. This quantity vanishes exactly under the stated invariance. It measures the part of $\rho_{AC}$ invisible to products of local real effects~\cite{HardyWootters2012}. SM~\otherref{app:skew} gives the quantitative bounds
\begin{align}
F_3&\leq6\sqrt6+5\varepsilon_{AC},\nonumber\\
F_6&\leq3\sqrt{15}+\tfrac{37}{5}\varepsilon_{AC}.
\label{eq:skew-bounds}
\end{align}
The all-$n$ argument of SM~\otherref{app:symplectic} uses the product marginal in each component. For $T$ the partial-transpose condition alone is insufficient. The real common-source model in the proof of Proposition~3 of Ref.~\cite{Ward2026} has $\rho_{AC}^{T_A}=\rho_{AC}$ and reaches $T=2+4\sqrt2>4\sqrt3$. Its outer marginal is diagonal in a real product basis. Our extension to correlated sources concerns only the score bounds for $F_3$ and $F_6$. The dimension results and the proofs for $T$, $V$, $F_6^\pm$ and repetition retain Eq.~\eqref{eq:sources}.

\section{Implementation on eight superconducting qubits}\label{sec:experiment}

\begin{figure}[!tbp]
\centering
\includegraphics[width=\columnwidth]{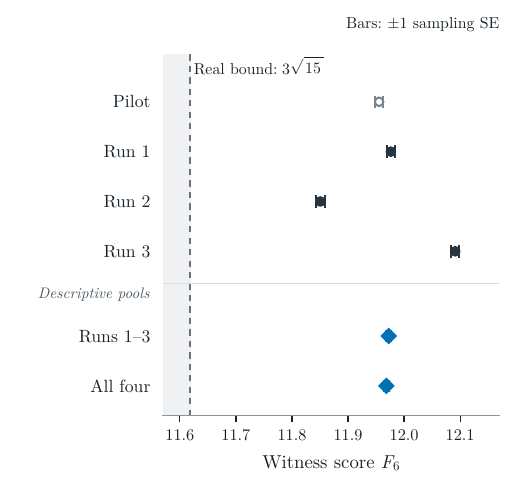}
\caption{The pilot, three subsequent runs, and descriptive pools for $F_6$ on \texttt{ibm\_kingston}. Error bars give one conditional sampling standard error. The variation of the run means is shown separately by their positions. Each run has $10\,800$ contexts and $128$ shots per context. The dashed line marks the real bound $3\sqrt{15}$. SM~\otherref{app:experiment} gives the counts and pooling history.}
\label{fig:experiment}
\end{figure}

\begin{figure*}[!tp]
\centering
\includegraphics[width=\textwidth]{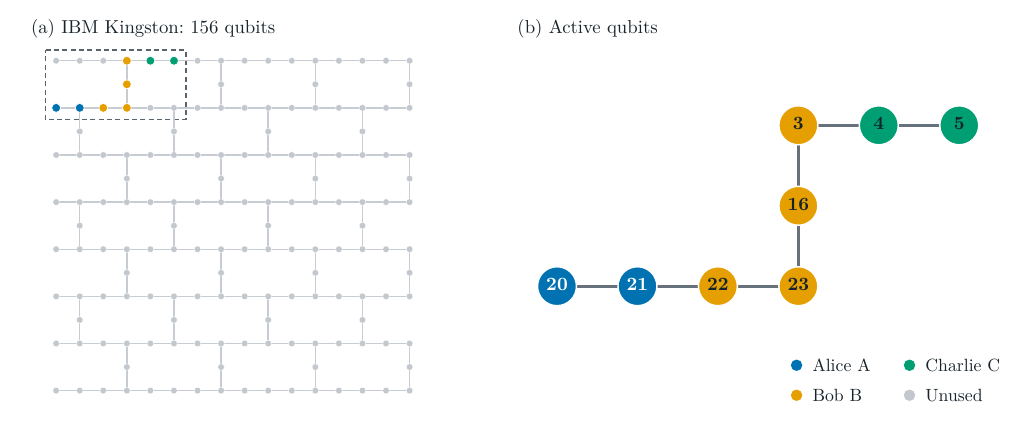}
\caption{Physical allocation on \texttt{ibm\_kingston}. (a) The full coupling graph of the $156$ qubits; the dashed box identifies the region enlarged in (b). (b) The eight active qubits, labeled by physical index and colored by party: $A=(20,21)$, $B_L=(22,23)$, $B_R=(16,3)$, and $C=(4,5)$. Both parts of Bob's system have the same color. Lines indicate available hardware couplings. The graph agrees with all four calibration records; coordinates come from the official IBM configuration~\cite{QiskitKingston2026}.}
\label{fig:kingston}
\end{figure*}

We implemented the 16-outcome strategy of Sec.~\ref{sec:s6-special} for $\mathcal F_2=F_6$ on \texttt{ibm\_kingston} using IBM Quantum services~\cite{IBMQuantum} on 2 November 2026. Two qubits encode each system $A,B_L,B_R,C$. In that logical order, the physical qubits are
\begin{equation}
(20,21;\ 22,23;\ 16,3;\ 4,5).
\label{eq:physical-qubits}
\end{equation}
Thus Alice uses qubits $20,21$, Bob uses $22,23,16,3$, and Charlie uses $4,5$. Figure~\ref{fig:kingston} shows their positions and the couplings within the active region.

For input $g$, Bob's circuit applies $U_g^\dagger$ to $B_L$ and performs Bell decoding on the central qubit pairs, with the internal swap required by the layout. Local basis rotations implement the outer Pauli measurements. The fixed decoder converts the eight recorded bits into $(a,t,c)$ and the score in Eq.~\eqref{eq:f6-score}.

Two transpose signs play different roles. Alice multiplies the measured Pauli parity by $\vartheta(gv)$ to implement $P_{gv}^{\mathsf T}$. This is a fixed relabeling of her binary output at input $x=gv$. Omitting it changes the strategy to $A_x=P_x$ and leaves the real bound unchanged. The factor $\vartheta(v)^{p(g)}$ in Eq.~\eqref{eq:mu-nu} belongs to the witness. Omitting that factor replaces $\mu_g$ by $\nu_g$ and changes the functional. SM~\otherref{app:experiment} compares the three scores on the same recorded bits.

The records contain a planning pilot followed by three runs. Each run covers all $10\,800$ contexts with $128$ shots per context, or $1\,382\,400$ shots. Scores use every raw outcome, without readout correction. The three subsequent runs give, respectively,
\begin{align}
\widehat F_6^{(1)}&=11.9764\pm0.0077,\nonumber\\
\widehat F_6^{(2)}&=11.8506\pm0.0078,\nonumber\\
\widehat F_6^{(3)}&=12.0912\pm0.0075,
\label{eq:experiment-value}
\end{align}
where the uncertainties are sampling standard errors calculated within each run and context. Each run exceeds the real bound $3\sqrt{15}\simeq11.61895$.

Conditional on the submitted order and assuming independent shots, Hoeffding's inequality~\cite{Hoeffding1963} with failure probability $\alpha/3$ per run gives simultaneous lower endpoints $11.9039$, $11.7780$, and $12.0186$ for the three expected scores. Here $\alpha=2.8665\times10^{-7}$, numerically the one-sided Gaussian five-sigma tail. For any real explanation with a fixed state and fixed local measurements for each input within a run, Eq.~\eqref{eq:skew-bounds} requires $\varepsilon_{AC}>0.0214$ in every run at this simultaneous confidence level. SM~\otherref{app:experiment} gives the inference and its assumptions.

The sample standard deviation of the run means, $0.1203$, exceeds the sampling errors. We therefore present the runs separately as the main evidence. Figure~\ref{fig:experiment} also retains the pilot and both pooled summaries. The pilot gives $11.9554$, the three subsequent runs pooled give $11.9727$, and the descriptive four-run pool gives $11.9684$ from $5\,529\,600$ shots. SM~\otherref{app:experiment} records the selected pilot and retrospective pooling history and gives the sampling errors for these fixed data summaries. The ratio $11.9727/15\simeq0.7982$ for Runs~1--3 lies between the two visibility thresholds in Sec.~\ref{sec:s6}. This comparison uses a common attenuation model and does not predict the noise in a different experiment.

The scores also vary within runs. If device behavior varies independently of the random permutation of contexts, the expected score averaged over permutations is the mean of the witness values at the successive positions. The conditional endpoints above do not include fluctuations from assigning contexts to positions. As a diagnostic, we divide each submitted list into quarters. All sixteen estimates exceed the real bound. The lowest, in the third quarter of Run~2, is $11.677\pm0.019$ under the sampling model of SM~\otherref{app:experiment-quarters}. These data provide evidence against a favorable ordering as the explanation for the excess, while leaving open the effect of arbitrary drift.

The AI tools identified in the Acknowledgments assisted in planning the experiment. The estimates use the recorded hardware outcomes. The archive supplies counts, individual shots, calibration and circuit records, per-context summaries, and reproduction code. The audit of all $43\,200$ circuits verifies the nominal construction. Context-independent local measurements and the condition on the outer marginal remain physical assumptions on a shared processor. SM~\otherref{app:experiment} examines dependence on remote settings and finds no statistically significant effect after accounting for the twelve tests.

\section{Repeated witnesses and unbounded ratios}\label{sec:unbounded}

\subsection{A four-input witness and its repetitions}

For this construction each outer party has four inputs $x,z\in\{0,1,2,3\}$ and binary outputs. Bob receives $\pi\in S_3$, extended to fix $0$, and returns a sign vector in
\begin{equation}
H_\pi=\left\{h\in\{+1,-1\}^4:
\prod_{z=0}^3 h_z=-\sgn(\pi)\right\}.
\label{eq:seed-outputs}
\end{equation}
There are eight legal outputs. Define
\begin{equation}
V[p]=\frac1{24}\sum_{\pi\in S_3}\sum_{z=0}^3\sum_{h\in H_\pi}
h_z\langle A_{\pi(z)}E_{h|\pi}C_z\rangle.
\label{eq:seed}
\end{equation}
This is the seed $V=\mathcal W_1$. All four inputs label freely chosen binary measurements. The additional coordinate makes the legal output set closed under $h\mapsto-h$, because the product contains four signs. This antipodal symmetry supplies the product theorem below. Fixing $A_0=C_0=\id$ and $h_0=+1$ gives $V=(F_3+6)/24$ (SM~\otherref{app:seed-fourth-input}, Eq.~\othereqref{eq:e-restricted-f3-seed}). With all four coordinates free the exact values are
\begin{equation}
\beta_{\RR}(V)=\eta=\frac{\sqrt3}{2},\qquad
\beta_{\CC}(V)=1.
\label{eq:seed-values}
\end{equation}
The real upper bound uses the computer-assisted certificate in SM~\otherref{app:seed-certificate} and archive~04. SM~\otherref{app:seed-attainment} constructs strategies with supports $(1,1,8,8)$ over $\RR$ and $(2,2,2,2)$ over $\CC$ attaining these values. As for $F_3$, the real seed maximum is attained with a deterministic outer party and one nontrivial bipartite source. In that restricted network, real simulation of bipartite complex correlations~\cite{McKague2009} implies equal real and complex maxima when dimensions are unrestricted. The second source raises the full complex maximum. For $T$, a one-dimensional outer system gives only $6$, so its real optimum has a different source requirement.

Now use $k$ distinct outer pairs and all $2k$ sources of Eq.~\eqref{eq:sources}. In each block draw $(\pi_j,z_j)$ independently and uniformly from the $24$ possibilities. Give $x_j=\pi_j(z_j)$ to Alice~$j$, $z_j$ to Charlie~$j$ and $\bm\pi$ to Bob. Bob reports one tuple $\mathbf h=(h^{(1)},\ldots,h^{(k)})$ with $h^{(j)}\in H_{\pi_j}$. The repetition $\mathcal W_k=V^{\otimes k}$ of Eq.~\eqref{eq:repetition} has score
\begin{align}
\mathcal W_k[p]
={}&\frac1{24^k}
\sum_{\substack{\bm\pi,\mathbf z,\mathbf h\\\mathbf a,\mathbf c}}
\left(\prod_{j=1}^k a_jc_jh^{(j)}_{z_j}\right)\nonumber\\
&\qquad\times
p(\mathbf a,\mathbf h,\mathbf c\mid
\bm\pi(\mathbf z),\bm\pi,\mathbf z).
\label{eq:product-witness}
\end{align}
Here $\bm\pi(\mathbf z)=(\pi_1(z_1),\ldots,\pi_k(z_k))$, and the sum includes only legal $\mathbf h$. Equation~\eqref{eq:born} supplies the probabilities with $y=\bm\pi$ and $b=\mathbf h$, allowing an arbitrary joint Bob POVM. Equation~\eqref{eq:product-witness} is a linear functional of the full joint distribution.

The exact maxima are
\begin{equation}
\beta_{\RR}(\mathcal W_k)=\eta^k,\qquad
\beta_{\CC}(\mathcal W_k)=1,
\qquad \mathrm{C/R}=(2/\sqrt3)^k.
\label{eq:unbounded-values}
\end{equation}
Product strategies attain both values. We show below why a joint measurement by Bob cannot increase the real score.

\begin{table*}[t]
\caption{Comparison with $2k$ distinct outer parties and $2k$ sources. Each score has complex maximum one. For each central outcome $\ell$, Ref.~\cite{Sarkar2026} requires $p(\ell)=2^{-2k}$ and the maximal conditional Bell value $\langle\mathcal I_\ell\rangle=2(2k-1)$, with the Bell operator defined in Eq.~(3) of its arXiv version. Our bounds apply to the full model of Sec.~\ref{sec:model}. The normalized gap is one minus the real supremum.}
\label{tab:families-comparison}
\centering\small
\begin{tabular}{@{}lccccc@{}}
\toprule
Family & Outer inputs & Central inputs & Central outputs & C/R & Normalized gap\\
\midrule
Ref.~\cite{Sarkar2026}, conditional & $3$ & $1$ & $2^{2k}$ & $\geq 2k-1$ & $\geq1-(2k-1)^{-1}$\\[4pt]
$\mathcal W_k$ & $4$ & $6^k$ & $8^k$ & $(2/\sqrt3)^k$ & $1-\eta^k$\\[4pt]
$(F_6^\pm)^{\otimes k}/15^k$ & $15$ & $720^k$ & $32^k$ & $(\sqrt{3/2})^k$ & $1-(\sqrt{2/3})^k$\\[4pt]
$F_6^{\otimes k}/15^k$ & $15$ & $720^k$ & $16^k$ & $>(\sqrt{3/2})^k$ & $>1-(\sqrt{2/3})^k$\\
\bottomrule
\end{tabular}
\end{table*}

\subsection{Why the product rule needs a proof}

Fix a product preparation and the outer measurements in one block. The signed partial traces
\begin{align*}
\mathsf A_x&=\Tr_A[(A_x\otimes\id)\rho_{AB_L}],\\
\mathsf C_z&=\Tr_C[(\id\otimes C_z)\rho_{B_RC}]
\end{align*}
act on Bob's two systems. Before averaging over $\pi$, the contribution to $V$ is $\sum_h\Tr(E_{h|\pi}K_h)$ with score operator
\[
 K_h=K_{\pi,h}=\tfrac14\sum_{z=0}^3
 h_z\,\mathsf A_{\pi(z)}\otimes\mathsf C_z .
\]
Optimizing over Bob's measurement at that input gives
\begin{equation}
\max_{\substack{E_h\succeq0\\\sum_hE_h=\id}}
\sum_h\Tr(E_hK_h)
=\min_{Y\succeq K_h\ \forall h}\Tr Y,
\label{eq:hub-dual}
\end{equation}
where $E_h=E_{h|\pi}$. For $V$, both $h$ and $-h$ are legal and $K_{-h}=-K_h$. A feasible dual matrix therefore obeys $Y\succeq\pm K_h$ and $Y\succeq0$. These inequalities imply that tensor products of feasible dual matrices bound every product score operator, including the optimization over a joint central POVM. Averaging the independently chosen inputs and applying the real seed bound to each distinct outer pair proves Eq.~\eqref{eq:unbounded-values}. Linearity covers classical mixtures. SM~\otherref{app:product-theorem} gives the tensor identity and proof, related to product results for SDPs and quantum XOR systems~\cite{MittalSzegedy2007,Cleve2008}.

For the earlier witnesses, joint coordination at Bob produces real strategies satisfying
\begin{equation}
\beta_{\RR}(\mathcal X^{\otimes k})\geq\frac23\,
\beta_{\CC}(\mathcal X)^k,\qquad \mathcal X\in\{F_3,T\},
\label{eq:multicopy-obstruction}
\end{equation}
whereas the complex maxima are exactly $\beta_{\CC}(\mathcal X)^k$. The ratios for these repeated tests are therefore at most $3/2$ for every $k$. For $F_3$, deterministic coordination of Bob's output labels suffices. For $T$, two real maximally entangled states of local dimension four per block give the same obstruction. SM~\otherref{app:multicopy-obstructions} gives the constructions. For $k\geq3$ they exceed the powers of the single-copy real maxima.

\subsection{The signed witness and repetition of \texorpdfstring{$F_6$}{F6}}\label{sec:f6-repetition}

The sixteen outputs of $F_6$ do not occur in opposite pairs. In fact no character $\chi_t(v)=(-1)^{[t,v]}$ is $-1$ on every nonzero $v$. Give Bob an additional output $s=\pm1$ and multiply the score by $s$. With the same settings and signs as in Eq.~\eqref{eq:f6}, this defines
\begin{equation}
F_6^\pm[p]=\frac1{720}\sum_{g\in G}\sum_{v\ne0}\sum_{s,t}
s\,\mu_g(v)\chi_t(v)
\langle A_{gv}E_{s,t|g}C_v\rangle .
\label{eq:f6-signed}
\end{equation}
Here $v\in \mathcal L\setminus\{0\}$ and $t\in \mathcal L$. Restricting Bob to $s=+1$ recovers the witness measured in Sec.~\ref{sec:experiment}. The unrestricted 32-outcome witness has exact values
\begin{equation}
\beta_{\RR}(F_6^\pm)=5\sqrt6,\qquad
\beta_{\CC}(F_6^\pm)=15.
\label{eq:f6-signed-values}
\end{equation}
The real strategy in SM~\otherref{app:f6-amplification}, Eqs.~\othereqref{eq:pm-outer-tuples}--\othereqref{eq:pm-real-value}, attains $5\sqrt6$ with two maximally entangled pairs of local dimension eight. The complex strategy for $F_6$ still attains $15$. The upper bound confines a putative violation to a neighborhood of an attaining strategy and controls deviations there. The comparison in SM~\otherref{app:f6-amplification} uses the operator estimates in \path{Proof.pdf} and \path{Derivations.pdf} (archive~06, also in \path{supplement/signed/}). Archive~06 supplies the exact tables and verification code.

For fixed $g,t$, reversing $s$ negates the central score operator. The product theorem of SM~\otherref{app:product-theorem} therefore applies with $2k$ distinct outer parties and an arbitrary joint measurement by Bob. In the network of Fig.~\ref{fig:networks}(b),
\begin{align}
\beta_{\RR}((F_6^\pm)^{\otimes k})&=(5\sqrt6)^k,\nonumber\\
\beta_{\CC}((F_6^\pm)^{\otimes k})&=15^k .
\label{eq:f6-signed-product}
\end{align}
Thus the ratio is exactly $(\sqrt{3/2})^k$.

For the unsigned witness write $R_k=\beta_{\RR}(F_6^{\otimes k})$ and $B=5\sqrt6$. For every integer $k\geq1$ we obtain
\begin{equation}
\begin{gathered}
R_2=(3\sqrt{15})^2=135,\qquad
\beta_{\CC}(F_6^{\otimes k})=15^k,\\
\max\!\left\{(3\sqrt{15})^k,3\sqrt{10}\,B^{k-1}\right\}
\leq R_k<B^k .
\end{gathered}
\label{eq:f6-repetition-values}
\end{equation}
Repeating the one-copy real optimizer gives $135$. To find the marginal score for each copy, average over the other copy's input and sum over its output. Orient the signs as in SM~\otherref{app:two-pair-marginals} and divide both scores by $3\sqrt{15}$. If their mean is $f$, a joint score above $135$ would force a larger loss $1-f$ than the certificate permits. SM~\otherref{app:two-pair} combines the local comparison in SM~\otherref{app:two-pair-loss} with the ten inputs of Table~\otherref{tab:two-pair-inputs}. Archive~07 gives the auxiliary derivations and 19 rational certificates, indexed in \path{CLAIMS.md}. The ratio at four sources is therefore $225/135=5/3$.

For the second lower bound Bob performs the optimal signed measurement on copies $2,\ldots,k$. The product of the signs selects one of two measurements on copy~1, with scores $\pm3\sqrt{10}$ (SM~\otherref{app:f6-unsigned}, Eqs.~\othereqref{eq:f6-opposite-scores}--\othereqref{eq:f6-controlled-povm}). This copy uses two real maximally entangled pairs of local dimensions eight and $1024$. All outer measurements stay fixed. Bob reports only the $k$ labels. The squared lower bounds divided by $B^{2k}$ are $(9/10)^k$ and $3/5$. The second is larger precisely for $k\geq5$. Thus classical coordination by Bob suffices for the gain.

For $k\geq2$, SM~\otherref{app:f6-fixed} proves optimality of the second construction under the restrictions on the outer observables specified there, including Eq.~\othereqref{eq:pm-outer-tuples}.

Fixing all signs to $+1$ gives $R_k\leq B^k$. For strictness, SM~\otherref{app:f6-unsigned} uses the operator estimates of archive~06 to show that near equality forces each outer pair close to a signed optimum [Eq.~\othereqref{eq:f6-outer-limit}], even for growing dimensions. For those ideal observables the top eigenspaces of the unsigned outputs together carry at most half the weight of the outer state. This excludes equality in the supremum.

The common exponential rate follows already from $\sqrt{3/5}\leq R_k/B^k\leq1$, by taking $k$th roots. Thus
\begin{equation}
\lim_{k\to\infty}R_k^{1/k}=5\sqrt6,\qquad
\lim_{k\to\infty}(15^k/R_k)^{1/k}=\sqrt{3/2}.
\label{eq:f6-rate}
\end{equation}

\subsection{Resources and comparison}

For $\mathcal W_k$, each outer party has four inputs and a binary output. Bob has $6^k$ inputs and $8^k$ output tuples. There are $24^k$ scored contexts. The repetitions of $F_6$ and $F_6^\pm$ use fifteen inputs at each outer party, $720^k$ central inputs, and $(10\,800)^k$ scored contexts. Bob has $16^k$ output tuples for $F_6$ and $32^k$ for $F_6^\pm$. The latter can be grouped into $2\cdot16^k$ outcomes by retaining only the product of the signs. The seed family uses fewer settings and has a smaller exponential rate.

The ratios for $\mathcal W_k$ and repeated $F_6^\pm$ first exceed two at $k=5$ and $k=4$, respectively. Under the auxiliary conditions of Table~\ref{tab:families-comparison}, Ref.~\cite{Sarkar2026} guarantees a ratio of at least $2k-1$. Among $k\geq2$, our two exact ratios first exceed this benchmark at $k=28$ and $k=18$, respectively. For $k=1$ the benchmark is one. All three of our families increase the number of parties with $k$. The ratios concern linear scores. For example, the winning probability $(1+\mathcal W_k)/2$ has real maximum $(1+\eta^k)/2$ and complex maximum one.

\section{Conclusions}\label{sec:conclusions}

For two independent sources the supremum of the complex-to-real ratio for correlation witnesses with a positive real bound is $\pi/2$. Replacing Alice's binary outcome by a fair coin with probability $1-2/\pi$ allows a real simulation of the whole distribution. This gives the upper bound. The strict gap for bounded input counts (SM~\otherref{ratio:sec:strict}) excludes equality for any finite test. The Weyl witnesses and the explicit Clifford orbits approach the supremum as the numbers of settings at both ends diverge. For a star with $m$ sources and scores linear in the product of all $m$ binary outer outcomes, the ratio is at most $(\pi/2)^{m-1}$.

We determine the real maxima of $F_3$ and $T$ for every pair of outer dimensions. The value $F_3=6\sqrt6$ is attainable with outer dimensions one and four. Reaching $T=4\sqrt3$ requires at least two dimensions for Alice and four for Charlie. This benchmark applies to the full $T$ score under the source assumptions of Sec.~\ref{sec:preparation}. For the Pauli family $\mathcal F_n$ the ratio increases from $\sqrt{3/2}$ towards $\sqrt2$. When the ideal probability table is mixed with uniform white noise, the exact visibility threshold is $r_d$. At $n=3$ the real maximum requires rank at least $2^{21}$ at one end, whereas rank eight suffices at both ends for the complex maximum.

On eight superconducting qubits the pilot gave $F_6=11.96$. The subsequent runs gave $11.98$, $11.85$, and $12.09$ without readout correction or postselection. All exceed $3\sqrt{15}\simeq11.62$. The spread exceeds the sampling errors. A single processor cannot independently establish the preparation and measurement assumptions. In the real model, invariance of the outer state under partial transposition guarantees the one-copy bounds on $F_3$ and $F_6$. The same condition is insufficient for $T$ (Sec.~\ref{sec:sp-weak}). With a fixed state and fixed local measurements, exceeding either bound in expectation requires outer correlations invisible to products of local real effects.

With $2k$ independent sources and $2k$ distinct outer parties, Bob may measure all his systems jointly. The witnesses $F_3$, $T$, and $F_6^\pm$ share the one-copy ratio $\sqrt{3/2}$. The first two ratios never exceed $3/2$ under repetition, whereas the third equals $(\sqrt{3/2})^k$. The four-input family $\mathcal W_k$ gives $(2/\sqrt3)^k$. For the unsigned $F_6$ the ratio is $\sqrt{5/3}$ for one copy and $5/3$ for two copies with four sources. Bob gains nothing at two copies, but classical coordination beats the product of the real maxima for every $k\geq5$. The unsigned ratio remains larger than the signed one for all finite $k$, with the same exponential rate.

Can Bob already improve the unsigned score at $k=3$ or $4$? The exact real values $R_k$ remain open for $k\geq3$. Does $R_k\leq3\sqrt{15}\,(5\sqrt6)^{k-1}$ hold for all $k$? How fast do the Weyl and Clifford ratios approach $\pi/2$, and how many settings are necessary for a given accuracy? What is the exact real value of $\mathcal O_r$ beyond one qubit? Is the star bound sharp for $m\geq3$? For experiments with distant parties and separate sources, can one reach a ratio comparable to that of $F_6$ with fewer than the $720$ settings used by Bob here?

\section*{Acknowledgments}

We thank Thomas Misera and Marc-Olivier Renou for helpful discussions. We acknowledge the use of IBM Quantum services for the experiment on \texttt{ibm\_kingston}. The views expressed here are those of the authors and do not represent IBM or the IBM Quantum team.

\emph{AI disclosure.} We used ChatGPT 6.3 Astra (OpenAI) and Claude Opus 5.5 (Anthropic) to help construct and check the mathematical proofs and their certificates, guide the design of the IBM Quantum experiment, and revise the manuscript. The authors supervised the use of these tools and take full responsibility for the content and accuracy of this work.

\begin{samepage}
\noindent\phantomsection\label{note:independent}\emph{Note added.} During the preparation of this manuscript we became aware of two works overlapping with the results of Sec.~\ref{sec:finite}. We obtained the real strategies presented in SM~\otherref{app:f3-attainment} and SM~\otherref{app:t-attainment} independently of these works.\par
\end{samepage}

Ward, Daugherty, and Ryan~\cite{Ward2026} constructed an explicit real strategy with independent sources attaining $T=4\sqrt3$ and improved the earlier upper bound on $T$~\cite{Renou2021}. Their strategy (Theorem~1 of Ref.~\cite{Ward2026}) coincides with that of Eqs.~\othereqref{eq:t-real-alice}--\othereqref{eq:t-witness-attaining-pvm} up to a local orthogonal change of basis and a relabeling of Bob's outcomes, as shown in SM~\otherref{app:t-attainment}.

Singh~\cite{Singh2026} obtained $T=4\sqrt3$ and $F_3=6\sqrt6$ using a common construction (Proposition~9 and Corollary~10, respectively). The latter result establishes the tightness of the real upper bound derived in our earlier work~\cite{Batle2025}. Singh's construction uses outer dimensions two and four. The construction in SM~\otherref{app:f3-attainment}, Eqs.~\othereqref{eq:f3-four-observables}--\othereqref{eq:f3-frame-traces}, attains the same value with one of the outer systems of dimension one.

Singh also conjectured that $4\sqrt3$ is the unrestricted real maximum of $T$. The upper bound in Eq.~\eqref{eq:t-witness-values}, proved in SM~\otherref{app:t-prep} and~\otherref{app:t-unrestricted}, establishes this conjecture. Tables~\ref{tab:f3-dimensions} and~\ref{tab:t-witness-dimensions} in Secs.~\ref{sec:f3} and~\ref{sec:t-witness} give the complete dependence of the two real maxima on the outer dimensions.

Misera~\cite{misera} also obtained $T\simeq4\sqrt3$ numerically in a see-saw search with independent real sources.

\section*{Data and code availability}

% Check publication status and the bibliography entry before submission.
The certificates, constructions, experimental records and verification programs are in a Zenodo repository \href{https://doi.org/10.5281/zenodo.24800997}{DOI 10.5281/zenodo.24800997}~\cite{ZenodoRepository}. Table~\otherref{tab:verification-entrypoints} identifies the eight archives. Archive~08 contains the standalone proof of the sharp ratio, the rational certificates of SM~\otherref{app:ratio-cert}, and the construction and numerical checks for the Clifford orbit of SM~\otherref{app:clifford-orbit}. The manuscript sources include the exact ratio checker, the finite checks for the symplectic proof in SM~\otherref{app:symplectic}, the operator rows for $T$, the signed proof and derivations from archive~06, the matrix checks for SM~\otherref{app:f6-unsigned} and SM~\otherref{app:f6-fixed}, and the scripts for the experimental analysis in SM~\otherref{app:experiment}.

\onecolumngrid
\twocolumngrid
% Entries in order of first citation. Journal records reviewed 26 December 2026.

\end{document}

\renewcommand{\thepage}{\arabic{page}}
\renewcommand{\thesection}{\Alph{section}}
\renewcommand{\thesubsection}{\arabic{subsection}}
\renewcommand{\thesubsubsection}{\alph{subsubsection}}
% The two counters restart independently at each lettered section.
\counterwithin*{equation}{section}
\counterwithin*{table}{section}
\renewcommand{\theequation}{\thesection\arabic{equation}}
\renewcommand{\thetable}{\thesection\arabic{table}}
% Include the section in each PDF destination as well as in print.
\renewcommand{\theHequation}{\Alph{section}.\arabic{equation}}
\renewcommand{\theHtable}{\Alph{section}.\arabic{table}}
\renewcommand{\thefigure}{S\arabic{figure}}
\renewcommand{\citenumfont}[1]{S#1}
\renewcommand{\bibnumfmt}[1]{[S#1]}
\title{Supplementary Material for\texorpdfstring{\\}{ }Tight and unbounded separations between real and complex quantum networks}
\author{Josep Batle}
\affiliation{CRISP -- Centre de Recerca Independent de sa Pobla, 07420 sa Pobla,
Balearic Islands, Spain}
\author{Tomasz Bia\l{}ecki}
\affiliation{Faculty of Physics, University of Warsaw,
ul. Pasteura 5, PL-02-093 Warsaw, Poland}
\affiliation{Faculty of Physics and Applied Informatics, University of Lodz,
ul. Pomorska 149/153, PL-90-236 Lodz, Poland}
\author{Tomasz Rybotycki}
\affiliation{Systems Research Institute, Polish Academy of Sciences,
ul. Newelska 6, 01-447 Warsaw, Poland}
\affiliation{Nicolaus Copernicus Astronomical Center, Polish Academy of Sciences,
ul. Bartycka 18, 00-716 Warsaw, Poland}
\affiliation{Center of Excellence in Artificial Intelligence, AGH University,
al. Mickiewicza 30, 30-059 Cracow, Poland}
\author{Jakub Tworzyd\l{}o}
\affiliation{Faculty of Physics, University of Warsaw,
ul. Pasteura 5, PL-02-093 Warsaw, Poland}
\author{Adam Bednorz}
\email{abednorz@fuw.edu.pl}
\affiliation{Faculty of Physics, University of Warsaw,
ul. Pasteura 5, PL-02-093 Warsaw, Poland}

\maketitle
\thispagestyle{article}
\raggedbottom

\onecolumngrid
\pdfbookmark[1]{Contents}{smcontents}
\begin{center}
\textbf{CONTENTS}
\end{center}
\newcommand{\smitem}[2]{%
\noindent\hyperref[#1]{\makebox[2.5em][l]{\textbf{\ref*{#1}}}#2}\dotfill
\hyperref[#1]{\makebox[2em][r]{\pageref*{#1}}}\par\smallskip}
\begingroup\small
\setlength{\leftskip}{1.2em}\setlength{\rightskip}{1.2em}
\smitem{app:certificates}{Physical reductions and exact verification}
\smitem{app:f3}{The $F_3$ certificate and attaining strategies}
\smitem{app:t-witness}{The $T$ certificate and dimension frontier}
\smitem{app:s6}{The $F_6$ witness theory}
\smitem{app:unbounded}{The seed, product theorem, and multicopy comparison}
\smitem{app:experiment}{Experimental implementation and analysis}
\smitem{app:two-pair}{The exact unsigned value for two copies}
\smitem{app:symplectic}{The symplectic Pauli witness in all dimensions}
\smitem{app:ratio-sim}{Real simulation and the two-source bound}
\smitem{app:ratio-weyl}{Weyl witnesses and analytic estimates}
\smitem{app:ratio-cert}{Rational certificates and proof of sharpness}
\smitem{app:ratio-strict}{Finite dimensions, strictness and exact simulation}
\smitem{app:clifford-orbit}{An explicit Clifford orbit approaching the sharp ratio}
\noindent\hspace*{2.5em}\hyperref[LastBibItem]{References}\dotfill\makebox[2em][r]{\pageref{LastBibItem}}\par
\endgroup

\smallskip\begingroup\small
\begin{center}
\textbf{GUIDE TO THE PROOFS}
\end{center}
\noindent The main paper cites this Supplementary Material (SM) by section letter and subsection number. For example, SM~\ref{app:experiment-quarters} refers to the analysis of randomized order in Sec.~\ref{app:experiment}. Here I denotes the ninth SM section. References to the main paper use Roman numerals, as in Sec.~\otherref{sec:sharp-ratio}. Equations and tables are numbered separately in each section, starting with the section letter followed by 1. Bibliographic references carry the prefix S. When we refer to a separate certificate or its derivations, we use the numbering in that file.

\medskip
\noindent\textit{Two sources and one central measurement.}
Section~\ref{app:skew} derives the bound for a real outer marginal that need not factor across the two parties. Sections~\ref{app:f3} and~\ref{app:t-witness} give the dimension frontiers in the main text. For the two-qubit witness, Sec.~\ref{app:gauge} fixes the signs used to evaluate the experimental data in Sec.~\ref{app:experiment}. The analysis of time dependence starts in Sec.~\ref{app:experiment-quarters}.

\medskip
\noindent\textit{Repeated witnesses.}
The product theorem in Sec.~\ref{app:product-theorem} permits a joint measurement by the central party. Sections~\ref{app:f6-amplification} and~\ref{app:f6-unsigned} compare signed and unsigned repetitions of $F_6$. The exact unsigned two-copy bound in Sec.~\ref{app:two-pair} requires a separate argument.

\medskip
\noindent\textit{Symplectic witnesses.}
Section~\ref{app:sp-1} gives an attaining strategy for every $n$. The upper bounds for one and two qubits are in Sec.~\ref{app:sp-2}, for three qubits in Sec.~\ref{app:sp-11}, for four in Sec.~\ref{app:sp-10} and for five or more in Sec.~\ref{app:sp-9}. Sections~\ref{app:sp-12}--\ref{app:sp-16} determine the minimum real outer ranks. Section~\ref{app:sp-seeds} lists all 104 integer seeds of the three-qubit certificate. Section~\ref{app:sp-white-noise} proves the exact white-noise threshold.

\medskip
\noindent\textit{Sharp two-source ratio.}
Section~\ref{app:ratio-sim} proves the simulation bound. Sections~\ref{app:ratio-weyl} and \ref{app:ratio-cert} give the Weyl family and prove sharpness. Section~\ref{app:ratio-strict} explains why every finite witness falls strictly below the supremum. Section~\ref{app:clifford-orbit} proves sharpness with a single Clifford orbit at each size.

\medskip
\noindent\textit{Verification.}
Table~\ref{tab:verification-entrypoints} identifies the data and programs for the eight archives. The manuscript sources also contain the finite arithmetic checks for Sec.~\ref{app:symplectic}.
\endgroup

\clearpage
\twocolumngrid

\section{Physical reductions and exact verification}\label{app:certificates}

\subsection{Matrix, state, and word notation}\label{app:matrix-notation}

We use the conventions of Sec.~\otherref{sec:model}. The identity $\id_d$ may also carry a system label, as in $\id_A$. In fixed local orthonormal bases, partial transposition at $A$ is
\begin{equation}
\langle i,k|R^{T_A}|j,\ell\rangle
=\langle j,k|R|i,\ell\rangle,
\label{eq:app-partial-transpose}
\end{equation}
for an operator $R$ on $A\otimes C$: only Alice's matrix indices are transposed. The scalar witness $T$ is distinguished by its position from a transpose superscript.

The letter $I$ in a Pauli string denotes $\id_2$. For operators, $[M,N]=MN-NM$ is the commutator and $\{M,N\}=MN+NM$ is the anticommutator. The symplectic bracket $[u,v]$ defined in Sec.~\otherref{sec:scores} of the article takes binary vectors as arguments.

An involution satisfies $R^2=\id$. A word $w=(i_1,\ldots,i_r)$ denotes the ordered product of the indicated observables; its reversal is $w^{\mathrm{rev}}=(i_r,\ldots,i_1)$. Concatenating words denotes multiplication of their operator products.

\subsection{Conditional states and real transposition}\label{app:skew}

The partial trace over Bob is cyclic in operators acting on Bob alone. With $D_{b|y}=\id_A\otimes E_{b|y}^{1/2}\otimes\id_C$, the conditional states of Sec.~\otherref{sec:real-sources} thus satisfy
\begin{align}
\sigma_{b|y}&=\Tr_B(D_{b|y}\Omega_{\RR}D_{b|y})\succeq0,\nonumber\\
\sum_b\sigma_{b|y}&=\rho_{AC},\quad
\Tr\rho_{AC}=1,\quad \rho_{AC}^{T_A}=\rho_{AC}.
\label{eq:app-assemblage}
\end{align}
Only the last equality needs a hypothesis beyond a real tripartite state and a complete central measurement. It suffices for the unrestricted one-copy bounds on $F_3$ and $F_6$. The proofs for $T$, $V$, $F_6^\pm$ and the repeated witnesses use the product components of Eq.~\othereqref{eq:sources}.

\paragraph{The part invisible to local measurements.}
Let $\mathcal S_X$ and $\mathcal K_X$ denote the real symmetric and skew-symmetric matrices on $X$. Since the full transpose fixes $\rho_{AC}$, it splits orthogonally into
\begin{align}
\rho_+&=\tfrac12(\rho_{AC}+\rho_{AC}^{T_A})
   \in\mathcal S_A\otimes\mathcal S_C,\nonumber\\
\rho_-&=\tfrac12(\rho_{AC}-\rho_{AC}^{T_A})
   \in\mathcal K_A\otimes\mathcal K_C .
\label{eq:skew-parts}
\end{align}
This is the two-party decomposition underlying the failure of local tomography in real quantum theory~\cite{HardyWootters2012}. Local real effects span $\mathcal S_X$. Thus products of such effects determine $\rho_+$ and have zero pairing with $\rho_-$. Conversely, products of skew-symmetric contractions span the second space, so $\varepsilon_{AC}=0$ in Eq.~\othereqref{eq:skew-size} exactly when $\rho_-=0$. The two components need not be states.

For example, let $J=XZ$ on a real two-dimensional system. Since $J^{\mathsf T}=-J$ and $(J\otimes J)^2=\id_4$, the matrix $(\id_4+J\otimes J)/4$ is a state. It gives the same local product statistics as $\id_4/4$, yet $\varepsilon_{AC}=1$, as witnessed by $J_A=J_C=J$.

\paragraph{Quantitative reversal estimate.}
For a real matrix $U$ write $U_-=(U-U^{\mathsf T})/2$. For any real contractions $U,V$, symmetry of the marginal under full transpose gives
\begin{align}
&\tfrac12\left|\Tr\!\left[\rho_{AC}
 \big((U-U^{\mathsf T})\otimes V\big)\right]\right|\nonumber\\
&\qquad=\left|\Tr[\rho_{AC}(U_-\otimes V_-)]\right|
 \leq\varepsilon_{AC}.
\label{eq:skew-reverse}
\end{align}
Indeed $U_-,V_-$ are skew-symmetric contractions. We can take the binary observables to be reflections on the same spaces by the extremal argument below, keeping the marginal fixed. All their words are contractions.

In the expansions of Sections~\ref{app:f3} and~\ref{app:s6}, sum over Bob's outcomes first. Each remainder word then pairs with another of opposite sign in which the Alice word reverses and the Charlie word is unchanged. Equation~\eqref{eq:skew-reverse} bounds the absolute contribution per word, averaged over that pair, by $\varepsilon_{AC}$ before its scalar weight. Positivity is still tested on the original conditional states.

For $F_3$, Eq.~\eqref{eq:f3-expanded-sos} has six settings and six ordered triples with absolute weights $9$ and $1$ in units of $6^{-5/2}$. After division by the score coefficient, the error multiplier is
\begin{equation}
\frac{6\cdot6\cdot(9+1)}{6^{5/2}\sqrt{2/3}}=5 .
\end{equation}
For $F_6$, the $720$ settings cancel the normalization in Eq.~\othereqref{eq:f6}. The three orbit sizes in Eq.~\eqref{eq:s6-sos} give
\begin{equation}
120\cdot\frac7{150}+(360+720)\cdot\frac1{600}
=\frac{37}{5}.
\end{equation}
This proves Eq.~\othereqref{eq:skew-bounds}. The estimates bound the failure of cancellation and make no claim of optimality for these two multipliers.

\subsection{Binary POVMs and positive moment matrices}\label{app:physical-moments}

A real binary observable is a symmetric contraction $X$. For a bound without a dimension restriction, one may replace it by the real reflection
\begin{equation}
\widehat X=
\begin{pmatrix}
X&\sqrt{\id-X^2}\\
\sqrt{\id-X^2}&-X
\end{pmatrix},\qquad \widehat X^2=\id.
\label{eq:app-reflection-dilation}
\end{equation}
The same embedding $|\psi\rangle\mapsto(|\psi\rangle,0)$ works for every setting of that party. Attaching the corresponding fixed local ancilla to its source preserves the source structure and every measured correlator. This argument covers general binary POVMs for the unrestricted bounds.

For a bound at fixed outer dimension, the dilation in Eq.~\eqref{eq:app-reflection-dilation} would change the resource under discussion. Instead, the objective is affine in each outer observable with everything else fixed. The extreme points of the real symmetric contraction interval are reflections. Replacing the observables successively by maximizing extreme points cannot reduce the score and leaves the dimensions unchanged. Restrictions on the rank of an outcome effect require their own reduction, given in Sec.~\ref{app:f3}.

The Gram argument of Sec.~\otherref{sec:model} also works for a positive operator $H$ inserted between the words, since $\Tr(\sigma V^\dagger H V)\ge0$ for every linear combination $V$ of words and every $\sigma\succeq0$. Nonnegative scalar factors preserve positivity. The following sections specify which lists, middle factors and source polynomials occur in each proof.

The moment coordinates are real expectation values; they are not restricted to an algebraic number field. Only the \emph{coefficients} in the maps and certificates belong to such a field. In a real model, transposition reverses each real operator word. Combined with Eq.~\eqref{eq:app-assemblage}, this also permits reversal of just one party's word after summing Bob's outcomes. Relations valid only for that sum must not be imposed on every conditional matrix separately.

\subsection{What the finite certificate establishes}\label{app:exact-certificate}

In a direct certificate, the Gram matrices and equality constraints depend linearly on the moment vector $m$ after the physical reduction. The upper bound then follows from an exact coefficient identity of the form Eq.~\othereqref{eq:certificate}. Its use has three distinct requirements: every allowed physical strategy must induce admissible moments, the coefficient identity must hold exactly, and the dual matrices and scalar multipliers must have the stated signs. An attaining strategy then supplies the reverse inequality.

Positive semidefiniteness is checked by exact factorizations, by strict diagonal dominance after an exact congruence, or by removal of an exactly identified kernel followed by an exact positive pivot or principal minor test on the remaining matrix. The diagonal dominance test is the following consequence of the Gershgorin criterion. For a real symmetric matrix $H$,
\begin{equation}
\lambda_{\min}(H)\geq
\min_i\left(H_{ii}-\sum_{j\ne i}|H_{ij}|\right).
\label{eq:app-diagonal-dominance}
\end{equation}
If the right side is strictly positive, then $H\succ0$. An invertible congruence preserves positivity, so this test can certify the original matrix after a rational change of coordinates. It also proves $K W K^{\mathsf T}\succeq0$ whenever it establishes $W\succ0$, even if $K$ is rectangular.

Algebraic coefficients such as $a+b\sqrt2$ retain their separate rational components and the specified real embedding. Numerical eigenvalues, rounded zeros, and saved solver statuses are not acceptance criteria. This matters when large terms nearly cancel. The $T$ proof additionally uses stationarity equations obtained from a legitimate optimization step; the reason those equations may be used is part of Sec.~\ref{app:t-witness}, rather than a new restriction on the observed distribution.

For $F_6^\pm$ we first localize a putative violating maximizer. The positive form vanishes at the attaining strategy and controls the residual of the coefficient identity throughout the localized region. Section~\ref{app:f6-amplification} explains why the two estimates use the same moment data.

The files are mathematical inputs to the certificate, while a saved successful run is only a record of a previous check. The verification programs reconstruct the used maps from their word descriptions, test the exact identities and positivity, and verify the attaining states and measurements. Hash manifests identify the version of those inputs; hashes alone do not prove their mathematical properties.

\begin{table*}[t]
\caption{The eight standalone archives in the Zenodo repository~\cite{ZenodoRepository}. The middle column gives each ZIP filename and its directory after extraction. Input paths in the last column are relative to that directory. All eight packages use the common verification command in the text.}
\label{tab:verification-entrypoints}
\centering\small
\begin{tabular}{@{}p{0.12\textwidth}p{0.34\textwidth}p{0.48\textwidth}@{}}
\toprule
Subject & ZIP file and extracted directory & Principal inputs and instructions\\
\midrule
$F_3$ & \path{01_F3_certificates.zip}\newline\path{F3_certificates/} & \path{report.tex}, \path{DATA_FORMAT.md}, and \path{certificate/}; analytic SOS and exact dual data\\[5pt]
$T$ & \path{02_T_certificates.zip}\newline\path{T_certificates/} & \path{report/proof_report.tex}, \path{unrestricted/}, \path{model_c3/}, and \path{c3_certificate/}\\[5pt]
$F_6$ theory & \path{03_F6_witness_theory.zip}\newline\path{F6_witness_theory/} & \path{data/certificate_data.json}, \path{data/real_seed.json}, and \path{report/S6_witness.tex}\\[5pt]
Unbounded family & \path{04_unbounded_family.zip}\newline\path{unbounded_family/} & \path{data/specification.json}, \path{data/numeric.npz}, \path{data/FORMAT.txt}, and \path{supplement/}\\[5pt]
Experiment & \path{05_F6_experiment.zip}\newline\path{F6_experiment/} & \path{recorded_project/data/runs/}, \path{recorded_project/metadata/analysis_design.json}, and \path{code/}\\[5pt]
$F_6^\pm$ & \path{06_F6_pm_certificates.zip}\newline\path{F6_pm_certificates/} & \path{certificate/Proof.pdf}, \path{certificate/Derivations.pdf}, \path{certificate/verify.py}, and \path{verify_conventions.py}\\[5pt]
$F_6^{\otimes2}$ & \path{07_F6_two_pair.zip}\newline\path{F6_two_pair/} & \path{certificate/cvr5_R2_exchange.pdf}, \path{certificate/results/}, \path{certificate/verify.py}, and \path{verify_conventions.py}\\[5pt]
Sharp ratio & \path{08_sharp_ratio.zip}\newline\path{sharp_ratio/} & \path{Sharp_Ratio.tex}, \path{anc/check_certificates.py}, \path{anc/second_case.json}, \path{anc/third_case.json}, and \path{anc/clifford_orbit.py}\\
\bottomrule
\end{tabular}
\end{table*}

Table~\ref{tab:verification-entrypoints} identifies the eight packages. The all-$n$ proof in Sec.~\ref{app:symplectic} appears in this Supplementary Material. Archive~03 contains its finite checks as well as the two-qubit conventions, construction and certificate of Sec.~\ref{app:s6}. Archive~08 supplies the proof and exact computations of Secs.~\ref{app:ratio-sim}--\ref{app:clifford-orbit}. The orbit program generates settings and checks small examples. The convergence proof is analytical. The outer \path{README.md} relates them to the paper, and \path{SHA256SUMS.txt} covers the eight ZIPs, the README, and the reconstruction script. Each archive includes its own README, requirements, provenance, and input inventory. The dimension tables cited as Tables~II and III in the \path{CLAIMS.md} files of archives~01 and 02 correspond to Tables~\otherref{tab:f3-dimensions} and~\otherref{tab:t-witness-dimensions} in the main text. The READMEs map archived notation to $F_3$, $T$, $F_6$, $F_6^\pm$, $V$, and $\mathcal W_k$.

Each README gives the requirements and exact commands. Archive~07 uses only the standard library of Python 3.10 or later with assertions enabled. After installation, the common entry point from the extracted package root is
\begingroup\footnotesize
\begin{verbatim}
python -B verify_release.py \
  --output verification_runs/check_01
\end{verbatim}
\endgroup
It checks the input inventory and creates a fresh report directory. The package README defines the acceptance fields in the resulting \path{verification_summary.json} and the native reports. The package \path{CLAIMS.md} files connect those fields to the equations and table entries in this paper. The packages include verification reports, input hashes and measured running times. Some also report memory use.

Verification runs offline after dependency installation and uses no SDP solver or hardware account. The experiment provides an additional full circuit audit, described in Sec.~\ref{app:experiment}. Section~\ref{app:unbounded} proves both product rules and the rate for repeated $F_6$. Section~\ref{app:two-pair} gives the sharp unsigned two-copy bound and maps the inputs to archive~07.

\section{The \texorpdfstring{$F_3$}{F3} certificate and attaining strategies}\label{app:f3}

Write $p_\pi=\sgn\pi$ and
$s_{bz}=(-1)^{\delta_{bz}+\delta_{b0}}$, as in Eq.~\othereqref{eq:f3}.
The four rows $s_b$ are all sign triples of product $-1$.
We prove the upper bounds in the larger assemblage domain of
Eq.~\eqref{eq:app-assemblage}. In particular, its common marginal obeys
$\rho_{AC}^{T_A}=\rho_{AC}$; no such condition is imposed separately
on $\sigma_{b|\pi}$.

\subsection{The unrestricted upper bound}

For fixed assemblage and five endpoint observables, $F_3$ is linear in
the remaining real symmetric contraction. Diagonalizing its symmetric
coefficient matrix and choosing its sign gives an extremal reflection on
the same space. Successively replacing all six observables never decreases
the score. It therefore suffices to prove the bound when
$A_x^2=C_z^2=\id$, without changing the endpoint dimensions.

For fixed $(b,\pi)$ put
\begin{equation}
g_i=p_\pi s_{bi}(A_{\pi(i)}\otimes C_i),\qquad
[i_1\cdots i_r]=g_{i_1}\cdots g_{i_r}.
\end{equation}
The $g_i$ are real symmetric involutions. The following sum of squares,
originally used for the upper bound in Ref.~\cite{Batle2025}, makes its
application to the assemblage model explicit. Define
\begin{align}
R_1&=\sqrt6\,\id-[1]-[2]-[3],\nonumber\\
R_2(ijk)&=36\id-14\sqrt6[i]+3([ij]+[ik])\nonumber\\
&\hspace{25mm}-11([kj]+[jk]),\nonumber\\
R_3(ijk)&=[ij]-[ik]+[kj]-[jk],\nonumber\\
R_4(ijk)&=\sqrt6[ki]-[iji]-3[k]+2[j].
\label{eq:f3-sos-roots}
\end{align}
Let $\mathcal C=\{(1,2,3),(2,3,1),(3,1,2)\}$. Then
\begin{align}
\mathcal S_{b|\pi}={}&\frac{R_1^{\mathsf T}R_1}{11}
+\sum_{ijk\in\mathcal C}\left[
\frac{R_2(ijk)^{\mathsf T}R_2(ijk)}{11\cdot2^5 3^3}\right.\nonumber\\
&\left.\hspace{27mm}+\frac{3R_3(ijk)^{\mathsf T}R_3(ijk)}{2^5 3^3}\right]
\nonumber\\
&+\sum_{ijk\in S_3}\frac{R_4(ijk)^{\mathsf T}R_4(ijk)}{2^4 3^3}
\succeq0.
\label{eq:f3-positive-polynomial}
\end{align}
Expanding and cancelling adjacent $g_i^2=\id$ gives the exact identity
\begin{align}
\mathcal S_{b|\pi}={}&2\id-\sqrt{\frac23}([1]+[2]+[3])\nonumber\\
&+\frac1{6^{5/2}}\sum_{ijk\in S_3}(9[ijk]-[ijiki]).
\label{eq:f3-expanded-sos}
\end{align}
No commutation relation within either endpoint is used in this expansion.

In both remainder words, the product of scalar signs is $-p_\pi$,
independent of $b$. Summing their expectations over $b$ therefore replaces
$\sigma_{b|\pi}$ by the common marginal $\rho_{AC}$.
For arbitrary real endpoint words $U,V$, partial transpose invariance gives
\begin{equation}
\Tr[\rho_{AC}(U\otimes V)]
=\Tr[\rho_{AC}(U^{\mathsf T}\otimes V)].
\label{eq:f3-marginal-reversal}
\end{equation}
For each fixed ordered triple $(i,j,k)$, pair the cubic term at $\pi$
with that at $\pi\circ(i\ k)$. The Alice word reverses, the Charlie word
is unchanged, and the permutation parity changes sign. For the quintic
term use $\pi\circ(j\ k)$ instead: the Alice word
$A_{\pi(i)}A_{\pi(j)}A_{\pi(i)}A_{\pi(k)}A_{\pi(i)}$
again reverses. Equation~\eqref{eq:f3-marginal-reversal} cancels both sums.
The constant and linear terms that remain yield
\begin{equation}
0\leq\sum_{\pi,b}\Tr(\sigma_{b|\pi}\mathcal S_{b|\pi})
=12-\sqrt{\frac23}F_3,
\end{equation}
which proves $F_3\leq6\sqrt6$.

\subsection{Explicit real attainment}\label{app:f3-attainment}

The construction can be written using only real matrices of order two.
Let $X,Z$ be the usual real Pauli matrices, $J=XZ$, and define reflections
on $\RR^4$ by
\begin{align}
D_1&=X\otimes(X+Z)/\sqrt2,\nonumber\\
D_2&=(X\otimes\id+Z\otimes X)/\sqrt2,\nonumber\\
D_3&=(\id\otimes X+J\otimes J)/\sqrt2.
\label{eq:f3-four-observables}
\end{align}
Although $J$ is skew, $J\otimes J$ is symmetric. Each $D_z$ is
real symmetric, traceless, and satisfies $D_z^2=\id_4$.
For $p=\pm1$, set
\begin{equation}
L_p=\begin{pmatrix}
\sqrt3&-p&-p&-p\\
1&p\sqrt3&-1&1\\
1&-1&1&p\sqrt3\\
1&1&p\sqrt3&-1
\end{pmatrix}.
\label{eq:f3-four-frame}
\end{equation}
Let $v_b^p$ be row $b$ of $L_p/\sqrt6$, transposed, with rows labeled
$b=0,1,2,3$, and let $\Pi_b^p=v_b^p(v_b^p)^{\mathsf T}$. Direct multiplication gives
\begin{equation}
L_pL_p^{\mathsf T}=6\id_4,\qquad
\Tr(\Pi_b^pD_z)=p\,s_{bz}\sqrt{\frac23}.
\label{eq:f3-frame-traces}
\end{equation}
Thus $\{\Pi_b^p\}_b$ is a complete projective measurement.

Use a trivial first source and $|\Phi_4\rangle$ on $B_RC$, with
$A_x=1$, $C_z=D_z$, and $E_{b|\pi}=\Pi_b^{p_\pi}$.
The identity
$\langle\Phi_d|M\otimes N|\Phi_d\rangle=\Tr(M^{\mathsf T}N)/d$
gives each signed correlator the value $\sqrt6/12$. The $72$ terms
therefore sum to $6\sqrt6$, on supports $(1,1,4,4)$.
For supports $(4,4,1,1)$, use $|\Phi_4\rangle$ on $AB_L$,
$A_x=D_x$, $C_z=1$, and $E_{b|\pi}=\Pi_{\pi(b)}^{p_\pi}$, with
$\pi(0)=0$. The identity $s_{\pi(b),\pi(z)}=s_{bz}$ gives the same value.

For the smaller value, replace the nontrivial source by $|\Phi_2\rangle$
and take $(D_1,D_2,D_3)=(X,Z,\id_2)$. Define
\begin{equation}
Q_b^p=\begin{cases}
\dfrac12\left[\id_2+\dfrac{p(s_{b1}X+s_{b2}Z)}{\sqrt2}\right],
&p s_{b3}=1,\\[5pt]
0,&p s_{b3}=-1.
\end{cases}
\label{eq:f3-qubit-povm}
\end{equation}
The two nonzero effects are complementary projectors, so this is a valid
POVM with four labeled outcomes. With $A_x=1$, $C_z=D_z$, and
$E_{b|\pi}=Q_b^{p_\pi}$, the three contributions in each context are
$1/\sqrt2,1/\sqrt2,1$. The result is $6(1+\sqrt2)$ on supports
$(1,1,2,2)$. Exchanging the endpoints and using $Q_{\pi(b)}^{p_\pi}$
gives the construction on $(2,2,1,1)$.

More generally, exchanging the sources and endpoints is a symmetry of the
whole witness. If $W_{\rm sw}$ exchanges Bob's two source factors, use
\begin{equation}
A'_x=C_x,\quad C'_z=A_z,\quad
E'_{b|\pi}=W_{\rm sw}E_{\pi(b)|\pi^{-1}}W_{\rm sw}^{\mathsf T}.
\end{equation}
Reindexing the old setting as $\pi(z)$ uses
$s_{\pi(b),\pi(z)}=s_{bz}$ and
$\sgn\pi^{-1}=\sgn\pi$ to preserve the score term by term.

If both endpoints have dimension one, their contractions may be replaced
by signs $a_i,c_j$. The product of $r_z=a_{\pi(z)}c_z$ is independent
of $\pi$. For three permutations the optimized central contribution is
$3$, and for the other three it is $1$. Thus the exact scalar value is
$12$, attained by choosing a maximizing central outcome for each input.

\subsection{The structural bound and the finite moment model}\label{app:f3-structural}

We now prove $F_3\leq6(1+\sqrt2)$ whenever each of the six outer
measurements has an outcome effect of rank at most one. The bound is
independent of the ambient dimensions. Its computer-assisted step is the
exact dual identity~\eqref{eq:f3-small-dual} and the positivity of its
ten blocks. Archive~01 supplies these proof data.

Consider first endpoint reflections of the form
\begin{equation}
A_i=\epsilon_i(\id-2P_i),\qquad
C_z=\delta_z(\id-2Q_z),
\label{eq:f3-signed-rank-reflections}
\end{equation}
where every $P_i,Q_z$ is a real projector of rank at most one.
The signs can be absorbed without changing the score. Put
$e=\prod_i\epsilon_i\prod_z\delta_z$, choose $\tau\in S_3$ of
parity $e$, and relabel Alice by $i\mapsto\tau(i)$. For a new context
$\pi$, use the old context $\tau\pi$ and multiply its sign row by
$m_z=e\epsilon_{\tau\pi(z)}\delta_z$.
Since $\prod_zm_z=1$, this permutes the four legal rows $s_b$.
The new endpoint observables can consequently be written
$A_i=\id-2P_i$, $C_z=\id-2Q_z$.

For a nonzero projector $P_i=u_iu_i^{\mathsf T}$, a reduced local word satisfies
\begin{equation}
P_{i_1}\cdots P_{i_r}
=\left(\prod_{t=1}^{r-1}u_{i_t}^{\mathsf T}u_{i_{t+1}}\right)
u_{i_1}u_{i_r}^{\mathsf T}.
\label{eq:f3-word-path}
\end{equation}
Hence its ordered first and last labels, together with the counts of the
three undirected edges $12,13,23$, determine the operator. This rule also
handles zero projectors: the same data determine which labels occur, and
every word containing a zero projector vanishes. The identity word has a
separate key. The rule is applied independently to Alice's and Charlie's
triples; it imposes no ambient dimension or ordinary trace constraint.

Let $\mathcal L_r^A$ and $\mathcal L_r^C$ be the resulting formal local
word lists of length at most $r$, including the identity. Their orders are
$10$ for $r=2$ and $22$ for $r=3$. The mixed list
\begin{equation}
\mathcal U=(\mathcal L_2^A\otimes\mathcal L_3^C)
\cup(\mathcal L_3^A\otimes\mathcal L_2^C),\qquad
|\mathcal U|=340,
\end{equation}
defines the conditional Grams
\begin{equation}
\Gamma_{b|\pi}[u,v]=\Tr(\sigma_{b|\pi}u^{\mathsf T}v)\succeq0.
\end{equation}
Cross entries between the two tensor lists are included. Conditional
moments identify simultaneous reversal of both local words. Reversal at
Alice alone is imposed only after summing outcomes, through
Eq.~\eqref{eq:f3-marginal-reversal}.

Average under the $18$ pairs of endpoint permutations having the same
parity. Their action is
$(\pi,b)\mapsto(\tau_A\pi\tau_C^{-1},\tau_C(b))$, with the same
permutations applied to the two word alphabets. The score and all physical
constraints are preserved. The four condition orbits, distinguished by
context parity and $b=0$ versus $b\ne0$, have sizes $3,9,3,9$.
Using their representatives and stabilizers gives $7\,366$ real moment
coordinates $y$. Normalization, equality of all context marginals, and
partial transpose invariance give $3\,581$ equations
$\mathsf E y=\mathbf h$.

For each block $j$, let $B_j/6$ be the stored congruence matrix, with
$B_j$ integral and $340$ rows. Applied to the corresponding conditional
Gram, it gives $G_j(y)=B_j^{\mathsf T}\Gamma_{b|\pi}B_j/36$.
The ten positive matrices have orders
\begin{equation}
59,55,113,172,168,59,55,113,172,168.
\end{equation}
For a matrix $M$, $\operatorname{vec}M$ is the column vector obtained by
reading all entries row by row. For a block of order $n_j$, this vector
has $n_j^2$ entries, including both off diagonal entries of a symmetric
pair. We use this same convention for the moment matrix $G_j(y)$ and
the symmetric dual matrix $Y_j$. In particular,
\begin{equation*}
(\operatorname{vec}Y_j)^{\mathsf T}\operatorname{vec}G_j(y)
=\Tr[Y_jG_j(y)].
\end{equation*}
In the file convention,
\begin{equation}
\operatorname{vec}G_j(y)=M_jy/36,
\qquad F_3=f^{\mathsf T}y.
\label{eq:f3-model-map}
\end{equation}
Thus $M_j$ maps the $7\,366$ moment coordinates to the $n_j^2$ matrix
entries, with the displayed normalization $1/36$. The fixed integer maps,
the equation matrix, and the objective are generated
from the word rules, common marginal relations, and the expansion
$(\id-2P_{\pi(z)})\otimes(\id-2Q_z)$. A real congruence preserves
positivity irrespective of whether its columns span every Gram direction.

The exact data supply $\lambda$ and symmetric matrices $Y_j$ over
$\mathbb Q(\sqrt2)$ satisfying
\begin{align}
\mathsf E^{\mathsf T}\lambda-\frac1{36}\sum_jM_j^{\mathsf T}\operatorname{vec}Y_j&=f,
\nonumber\\
\mathbf h^{\mathsf T}\lambda&=6+6\sqrt2,\qquad Y_j\succeq0.
\label{eq:f3-small-dual}
\end{align}
Positivity is proved from supplied exact factors
$Y_j=K_jW_jK_j^{\mathsf T}$. Here $W_j$ is a symmetric matrix of order $r_j$
and $K_j$ is a stored matrix of size $n_j\times r_j$ that expands
this core to the full dual block. These factors need not be orthogonal,
and the rectangular $K_j$ need not be invertible. An invertible rational
congruence transforms $W_j$ to a strictly diagonally dominant matrix
with positive diagonal. The Gershgorin bound in
Eq.~\eqref{eq:app-diagonal-dominance} then gives $W_j\succ0$, hence
$Y_j\succeq0$: for every vector $\xi$,
\begin{equation*}
\xi^{\mathsf T}Y_j\xi
=(K_j^{\mathsf T}\xi)^{\mathsf T}W_j(K_j^{\mathsf T}\xi)\geq0.
\end{equation*}
All coefficient equalities and sign decisions use the positive embedding
$\sqrt2>0$.
Taking the dot product with a physical $y$ gives
\begin{equation}
6+6\sqrt2-F_3=\sum_j\Tr[Y_jG_j(y)]\geq0.
\label{eq:f3-small-gap}
\end{equation}
This finite implication uses weak duality, with no numerical tolerance or
assumption about convergence of an SDP hierarchy.

A binary POVM with one outcome of rank at most one has observable
\begin{equation}
\epsilon(\id-2tP)
=(1-t)\epsilon\id+t\epsilon(\id-2P),\qquad 0\leq t\leq1.
\end{equation}
Separate linearity therefore extends the bound to this class of POVMs,
provided the condition holds for \emph{all six endpoint measurements}.
For arbitrary contractions when $d_A,d_C\leq3$, first use the extremal
replacement above. Every reflection in these dimensions has an eigenspace
of dimension at most one and hence has the form
\eqref{eq:f3-signed-rank-reflections}. This proves the smaller upper bound
in Table~\otherref{tab:f3-dimensions}. Embedding the explicit constructions into
unused levels, and using the scalar case, proves every table entry.

\subsection{Certificate files and independent checks}

Archive paths here are relative to \path{F3_certificates/}, extracted from
\path{01_F3_certificates.zip} in the repository~\cite{ZenodoRepository}.
\path{report.tex} contains the full derivation.
\path{certificate/rank_one_moments.py} generates the word model;
\path{certificate/rank_one_model.npz} stores its rational maps, and
\path{certificate/rank_one_bases.npz} its integer congruences.
The fields \texttt{lambda} and \texttt{Z} of
\path{certificate/rank_one_certificate.json} give $\lambda$ and
$(Y_j)_j$. The factors $K_j,W_j$ and the rational congruences are in
\path{certificate/rank_one_psd.json}. The ten core orders are
$51,47,97,148,144$, repeated twice. A pair of rational strings $(a,b)$
represents $a+b\sqrt2$ in the positive embedding.
\path{DATA_FORMAT.md} fixes all indices and denominators.

One can check the bound without solving an SDP. In the stored model
$\mathbf h=(1,0,\ldots,0)^{\mathsf T}$ and $\lambda_0=6+6\sqrt2$.
For each of the $7\,366$ columns $i$, check both rational components of
\begin{equation*}
36\big[(\mathsf E^{\mathsf T}\lambda)_i-f_i\big]
=\sum_{j,a,b}(M_j)_{a n_j+b,i}(Y_j)_{ab},
\end{equation*}
with indices starting at zero. The sum includes both triangles.
For the positivity tests, compare $a^2$ and $2b^2$ whenever $a$ and $b$
have opposite signs to decide the sign of $a+b\sqrt2$ exactly.
The manuscript source includes a second checker,
\path{analysis/verify_f3_dual.py}, which takes archive~01 as its
argument. It clears denominators and checks this identity, the
factorizations and strict diagonal dominance using integer arithmetic.
It takes the moment maps as given. The full verification below also
regenerates them from the physical words.

From \path{F3_certificates/}, the command in Sec.~\ref{app:certificates}
invokes \path{verify_all.py} and writes fresh outputs under
\path{verification_runs/check_01/native/}. Its six stages check the exact
polynomial identity, relabeling, moment semantics, dual and positivity
conditions, and the explicit physical constructions. The native
\path{summary.json} must report \texttt{verified: true}, in addition to
the common wrapper's successful summary. The specialized scripts
\path{verify_global_sos.py}, \path{verify_four_saturation.py}, and
\path{verify_qubit_saturation.py} can also be run separately.
Large cancelling rational components in the certificate must be kept
exact; rounding them separately can even change the sign of a field
element. The stored reference outputs are records, not proof inputs.

\section{The \texorpdfstring{$T$}{T} certificate and dimension frontier}\label{app:t-witness}

We use the coefficient matrix $\Lambda$ and outcome signs $\sigma_i(b)$
of Eqs.~\othereqref{eq:t-witness-coefficients} and~\othereqref{eq:t-witness}. It suffices
to prove upper bounds for product sources; linearity then covers the
classical mixtures in Eq.~\othereqref{eq:sources}. The unrestricted bound
$4\sqrt3$ and the bound $4+2\sqrt2$ for $d_C\leq3$ are computer-assisted.
We first derive the stationarity relations that make the certificates
applicable. The file \path{analysis/T_rows_and_equations.txt}
in the manuscript sources lists the physical rows, equations and
moment coordinates of both proofs. It includes the full unrestricted
dual. Archive~02 supplies the larger dual for $d_C\leq3$ and the
verification programs for both bounds.

\subsection{Physical preparation and stationary relations}\label{app:t-prep}

\paragraph{Lemma (physical reduction).}\label{lem:t-physical-reduction}
Every finite real strategy of score $T_0$ admits a prepared collection of product source strategies whose averaged moment score is at least $T_0$. Charlie's dimension bound is preserved. Its moments satisfy reflection and central group relations, the stationary identities in Eq.~\eqref{eq:t-witness-stationarity}, the source factorization, flag selection, and signed permutation relations below. The canonical word reductions preserve their values, and every Gram matrix formed from the physical rows is positive. Scalar source expectations are evaluated separately within each component before averaging. The following construction proves these statements.

Extremizing each of the nine endpoint contractions separately replaces it
by a real symmetric reflection on the same space, with no decrease of $T$.
A real Naimark dilation makes Bob's four effects projective. Its pure
ancilla is assigned to $B_L$, within the first source, so source
factorization and both endpoint dimensions are preserved. Define
\begin{equation}
B_i=\sum_b\sigma_i(b)E_b,\qquad
S_i=-B_i\ (i=1,2,3),\qquad S_0=\id.
\end{equation}
The $B_i$ commute, satisfy $B_i^2=\id$ and $B_1B_2B_3=-\id$.
Thus $S_gS_h=S_{g\oplus h}$ for $g,h\in\{0,1,2,3\}$, where
$\oplus$ is addition in the Klein group, using the binary labels.
Set
\begin{align}
H&=-\sum_{i,z}\Lambda_{iz}A_iS_iC_z,\nonumber\\
H_z&=-\sum_i\Lambda_{iz}A_iS_i,\qquad
J_i=-S_i\sum_z\Lambda_{iz}C_z.
\label{eq:t-witness-score-operators}
\end{align}
Then $T=\langle H\rangle$ in the product state
$\rho_1{}_{AB_L}\otimes\rho_2{}_{B_RC}$.

For any initial finite strategy of score $T_0$, fix these finite spaces,
Bob's projective measurement, and $\rho_2$. Maximize over $\rho_1$ and
all endpoint reflections. Compactness gives a prepared strategy with
score $T\geq T_0$. This argument does not assume existence of an optimizer
over unbounded dimensions. For the bound with $d_C\leq3$, first embed
Charlie in $\RR^3$, with zero state weight on unused levels.

For an Alice word $A_w$, write $p_w=\Tr(\rho_AA_w)$, and let $s$
be a finite product of these scalar expectations. The prepared strategy
obeys, for Charlie words $W$ and Alice words $V$,
\begin{align}
\langle sH_z(W-W^{\mathsf T})C_z\rangle&=0,\nonumber\\
\langle sJ_i(V-V^{\mathsf T})A_i\rangle&=0,\nonumber\\
\langle s(HA_w-p_wH)\rangle&=0.
\label{eq:t-witness-stationarity}
\end{align}
The first two relations follow by varying a reflection as
$Q(t)=e^{tK}Qe^{-tK}$ with real skew $K$. Write the part of $H$ involving
$Q$ as $G_QQ$. Its coefficient $G_Q$ is symmetric and acts outside
that endpoint. Transposition gives
$\langle G_Q[K,Q]\rangle=2\langle G_QKQ\rangle$, which vanishes
at a maximum. Take
$K=W-W^{\mathsf T}$ or $V-V^{\mathsf T}$. For the last relation use the allowed source variation
\begin{equation}
\rho_1(t)=
\frac{(\id+tA_w)\rho_1(\id+tA_w)^{\mathsf T}}
{\Tr[(\id+tA_w)\rho_1(\id+tA_w)^{\mathsf T}]}.
\label{eq:t-witness-source-filter}
\end{equation}
It is a valid state for either sign of sufficiently small $t$, including
when $\rho_1$ is singular. Its score derivative is
$2(\langle HA_w\rangle-p_wT)$. Multiplication by $s$ is performed
after obtaining the zero relation; the scalar prefix is not an independent
variable in the variation. These are proof relations for a strategy of
no smaller score, not assumptions on the original device.

\subsection{Moments and the unrestricted certificate}\label{app:t-unrestricted}

Two reductions make the certificate compact. First, append correlated
classical flags $f=(f_1,f_2,f_3)$, with $\prod_i f_i=1$, entirely within
source one, and replace $A_i,S_i$ by their respective flagged versions
$f_iA_i,f_iS_i$. Every score term is unchanged. Averaging the four flags
annihilates a completed expectation $\langle A_wS_gC_v\rangle$ unless
$q(w)\oplus g=0$, where $q(w)$ is the sum of its Alice letter labels in
the Klein group. The flagged value of each $p_u$ is $\delta_{q(u),0}p_u$,
so this selection applies separately to each scalar factor. In each
occupied flag sector the Charlie relation in
Eq.~\eqref{eq:t-witness-stationarity} is unchanged, and the Alice relation
for $V=A_v$ acquires $f_{q(v)}$, where $f_0=1$. Both parts of the source
relation acquire the same projection $\delta_{q(w),0}$ upon averaging.
Thus stationarity survives without another optimization on the enlarged space.
Alice's dimension can grow, which is allowed for both upper certificates;
Charlie's dimension and the product of the two sources are unchanged.

Second, average formal moments under $192$ relabelings. For
$\pi\in S_3$, arbitrary signs $\eta_i$, and signs $\beta_i$ with
$\prod_i\beta_i=1$, put $\theta_i=\eta_i\beta_i$ and use
\begin{align}
A_i&\mapsto\eta_iA_{\pi(i)},&
S_i&\mapsto\beta_iS_{\pi(i)},\nonumber\\
C_{ij,\delta}&\mapsto
\theta_i C_{\pi(i)\pi(j),\,\delta\theta_i\theta_j}.
\label{eq:t-witness-symmetry-action}
\end{align}
Here $C_{ij,\pm}$ denotes the six settings in the order of the columns
of $\Lambda$, extended by $C_{ji,\delta}=\delta C_{ij,\delta}$ for
$i<j$. Direct substitution preserves the score and Bob's group law.
Let $\mathcal M$ denote the average of
$s\langle A_wS_gC_v\rangle$ over the resulting physical components.
Each scalar prefix is evaluated \emph{inside its component} before the
average is taken. Source factorization is used on completed words as
\begin{equation}
s\langle A_wS_0C_v\rangle=s p_w\langle C_v\rangle.
\end{equation}
It is not a substitution inside an unfinished operator product.
The averaged moment vector need not itself describe one physical strategy;
positivity and linear zero identities survive componentwise averaging.

For canonical keys $k=(s,w,g,v)$ define
\begin{equation}
\mathcal M[sA_wS_gC_v]
=(\sqrt3)^{|v|\bmod2}x_k.
\label{eq:t-witness-free-moment-scale}
\end{equation}
The archive order starts with the identity at index $0$ and
$A_1S_1C_1$ at index $2$. The twelve scored terms form one signed orbit,
so
\begin{equation}
x_0=1,\qquad T=-12\sqrt3\,x_2.
\label{eq:t-witness-objective-coordinate}
\end{equation}
These indices are serialized coordinate labels, not physical dimensions.
Canonicalization cancels adjacent equal reflection letters, combines Bob
labels, reverses scalar Alice words, and transposes both endpoint words
together. It also applies the source, flag, and symmetry relations above;
it never arbitrarily reorders noncommuting letters.

Rows are finite polynomials
\begin{equation}
R_r=\sum_\nu(a_\nu+b_\nu\sqrt3)
\left(\prod_u p_{u,\nu}\right)A_{w_\nu}S_{g_\nu}C_{v_\nu},
\end{equation}
with fixed integer coefficients. Their physical Grams
$\Gamma_{rs}=\mathcal M[R_r^{\mathsf T}R_s]$ are positive. Exact expansion and
the scaling~\eqref{eq:t-witness-free-moment-scale} give integer coefficient
maps on $1\,965$ moments. The nine Gram orders are
\begin{equation}
42,13,36,42,13,43,17,26,28.
\end{equation}
The $126$ homogeneous equations $\ell_\nu(x)=0$ comprise $120$ Charlie
stationarity relations, four Alice stationarity relations, and two source
filter relations, all instances of Eq.~\eqref{eq:t-witness-stationarity}.

For example, row $29$ of block $0$ in that file is
\begin{equation*}
R_{29}=\sqrt3\,(p_{123}C_3+p_{132}C_1+p_{213}C_5).
\end{equation*}
Equation row $0$ uses $s=1$, $z=2$, and $W=C_2C_3$. Thus
$(W-W^{\mathsf T})C_2=C_2C_3C_2-C_3$. With
$H_2=-A_1S_1+A_2S_2$, Eq.~\eqref{eq:t-witness-symmetry-action}
reduces the four terms, in expansion order, to
$\sqrt3\,(-x_{11}+x_2-x_{15}+0)$. Here $\sqrt3\,x_{11}$ and
$\sqrt3\,x_{15}$ are the moments of $A_1S_1C_1C_jC_1$ with
$j=3,5$, respectively. Removing the common factor gives
$\ell_0=x_2-x_{11}-x_{15}$. In general, remove the common radical,
divide by the greatest common divisor of the integer coefficients,
and choose the sign making the first nonzero coefficient positive.
This fixes the scale of every equality multiplier. The two source
rows $124,125$ use $s=p_{123}$ and $w=123,132$, respectively.

The stored integer matrices $N_j$ and integer multipliers $\lambda_\nu$
satisfy the coefficient identity
\begin{align}
\sum_{j=0}^8\Tr[N_j\Gamma_j(x)]
={}&D(4x_0+12x_2)+\sum_{\nu=0}^{125}\lambda_\nu\ell_\nu(x),
\nonumber\\
D={}&27\cdot2^{44}=474\,989\,023\,199\,232.
\label{eq:t-witness-free-dual}
\end{align}
Exact rational Schur elimination proves every $N_j$ positive definite:
all $260$ pivots are positive. Each step separates a positive scalar
pivot and its Schur complement by an invertible congruence, so the
positive pivots prove positivity of the original matrices. Every coefficient in
Eq.~\eqref{eq:t-witness-free-dual} is checked after regeneration of the
physical rows and equations. On a prepared vector the zero terms vanish,
and the remaining expression is $D(4-T/\sqrt3)\geq0$. Therefore
$T_0\leq T\leq4\sqrt3$.

\subsection{The certificate with Charlie dimension at most three}

Only Charlie's algebra is further restricted. For a reflection on
$\RR^3$, let
\begin{align}
\epsilon_z&=\sgn\Tr C_z,\qquad U_z=\id-\epsilon_z C_z,\nonumber\\
U_z&=2\Pi_z,\qquad\operatorname{rank}\Pi_z\leq1.
\end{align}
Scalar reflections give $\Pi_z=0$. Both $\id\pm\epsilon_zC_z$ are
positive. Since a real skew matrix has zero quadratic form on a real
vector, every Charlie word satisfies
\begin{equation}
U_z(W-W^{\mathsf T})U_z=0.
\label{eq:t-witness-rank-sandwich}
\end{equation}
There is a second identity special to real dimension three. For
$u=(u_1,u_2,u_3)\in\RR^3$, define the cross product matrix
\begin{equation*}
[u]_\times=
\begin{pmatrix}
0&-u_3&u_2\\u_3&0&-u_1\\-u_2&u_1&0
\end{pmatrix},\qquad [u]_\times w=u\times w.
\end{equation*}
Every real skew matrix of order three has this form. Writing
$K_1=[u]_\times$, $K_2=[v]_\times$ gives
$K_1K_2K_1=-(u\cdot v)K_1$, hence
\begin{equation}
K_1K_2K_1^2-K_1^2K_2K_1=0.
\label{eq:t-witness-skew-identity}
\end{equation}
The certificate substitutes Charlie commutators for $K_1,K_2$. No
dimension identity is imposed on Alice.

Include orientation monomials $\epsilon^m=\prod_z\epsilon_z^{m_z}$
in the moment keys, with $m_z\in\{0,1\}$. Each $\epsilon_z$ transforms
under relabeling with the same sign and permutation as $C_z$.
Conjugating a reflection preserves its trace, so the orientation
is fixed even when that setting is varied. The normalization becomes
\begin{equation}
\mathcal M[\epsilon^m sA_wS_gC_v]
=(\sqrt3)^{(|v|+\sum_zm_z)\bmod2}x_{m,s,w,g,v}.
\end{equation}
The physical row polynomials still have coefficients in
$\mathbb Q(\sqrt3)$. The extra Grams have the form
\begin{equation}
\Gamma_j(x)_{ab}=\mathcal M[V_a^{\mathsf T}\Omega_jV_b],\qquad
\Omega_j=\id\ \text{or}\ \id\pm\epsilon_1C_1,
\label{eq:t-witness-localized-gram}
\end{equation}
where $V_a$ are specified real congruences of those rows. This proves their
positivity directly. The resulting integer maps contain $19\,204$
moments, $39$ PSD blocks, and $1\,084$ zero equations. They retain the
entire unrestricted core. The additional equations comprise $25$ instances
of Eq.~\eqref{eq:t-witness-skew-identity}, $894$ direct sandwiches
from Eq.~\eqref{eq:t-witness-rank-sandwich}, $27$ Charlie stationarity
relations with orientation prefixes and $12$ further consequences of the
sandwich identity. For the last twelve, the file gives $51$ more
sandwiches and $39$ exact linear combinations. All $45$ temporary
moments cancel before these equations enter the model.

One scalar bound is also used. In the stored list of $19\,204$ coordinates,
whose indexing starts at zero, index $2353$ denotes the moment
\begin{equation*}
x_{2353}=\mathcal M[(C_1C_2)^4].
\end{equation*}
The number $2353$ specifies its position in that archive list.
Since $(C_1C_2)^4$ is orthogonal, its expectation in each normalized
component is at most one, and hence $x_{2353}\leq1$ after averaging.
Write $e_r$ for the unit coordinate vector with entry one at index $r$,
so $e_r^{\mathsf T}x=x_r$ and $e_0^{\mathsf T}x=1$.

Let $Y=(Y_0,\ldots,Y_{38})$ be the tuple of symmetric dual blocks.
The column vector $\operatorname{pack}(Y)$ concatenates their unscaled
lower triangular entries in the archive's block and entry order. If
$Y_j$ has order $n_j$, that block contributes $n_j(n_j+1)/2$ entries.
The fixed linear map $\mathcal A$ converts this packed vector into the
$19\,204$ coefficients of the linear functional of $x$ defined by
\begin{equation}
(\mathcal A\operatorname{pack}(Y))^{\mathsf T}x
=\sum_{j=0}^{38}\Tr[Y_j\Gamma_j(x)].
\end{equation}
The map includes the factor two on off diagonal entries because, for
symmetric matrices,
\begin{align*}
\Tr[Y_j\Gamma_j(x)]
={}&\sum_a(Y_j)_{aa}(\Gamma_j(x))_{aa}\\
&+2\sum_{a>b}(Y_j)_{ab}(\Gamma_j(x))_{ab}.
\end{align*}
Thus packing removes the repeated entries, while $\mathcal A$ restores
their multiplicity in the trace pairing. Let $M_{\rm eq}x=0$ denote
the equality constraints.

The dual data are in the larger ordered field
$K=\mathbb Q(\sqrt2,\sqrt3)$, without restricting the physical moments
to algebraic values. They give $Y_j\succeq0$, $\mu>0$, and multipliers
$\gamma$ satisfying
\begin{align}
&\mathcal A\operatorname{pack}(Y)+M_{\rm eq}^{\mathsf T}\gamma
+\mu(e_0-e_{2353})\nonumber\\
&\hspace{22mm}=(4+2\sqrt2)e_0+12\sqrt3e_2.
\label{eq:t-witness-small-dual}
\end{align}
Each field entry is stored by its rational coefficients in the basis
$(1,\sqrt2,\sqrt3,\sqrt6)$. All four coefficients of every residual row in
Eq.~\eqref{eq:t-witness-small-dual} vanish exactly after clearing
denominators. The matrices are supplied as exact factorizations
$Y_j=\mathcal B_j\mathsf H_j\mathcal B_j^{\mathsf T}$. Here $\mathsf H_j$ is
a symmetric core of order $r_j$, and the stored matrix
$\mathcal B_j$ has size $n_j\times r_j$, where $n_j$ is the order
of $\Gamma_j(x)$ and $Y_j$. Multiplication by $\mathcal B_j$ expands
the core to the full dual block; it is not required to be orthogonal
or square. Invertible rational
congruences transform each $\mathsf H_j$ to a strictly diagonally dominant
matrix with positive diagonal;
the signs are established using rational enclosures of the radicals whose
endpoints are certified by integer squaring. The Gershgorin bound in
Eq.~\eqref{eq:app-diagonal-dominance} and the invertibility of the
congruence imply $\mathsf H_j\succ0$, hence
$Y_j\succeq0$ for the same matrices appearing in the identity.
Taking its dot product with a physical $x$ gives
\begin{equation}
4+2\sqrt2-T
=\sum_j\Tr[Y_j\Gamma_j(x)]+\mu(1-x_{2353})\geq0.
\end{equation}
Together with $T\geq T_0$, this proves the middle column of
Table~\otherref{tab:t-witness-dimensions} for arbitrary finite Alice dimension.

\subsection{Attaining strategies and the scalar case}\label{app:t-attainment}

For $4\sqrt3$, use $|\Phi_2\rangle$ on $AB_L$ and $|\Phi_4\rangle$
on $B_RC$. Choose
\begin{equation}
A_1=Z,\qquad A_{2,3}=(-Z\pm\sqrt3X)/2,\label{eq:t-real-alice}
\end{equation}
and on Charlie let
\begin{align}
\Xi_1&=Z\otimes\id,\quad\Xi_2=X\otimes Z,
\quad\Xi_3=X\otimes X,\nonumber\\
C_{ij,\pm}&=(\Xi_i\pm\Xi_j)/\sqrt2.
\end{align}
The $\Xi_i$ are real symmetric anticommuting reflections. For a legal
sign triple $s=\bm\sigma(b)$, define Bob's effects by
\begin{equation}
h_s=\sum_i s_i A_i\otimes\Xi_i,\qquad
E_s=\frac{h_s^2+\sqrt6h_s}{12}.
\label{eq:t-witness-attaining-pvm}
\end{equation}
This strategy agrees with that of Ward, Daugherty, and Ryan~\cite{Ward2026} after identifying their outcome bits $(u,v)$ with $(b_2,b_1)$ and changing basis on the second source. For $J=XZ$ and $O=\operatorname{diag}(Z,\id_2)$, direct multiplication gives
\[
 O(Z\otimes\id,\,X\otimes\id,\,J\otimes J)O^{\mathsf T}
 =(\Xi_1,\Xi_2,\Xi_3).
\]
Applying $O$ on both $B_R$ and $C$ preserves $|\Phi_4\rangle$ and conjugates Bob's effects by $\id_2\otimes O$, since they are polynomials in $h_s$.

The relations $\sum_iA_i=0$, $\{A_i,A_j\}=-\id$ for $i\ne j$,
and anticommutation of the $\Xi_i$ give $h_s^3=6h_s$.
Since $h_s$ is symmetric, its eigenvalues are $0,\pm\sqrt6$,
and $E_s$ is its spectral projector at $\sqrt6$.
Sign summation gives $\sum_s h_s=0$ and $\sum_s h_s^2=12\id$;
therefore $\sum_sE_s=\id$. Each effect has rank two.

The two source states give
$\langle M_AE_sN_C\rangle=\Tr[E_s(M^{\mathsf T}\otimes N^{\mathsf T})]/8$.
Summing the signs in Eq.~\eqref{eq:t-witness-attaining-pvm} gives, with
$j<k$ the two labels different from $i$,
\begin{equation}
B_i=\sqrt{\frac23}A_i\otimes\Xi_i
-\frac13[A_j,A_k]\otimes\Xi_j\Xi_k.
\end{equation}
The skew commutator has zero trace against the symmetric $A_i$.
Consequently $\langle A_iB_i\Xi_i\rangle=\sqrt{2/3}$ and
$T=2\sqrt2\sum_i\langle A_iB_i\Xi_i\rangle=4\sqrt3$.
The supports are $(2,2,4,4)$.

For $4+2\sqrt2$, use two copies of $|\Phi_2\rangle$ and set
\begin{align}
(A_1,A_2,A_3)&=(Z,X,Z),\nonumber\\
(C_1,C_2)&=((Z+X)/\sqrt2,(Z-X)/\sqrt2),\nonumber\\
C_3=C_4&=Z,\qquad C_5=C_6=X.
\end{align}
Bob uses the real Bell measurement
\begin{equation}
E_b=\frac14(\id+\sigma_1(b)Z\otimes Z)
(\id+\sigma_2(b)X\otimes X).
\end{equation}
The first two coarsenings are $B_1=Z\otimes Z$ and $B_2=X\otimes X$.
The corresponding Charlie sums are $(2+\sqrt2)Z$ and $(2+\sqrt2)X$;
the third sum vanishes. Both matched source correlators are one, proving
$T=4+2\sqrt2$ on supports $(2,2,2,2)$. Embedding these supports and
extending observables arbitrarily on unused levels proves attainability
throughout the stated dimension ranges.

If either endpoint has dimension one, a conditional correlator for any
Bob outcome factors into two numbers $\alpha_i,\gamma_z\in[-1,1]$.
Writing $u_i=\sigma_i(b)\alpha_i$, each of the three CHSH pairs is at
most
\begin{equation}
|u_i+u_j|+|u_i-u_j|=2\max(|u_i|,|u_j|)\leq2.
\end{equation}
Weighting by Bob's outcome probabilities gives $T\leq6$, even without
source independence. Deterministic outer outputs $+1$ and central outcome
$b=00$ attain six. This completes the real frontier.

For completeness, the complex value $6\sqrt2$ is attained with two Bell
pairs, $(A_1,A_2,A_3)=(Z,X,Y)$, and
$C_{ij,\pm}=(A_i\pm A_j)/\sqrt2$ on Charlie's copy of the qubit.
The same Bell measurement has coarsenings $Z\otimes Z,X\otimes X,Y\otimes Y$,
and all three matched source correlators equal one. Conversely, after any
Bob outcome the conditional outer state is positive, and each of the
three CHSH operators has norm at most $2\sqrt2$. Summing their norms and
the outcome probabilities proves the universal complex upper bound.

\subsection{Exact files and reproduction}

All paths in this subsection are relative to \path{T_certificates/},
extracted from \path{02_T_certificates.zip} in the
repository~\cite{ZenodoRepository}.
The file uses one-based settings. To read the archive, add one
to each Alice or Charlie letter, including those in scalar words, and
leave the Bob, block, equation and moment indices unchanged.
In \path{unrestricted/data/}, the directories \path{rows/} and
\path{weights/} pair each block's operator rows with $N_j$.
\path{relations.json} and \path{multipliers.json} pair each equation
with its $\lambda_\nu$, and \path{moments.json} orders the coordinates.
The conventions are in \path{unrestricted/proof_specification.txt}.
\path{unrestricted/verify_upper.py} regenerates all Gram entries and
equations, checks Eq.~\eqref{eq:t-witness-free-dual}, and proves the positive
rational pivots. It uses no saved coefficient map.

In \path{model_c3/descriptors/}, \path{physical_families.json} lists the
$17$ families of raw rows. Each column in \path{gram_blocks.json}
specifies an integer combination $V_a$ of rows in one family, and
each block specifies $\Omega_j$ in Eq.~\eqref{eq:t-witness-localized-gram}.
The first $1\,072$ equations come from \path{equations.json}, the
last twelve from \path{rank_one_closure.json}.
\path{model_c3/verify_model.py} regenerates every integer coefficient and
checks it against the supplied maps. The fields, matrices, multipliers,
and rational preconditioners for Eq.~\eqref{eq:t-witness-small-dual} are in
\path{c3_certificate/data/}. In particular, \path{multipliers.npz}
encodes the cores $\mathsf H_j$, the column scales of $\mathcal B_j$,
$\gamma$ and $\mu$. The lower triangles are packed by columns.
\path{c3_certificate/certificate_format.txt} gives the complete encoding.

After installing the package requirements, use the common command in
Section~\ref{app:certificates}. It invokes \path{verify.py}, checks all
eight stages, and supplies the \emph{freshly regenerated} dimension model
to the dual checker. For the example output directory given there, native
reports are written under \path{verification_runs/check_01/native/}.
Their \path{verification_summary.json} must report
\texttt{verified: true}, with every stage successful and both
\path{all_physical_maps_freshly_regenerated} and
\path{c3_certificate_checked_against_fresh_model} true.
The enclosing wrapper also writes its own successful summary.
The independent construction checks are in
\path{unrestricted/physical_attainment.py} and \path{checks/}.
The full report \path{report/proof_report.tex} records the detailed
word rules and file schemas. The two parts of the proof remain distinct:
the physical reduction makes a moment vector feasible, and exact
coefficient identities and positivity establish its upper bound.

\subsection{Comparison with the sampling scores of Lancaster and Palladino}\label{app:t-sampling}

Lancaster and Palladino~\cite{LancasterPalladino2025} implemented the witness
on IBM quantum processors. Their sampling protocol evaluates
$\Gamma=T$ in Eq.~\othereqref{eq:t-witness} using all twelve scored setting
pairs and all four outcomes of Bob. Their main hardware results include
readout-error mitigation. Tables~XVII and XVIII of their supplementary
material~\cite{LancasterPalladinoData} also give uncorrected sampling scores
for \texttt{ibm\_lagos}. The $45$ point estimates range from $6.905$ to
$7.454$, and $42$ exceed $4\sqrt3\simeq6.9282$. We use the tabulated scores
rounded to three decimal places. This comparison assumes the source and
measurement model of Sec.~\otherref{sec:model} of the main text. We have
neither reconstructed the scores from individual shots nor assigned a new
statistical significance.

The same study reports results from the Estimator using only three Pauli
correlators. Equating this reduced statistic with $T$ requires additional
identities among the intended observables. A value above $4\sqrt3$ for
that statistic alone therefore cannot establish a violation of the
unrestricted real bound on $T$.

\section{The \texorpdfstring{$F_6$}{F6} witness theory}\label{app:s6}

\subsection{Six points, fifteen Pauli labels, and two qubits}

There is a short way to see the exceptional isomorphism used in Sec.~\otherref{sec:s6}. Let
\begin{equation}
\mathcal E=\{u\in\FF_2^6:\ \textstyle\sum_i u_i=0\},
\qquad \mathbf j=(1,1,1,1,1,1).
\end{equation}
The ordinary binary dot product on $\mathcal E$ is alternating: $u\cdot u=\sum_i u_i=0$. Its radical is $\langle\mathbf j\rangle$. It therefore induces a nondegenerate alternating form on the four dimensional quotient
\begin{equation}
\mathcal E/\langle\mathbf j\rangle\simeq \mathcal L=\FF_2^4.
\label{eq:s6-quotient}
\end{equation}
Every nonzero quotient class has a unique representative of weight two, identified with an edge $ij$ of $K_6$; its other representative is the complementary vector of weight four. The pairing of two edge classes is one exactly when the edges share one vertex. Permuting the six coordinates preserves the form. This action is faithful, since a permutation fixing all two element subsets is the identity. Finally,
\begin{equation}
|\Sp(4,2)|=2^4(2^2-1)(2^4-1)=720=|S_6|,
\end{equation}
so the faithful action exhausts $\Sp(4,2)$~\cite{Cameron2000}.

Choose a symplectic basis of the quotient and write its coordinates as $v=(x_1,x_2,z_1,z_2)$. For $n=2$ the Pauli operators defined in Sec.~\otherref{sec:scores} of the article satisfy
\begin{align}
P_uP_v&=(-1)^{[u,v]}P_vP_u,&
\Tr(P_uP_v)&=4\delta_{uv},\nonumber\\
P_v^{\mathsf T}&=\vartheta(v)P_v,&
\vartheta(v)&=(-1)^{x_1z_1+x_2z_2}.
\label{eq:s6-pauli-relations}
\end{align}
Thus incidence of the fifteen edges records commutation or anticommutation of the fifteen nonidentity Paulis. This is the sense in which the six point symmetry is realized by two qubits. Modulo scalar phases, the Clifford group has the Pauli group as a normal subgroup, with quotient $\Sp(4,2)$~\cite{DehaeneDeMoor2003,Zhu2017}. Each symplectic map consequently has a unitary Clifford lift on $\CC^4$. Choosing one lift for each map does not give an ordinary four dimensional representation of $S_6$: multiplication can require an additional Pauli, as well as a scalar phase.

\subsection{Canonical signs and Clifford lifts}\label{app:gauge}

Table~\ref{tab:s6-labels} fixes the relation between the edge description and the binary coordinates. For $e(v)=ij$ with $i<j$, let $\epsilon_g(ij)$ be $+1$ if $g(i)<g(j)$ and $-1$ otherwise, and let $p(g)$ be the permutation parity. Define
\begin{align}
\nu_g(v)&=d_vd_{gv}\sgn(g)\epsilon_g(e(v)),\nonumber\\
\mu_g(v)&=\nu_g(v)\vartheta(v)^{p(g)},
\qquad \chi_t(v)=(-1)^{[t,v]}.
\label{eq:s6-gauge}
\end{align}
The ordinary transport signs obey $\nu_{gh}(v)=\nu_g(hv)\nu_h(v)$. The physical signs $\mu_g(v)$ require the displayed transpose correction; they must not be substituted for $\nu_g(v)$ in that composition law.

\begin{table}[!tbp]
\caption{The canonical edge identification and sign gauge used for $F_6$ and $F_6^\pm$ and in the $F_6$ experiment. The integer label is $v=8x_1+4x_2+2z_1+z_2$. The transpose sign is given by Eq.~\eqref{eq:s6-pauli-relations}.}
\label{tab:s6-labels}
\centering
\setlength{\tabcolsep}{10pt}
\begin{tabular}{@{}rccc@{}}
\toprule
$v$ & $P_v$ & Edge $e(v)$ & $d_v$\\
\midrule
1 & $IZ$ & $12$ & $+1$\\
2 & $ZI$ & $56$ & $-1$\\
3 & $ZZ$ & $34$ & $-1$\\
4 & $IX$ & $13$ & $-1$\\
5 & $IY$ & $23$ & $-1$\\
6 & $ZX$ & $24$ & $-1$\\
7 & $ZY$ & $14$ & $+1$\\
8 & $XI$ & $45$ & $-1$\\
9 & $XZ$ & $36$ & $-1$\\
10 & $YI$ & $46$ & $+1$\\
11 & $YZ$ & $35$ & $-1$\\
12 & $XX$ & $26$ & $-1$\\
13 & $XY$ & $16$ & $+1$\\
14 & $YX$ & $25$ & $-1$\\
15 & $YY$ & $15$ & $+1$\\
\bottomrule
\end{tabular}
\end{table}

Two unitary lifts of the same $g$ have conjugation signs that differ by a character. The lifts below realize $\mu_g$. For odd $g$, $\nu_g(v)/\mu_g(v)=\vartheta(v)$ cannot be a character. The labels $1,4,5$ of $IZ,IX,IY$ satisfy $1\oplus4\oplus5=0$, but $\vartheta(1)\vartheta(4)\vartheta(5)=-1$. The edge signs then come from the antiunitary $U_gK$, since $KP_vK=\vartheta(v)P_v$ for complex conjugation $K$.

\paragraph{Output relabelings at fixed inputs.}
Allow arbitrary local flips $\alpha(x),\gamma(z)$ and any permutation of Bob's outcomes for each $g$. If they related the two arrays, comparing the coefficient of Bob's label $0$ with that of its image $t_g$ would require
\begin{equation}
\vartheta(v)^{p(g)}=\alpha(gv)\gamma(v)\chi_{t_g}(v)
\quad(v\ne0).
\label{eq:gauge-test}
\end{equation}
Multiply over $v=1,4,5$. The character product is one. The identity setting and the odd permutation $(45)$ both fix all three labels, whose edges are $12,13,23$. Thus the right hand products agree, while the left hand products are $+1$ and $-1$. This proves inequivalence under output relabeling. The two arrays nevertheless have the same real maximum, as shown below.

\paragraph{Unitary lifts.}

For a concrete construction, let $s_i=(i,i+1)$ and use
\begin{align}
U_i&=\frac{\id+iP_{w_i}}{\sqrt2}\,P_{r_i},\nonumber\\
(w_1,\ldots,w_5)&=(1,5,3,8,2),\nonumber\\
(r_1,\ldots,r_5)&=(10,14,13,5,7).
\label{eq:s6-clifford-generators}
\end{align}
Direct Pauli multiplication gives $U_iP_vU_i^\dagger=\mu_{s_i}(v)P_{s_iv}$. For a chosen word $g=s_{i_1}\cdots s_{i_m}$, form $U_w=U_{i_1}\cdots U_{i_m}$ and write $U_wP_vU_w^\dagger=\xi_w(v)P_{gv}$. The ratio $\mu_g(v)\xi_w(v)$ is a character $\chi_{\kappa_g}(v)$, so
\begin{equation}
U_g=U_wP_{\kappa_g}
\label{eq:s6-corrected-lift}
\end{equation}
has exactly the conjugation signs used in the witness. The archive generates the words by breadth first search through $s_1,\ldots,s_5$ and finds the unique $\kappa_g\in \mathcal L$ from the four basis labels. Any other lift for the same $g$ differs by a Pauli and a phase; changing that lift only relabels Bob's outcome $t$. The real and complex maxima are therefore independent of this choice, while comparison with recorded bit strings requires the fixed gauge above.

The complex strategy in the main text is normalized by the identity
\begin{equation}
\langle A\,E(W)\,C\rangle
=\frac1{64}\Tr(W^\dagger A^{\mathsf T}WC),
\end{equation}
where $E(W)=|\beta(W)\rangle\langle\beta(W)|$ and the sources are two copies of $|\Phi_4\rangle$. For any $x,z\ne0$ this gives
\begin{equation}
p(a,t,c|x,g,z)=\frac1{64}
\left[1+ac\,\mu_g(z)\chi_t(z)\delta_{x,gz}\right].
\label{eq:s6-full-complex-probability}
\end{equation}
In particular, $p(t|g)=1/16$ and all $10\,800$ scored contexts contribute one after summing over $t$. Since the signed sum of a complete POVM is a contraction, each such context is at most one in any quantum strategy. This proves the complex maximum $15$. With $\nu_g$ the same probabilities give $15$ for even $g$ and $\sum_{v\ne0}\vartheta(v)=3$ for odd $g$.

\subsection{A finite exact certificate}

The real upper certificate is an identity in the free real $*$ algebra generated by fifteen symbols $x_e$ subject only to $x_e^*=x_e$ and $x_e^2=1$. No Pauli or commutation relations are imposed on these symbols. The column $m$ consists of the constant, fifteen single letters, the $120$ ordered words $x_ex_f$ for distinct edges sharing a vertex, and the $360$ simple path words $x_{ab}x_{bc}x_{cd}$ with four distinct vertices. Thus $m$ has $496$ entries.

Let $\mathcal O_3,\mathcal O_{5a},\mathcal O_{5b}$ be the unsigned vertex permutation orbits of
\begin{equation}
(12,13,23),\quad(12,13,34,14,12),\quad(12,13,34,45,25).
\label{eq:s6-null-representatives}
\end{equation}
An ordered tuple denotes an ordered product; each distinct word is included once. These orbits contain $120$, $360$, and $720$ words, respectively. Put $N_3=\sum_{w\in\mathcal O_3}w$ and $N_5=\sum_{w\in\mathcal O_{5a}\cup\mathcal O_{5b}}w$. The certificate is
\begin{align}
m^*Qm={}&3\sqrt{15}\,\id-\sum_e x_e
+\frac7{150}N_3-\frac1{600}N_5,\nonumber\\
&Q\succeq0.
\label{eq:s6-sos}
\end{align}
Table~\ref{tab:s6-gram} specifies $1200Q$. Apply each vertex permutation simultaneously to the two words of a seed, preserving letter order and sorting the endpoints of each edge. Fill both symmetric positions with the indicated value. All unspecified entries vanish. Overlapping assignments agree. Each entry belongs to $\mathbb Q(\sqrt{15})$. Expanding $m^*Qm$, reversing row words and canceling adjacent repeated letters verifies Eq.~\eqref{eq:s6-sos} coefficient by coefficient. There are exactly $1216$ nonzero coefficients, including the constant and fifteen linear terms.

\begin{table}[tbp]
\caption{All seeds of $1200Q$. Each quartet of columns gives a row word $u$, a column word $v$ and the entry $a+b\sqrt{15}$. The symbol $1$ denotes the empty word and $12\,13$ denotes $x_{12}x_{13}$, for example.}
\label{tab:s6-gram}
\centering
\setlength{\tabcolsep}{3pt}
\begin{tabular}{@{}llrr@{\qquad}llrr@{}}
\toprule
$u$ & $v$ & $a$ & $b$ & $u$ & $v$ & $a$ & $b$\\
\midrule
$1$ & $1$ & $-3840$ & $2160$ & $12\,13$ & $12\,13$ & $12$ & $2$\\
$1$ & $12$ & $-608$ & $56$ & $12\,13$ & $12\,14$ & $1$ & $0$\\
$1$ & $12\,13$ & $22$ & $-8$ & $12\,13$ & $12\,23$ & $1$ & $0$\\
$1$ & $12\,23\,34$ & $4$ & $0$ & $12\,13$ & $12\,24$ & $1$ & $0$\\
$12$ & $12$ & $136$ & $80$ & $12\,13$ & $24\,34$ & $-4$ & $2$\\
$12$ & $13$ & $-18$ & $10$ & $12\,13$ & $12\,13\,34$ & $-1$ & $0$\\
$12$ & $34$ & $-4$ & $0$ & $12\,13$ & $12\,14\,34$ & $-2$ & $1$\\
$12$ & $12\,13$ & $4$ & $-7$ & $12\,13$ & $12\,14\,45$ & $-1$ & $0$\\
$12$ & $13\,23$ & $34$ & $-3$ & $12\,13$ & $24\,14\,13$ & $-1$ & $0$\\
$12$ & $13\,34$ & $-2$ & $0$ & $12\,13$ & $24\,45\,35$ & $-1$ & $0$\\
$12$ & $12\,23\,34$ & $-5$ & $1$ & $12\,23\,34$ & $12\,23\,34$ & $1$ & $0$\\
$12$ & $13\,34\,24$ & $1$ & $-1$ & $12\,23\,34$ & $12\,25\,45$ & $1$ & $0$\\
\bottomrule
\end{tabular}
\end{table}

The path sector of $1200Q$ consists of $120$ copies of the matrix of ones of size three, with three identical columns in the full matrix for each copy. Removing the resulting $240$ kernel directions leaves a block with an identity matrix of size $120$. Its Schur complement $S$ has size $136$. Let $J$ be the $70\times136$ matrix of nonzero rows in the reduced row echelon form of the rational part of $S$, with pivot columns $P$. Direct multiplication gives
\begin{equation}
R=S_{P,P},\qquad S=J^{\mathsf T}RJ,\qquad J_P=\id_{70},
\end{equation}
where $J_P$ denotes restriction to those columns. The reconstruction identity is checked for both the rational and radical parts of $S$. Symmetric elimination of $R$ over $\mathbb Q(\sqrt{15})$ gives $60$ positive pivots and ten zero pivots; every zero pivot has a zero remaining row. The signs are checked in the positive real embedding by rational comparisons of $a^2$ and $15b^2$ for numbers $a+b\sqrt{15}$. Reversing the congruences gives $\operatorname{rank}Q=180$ and $\dim\ker Q=316$. Archive~03 checks this reduction. The manuscript script \path{analysis/verify_f6_one_copy.py} reads Table~\ref{tab:s6-gram} directly and checks positivity independently using an annihilating polynomial of $S$.

\subsection{Why the remainder vanishes for real sources}

Use the common outer marginal of Eq.~\eqref{eq:app-assemblage} and reflection observables. For each setting and outcome, make the substitution
\begin{equation}
x_e\longmapsto X_e^{t,g}
=\mu_g(v_e)\chi_t(v_e)A_{gv_e}\otimes C_{v_e}.
\label{eq:s6-physical-substitution}
\end{equation}
These are real symmetric involutions, so the positive term in Eq.~\eqref{eq:s6-sos} has nonnegative expectation in $\sigma_{t|g}$.

Every remainder word $w=(e_1,\ldots,e_r)$ has odd length and satisfies
\begin{equation}
\bigoplus_jv_{e_j}=0,\qquad
\prod_j\vartheta(v_{e_j})=-1.
\label{eq:s6-null-properties}
\end{equation}
These properties follow for each representative from Table~\ref{tab:s6-labels}. To see that the second property survives the symplectic action, put $q(v)=x_1z_1+x_2z_2$. The identity $q(\sum_jv_j)=\sum_jq(v_j)+\sum_{i<j}[v_i,v_j]$ makes $\sum_jq(v_j)$ invariant when $\sum_jv_j=0$. The representatives in Eq.~\eqref{eq:s6-null-representatives} have reversing permutations
\begin{equation}
h_3=(13),\qquad h_{5a}=(34),\qquad h_{5b}=(15)(34).
\end{equation}
Each is an involution, reverses the ordered word, and has edge orientation product $\prod_j\epsilon_h(e_j)=-1$. Conjugating $h$ gives the corresponding reversal for every orbit member.

Write $D(w)=\prod_jd_{v_{e_j}}$ and $\gamma_g(w)=\prod_j\mu_g(v_{e_j})$. The parity and transpose factors cancel by Eq.~\eqref{eq:s6-null-properties}, giving
\begin{equation}
\gamma_g(w)=D(w)D(gw)\prod_j\epsilon_g(e_j),
\qquad \gamma_{gh}(w)=-\gamma_g(w).
\label{eq:s6-reversal-sign}
\end{equation}
Write $R_g=A_{gv_{e_1}}\cdots A_{gv_{e_r}}$ and $C_w=C_{v_{e_1}}\cdots C_{v_{e_r}}$. The zero label sum makes the product of outcome characters one. Completeness of Bob's measurement gives
\begin{align}
&\sum_t\Tr\!\left[\sigma_{t|g}w(X^{t,g})\right]\nonumber\\
&\qquad=\gamma_g(w)\Tr[\rho_{AC}(R_g\otimes C_w)] .
\label{eq:s6-null-factorization}
\end{align}
Since $R_{gh}=R_g^{\mathsf T}$, partial transpose invariance of $\rho_{AC}$ makes the traces for $g$ and $gh$ equal. Their coefficients have opposite signs by Eq.~\eqref{eq:s6-reversal-sign}. The two terms cancel after summing Bob's outcomes, with no transpose condition on the individual $\sigma_{t|g}$. Without invariance, Eq.~\eqref{eq:skew-reverse} bounds the residual of each pair.

For the array with $\nu_g$, the coefficient in Eq.~\eqref{eq:s6-null-factorization} becomes $\widetilde\gamma_g(w)=\sgn(g)\gamma_g(w)$, so
\begin{equation}
\widetilde\gamma_{gh}(w)=-\sgn(h)\widetilde\gamma_g(w).
\label{eq:s6-nu-remainder}
\end{equation}
The even reversal $h_{5b}$ still gives cancellation on $\mathcal O_{5b}$. For $\mathcal O_3$ and $\mathcal O_{5a}$ the reversals are odd. Instead, choose a transposition $\tau$ of two vertices unused by $w$, possible since these words use only three or four vertices. Then $g\tau$ and $g$ agree on every endpoint in $w$, so $R_{g\tau}=R_g$ and the orientation and gauge factors agree. Parity changes sign and the length is odd, giving $\widetilde\gamma_{g\tau}(w)=-\widetilde\gamma_g(w)$. This pairs off the remaining terms.

Taking the conditional expectations of Eq.~\eqref{eq:s6-sos} and summing now gives
\begin{equation}
0\leq720\left(3\sqrt{15}-F_6[p]\right).
\end{equation}
The same inequality holds with $\nu_g$ replacing $\mu_g$ in the score. The extremal argument in Sec.~\ref{app:certificates} extends the bound to general binary POVMs on the same spaces. Every source mixture in Eq.~\othereqref{eq:sources} has the required marginal invariance.

\subsection{A matching real construction}

The sources are $|\Phi_{16}\rangle_{AB_L}\otimes|\Phi_8\rangle_{B_RC}$. We give the six matrices of \path{data/real_seed.json} in compact form. Index the basis by the $16$ standard tableaux $Y$ of shape $(3,2,1)$, filled with $1,\ldots,6$ in increasing order along rows and columns. Number them $0,\ldots,15$ in lexicographic order of the strings read row by row from the top. Let $\sigma_Y$ be the permutation given by this string and $c_Y(i)$ the column minus row of $i$. For $s_i=(i,i+1)$ and $r=c_Y(i+1)-c_Y(i)$ put
\begin{align*}
J_0|Y\rangle&=\sgn(\sigma_Y)|Y^{\mathsf T}\rangle,\\
S_i|Y\rangle&=r^{-1}|Y\rangle+\sqrt{1-r^{-2}}\,|s_iY\rangle .
\end{align*}
Here $Y^{\mathsf T}$ transposes the tableau and $s_iY$ exchanges the two entries. Omit the second term for $|r|=1$. The orthogonal transport for $s_i$ is $T_i=S_iJ_0$.

Label $2$ corresponds to edge $56$. Define its reflection $A_2$ using the matrices
\begin{align*}
D&=-\tfrac16(\sqrt{15}\,Z+\sqrt5\,X),&
E&=\tfrac13(Z-\sqrt3\,X),\\
B_{\pm}&=\begin{pmatrix}D&\pm E\\ \pm E&D\end{pmatrix},&
B_0&=\tfrac14(\sqrt{15}\,Z+X).
\end{align*}
Use $B_+$ on $(0,1,14,15)$ and $(5,7,8,9)$, $B_-$ on $(2,3,11,13)$, and $B_0$ on $(4,6)$ and $(10,12)$, with zero entries between blocks.

For $e(v)=ab$, $a<b$, let $h_v$ send $5,6$ to $a,b$ and $1,\ldots,4$ to the remaining vertices in increasing order. For $g=s_{i_1}\cdots s_{i_m}$ put $T_g=T_{i_1}\cdots T_{i_m}$, choosing a shortest word, lexicographically first in case of ties. Set
\begin{equation}
A_v=\nu_{h_v}(2)\,T_{h_v}A_2T_{h_v}^{\mathsf T},
\qquad \nu_{h_v}(2)=-d_v\sgn(h_v).
\end{equation}
These matrices satisfy $A_v^{\mathsf T}=A_v$, $A_v^2=\id$, and $\Tr(A_uA_v)=16\delta_{uv}$. Multiplying the five transports against the fifteen reflections gives
\begin{equation}
T_iA_vT_i^{\mathsf T}=\nu_{s_i}(v)A_{s_iv}.
\end{equation}
The composition law for $\nu$ thus gives $T_gA_vT_g^{\mathsf T}=\nu_g(v)A_{gv}$ for any generator word.

For Charlie, realify the canonical Paulis:
\begin{equation}
C_v=\mathcal R(P_v),\qquad
\mathcal R(M)=
\begin{pmatrix}\operatorname{Re}M&-\operatorname{Im}M\\
\operatorname{Im}M&\operatorname{Re}M\end{pmatrix}.
\end{equation}
These are real symmetric reflections of size eight. With $C_0=\id_8$ and $K=\operatorname{diag}(\id_4,-\id_4)$, they obey
\begin{equation}
C_tC_vC_t^{\mathsf T}=\chi_t(v)C_v,
\qquad KC_vK=\vartheta(v)C_v.
\end{equation}
On Bob's space define $H_0=\sum_{v\ne0}A_v\otimes C_v$. Exact multiplication of the seed matrices gives
\begin{align}
&(H_0-3\sqrt{15}\id)(H_0-\sqrt{15}\id/3)
(H_0+\sqrt{15}\id)=0,\nonumber\\
&\Tr H_0=0,\qquad \Tr H_0^2=1920.
\end{align}
The three eigenspaces have dimensions $8$, $72$, and $48$. The projector onto the first is therefore
\begin{equation}
\Pi_0=\frac{H_0^2+(2\sqrt{15}/3)H_0-5\id_{128}}{160}.
\label{eq:s6-real-projector}
\end{equation}
Averaging conjugation by $\id_{16}\otimes C_t$ kills $H_0$ and all cross terms of $H_0^2$ by character orthogonality. The surviving squares sum to $15\id_{128}$, so
\begin{equation}
\sum_{t\in \mathcal L}(\id_{16}\otimes C_t)\Pi_0
(\id_{16}\otimes C_t)^{\mathsf T}=\id_{128}.
\end{equation}
Bob's effects for all settings are
\begin{align}
W_{t,g}&=T_g\otimes C_tK^{p(g)},\nonumber\\
E_{t|g}&=W_{t,g}\Pi_0W_{t,g}^{\mathsf T}.
\label{eq:s6-real-bob}
\end{align}
They form a complete PVM of sixteen projectors of rank eight. Indeed, $W_{t,g}=\vartheta(t)^{p(g)}(T_g\otimes K^{p(g)})(\id\otimes C_t)$, so completeness follows by conjugating the identity setting measurement. Moreover,
\begin{align}
H_{t|g}&=\sum_{v\ne0}\mu_g(v)\chi_t(v)A_{gv}\otimes C_v\nonumber\\
&=W_{t,g}H_0W_{t,g}^{\mathsf T},\qquad
H_{t|g}E_{t|g}=3\sqrt{15}E_{t|g}.
\end{align}
For the two maximally entangled real sources,
\begin{equation}
\langle AEC\rangle=\frac1{128}\Tr[(A\otimes C)E].
\end{equation}
Consequently, every setting has score
\begin{equation}
\frac1{128}\sum_t\Tr(H_{t|g}E_{t|g})
=\frac{16\cdot8\cdot3\sqrt{15}}{128}=3\sqrt{15}.
\end{equation}
This attains the real bound with supports $(16,16,8,8)$. For the $\nu_g$ array use $W_{t,g}=T_g\otimes C_t$ instead. The conjugation of $H_0$ now produces exactly $\nu_g(v)\chi_t(v)$ in each term. Completeness and the eigenvalue are unchanged, proving the same real maximum $3\sqrt{15}$ for this array.

\subsection{Archive verification}

The repository archive \path{03_F6_witness_theory.zip} extracts to \path{F6_witness_theory/}. All paths here are relative to that root. The file \path{code/witness_conventions.py} fixes the labels, gauge, setting order, and generator words. The two mathematical inputs are \path{data/certificate_data.json} and \path{data/real_seed.json}. The original report is retained as \path{report/S6_witness.pdf}, with its source alongside it; its raw $F$ equals $720F_6$, and its normalized $\lambda$ equals $F_6$.

The common command in Sec.~\ref{app:certificates} runs four exact verifiers for the Gram identity and positivity, the physical remainder cancellation, the real construction, and the complex construction. With the example output directory, fresh reports are written under \path{verification_runs/check_01/} as \path{certificate.json}, \path{physical_null.json}, \path{real.json}, and \path{complex.json}. Each must report \texttt{status: "PASS"}. The wrapper preserves the historical reports under \path{verification/}. In particular, the physical verifier checks all $864\,000$ remainder word and setting pairs, and the complex verifier checks all $10\,800$ Pauli conjugations. The programs regenerate measurement matrices from the seeds; numerical matrix exports are not inputs to these proof checks.

A separate checker, \path{supplement/verify_f6_certificate_independent.py}, reconstructs the full $496\times496$ Gram matrix from its $24$ seeds and verifies all $1\,216$ free word coefficients. It uses SymPy over $\mathbb Q(\sqrt{15})$ with FLINT rational arithmetic and a generic sparse symmetric elimination, independently of the original verifier and its compression. Its $180$ positive pivots and exactly zero residual of dimension $316$ prove positivity and rank. The archive README gives the command and the corresponding fresh report.

\section{The seed, product theorem, and multicopy comparison}
\label{app:unbounded}

This section proves the seed values and the product rule used in
Sec.~\otherref{sec:unbounded}, determines the exact values for repeated
$F_6^\pm$, proves the finite-copy bounds and exponential rate for repeated $F_6$, and gives bounded ratio constructions for direct products of
$F_3$ and $T$. Section~\ref{app:two-pair} specializes the unsigned problem to two copies. Unless explicitly fixed in Sec.~\ref{app:f6-fixed}, the outer measurements may be arbitrary binary POVMs in any finite dimension. The sources are products
within each component of Eq.~\othereqref{eq:sources}; the extension to its
classical mixtures follows by linearity. Matrix and state notation follows
Section~\ref{app:matrix-notation}.

\subsection{The fourth input and the relation to \texorpdfstring{$F_3$}{F3}}
\label{app:seed-fourth-input}

The extra input $0$ has a specific role. The three signs of the $F_3$
output have prescribed product $-\sgn\pi$, which changes under a
simultaneous sign reversal. The seed has four scored signs with the
same prescribed product, so both $h$ and $-h$ are legal. This antipodal
symmetry makes the central score operators occur in pairs $K_h,-K_h$;
it is the property used by the product theorem below.

There is also a precise relation between the two witnesses on a
restricted set of strategies. Fix $A_0=C_0=\id$ and require $h_0=+1$
for every reported output. Then the remaining three signs can be
labeled as $h_z=\sgn(\pi)s_{bz}$, where
$s_{bz}=(-1)^{\delta_{bz}+\delta_{b0}}$ and $z=1,2,3$.
The six tests with $z=0$ each contribute one, and hence
\begin{equation}
V=\frac{F_3+6}{24}
\quad\text{when }A_0=C_0=\id\text{ and }h_0=+1.
\label{eq:e-restricted-f3-seed}
\end{equation}
The real maximum of this restriction is
$(6\sqrt6+6)/24\simeq0.86237$, below the unrestricted seed value
$\sqrt3/2\simeq0.86603$. Fixing $h_0$ alone would leave the zeroth
correlators dependent on $A_0,C_0$. In the seed itself all four outer
inputs are free binary measurements and all eight legal outputs are
available.

\subsection{Physical reduction for the real seed bound}
\label{app:seed-reduction}

The seed is Eq.~\othereqref{eq:seed}, with eight outputs satisfying
$\prod_{z=0}^3h_z=-\sgn\pi$. Local reflection dilation preserves its
score and source structure, so its real upper bound may be proved for
$A_x^2=C_z^2=\id$. Dimension is unrestricted in this reduction. For a
word $a=(a_1,\ldots,a_r)$, write $A_a=A_{a_1}\cdots A_{a_r}$;
$a^{\mathrm{rev}}=(a_r,\ldots,a_1)$ is its reversal, $n_0(a)$ counts its zero letters,
and $\chi(a)\in\FF_2^4$ records the parity of each letter count.

Let $\mathcal D=\{\varepsilon\in\{\pm1\}^4:
\prod_x\varepsilon_x=1\}$. A local symmetry is labeled by
$(\varepsilon,\alpha)\in\mathcal D\times S_3$, where every permutation
fixes zero, and acts as
\begin{equation}
A'_x=\varepsilon_xs_\alpha(x)A_{\alpha(x)},
\qquad s_\alpha(x)=(\sgn\alpha)^{[x=0]}.
\label{eq:e-local-symmetry}
\end{equation}
The exponent $[x=0]$ is the indicator of the statement $x=0$: it equals
one when $x=0$ and zero otherwise. Thus $s_\alpha(0)=\sgn\alpha$,
whereas $s_\alpha(x)=1$ for $x=1,2,3$.
For independent labels $(\varepsilon,\alpha)$ and $(\zeta,\beta)$ at
the two sources, transform Charlie in the same way. On new input $\pi$,
Bob uses the original input $q=\alpha\pi\beta^{-1}$ and relabels its
answer according to
\begin{equation}
h'_z=\varepsilon_{\pi(z)}\zeta_z
s_\alpha(\pi(z))s_\beta(z)h_{\beta(z)}.
\label{eq:e-output-symmetry}
\end{equation}
The output parity remains legal, every introduced sign cancels its
endpoint sign, and $(\pi,z)\mapsto(q,\beta(z))$ permutes the 24 equally
weighted tests. Thus the score is unchanged.

Each source can choose its own uniform label among these 48 symmetries
and share an orthogonal classical flag only with its two recipients.
The two flags are independent, so this averaging preserves product
sources. The resulting strategy is invariant under the displayed
relabelings.

Let $\tau_{h|\pi}$ be its unnormalized conditional state at the outer
parties. Transitivity of the even sign changes gives
$\Tr\tau_{h|\pi}=1/8$. Define
\begin{align}
h^\pi&=(-\sgn\pi,1,1,1),\nonumber\\
L_\pi(A_aC_c)&=8\Tr[\tau_{h^\pi|\pi}(A_a\otimes C_c)].
\end{align}
These are normalized positive real functionals. With $L=L_{\mathrm{id}}$,
the permutation covariance gives
\begin{equation}
L_\pi(A_aC_c)=(\sgn\pi)^{n_0(a)}
L(A_{\pi^{-1}a}C_c).
\end{equation}
Summing all eight outcomes in the original score therefore yields
\begin{equation}
V=\frac{-L(A_0C_0)+3L(A_1C_1)}4.
\label{eq:e-reduced-objective}
\end{equation}
The word identities used in the certificate are adjacent reflection
cancellation, the parity selection rule
\begin{equation}
L(A_aC_c)=0\quad\hbox{unless}\quad
\chi(a)\mathbin\oplus\chi(c)\in\{0000,1111\},
\end{equation}
and the two relations
\begin{align}
L(A_aC_c)&=(\sgn\alpha)^{n_0(a)+n_0(c)}
L(A_{\alpha a}C_{\alpha c}),\nonumber\\
L(A_aC_c)&=L(A_{a^{\mathrm{rev}}}C_{c^{\mathrm{rev}}}).
\label{eq:e-word-identities}
\end{align}
The last equality reverses both words together by transposing the
entire real trace.

A local word is called neutral if its parity is $0000$ or $1111$.
For neutral $a,c$, the unconditional source marginal functionals
$\varphi_A,\varphi_C$ obey
\begin{equation}
L_\pi(A_aC_c)=\varphi_A(A_a)\varphi_C(C_c).
\label{eq:e-neutral-factorization}
\end{equation}
Indeed, for each raw central answer exactly eight of the 64 pairs of
even sign flags map it to $h^\pi$. Neutral words are unchanged by these
flags. Each raw answer therefore receives the same weight, and summing
the answers replaces Bob's POVM by the identity. The two unconditional
outer marginals factor because the sources do. Independent permutation
flags preserve this factorization. Each factor in
Eq.~\eqref{eq:e-neutral-factorization} separately has the signed
permutation symmetry and real word reversal.

\subsection{The finite exact seed certificate}
\label{app:seed-certificate}

For either source introduce four real scalar moments
\begin{equation}
(p,u,t,q)=\bigl(\varphi(0101),\varphi(1023),
\varphi(0123),\varphi(1212)\bigr).
\end{equation}
Their absolute values are at most one. Exchanging the complete sources,
with Bob's input changed to $\pi^{-1}$ and its answer to
$h'_z=h_{\pi(z)}$, preserves the score. It can arrange
$|t_C|\geq|t_A|$. Simultaneously changing the signs of $A_0,C_0$ then
arranges
\begin{equation}
0\leq t_C\leq1,\qquad -t_C\leq t_A\leq t_C.
\label{eq:e-ordering}
\end{equation}
These operations preserve the established symmetries: exchange swaps
the two flag groups, and the zero input sign change commutes with them.
The remaining square $(p_A,q_A)\in[-1,1]^2$ is covered by the four
closed rectangles with endpoints $-1,0,1$.

The source words $(01,10,23,32)$ have the Gram matrix
\begin{equation}
G(p,u,t,q)=
\begin{pmatrix}
1&p&u&-u\\p&1&t&-t\\u&t&1&q\\-u&-t&q&1
\end{pmatrix}\succeq0.
\label{eq:e-source-gram}
\end{equation}
Its entries follow from the preceding word relations, and its
positivity is the usual positivity of $\varphi(w_i^*w_j)$.
Writing $e_0,\ldots,e_3$ for the standard coordinate vectors of
$\RR^4$, congruences using $e_0,e_1,e_2-e_3$ and $e_2+e_3$ give
\begin{equation}
H=\begin{pmatrix}1&p&2u\\p&1&2t\\2u&2t&2(1-q)\end{pmatrix}\succeq0,
\qquad \kappa=2(1+q)\geq0.
\end{equation}
Their principal minors give $1-q-2u^2\geq0$, $1-q-2t^2\geq0$, and
\begin{equation}
\Delta=(1-q)(1-p^2)-2u^2-2t^2+4put\geq0.
\label{eq:e-source-minor}
\end{equation}

Write $s=(p_A,u_A,t_A,q_A,p_C,u_C,t_C,q_C)$. For rows
$R_i=s^{e_i}A_{a_i}C_{c_i}$, the conditional moment matrices are
\begin{equation}
P_{ij}=s^{e_i+e_j}
L(A_{a_i^{\mathrm{rev}}a_j}C_{c_i^{\mathrm{rev}}c_j}),
\qquad P\succeq0.
\label{eq:e-moment-generator}
\end{equation}
Here $e_i$ denotes a vector of nonnegative integer exponents and
$s^{e_i}$ is a scalar monomial in the eight source variables. The notation
$a_i^{\mathrm{rev}}a_j$ means the word $a_i$ read in reverse order
and then concatenated with $a_j$, with the same convention for the
Charlie words. Reversal gives the adjoint of the corresponding
operator product because the local reflections are selfadjoint.
The certificate uses these matrices, their scalar localizers, and
congruences and compressions of source matrices tensored with them.
The source factors are $G_A,G_C,H_A,H_C,\kappa_A,\kappa_C$ and their
specified pairwise tensor products. They are numerical positive
matrices at a fixed strategy, so this operation needs no factorization
of a conditional state. Nonnegative scalar factors come from
$1\pm s_j$, Eq.~\eqref{eq:e-ordering}, the branch endpoints, the
displayed source minors, and products of these quantities. Every row,
congruence, and scalar factor actually used is specified in the archive.

Before scaling, a moment coordinate is $x_{e,a,c}=s^eL(A_aC_c)$,
reduced using Eqs.~\eqref{eq:e-word-identities} and
\eqref{eq:e-neutral-factorization}. Put
\begin{equation}
y_{e,a,c}=3^{-(|a|\bmod2)/2}x_{e,a,c}.
\end{equation}
This gives 25\,597 retained coordinates, including the constant one.
The scaling is rational at matrix level: conjugating
$P(x(y))$ by the diagonal matrix with entries
$3^{(|a_i|\bmod2)/2}$ gives coefficients multiplied by one or three.
Hence all stored affine matrix maps are rational and remain positive.
In particular,
\begin{equation}
f(y)=\frac{-y_1+3y_2}{4},\qquad V=\sqrt3\,f(y),
\label{eq:e-rational-score}
\end{equation}
where $y_1=L(A_0C_0)/\sqrt3$ and $y_2=L(A_1C_1)/\sqrt3$.

For each branch the exact certificate is
\begin{align}
\frac12-f(y)
={}&\sum_i\Tr\!\left[
\frac{N_i}{\delta_i}B_i^{\mathsf T}M_i(y)B_i\right]
\nonumber\\
&+\sum_j\mu_j\ell_j(s).
\label{eq:e-seed-exact-certificate}
\end{align}
Here $M_i(y)\succeq0$ are the physical affine generators just described,
$B_i,N_i$ are integer matrices, $\delta_i>0$ are integer denominators,
$\mu_j\geq0$ are rational numbers, and $\ell_j(s)\geq0$ are the verified
scalar cuts. Table~\ref{tab:e-branches} records the finite obligations.

\begin{table}[t]
\caption{The four closed branches of the real seed certificate. Each
identity has 25\,597 coefficient rows. Zero and all boundary points are
included. ``Grams'' counts the positive certificate numerators $N_i$.}
\label{tab:e-branches}
\centering
\begin{tabular}{@{}ccrr@{}}
\toprule
$p_A$ & $q_A$ & Grams & Scalar cuts\\
\midrule
$[-1,0]$ & $[-1,0]$ & 505 & 11\\
$[-1,0]$ & $[0,1]$  & 507 & 13\\
$[0,1]$  & $[-1,0]$ & 505 & 13\\
$[0,1]$  & $[0,1]$  & 507 & 13\\
\bottomrule
\end{tabular}
\end{table}

Positivity is checked without numerical eigenvalues. For every $N_i$
the archive supplies an invertible triangular integer matrix $R_i$
such that $J_i=R_iN_iR_i^{\mathsf T}$ obeys
\begin{equation}
(J_i)_{rr}>\sum_{s\ne r}|(J_i)_{rs}|.
\end{equation}
The Gershgorin bound in Eq.~\eqref{eq:app-diagonal-dominance} then gives
$J_i\succ0$, hence $N_i\succ0$, and every trace term in
Eq.~\eqref{eq:e-seed-exact-certificate} is nonnegative. Contracting the
full affine maps, including both off diagonal entries, and clearing
denominators gives an exactly zero coefficient for every coordinate.
The four branches therefore prove $f\leq1/2$ and
$V\leq\sqrt3/2$ for every real strategy. Large integer arrays establish
the finite identity; the preceding physical reduction explains why
that identity bounds the stated network.

\subsection{Explicit attainment of the two seed values}
\label{app:seed-attainment}

\paragraph{Complex value.}
Use two independent states $|\Phi_2\rangle$ and set
$A_0=C_0=\id$ and $(A_1,A_2,A_3)=(C_1,C_2,C_3)=(X,Y,Z)$.
For fixed $\pi$, Bob's reflections
\begin{equation}
Q_{\pi,z}=A_{\pi(z)}^{\mathsf T}\otimes C_z^{\mathsf T}
\end{equation}
commute and have product $-\sgn(\pi)\id$. Their joint spectral
measurement can be written
\begin{equation}
E_{h|\pi}=\prod_{z=0}^3\frac{\id+h_zQ_{\pi,z}}2,
\qquad h\in H_\pi.
\label{eq:e-complex-povm}
\end{equation}
Zero projections are allowed. The legal projections sum to the
identity, and $Q_{\pi,z}E_{h|\pi}=h_zE_{h|\pi}$. The EPR identity
\begin{equation}
\langle A\otimes E\otimes C\rangle
=\tfrac14\Tr[(A^{\mathsf T}\otimes C^{\mathsf T})E]
\end{equation}
then makes each of the 24 signed tests equal to one. Thus $V=1$,
which is also its algebraic maximum.

\paragraph{Real value.}
Alice is deterministic, $A_j=1$, the first source is trivial, and
Bob and Charlie share $|\Phi_8\rangle$. To construct Charlie's
observables, first work on $\RR^{16}$ with computational basis
$|b\rangle=|b_0b_1b_2b_3\rangle$, where $b_j\in\{0,1\}$.
Let $Z_j$ be the bit sign operator
\begin{equation}
Z_j|b\rangle=(-1)^{b_j}|b\rangle,\qquad j=0,1,2,3.
\end{equation}
Thus $Z_j$ is Pauli $Z$ on tensor factor $j$ and the identity on the
other factors. The even and odd sectors, $\mathcal H_{\mathrm{even}}$
and $\mathcal H_{\mathrm{odd}}$, are spanned by basis vectors with
even and odd $\sum_jb_j$, respectively. Both have dimension eight.
Define
\begin{equation}
\Gamma_j=Z^{\otimes j}\otimes X\otimes\id^{\otimes(3-j)},
\quad K=\tfrac12\sum_{j=0}^3\Gamma_j.
\end{equation}
The four $\Gamma_j$ are symmetric anticommuting reflections, so
$K^{\mathsf T}=K$ and $K^2=\id$. Each $\Gamma_j$ changes bit parity,
and $K$ exchanges the two sectors. Its block
$U:\mathcal H_{\mathrm{odd}}\to\mathcal H_{\mathrm{even}}$ is
therefore orthogonal. Each $Z_j$ preserves parity, so
$Z_j|_{\mathrm{even}}$ and $Z_j|_{\mathrm{odd}}$ denote its
restricted matrices of order eight. Set
\begin{equation}
D_j=Z_j|_{\mathrm{even}},\qquad
E_j=U(Z_j|_{\mathrm{odd}})U^{\mathsf T}.
\end{equation}
Both $D_j$ and $E_j$ act on $\mathcal H_{\mathrm{even}}$.
Within each family the matrices commute; their products are
$\prod_jD_j=\id$ and $\prod_jE_j=-\id$. The identities
$Z_jKZ_j=K-\Gamma_j$ and $\{K,\Gamma_j\}=\id$ give
\begin{equation}
D_jE_j+E_jD_j=\id,
\qquad C_j=\frac{D_j+E_j}{\sqrt3},\qquad C_j^2=\id.
\end{equation}
For odd $\pi$, Bob measures the joint $D$ family; for even $\pi$,
the joint $E$ family. Their eigenvalue tuples have the required
product $-\sgn\pi$. Since
\begin{equation}
\tfrac18\Tr[D_j(D_j+E_j)]
=\tfrac18\Tr[E_j(D_j+E_j)]=\tfrac32,
\end{equation}
each signed test has value $\sqrt3/2$. This attains the upper bound
with supports $(1,1,8,8)$.

In this construction only the source shared by Bob and Charlie is nontrivial.
When Alice is deterministic, the remaining correlations form a
bipartite experiment. With unrestricted local dimensions, its complex
correlations admit a real representation~\cite{McKague2009}. The real
and complex maxima within this restricted network are therefore equal,
and the construction shows that their common value is $\sqrt3/2$.
The analogous restriction attains $6\sqrt6$ for $F_3$. For $T$, a
trivial outer party gives at most $6$, so attaining $4\sqrt3$ requires
both sources to be nontrivial.

\subsection{The product theorem with an arbitrary joint Bob}
\label{app:product-theorem}

Fix one block's source states and outer POVMs. The positive conditional
state on $B_L$ for outcome $a$ is
\begin{equation}
\omega_{a|x}=\Tr_A\!\left[
(\sqrt{M^A_{a|x}}\otimes\id)\rho_{AB_L}
(\sqrt{M^A_{a|x}}\otimes\id)\right],
\end{equation}
and define $\nu_{c|z}$ analogously on $B_R$. Set
$\mathsf A_x=\sum_a a\omega_{a|x}$ and
$\mathsf C_z=\sum_c c\nu_{c|z}$. The effective central score operators
are
\begin{equation}
K_{\pi,h}=\frac14\sum_{z=0}^3
h_z\mathsf A_{\pi(z)}\otimes\mathsf C_z.
\label{eq:e-effective-score}
\end{equation}
The source product makes the conditional central state exactly
$\omega_{a|x}\otimes\nu_{c|z}$. This establishes
Eq.~\eqref{eq:e-effective-score} before placing any restriction on
Bob's effect. Moreover $K_{\pi,-h}=-K_{\pi,h}$ because $h$ and $-h$
are both legal.

For any finite family of Hermitian operators $K_h$, let
\begin{equation}
m(K)=\max_{\substack{E_h\succeq0\\\sum_hE_h=\id}}
\sum_h\Tr(E_hK_h)
=\min_{Y\succeq K_h\ \forall h}\Tr Y.
\label{eq:e-measurement-dual}
\end{equation}
Both problems have strictly feasible points, namely $E_h=\id/|H|$
and $Y=c\id$ for sufficiently large $c$, so finite dimensional SDP
duality gives equality and attained optima. For real symmetric score
operators, taking entrywise real parts preserves feasibility and the
objective in both problems, so the same duality applies over $\RR$.
For an antipodal family,
every feasible dual matrix satisfies $Y\succeq\pm K_h$ and $Y\succeq0$.

If $Y_j\succeq\pm X_j$, the exact identity
\begin{align}
&\bigotimes_{j=1}^kY_j-\theta\bigotimes_{j=1}^kX_j\nonumber\\
&\quad=2^{1-k}
\sum_{\substack{\xi\in\{\pm1\}^k\\\prod_j\xi_j=-\theta}}
\bigotimes_{j=1}^k(Y_j+\xi_jX_j)\succeq0,
\qquad \theta=\pm1,
\label{eq:e-tensor-identity}
\end{align}
follows by expansion. Each term is positive. Applying it to optimal
dual matrices shows that their tensor product is feasible against
every tuple of central outputs, including for a joint POVM. Conversely,
products of optimal POVMs attain the product value. Hence
\begin{equation}
m\!\left(\left\{\bigotimes_jK^{(j)}_{h_j}\right\}\right)
=\prod_jm(K^{(j)})
\label{eq:e-measurement-product}
\end{equation}
for antipodal families.

For a fixed choice $\mathfrak s$ of a block's sources and outer
measurements, the optimized seed value is
$b(\mathfrak s)=6^{-1}\sum_\pi m(K_\pi)$, which is nonnegative.
In the repeated network the effective operators factor as
$K_{\bm\pi,\mathbf h}=\bigotimes_jK^{(j)}_{\pi_j,h^{(j)}}$.
This factorization follows from the product sources, distinct outer
parties, and independent input choices; Bob's POVM remains joint. Thus
\begin{align}
\max_{\text{joint Bob}}\mathcal W_k
&=\frac1{6^k}\sum_{\bm\pi}\prod_jm(K^{(j)}_{\pi_j})\nonumber\\
&=\prod_j b(\mathfrak s_j).
\end{align}
Optimizing each block gives
\begin{equation}
\beta_{\FF}(\mathcal W_k)=\beta_{\FF}(V)^k,
\qquad \FF\in\{\RR,\CC\}.
\label{eq:e-final-product}
\end{equation}
The upper inequality uses $0\leq b(\mathfrak s_j)\leq\beta_{\FF}(V)$;
the reverse inequality follows by repeating an attaining seed strategy.
Each component of a classical mixture of source products obeys the
same bound, so Eq.~\eqref{eq:e-final-product} also holds in the common
model of Sec.~\otherref{sec:model}. This proves the claimed values
$(\sqrt3/2)^k$ and $1$. Merging outer parties and permitting joint
outer measurements would change the factorization premise.

\subsection{Why direct products of \texorpdfstring{$F_3$ and $T$}{F3 and T} fail to amplify without bound}
\label{app:multicopy-obstructions}

For a linear witness $X$, write $X^{\otimes k}$ for the witness whose
coefficient array is the tensor product of its array in
Eq.~\othereqref{eq:general-witness}. It is evaluated on the enlarged joint
distribution with distinct outer parties and one Bob. The numerical
power $X[p]^k$ on the original probability space is a different,
nonlinear expression. If the complete block correlations were required
to factor, the ratios of $F_3,T,F_6$ would multiply: each has a
symmetric score range under reversal of an outer output. Such a
restriction on the complete behavior is stronger than the source
structure imposed here.

\paragraph{A classical strategy for $F_3^{\otimes k}$.}
Let $f_3=F_3/18$ and write
\begin{equation}
\begin{aligned}
s_0&=(-1,-1,-1),&s_1&=(-1,1,1),\\
s_2&=(1,-1,1),&s_3&=(1,1,-1).
\end{aligned}
\end{equation}
All outer parties report $+1$, using trivial real sources. For central
input $\pi_j$, put $e_j=-\sgn\pi_j$. The mean over the three settings
$z_j$ is $e_j$ if Bob reports $b_j=0$, and $-e_j/3$ for any other
report. Bob knows all permutations. If $\prod_je_j=1$, he reports zero
in every block and obtains product mean one. Otherwise, he changes
exactly one output to $1$, obtaining product mean $1/3$. The two
parities are equally likely, giving
\begin{equation}
\beta_{\RR}(f_3^{\otimes k})\geq
\frac12\left(1+\frac13\right)=\frac23
\quad\text{for every }k\geq1.
\label{eq:e-f3-counterstrategy}
\end{equation}
The complex value is one in this normalization. Its algebraic upper
bound is one, and products of complex maximizing strategies attain it.
An explicit seed uses two qubit EPR pairs and
$P_1=X,P_2=Y,P_3=Z$ at both ends. Bob jointly measures
$P_{\pi(z)}^{\mathsf T}\otimes P_z^{\mathsf T}$, whose product is
$-\sgn(\pi)\id$, and labels their eigenvalues by
$g_z=\sgn(\pi)s_{bz}$. Every signed payoff is then one. Consequently,
\begin{equation}
\beta_{\CC}(F_3^{\otimes k})=18^k,
\qquad
\beta_{\RR}(F_3^{\otimes k})\geq\tfrac23\,18^k.
\label{eq:e-f3-power-values}
\end{equation}

\paragraph{A real strategy for $T^{\otimes k}$.}
Use two independent real states $|\Phi_4\rangle$ in each block and set
\begin{equation}
\Gamma_1=X\otimes\id_2,\qquad
\Gamma_2=Z\otimes X,\qquad
\Gamma_3=Z\otimes Z.
\end{equation}
Alice measures these symmetric anticommuting reflections. Charlie
measures $(\Gamma_i\pm\Gamma_j)/\sqrt2$ for the pairs $(1,2),(1,3),(2,3)$,
in the order of the columns of $\Lambda$ in
Eq.~\othereqref{eq:t-witness-coefficients}. Then
$\sum_z\Lambda_{iz}C_z=2\sqrt2\Gamma_i$.

The three real central reflections $G_i=\Gamma_i\otimes\Gamma_i$
commute. Their eight joint spectral projections are
\begin{equation}
Q_g=\frac18\prod_{i=1}^3(\id_{16}+g_iG_i),
\qquad g\in\{\pm1\}^3.
\label{eq:e-t-projectors}
\end{equation}
Every nonempty product of distinct $\Gamma_i$ has zero trace, so
$\Tr Q_g=2$. Bob's marginal is $\id_{16}/16$; each internal label
$g$ therefore occurs with probability $1/8$. The EPR trace identity
has factor $1/16$, and all endpoint matrices are symmetric. Conditional
on $g$, the effective score of a legal reported sign vector $\sigma$
is $2\sqrt2\,\sigma\cdot g$, with $\prod_i\sigma_i=-1$.

Put $e=-g_1g_2g_3$. The choice $\sigma=eg$ is legal and gives
$\sigma\cdot g=3e$. Flipping two of its signs preserves legality and
changes this value to $-e$. Across blocks the $e_j$ are independent
uniform signs. If their product is positive, Bob chooses $3e_j$ in
every block, obtaining $3^k$. For negative parity, he changes one
block to $-e_j$, obtaining $3^{k-1}$. The attained real score is
\begin{equation}
(2\sqrt2)^k\frac{3^k+3^{k-1}}2
=\frac23(6\sqrt2)^k.
\label{eq:e-t-counterstrategy}
\end{equation}
Measuring the product of the $Q_g$ and then combining internal labels
according to this rule defines a legitimate real POVM with $4^k$
reported outcomes. Each endpoint has dimension four and Bob has
dimension sixteen per block.

For the complex upper bound fix a reported output $b$. The outer
operator
$\mathcal B_b=\sum_{i,z}\sigma_i(b)\Lambda_{iz}A_i\otimes C_z$
is a sum of three CHSH operators, so
$\|\mathcal B_b\|\leq6\sqrt2$. For distinct outer pairs, a fixed
output tuple has operator $\bigotimes_j\mathcal B^{(j)}_{b_j}$ of norm
at most $(6\sqrt2)^k$. Bob's conditional outer states are positive
and their traces sum to one. Evaluating this operator bound against
them proves the upper bound for an arbitrary joint Bob measurement.
For attainment, replace $\Gamma_i$ by qubit Pauli matrices and use two
states $|\Phi_2\rangle$. Bob's commuting operators
$P_i^{\mathsf T}\otimes P_i^{\mathsf T}$ have product $-\id$, so all
joint eigenvalue triples have legal parity and give dot product three.
Products of this construction attain the complex upper bound. Hence
\begin{equation}
\beta_{\CC}(T^{\otimes k})=(6\sqrt2)^k,
\qquad
\beta_{\RR}(T^{\otimes k})\geq\tfrac23(6\sqrt2)^k.
\label{eq:e-t-power-values}
\end{equation}

Equations~\eqref{eq:e-f3-power-values} and \eqref{eq:e-t-power-values}
show that both direct product C/R ratios remain at most $3/2$ for
every $k$. Their normalized real values for one copy are
$\sqrt{2/3}$, whereas
\begin{equation}
\frac23>\left(\sqrt{\frac23}\right)^k\qquad(k\geq3).
\end{equation}
Thus naive real multiplicativity already fails at the third copy.
At two copies these constructions attain the naive squared value.

\subsection{The signed witness \texorpdfstring{$F_6^\pm$}{F6 signed} and its product rule}
\label{app:f6-amplification}

We first establish the one-copy values in Eq.~\othereqref{eq:f6-signed-values}. The exact real certificate is in archive~06 of Table~\ref{tab:verification-entrypoints}. Section~\ref{app:f6-unsigned} treats the original $F_6$.

\paragraph{Conventions and complex value.}
The signed score in Eq.~\othereqref{eq:f6-signed} uses precisely the characters and the corrected signs of Eq.~\eqref{eq:s6-gauge}. The certificate calls this score $F$ and writes $\eta_v$ for $d_v$ in Table~\ref{tab:s6-labels}. Exchanging the two sign labels negates $F$, so its maximum is also the maximum of $|F|$. The triangle inequality bounds each $(g,v)$ contribution by one after summing over outcomes. This gives $F\leq15$ over either field. The complex construction of Sec.~\ref{app:s6} with $s=+1$ attains equality.

\paragraph{Real attainment.}
Use $|\Phi_8\rangle$ on each link and the realification $\mathcal R$ of Sec.~\ref{app:s6}. The six anticommuting reflections
\begin{equation}
(\Gamma_j)_{j=1}^6=(XII,YII,ZXI,ZYI,ZZX,ZZY)
\end{equation}
interchange even and odd computational parity. Let $B_{eo}$ be the odd to even block of $\sum_i\Gamma_i$. For $e(v)=ab$ with $a<b$, let $Q_v,Q'_v$ be the even and odd blocks of $-d_v\mathrm i\Gamma_a\Gamma_b$, respectively. Put
\begin{align}
M_v&=6Q_v+B_{eo}Q'_v B_{eo}^\dagger,\nonumber\\
A_v&=\mathcal R(Q_v^{\mathsf T}),\qquad
C_v=\mathcal R(M_v)/\sqrt{96}.
\label{eq:pm-outer-tuples}
\end{align}
The two terms in $M_v$ each square to $36\id$ and their anticommutator is $24\id$. Both outer tuples therefore consist of real symmetric reflections. For the identity setting define
\begin{align}
N_t&=\sum_{v\ne0}\chi_t(v)A_v\otimes\mathcal R(M_v),\nonumber\\
P_{s,t}&=\frac{(120\id+sN_t)(N_t^2-576\id)}{3\,317\,760}.
\label{eq:pm-projectors}
\end{align}
Exact multiplication gives $P_{s,t}^2=P_{s,t}$, $\Tr P_{s,t}=2$, $N_tP_{s,t}=120sP_{s,t}$, and $\sum_{s,t}P_{s,t}=\id_{64}$. For every $g$ the map $Q_v\mapsto\mu_g(v)Q_{gv}$ preserves the multiplication table including phases. It extends to a $*$-automorphism of the full complex matrix algebra, hence is unitarily implemented. Transposition and realification give a common orthogonal conjugation sending each $A_v$ to $\mu_g(v)A_{gv}$. Bob applies this conjugation on the first factor of the projectors. At every setting the two maximally entangled states thus give the score
\begin{equation}
\frac1{64\sqrt{96}}\sum_{s,t}\Tr(P_{s,t}\,sN_t)
=\frac{120}{\sqrt{96}}=5\sqrt6 .\label{eq:pm-real-value}
\end{equation}

\paragraph{Real upper bound and scope of the computation.}
The computer-assisted proof uses two estimates on the same strategy. A positive form controls the deviation of one endpoint from a Pauli tuple. Expanding the form gives the score deficit plus a residual. Both estimates use the same sum of five nonnegative defects, which makes the comparison possible. We give the reduction and comparison here. The accompanying \path{supplement/signed/} contains \path{Proof.pdf} and \path{Derivations.pdf} from archive~06. Below, page numbers refer to the former and section numbers to the latter. The integer factors and exact interval checks are in archive~06.

By linearity a strict violation would occur on a product of the two sources. Purify separately and dilate as in Eq.~\eqref{eq:app-reflection-dilation}. At those fixed finite dimensions, maximize over unit source vectors, endpoint reflections and Bob's POVMs, a compact set. Write $\Delta=F-5\sqrt6$. We may thus assume $\Delta>0$ at a maximum of the unrestricted score in these dimensions. In particular, before imposing any interval constraints, the partial score operator on either source has its source vector as an eigenvector of eigenvalue $F$. At endpoint $X=A,C$, write the score as $\sum_i\Tr(X_i L_i)$ with symmetric coefficients $L_i$. Optimizing each reflection gives $X_i L_i=L_i X_i=|L_i|$. Partially tracing the source eigenvector equation gives $\sum_i X_i L_i=F\rho_X$, with $\rho_X$ the endpoint marginal. Section~\ref{app:f6-unsigned} derives the corresponding equations in the limit for near maximizers.

\paragraph{Endpoint defects from fourth moments.}
For a word $u$ let $\widehat X_u(\pi)$ be the ordered product of $\widehat X_i(\pi)=\mu_\pi(i)X_{\pi i}$ over its letters. Write $[u]_X=\mathbb E_\pi\Tr(\rho_X\widehat X_u(\pi))$, averaging uniformly over $S_6$. Each hexadecimal digit in a word is one label of Table~\ref{tab:s6-labels}. Suppress the endpoint index and put
\[
\begin{aligned}
(a,b,c,f)&=([1212],[1247],[128\mathrm b],[12\mathrm{cf}]),\\
(\alpha,h,\ell)&=([1414],[1436],[1463]).
\end{aligned}
\]
Define
\[
\begin{aligned}
 d&=(1-a)/2,& \delta&=1-d+f,\\
 v&=(1+\alpha-3h-3\ell)/2,& w&=(1+\alpha+h+\ell)/2,\\
 q&=(1-\alpha+h-\ell)/2,& \lambda&=(b-c)/2 .
\end{aligned}
\]
Two further coordinates are $r=(b+c)/2$ and $Z=\delta+3w/2$. Set
\begin{align}
x_X&=d_X+\tfrac23\delta_X,\qquad
y_X=\tfrac14(v_X+3w_X+3q_X),\nonumber\\
e^2&=90x_C+120y_C .
\end{align}

To see positivity, take the symmetric and skew parts of $\widehat X_i(\pi)\widehat X_{i\oplus1}(\pi)$ for $i$ in the two lists $D=(2,8,10)$ and $I=(4,6,12,14)$, now in decimal. Form the Gram matrices using $\mathbb E_\pi\Tr(\rho_X U^{\mathsf T}V)$. Write $J_m$ for the all-ones matrix of size $m$ and $p=(1,-1,-1,-1)^{\mathsf T}/2$. On expanding the products and reversing the left word, the four principal Gram matrices are
\[
\renewcommand{\arraystretch}{1.2}\setlength{\arraycolsep}{2pt}
\begin{array}{c|cc}
 &D&I\\ \hline
\text{sym.}&\delta(\id-J_3/3)+(1-x)J_3
 &w(\id-pp^{\mathsf T})+vpp^{\mathsf T}\\
\text{skew}&d\id&q(\id-J_4/4)+(1-y)J_4 .
\end{array}
\]
For example, the first block has diagonal $1-d$ and off-diagonal $-f$. The eigenvalues give $d,\delta,v,w,q\geq0$. The cross block of the two skew lists has singular values $2|\lambda|$ on the subspace perpendicular to the constant vector in $\RR^4$, so $4\lambda^2\leq dq$ (Sec.~1.1). Thus $e^2$ is the weighted sum of the five defects at $C$ with weights $(90,60,30,90,90)$.

The certificate orders the endpoints so that $x_A\ge x_C$. The first tuple of Eq.~\eqref{eq:pm-outer-tuples} is the Pauli block and the second is the $M$ block. Their respective $(d,\delta,v,w,q)$ are $(0,0,0,0,0)$ and $(1/4,0,1/4,0,1/8)$, so the reference has the Pauli block at $C$ and the $M$ block at $A$. The ideal tuples are direct sums up to orthogonal conjugation. Each Pauli block may have an overall sign, and the $M$ blocks allow the factors $\chi_t(i)\vartheta(i)^b$, $b=0,1$ (Sec.~10.3).

To see why the exchange preserves the score, put $w=gv$ and replace $g$ by $g^{-1}$. The lifts $U_g^\dagger$ and $U_{g^{-1}}$ implement the same symplectic map, so their signs differ by a character $\chi_{\delta_g}(w)$ (Sec.~\ref{app:gauge}). Since $\chi_{gt}(gv)=\chi_t(v)$,
\[
 \mu_{g^{-1}}(gv)\chi_{gt+\delta_g}(gv)=\mu_g(v)\chi_t(v).
\]
Bob therefore relabels $t$ as $gt+\delta_g$ and keeps $s$. This is a bijection for each setting.

\paragraph{Moments and localization.}
Choose independent uniform $\sigma,h\in S_6$ and use Bob's setting $g=\sigma h^{-1}$. For outcome $(s,t)$ put
\[
 b_i=s\chi_t(hi)\mu_g(hi)\mu_\sigma(i)\mu_h(i).
\]
The product $b(u)$ over a word $u$ depends only on the pair $\gamma(u)=(|u|\bmod2,\bigoplus_{i\in u}i)$, called its grade. Indeed the three $\mu$ factors together are a character by Sec.~\ref{app:gauge}. For words $u,v$ of equal grade set
\[
 M_0(u,v)=\mathbb E_{\sigma,h}\sum_{s,t} b(u)
 \langle\widehat A_u(\sigma) E_{s,t|g}\widehat C_v(h)\rangle .
\]
Then $|M_0|\le1$ by contraction and $15M_0((1),(1))=F$. At grade zero, $b(u)=1$ and completeness gives $M_0(u,v)=[u]_A[v]_C$ by source independence. We call such words neutral. This factorization precedes averaging over endpoint order. For row pairs $(u,v)$ with fixed $\gamma(u)+\gamma(v)$, the entries $M_0(u^{\rm rev}u',v^{\rm rev}v')$ form a positive matrix. They are inner products of the vectors $b(u)\widehat A_u\widehat C_v E_{s,t|g}^{1/2}|\Omega\rangle$ summed over outcomes and averaged over $\sigma,h$, where $|\Omega\rangle$ is the product source vector. Symmetrizing in endpoint order preserves positivity.

\emph{Localization lemma (computer-assisted).} At a maximum with $x_A\ge x_C$ and $F\geq5\sqrt6$, put $z=(d_C,\delta_C,v_C,w_C,q_C)$. There are positive $c_i$ with
\[
\begin{aligned}
 \sum_{i=1}^5z_i/c_i&\le1,\\
 X_*=\max(c_1,2c_2/3)&<4.1\cdot10^{-10},\\
 Y_*=\max(c_3,3c_4,3c_5)/4&<9.98\cdot10^{-11}.
\end{aligned}
\]
The joint inequality is essential. Comparing coefficients gives $x_C/X_*+y_C/Y_*\le1$ and hence
\[
 e^2\le\max(90X_*,120Y_*)<3.69\cdot10^{-8}.
\]

The finite tests add nonnegative terms $a_j\Tr(R_j^{\mathsf T}G_jR_j)$, with positive rational $a_j$ and integer $R_j$, to the score. The $G_j$ use the Gram matrices above, products of local moments and the stationarity equations (Secs.~1.1 and 4.9). After collecting coefficients, a coordinate of modulus at most one costs at most the absolute value of its coefficient. Retaining selected nonnegative terms on the left also bounds deviations. The covering tests in Parts~1--2 give $F<12.26$. The interval tests exclude $F\ge12.25$, then lower the ceiling successively to $12.248652343$, $12.247834837$ and $12.24744871391589908$ (p.~9). In the final region, two sets of 42 rational matrix tests in Sec.~6.22 bound the endpoint means and give the joint estimate
\[
 \sum_i p_i z_i\le B_0,\qquad
 B_0=8.64\cdot10^{-15},\qquad c_i=B_0/p_i .
\]
The positive $p_i$ come from the retained terms after three successive bounds on products across endpoints. The resulting $c_i$ are strictly bounded above, in order, by
\[
 (4.1,\ 0.137,\ 0.147,\ 0.075,\ 1.33)\cdot10^{-10}.
\]
These bounds give the stated $X_*$ and $Y_*$ estimates. Step~02b on p.~15 generates the exact $c_i$ in \path{endpoint_bounds.json}. All decimal bounds in this comparison are rational.

\paragraph{Lower bound from positive terms.}
On these same coordinates use $1\,908$ positively weighted tests to form $H_\star$. In an ordinary test, project the integer factor onto the kernel of its Gram matrix at the reference strategy. Thus the trace remains nonnegative and vanishes at the reference. Sections~9.1--9.4 give the extensions and the affine tangents used for score terms. The weights give coefficients $5\sqrt6$ and $-15$ on $1$ and $F/15$ respectively (p.~10). If $m_j^0$ are the reference values of the other coordinates, the exact identity is therefore
\[
 D_\star=H_\star+\Delta=\sum_j r_j(m_j-m_j^0).
\]
In particular, centering precedes rounding.

For the lower bound keep only the twenty tests on p.~3. They use the means and half-differences of $(x,y,v,q,Z,\lambda,r)$, scaled as on p.~2. In each endpoint order and for either simultaneous sign of $\lambda,r$, the resulting vector $V$ with a leading $1$ differs from its reference $V_0$ by at most $u=1/2500$ in every coordinate. For any positive semidefinite coefficient matrix $K$, dropping the quadratic remainder gives
\[
 V^{\mathsf T}KV\ge V_0^{\mathsf T}KV_0
 -2u\sum_{i=1}^{14}|(KV_0)_i|,
\]
where the constant has index zero. For the two tests coupling $d_C,q_C$, use $4|\lambda_C|\le d_C+q_C$ for the cross terms. Summing the lower coefficients of $z_i$, dividing each by its weight in $e^2$ and rounding down in units of $10^{-9}$ gives
\[
 (91\,633,\ 55\,261,\ 90\,201,\ 59\,228,\ 111\,229).
\]
Hence
\begin{equation}
H_\star\geq55\,261\cdot10^{-9}e^2 .
\label{eq:pm-lower}
\end{equation}

\paragraph{Upper bound on the residual.}
Parts~8 and 10 compare all coordinates with one reference. After local isometries, the sums of squared letter errors in Eq.~\eqref{eq:f6-outer-limit} satisfy $a_C^2\le375e^2$ and $a_A^2\le124\,912.125e^2$. Replacing both tuples costs at most $(a_A+a_C)^2/2\le69\,488e^2$. The ideal spectral gap $4\sqrt6$ then bounds the mean conditional weight outside the top eigenspaces by $7100e^2$. Projecting the source roots onto matrices commuting with the ideal letters and normalizing gives a sum of squared Frobenius distances at most $D e^2$, $D=85\,342$. The corresponding mean squared distance between purifications of the conditional states is at most $170\,400e^2$ (p.~11).

To see why word errors are quadratic, write a reflection as $P+U$ with $P$ ideal. Then $PU+UP=-U^2$. For the averaged words the derivative in one letter is proportional to $\Tr(\rho^0 P U)$ with $\rho^0$ the commuting ideal marginal (Secs.~10.2--10.4). This radial term equals the same multiplier times $-\Tr(\rho^0 U^2)/2$. For a word of total length $n$ involving Bob the multiplier has modulus at most $n/30$, by averaging over the two endpoints and fifteen labels. The first variations of the individual sources cancel because the weighted partial traces at the reference are scalar. Telescoping twice and applying Cauchy--Schwarz to pairs of errors then gives (pp.~4 and 13)
\[
  |m_j-m_j^0|\le e^2\!
 \begin{cases}
 2D+(584+338n)^2 & \text{Bob},\\
 (293+338n)^2 & \text{neutral}.
 \end{cases}
\]
Here $584^2>2\cdot170\,400$, $293^2>D$ and $338$ bounds $\sqrt{(124\,912.125+375)/60}+\sqrt D$.

For scalar products of the normalized endpoint coordinates, collect the 839 monomials of degree two through four before differentiating. The linear part uses $36x_A+64y_A\le19$ (Sec.~7.5), tight at the reference. In the remainder each monomial has at most six pairs of changes. Bound one change by $u$, the other by $190\cdot10^6 e^2$ and all unchanged factors by one. Page~5 includes the other 85 terms involving signs, vertex weights and the score. For the remaining neutral products, expand one factor at a time (Secs.~10.4 and 11.1).

A projected mass is the squared norm $\|Pb\|^2$ of the component of a Bob vector in a symmetry sector. Here $b$ comes from the signed outcome sum at a fixed grade, projected onto the tensor product of the two local word spaces at that grade. The orthogonal projection $P$ selects a sector of the label stabilizer on the first space (Sec.~3.15). For masses and cross terms $\langle Pb,Pc\rangle$, approximate $b,c$ by word combinations $a,d$. The exact expansion is
\[
 \langle b,Pd\rangle+\langle Pa,c\rangle-\langle a,Pd\rangle
 +\langle P(b-a),P(c-d)\rangle .
\]
In units of $10^6 e^2$, the last term costs at most $151$. The first three have total absolute coefficient sum at most $53$ on words of cost at most $11$. A further local mean costs at most $6$, giving $151+53\cdot11+6=740$ for masses and their products (Secs.~11.3--11.4).

The verifier encloses each $r_j$ on a $2^{-200}$ grid. It sums the costs weighted by the absolute coefficient bounds, using the joint derivative estimate for the scalar polynomial. The four disjoint families give the following upper bounds rounded up in units of $10^{-9}e^2$ (p.~6).
\[
\renewcommand{\arraystretch}{1.16}\begin{array}{lrr}
 &\text{Terms}&\text{Bound}\\ \hline
 \text{Direct words}&6\,968&50\,702\\
 \text{Scalars, vertices and score}&924&613\\
 \text{Other neutral products}&3\,224&200\\
 \text{Masses and products}&412&1\,901\\ \hline
 \text{Total}&11\,528&53\,416
\end{array}
\]
Summing gives
\begin{equation}
D_\star\leq53\,416\cdot10^{-9}e^2 .
\end{equation}
Subtracting Eq.~\eqref{eq:pm-lower} yields
\begin{equation}
\Delta=D_\star-H_\star\leq-1\,845\cdot10^{-9}e^2\leq0 .
\label{eq:pm-margin}
\end{equation}
This excludes a violation even at $e=0$. The optional refinement on p.~14 is unnecessary.

\paragraph{Exact repetition of the signed witness.}
For a fixed choice of sources and outer measurements, use the signed conditional states of Sec.~\ref{app:product-theorem}. At input $g$ the score operators are
\begin{equation}
K_{g,s,t}=s\sum_{v\ne0}\mu_g(v)\chi_t(v)
\,\mathsf A_{gv}\otimes\mathsf C_v .
\end{equation}
The factor $1/720$ enters when averaging over $g$. Each family $K_g$ is antipodal. For fixed product sources and distinct outer parties the operators at input $\mathbf g$ are tensor products, before optimizing Bob's measurement. Equation~\eqref{eq:e-measurement-product} gives
\begin{align}
\max_{\text{joint Bob}}(F_6^\pm)^{\otimes k}
&=\frac1{720^k}\sum_{\mathbf g}\prod_jm(K^{(j)}_{g_j})\nonumber\\
&=\prod_j\left[\frac1{720}\sum_g m(K^{(j)}_g)\right].
\end{align}
Each factor is nonnegative and at most the corresponding one-copy optimum. Products of attaining strategies give equality after optimization. Averaging over classical mixtures preserves the upper bound. This proves Eq.~\othereqref{eq:f6-signed-product}.

\subsection{Repetition without the sign}
\label{app:f6-unsigned}

Write $B=5\sqrt6$ and $\alpha=3\sqrt{10}$. To obtain the second lower bound in Eq.~\othereqref{eq:f6-repetition-values}, we construct two measurements for Bob with scores $\pm\alpha$ on the same pair of sources. Each of the fifteen labels contributes the same magnitude $\sqrt{2/5}$.

\paragraph{Two real measurements on one copy.}
Use $|\Phi_8\rangle$ on the left link and $|\Phi_d\rangle$ on the right, with $d=4m$. Alice uses $A_v=\mathcal R(P_v^{\mathsf T})$, with the realification of Sec.~\ref{app:s6}. Charlie's $C_v$ are real symmetric reflections of size $d$.

For a complex unitary $W$ of size $d$, put $P=P_v\otimes\id_m$ and $D_v(W)=\operatorname{Re}(W^\dagger P W)$, with the real part taken entrywise. On $\CC^4\otimes\CC^4\otimes\CC^m$ put $\Pi=|\Phi_4\rangle\langle\Phi_4|\otimes\id_m$. Using the Clifford lift defined in Sec.~\otherref{sec:scores} of the article, define
\begin{align}
 V_{t,g}(W)&=(\overline{U_g}P_t^{\mathsf T})\otimes W^\dagger,\nonumber\\
 E_{t|g}(W)&=\mathcal R\big(V_{t,g}(W)\Pi V_{t,g}(W)^\dagger\big).
\label{eq:f6-two-measurements}
\end{align}
Group the realification factor with Bob's left system. The effects are then real projectors on $\RR^8\otimes\RR^d$. The sixteen vectors $(P_t^{\mathsf T}\otimes\id_4)|\Phi_4\rangle$ form an orthonormal basis, so the projectors sum to the identity for every $g,W$.

Conjugation by $\overline{U_g}P_t^{\mathsf T}$ takes $P_v^{\mathsf T}$ to $\mu_g(v)\chi_t(v)P_{gv}^{\mathsf T}$. The trace of a realification is twice the real part of the complex trace. Contraction with $|\Phi_4\rangle$ transposes $P_v^{\mathsf T}$ and divides by four. Thus the contribution at fixed $g,v$ is
\begin{align}
 &\frac{1}{8d}\sum_t\mu_g(v)\chi_t(v)
 \Tr[(A_{gv}\otimes C_v)E_{t|g}(W)]\nonumber\\
 &\quad=\frac{16\cdot2}{8d\cdot4}\operatorname{Re}\Tr(C_v W^\dagger P W)
 =\frac1d\Tr(C_vD_v(W)).
\label{eq:f6-switch-trace}
\end{align}

\paragraph{Two commuting reflections.}
Write $\theta_a=\vartheta(a)$ for the transpose sign in Eq.~\eqref{eq:s6-pauli-relations}, including $\theta_0=1$. We need real symmetric reflections $B_a$ satisfying
\[
 B_aB_b=-\theta_{a+b}B_bB_a\qquad(a\ne b).
\]
Choose $m=2^8$, so $d=1024$. Index the sixteen labels by $r,c=0,1,2,3$ using the products, modulo phase, of entries of the lists
\[
 (II,IY,YX,YZ),\qquad (II,YI,XY,ZY).
\]
Every entry in the first list commutes with every entry in the second. In each list the three nonidentity labels have negative transpose sign and sum pairwise to the third. Hence $\theta_{a+b}=1$ for distinct labels exactly when both indices differ.

Let $e_c$ be the four coordinate vectors, $\mathbf1$ the vector of ones, and let $(x_r|z_r)$ run through $(10|00),(00|10),(11|10),(10|11)$. With binary exponents on eight qubits put
\begin{equation}
 B_{rc}=X^{x_r\otimes e_c} Z^{z_r\otimes(\mathbf1+e_c)} .
\label{eq:f6-auxiliary}
\end{equation}
The $X$ and $Z$ supports are disjoint. Since $x_r\cdot z_{r'}+z_r\cdot x_{r'}=[r\ne r']$ modulo two, the commutation sign against $B_{r'c'}$ is $(-1)^{[r\ne r'][c\ne c']}$, as required.

Put $\Lambda_a=P_a\otimes B_a$. By $\theta_{a+b}=\theta_a\theta_b\chi_a(b)$ the commutation sign for distinct $\Lambda_a,\Lambda_b$ is $-\theta_a\theta_b$. They anticommute within each transpose class and commute across classes. Define
\begin{equation}
\begin{gathered}
 T_+=\frac1{\sqrt{10}}\sum_{\theta_a=1}\Lambda_a,\qquad
 T_-=\frac1{\sqrt6}\sum_{\theta_a=-1}\Lambda_a,\\
 O=\mathrm i T_+T_-,\quad
 W_+=\frac{\id+\mathrm i T_+}{\sqrt2},\quad W_-=W_+O .
\end{gathered}
\label{eq:f6-unitaries}
\end{equation}
The normalized sums $T_\pm$ are commuting Hermitian reflections. Since $T_+$ is real and $T_-$ purely imaginary, $O$ is real orthogonal and skew symmetric. Both $W_\pm$ are unitary.

\paragraph{Equal contributions.}
Fix $v\ne0$, write $\theta=\theta_v$ and put $T'_\pm=PT_\pm P$. Conjugation by $P$ multiplies $\Lambda_a$ by $\chi_v(a)$. The sum of this character over $\mathcal L$ vanishes and
\[
 \sum_a\theta_a\chi_v(a)=\theta\sum_a\theta_{a+v}=4\theta .
\]
Thus the sums of $\chi_v$ over the two classes are $2\theta$ and $-2\theta$. Anticommutation within each class gives
\begin{equation}
 \{T_+,T'_+\}=\tfrac{2\theta}{5}\id,\qquad
 \{T_-,T'_-\}=-\tfrac{2\theta}{3}\id .
\label{eq:f6-anticommutators}
\end{equation}
Let $D_v^\pm=D_v(W_\pm)$ and $H_v=(D_v^+-D_v^-)/2$. Since $W_+W_+^{\mathsf T}=\mathrm i T_+$,
\[
 K=W_+D_v^+W_+^\dagger=(P+\theta T_+PT_+)/2 .
\]
Also $D_v^-=O^{\mathsf T}D_v^+O$. As $O$ commutes with $W_+$ and $T_+KT_+=\theta K$, we have $W_+D_v^-W_+^\dagger=\theta T_-KT_-$. Expanding the difference gives
\begin{equation}
 4W_+H_vW_+^\dagger
 =(\id+\theta T_+T'_+)(\id-\theta T_-T'_-)P .
\label{eq:f6-factor}
\end{equation}
Multiplying each parenthesized factor by its adjoint gives $(12/5)\id$ and $(8/3)\id$, respectively, by Eq.~\eqref{eq:f6-anticommutators}. Since $H_v$ is real symmetric, $H_v^2=(12/5)(8/3)\id/16=(2/5)\id$.

Charlie uses $C_v=H_v/\sqrt{2/5}$ for both measurements. Orthogonal conjugacy gives $\Tr[(D_v^++D_v^-)H_v]=0$, so $\Tr(D_v^\pm H_v)=\pm\Tr(H_v^2)$. For $E^\pm_{t|g}=E_{t|g}(W_\pm)$, Eq.~\eqref{eq:f6-switch-trace} now gives
\begin{equation}
 F_6(E^\pm)=\pm15\sqrt{2/5}=\pm3\sqrt{10}.
\label{eq:f6-opposite-scores}
\end{equation}

\paragraph{A joint unsigned measurement.}
Use the preceding construction on copy~1 and the signed optimum of Sec.~\ref{app:f6-amplification} on copies $2,\ldots,k$. Write $s'=\prod_{j=2}^k s_j$. Bob's effect for the reported tuple $\mathbf t$ is
\begin{equation}
 \sum_{s_2,\ldots,s_k}
 E^{s'}_{t_1|g_1}\otimes
 \bigotimes_{j=2}^k E^{(j)}_{s_j,t_j|g_j}.
\label{eq:f6-controlled-povm}
\end{equation}
It is positive and summing first over $t_1$ proves completeness. For fixed internal signs, summing over the settings, letters and outputs of copy~1 gives $s'\alpha$. The factor $s'$ supplies exactly the sign required in each remaining copy. Independence gives $\alpha B^{k-1}$, with the empty product equal to one. The product of the unsigned one-copy optimizers also gives $(3\sqrt{15})^k$.

\paragraph{Near equality for a signed copy.}
We need an implication of the one-copy proof for a sequence in which the dimensions may grow. Suppose the signed scores $F_n$ tend to $B$ for product sources, purified separately, with the outer observables dilated to reflections. After local isometries and possibly exchanging the endpoints, there are ideal tuples $X^0$ of Pauli type at $C$ and of type $M$ at $A$ such that
\begin{equation}
 a_X^2=\sum_{i=1}^{15}\|(X_i-X_i^0)\sqrt{\rho_X}\|_{\rm F}^2
 \to0,\quad X=A,C .
\label{eq:f6-outer-limit}
\end{equation}
Here $\rho_X$ is the actual marginal after embedding, and we extend the actual reflections to the orthogonal complement. The ideals are direct sums of the blocks in Secs.~8.9 and 10.3 of \path{certificate/Derivations.pdf} in archive~06~\cite{ZenodoRepository}. We write $\|\cdot\|_{\rm F}$ for the Frobenius norm and $\|\cdot\|_1$ for the trace norm.

We give the limiting argument since Eq.~\eqref{eq:pm-margin} was derived at a stationary maximum. If Eq.~\eqref{eq:f6-outer-limit} fails, the infimum of $a_A+a_C$ over embeddings and ideal tuples stays bounded away from zero along a subsequence. Pass to subsequences fixing the endpoint order and ensuring convergence of the bounded scalar data below. We use $F=F_n$, $\epsilon=B-F$ and suppress $n$.

Hold the measurements and the other source fixed. On the varied source, the partial score operator $H$ satisfies $-B\id\preceq H\preceq B\id$ by the signed bound applied to every unit vector. The actual source vector $\psi$ therefore satisfies
\begin{equation}
 \|(H-F\id)\psi\|^2=\langle H^2\rangle-F^2
 \leq B^2-F^2 .
\end{equation}
At this endpoint put $\rho=\rho_X$. Write the score as $\sum_i\Tr(X_i L_i)$. In Schmidt coordinates $L_i=\sqrt\rho\,H_i\sqrt\rho$, with $H_i$ a symmetric contraction. Indeed, each $H_i$ is the transpose of a compression of an average of signed POVM sums contracted against the other source and its observable. Partially tracing $(H-F\id)|\psi\rangle\langle\psi|$ gives
\begin{equation}
 \left\|\sum_i X_i L_i-F\rho\right\|_1
 \leq\sqrt{B^2-F^2}.
\label{eq:f6-asym-source}
\end{equation}

Set $D_i=|L_i|$ and take $U_i$ to be the sign of $L_i$, extended as a reflection on its kernel. Replacing $X_i$ by $U_i$ gains at most $\epsilon$. Since $\Tr D_i\leq1$,
\begin{align}
 \|(X_i-U_i)D_i^{1/2}\|_{\rm F}^2
 &=2\Tr(D_i-X_iL_i)\leq2\epsilon,\nonumber\\
 \|X_iL_i-D_i\|_1&\leq\sqrt{2\epsilon}.
\label{eq:f6-asym-letter}
\end{align}
The second estimate follows by factoring $(X_i-U_i)U_iD_i$ and applying Cauchy--Schwarz. Transposing gives the same estimate for $L_iX_i$. It follows that
\begin{equation}
 \|[X_i,D_i]\|_1=o(1),\qquad
 \left\|\sum_iD_i-F\rho\right\|_1=o(1).
\label{eq:f6-asym-response}
\end{equation}

\paragraph{Use of the one-copy estimates.}
In this paragraph we cite sections of \path{Derivations.pdf} and pages of \path{Proof.pdf} in archive~06. Equations~\eqref{eq:f6-asym-source}--\eqref{eq:f6-asym-response} give the stationarity substitutions of Sec.~4.9 in the limit, including when paired with matrices of uniformly bounded operator norm. For the positivity tests, diagonalizing $L_i$ gives
\[
 \Tr(D_i T^{\mathsf T}T)\pm
 \Tr(L_i T^{\mathsf T}X_iT)\geq0
\]
for each word combination $T$. Replacing $D_i$ by $X_iL_i$ costs $o(1)$ for bounded $T$. The single-word bounds of Sec.~6.10 follow from $|\Tr(L_iT)|\leq\Tr D_i$ for contractions. Gram positivity and the factorizations of scalar moments pass to the limit. The finite interval tests on p.~9 thus apply to the limiting data at $F=B$. We impose no threshold $F_n\geq B$ on the sequence.

We detail the operator estimates used both during localization in Secs.~6.16--6.22 and in the final extraction. In Sec.~8.3, the source transfer identity (1) follows in the limit by pairing Eq.~\eqref{eq:f6-asym-source} with the bounded sum of squared word differences there. For the change of weights, $D_t\preceq\sum_iD_i$ gives
\[
 \Tr(T^{\mathsf T}TD_t)\leq F\Tr(T^{\mathsf T}T\rho)+o(1).
\]
Use Eq.~\eqref{eq:f6-asym-letter} in the weighted pairings. Take limits of the scalar inequalities before dividing by a deviation. If its limit is zero, the corresponding upper estimate already holds.

In the filter identity of Sec.~8.5 the diagonal terms use Eq.~\eqref{eq:f6-asym-response} and $X_tD_tX_t=D_t+o_1(1)$, where $o_1(1)$ denotes convergence to zero in trace norm. The cross terms use $X_tD_t=L_t+o_1(1)$. The two directions of each edge thus have the same limiting cost. These substitutions give the estimates of Sec.~8.5 at the intermediate stages, and those of Sec.~8.9 in the final region. In particular, writing $e^2$ for the limiting defect and $r$ for the limiting filter probability, we obtain
\begin{align}
 e^2&\leq3.69\cdot10^{-8},\qquad r\geq1-7e^2,\nonumber\\
 \lim(F-F_P)&\leq\frac{31.87\cdot43.94}{64r}e^2
 \leq21.9e^2 .
\end{align}
The filtered strategy with score $F_P$ has an exact Pauli endpoint at each index. Section~8.1 bounds every setting score by $B$, so one can select a setting with deficit at most $B-F_P$. The constructions in Secs.~8.6--8.9 are made before taking limits. In particular, the inverse of a density root on its support is applied only to exact identities. Since $B-F=o(1)$, Sec.~8.9 gives the following bounds on the limiting errors, now denoted by $a_X$,
\begin{equation}
 a_C^2\leq375e^2,\qquad a_A^2\leq124\,912.125e^2 .
\end{equation}

Finally, for $T_i=X_i-X_i^0$, $T_i^2$ commutes with $X_i$. The replacement estimate on p.~4 becomes
\begin{align}
 \Tr(T_i L_i)&=\tfrac12\Tr(T_i^2D_i)+o(1)\nonumber\\
 &\leq\tfrac12\Tr(T_i^2\rho)+o(1).
\end{align}
Indeed $D_i=(X_iL_i+L_iX_i)/2+o_1(1)$, and pinching $-\rho\preceq L_i\preceq\rho$ in the two eigenspaces of $X_i$ bounds the symmetric part by $(\rho+X_i\rho X_i)/2$. The loss on replacing both endpoints is at most $(a_A+a_C)^2/2+o(1)$ by Cauchy--Schwarz. The spectral gap is $4\sqrt6$. Thus the limiting mean weight outside the ideal top eigenspaces on p.~11 is bounded by
\[
 \frac{(a_A+a_C)^2}{8\sqrt6}
 \leq\frac{69\,488}{4\sqrt6}\,e^2\leq7100 e^2 .
\] The common reference and word estimates on pp.~11--13 apply to the embedded strategies with normalization factors bounded away from zero. Subtracting the limiting estimates for $D_\star$ and $H_\star$ in Sec.~\ref{app:f6-amplification} gives
\begin{equation}
 0=\lim(F_n-B)\leq-1\,845\cdot10^{-9}e^2 .
\end{equation}
Hence $e=0$ and both limiting errors vanish, proving Eq.~\eqref{eq:f6-outer-limit}.

\paragraph{Strictness for fixed $k$.}
Suppose unsigned scores tend to $B^k$. By linearity select a product component of Eq.~\othereqref{eq:sources} at each step. Purify and dilate as above. For each block $j$, retain its sources and outer observables and optimize a signed measurement for that block alone, obtaining $b_j\leq B$. By the product theorem the original unsigned score is at most $\prod_j b_j$. Thus $b_j\to B$ for every $j$.

Apply Eq.~\eqref{eq:f6-outer-limit} separately in each block. Keep Bob's original joint measurement. Replacing the outer observables by their ideal versions changes the score by at most
\begin{equation}
 15^{k-1}\sqrt{15}\sum_{j=1}^k(a_{j,A}+a_{j,C})=o(1).
\end{equation}
Indeed, telescope one observable at a time. At fixed settings and letters the signed sum of the joint effects is contractive, as are all other outer observables. Cauchy--Schwarz bounds the change by the state norm of the changed letter. Summing its fifteen norms gives the factor $\sqrt{15}$, with $15^{k-1}$ choices of the other letters. Here $k$ is fixed.

For the ideal tuples the one-pair score operators on the outer systems are
\[
 L_{g,t}=\sum_{v\ne0}\mu_g(v)\chi_t(v)
 A^0_{gv}\otimes C^0_v .
\]
At the identity setting they are $N_t/\sqrt{96}$ for the canonical pair in Eq.~\eqref{eq:pm-projectors}. With $J_8=\mathcal R(\mathrm i\id_4)$ and $Z_*=-J_8\otimes J_8$, the identities on p.~8 of \path{certificate/Proof.pdf} give
\begin{align}
 (N_t^2-14400\id)(N_t^2-576\id)&=0,\nonumber\\
 \sum_t P_{s,t}&=(\id+sZ_*)/2 .
\label{eq:f6-sector}
\end{align}
Thus the eigenspaces with eigenvalues $sB$ lie in the $s$ eigenspace of the same involution $Z_*$ for all $t$. All other eigenvalues have magnitude $B/5$.

For a fixed setting, restrict to a pair of ideal blocks. Section~10.3 of the derivations reduces the whole family of output operators to the canonical one by local orthogonal changes of basis, a possible exchange of endpoints, a relabeling and an overall sign. Absorb that sign into the transported $Z_*$. Denote the resulting involution on pair $j$ by $Z_j$. It is independent of the output and is a tensor product of real skew matrices up to sign.

For fixed settings and block types the eigenspace at $B^k$ of every product score operator is contained in the range of
\begin{equation}
 P_+=\tfrac12\left(\id+\bigotimes_{j=1}^k Z_j\right).
\end{equation}
Indeed all factors must have magnitude $B$ and their signs must multiply to $+1$. Every other eigenvalue is at most $B^k/5$. If $\Pi_{\mathbf t}$ projects onto the $B^k$ eigenspace at these settings, then
\[
 B^k\id-\bigotimes_j L^{(j)}_{g_j,t_j}
 \succeq \tfrac45 B^k(\id-\Pi_{\mathbf t}),\qquad
 \Pi_{\mathbf t}\preceq P_+ .
\]
Take expectations in the conditional states of Eq.~\eqref{eq:app-assemblage} for all $k$ pairs and sum over outputs. A score tending to $B^k$ forces the weight in $P_+$ to tend to one on average over settings and block types.

Yet the sum of those conditional states over outputs is the original product marginal. Restricting to diagonal blocks suffices because the ideal observables preserve them. Within each block of nonzero weight the normalized marginal still factors across the endpoints. Each real symmetric marginal has zero trace against a skew matrix. Hence $\bigotimes_j Z_j$ has expectation zero and $P_+$ has weight exactly $1/2$ for every setting and block type. This contradiction proves strictness even for the supremum in Eq.~\othereqref{eq:optimum}.

Combining the two lower bounds with strictness gives
\begin{equation}
 \max\!\left\{(9/10)^{k/2},\sqrt{3/5}\right\}
 \leq\frac{R_k}{B^k}<1 .
\label{eq:f6-repetition-bounds}
\end{equation}
The complex product strategy attains the algebraic maximum $15^k$. With $q=15/B=\sqrt{3/2}$, taking reciprocals gives
\begin{equation}
 q^k<\frac{15^k}{R_k}
 \leq q^k\min\!\left\{(10/9)^{k/2},\sqrt{5/3}\right\}.
\label{eq:f6-repetition-ratio}
\end{equation}
The first term in the minimum gives the tighter bound for $1\leq k\leq4$ and is sharp at $k=1$ and $2$, with ratios $\sqrt{5/3}$ and $5/3$, respectively. The second is tighter for $k\geq5$. Taking $k$th roots proves Eq.~\othereqref{eq:f6-rate}.

\subsection{Optimality with fixed outer observables}
\label{app:f6-fixed}

For $k\geq2$, fix $A_v^{(1)}=\mathcal R(P_v^{\mathsf T})$ on $\RR^8$. On copies $2,\ldots,k$ fix both outer tuples to those of Eq.~\eqref{eq:pm-outer-tuples}. The real maximum under these restrictions is
\begin{equation}
 \beta_{\RR}^{\mathrm{fix}}(F_6^{\otimes k})=3\sqrt{10}\,B^{k-1}.
\label{eq:f6-fixed-value}
\end{equation}
Charlie's first system and binary measurements are arbitrary, as are the sources in Eq.~\othereqref{eq:sources} and Bob's joint POVM. Section~\ref{app:f6-unsigned} gives attainment. We prove the upper bound at fixed settings for a product of sources. Averaging over settings and classical mixtures then gives the claim.

\paragraph{Two ensembles.}
For each output tuple divide $\bigotimes_{j=2}^k L^{(j)}_{g_j,t_j}$ from Sec.~\ref{app:f6-unsigned} by $B^{k-1}$. These operators commute with $Z=\bigotimes_{j=2}^k Z_*$, since the observables in Eq.~\eqref{eq:pm-outer-tuples} commute with $J_8$. In the sector $Z=s\id$, their eigenvalues have the form $sw$ with
\[
 -1/5\leq w\leq1 .
\]
Indeed the setting conjugations in Sec.~\ref{app:f6-amplification} commute with $J_8$. By Eq.~\eqref{eq:f6-sector}, if every factor has extremal magnitude, the normalized product equals $s$. Otherwise its magnitude is at most $1/5$.

For each output, project the conditional state onto the joint eigenspaces of $Z$ and the normalized product, then trace out copies $2,\ldots,k$. Keep the first label $t$ and the weight $w$ with each resulting positive operator. Summing within either sector leaves $\rho_A\otimes\rho_C/2$ on the first pair. Indeed summing the spectral projections within a sector leaves the same projector $(\id+sZ)/2$ for every output. Completeness restores the product marginal, and $Z$ has expectation zero by skew symmetry. Multiply each ensemble by two to normalize it.

\paragraph{Reduction to Pauli matrices.}
Decompose each ensemble into subnormalized real vectors. Identify a vector on $\RR^8\otimes\RR^n$ with a complex $4\times n$ matrix by combining the two realification components on Alice's side. Here $n$ is Charlie's first dimension. Multiply each matrix on the left by $(\overline{U_g}P_t^{\mathsf T})^\dagger$, with $g$ the first setting. This absorbs $\mu_g(v)\chi_t(v)$ into Alice's observable as in Eq.~\eqref{eq:f6-switch-trace}. Stack the resulting matrices vertically to form $Y_s$. Then
\[
 Y_s^\dagger Y_s=\rho_C .
\]
The left unitaries preserve this Gram matrix. Before their application its real part is Charlie's marginal. Its imaginary part vanishes because it contracts the product marginal with the skew matrix $J_8$ on Alice's side.

Write $S=\sqrt{\rho_C}$ and $Y_s=V_s S$ with $V_s$ isometric on the support of $S$ and zero on its kernel. Let $J_s$ be diagonal with one entry $w_{s,i}$ for each four-row block. Put
\begin{align}
 D_{s,v}&=\operatorname{Re}\big[V_s^\dagger
 (J_s\otimes P_v^{\mathsf T})V_s\big],\nonumber\\
 H_v&=(D_{+,v}-D_{-,v})/2 .
\end{align}
The score divided by $B^{k-1}$ at these settings is
\begin{equation}
 \sum_{v\ne0}\Tr(S C_v S H_v).
\label{eq:f6-fixed-score}
\end{equation}
Here $C_v$ acts on the first copy. The difference and factor $1/2$ account for the two sector signs and probabilities.

\paragraph{A weighted Pauli estimate.}
Include $v=0$ in $L_{st}=\sum_{v\in \mathcal L}\Tr(SD_{s,v}SD_{t,v})$, where $s,t$ now denote sectors. Form the matrices
\[
 R=V_s S V_t^\dagger,\qquad T=V_s S V_t^{\mathsf T}
\]
in $4\times4$ blocks. For every $4\times4$ matrix $X$, Pauli orthogonality gives
\begin{align}
 \sum_{v\in \mathcal L}P_v^{\mathsf T} X P_v^{\mathsf T}&=4\Tr(X)\id_4,\nonumber\\
 \sum_{v\in \mathcal L}P_v^{\mathsf T} X P_v&=4X^{\mathsf T}.
\label{eq:f6-pauli-sums}
\end{align}
Expanding the real parts pairs the first compression with the second and with its complex conjugate, each with weight $1/2$ after taking the real part. Applying Eq.~\eqref{eq:f6-pauli-sums} to $R_{ij}$ and $T_{ij}$, respectively, gives
\begin{align}
 L_{st}=2\sum_{ij}w_{s,i}w_{t,j}
 \Big(&|\Tr R_{ij}|^2\nonumber\\
 &+\operatorname{Re}\Tr(T_{ij}^\dagger T_{ij}^{\mathsf T})\Big).
\label{eq:f6-weighted}
\end{align}

Both $R$ and $T$ have squared Frobenius norm $\Tr S^2=1$. Let $\Pi_s$ select the block rows with $w_{s,i}<0$. In either matrix those rows have squared norm $p_s=\Tr(SV_s^\dagger\Pi_s V_s S)$, and the negative columns have squared norm $p_t$. For $s=t$, use $2|w_{s,i}w_{s,j}|\leq w_{s,i}^2+w_{s,j}^2$. The squared weight is at most $1/25$ on negative rows and at most one elsewhere. Since $|\Tr X|^2\leq4\|X\|_{\rm F}^2$ and $|\Tr(X^\dagger X^{\mathsf T})|\leq\|X\|_{\rm F}^2$, we get
\[
 L_{ss}\leq10(1-24p_s/25).
\]
For $L_{+-}$ the transpose term is at least $-2$ since $|w_{+,i}w_{-,j}|\leq1$ and $\|T\|_{\rm F}=1$. The trace term can be negative only on blocks with opposite signs, whose total squared norm in $R$ is at most $p_++p_-$. The product of weights there is at least $-1/5$. Hence $L_{+-}\geq-2-\tfrac85(p_++p_-)$. Dropping the nonnegative $v=0$ term yields
\begin{align}
 \sum_{v\ne0}\Tr(S H_v S H_v)
 &\leq (L_{++}+L_{--}-2L_{+-})/4\nonumber\\
 &\leq 6-\tfrac85(p_++p_-)\leq6 .
\end{align}
For every symmetric contraction $C_v$,
$\Tr(S C_v S C_v)\leq\Tr(S^2 C_v^2)\leq1$.
The first inequality follows by expanding $\|S C_v-C_v S\|_{\rm F}^2$. Cauchy--Schwarz applied to $S^{1/2} C_v S^{1/2}$ and $S^{1/2} H_v S^{1/2}$ in Eq.~\eqref{eq:f6-fixed-score} bounds the normalized score by $\sqrt{15\cdot6}=3\sqrt{10}$. This proves Eq.~\eqref{eq:f6-fixed-value} under the stated restrictions.

\subsection{Independent comparison with the four input seed}
\label{app:f6-seed-comparison}

A convex decomposition of $F_6/15$ into relabeled copies of $V$ gives a second, weaker bound that uses only the seed certificate. We include it to exhibit the relation between the two families.

Let $\mathcal Q$ consist of four element subsets
$Q=\{v_0,v_1,v_2,v_3\}\subset \mathcal L\setminus\{0\}$ satisfying
\begin{equation}
\begin{aligned}
v_0&=v_1+v_2+v_3,&[v_0,v_i]&=0,\\
[v_i,v_j]&=1&& (1\leq i\ne j\leq3).
\end{aligned}
\label{eq:f6-quadruple}
\end{equation}
In the edge description of Sec.~\ref{app:s6}, $v_1,v_2,v_3$ form
three edges sharing one vertex, and $v_0$ joins the two remaining
vertices. There are $6\binom53=60$ such subsets. Each label occurs
sixteen times: four times as the isolated edge and twelve times among
the three incident edges. Fix an ordering of the incident edges in
each $Q$. Permuting their three leaves gives a subgroup
$\{\ell_\pi:\pi\in S_3\}\subset G$ satisfying
$\ell_\pi v_i=v_{\pi(i)}$, with $\pi(0)=0$.

The four Pauli product is $P_{v_0}P_{v_1}P_{v_2}P_{v_3}=\pm i\id_4$.
The last three factors anticommute pairwise and commute with the first.
For fixed $g_0\in G$, set
$\kappa=\prod_{z=0}^3\mu_{g_0}(v_z)$.
Clifford conjugation and permutation of those three factors give
\begin{equation}
\prod_{z=0}^3\mu_{g_0\ell_\pi}(v_z)=\kappa\,\sgn\pi.
\label{eq:f6-quad-parity}
\end{equation}
This identity uses the physical conjugation signs $\mu_g$ directly.
The character ambiguity of a Clifford lift cancels because the four
labels sum to zero.

Choose $a_0=-\kappa$ and $a_1=a_2=a_3=1$, and define the seed observables
\begin{equation}
A'_i=a_iA_{g_0v_i},\qquad C'_z=C_{v_z}.
\end{equation}
On seed input $\pi$, Bob uses setting $g_0\ell_\pi$ and maps outcome
$t\in \mathcal L$ to
\begin{equation}
h_z=a_z\mu_{g_0\ell_\pi}(v_z)\chi_t(v_z).
\end{equation}
The sum of the four labels is zero. Hence the character product is
one, and Eq.~\eqref{eq:f6-quad-parity} gives the legal seed parity
$\prod_z h_z=-\sgn\pi$. Summing all original effects with the same
new sign vector defines a complete POVM. Each of the eight seed
outputs collects two original outcomes. Since
$a_{\pi(z)}a_z=1$, the resulting seed score is exactly
\begin{align}
V_{Q,g_0}[p]&=\frac1{24}
\sum_{\pi\in S_3}\sum_{z=0}^3\sum_{t\in \mathcal L}
\mu_{g_0\ell_\pi}(v_z)\chi_t(v_z)\nonumber\\[-2pt]
&\quad\times\langle A_{g_0\ell_\pi v_z}
E_{t|g_0\ell_\pi}C_{v_z}\rangle.
\end{align}
Averaging $g_0$ makes every group setting occur six times; averaging
$Q$ makes every outer label occur sixteen times. Thus
\begin{equation}
\frac{F_6[p]}{15}
=\frac1{60|G|}\sum_{Q\in\mathcal Q}\sum_{g_0\in G}V_{Q,g_0}[p].
\label{eq:f6-seed-decomposition}
\end{equation}
Indeed, the coefficient of each original setting and label is
$96/(60\cdot720\cdot24)=1/(720\cdot15)$.

Taking the $k$th tensor power of this coefficient identity expresses
$(F_6/15)^{\otimes k}$ as an average of relabeled copies of
$\mathcal W_k$. Every copy retains the $2k$ sources and distinct outer
parties. A joint Bob POVM is coarse grained from its complete output
tuple to a tuple of legal seed outputs. Equation~\eqref{eq:e-final-product} therefore gives $R_k\leq(15\sqrt3/2)^k$. This comparison alone gives the larger base $15\sqrt3/2$. Equation~\eqref{eq:f6-repetition-bounds} determines the exact base $5\sqrt6$.

\subsection{Files and independent verification}
\label{app:unbounded-files}

From the extracted root of archive~04 or 06 in Table~\ref{tab:verification-entrypoints}, run
\begingroup\footnotesize
\begin{verbatim}
python -B verify_release.py \
  --output verification_runs/check_01
\end{verbatim}
\endgroup
Choose a fresh output directory for each run. Each archive README specifies the dependencies and acceptance tests.

\paragraph{Four input seed and comparisons.}
In archive~04, \path{data/specification.json} records the moment definitions, word reductions, four branches, generator rows and scalar cuts. The exact arrays and their format are in \path{data/numeric.npz} and \path{data/FORMAT.txt}. The programs in \path{code/} reconstruct the symmetry and physical generators, verify $102\,388$ coefficient rows, $2\,024$ positive Gram numerators and 50 scalar signs, and check both attaining strategies. The report is \path{report/real_complex_network_report.pdf}. A successful run gives \texttt{verified: true} in \path{native/summary.json} under the output directory.

In \path{supplement/}, \path{MULTICOPY_COMPARISON.md} and \path{verify_multicopy_counterexamples.py} cover $F_3$ and $T$. The program checks the matrices, projector ranks, scores and parity strategy through eight copies. Section~\ref{app:multicopy-obstructions} proves the result for all $k$. The files \path{F6_REPETITION_PROOF.md} and \path{verify_f6_repetition_embedding.py} cover the independent reduction to the seed. The latter checks all sixty quadruples, transport signs, output parities and coefficients of Eq.~\eqref{eq:f6-seed-decomposition}. Both checks enter \path{verification_summary.json}.

\paragraph{Signed certificate.}
In archive~06, \path{verify_conventions.py} checks all $345\,600$ signed coefficients. Under \path{certificate/}, \path{01_attainment/} checks Eq.~\eqref{eq:pm-projectors} and the setting changes. The next three stages localize the maximum, construct the positive form and bound the moment differences. The last stage, \path{05_comparison/comparison.py}, checks Eqs.~\eqref{eq:pm-lower} and~\eqref{eq:pm-margin}. Page~15 of \path{Proof.pdf} maps all 33 checks to the derivations and records.

\paragraph{Unsigned repetition.}
The manuscript script \path{analysis/verify_signed_repetition.py} checks all 720 setting actions, the spectrum and projectors in Eq.~\eqref{eq:f6-sector}, both measurements and scores in Eq.~\eqref{eq:f6-opposite-scores}, the comparison at four and five copies and the Pauli sums in Eq.~\eqref{eq:f6-pauli-sums}. All checks use exact arithmetic. Section~\ref{app:f6-unsigned} proves the limit in Eq.~\eqref{eq:f6-outer-limit} and strictness analytically. The optimality proof in Sec.~\ref{app:f6-fixed} applies only to the specified outer observables. For the unrestricted two-copy optimum see Sec.~\ref{app:two-pair} and archive~07.

\section{Experimental implementation and analysis}\label{app:experiment}

\subsection{Settings, circuits, and physical allocation}

The experiment implements the normalized $F_6$ witness of Eq.~\othereqref{eq:f6}. The archive calls the same quantity $\lambda=F_{15}/720$; its $F_{15}$ is the unnormalized sum. Each run contains all $720\times15$ matched contexts $(g,v)$, with Alice input $gv$, Bob input $g$, and Charlie input $v$.

Table~\ref{tab:s6-labels} and Eq.~\eqref{eq:s6-gauge} fix the Pauli labels, edge action, and signs. The $F_6$ witness theory package lists permutations lexicographically, while the experiment assigns indices by a breadth first traversal from the identity using the five adjacent transpositions in increasing order and multiplying on the right. The tuple $(g(1),\ldots,g(6))$ identifies the same setting in both packages. Reordering the complete sum leaves $F_6$ unchanged. For example, the permutation $213456$ has experimental index $1$ and lexicographic index $120$, with indices starting at zero.

The eight active logical wires $q_0,\ldots,q_7$ represent
\begin{equation}
(A_1,A_2,B_{L,1},B_{L,2},B_{R,1},B_{R,2},C_1,C_2).
\end{equation}
Here the indices label qubits within a party. Their physical indices are those in Eq.~\othereqref{eq:physical-qubits}. Source preparation produces $|\Phi_4\rangle_{AB_L}\otimes|\Phi_4\rangle_{B_RC}$ on the separate supports $\{0,1,2,3\}$ and $\{4,5,6,7\}$. A recorded barrier marks the completion of these preparations. The native preparation uses the available chain couplings shown in Fig.~\otherref{fig:kingston}.

Bob's measurement applies $U_g^\dagger$ to $B_L$, swaps wires $q_3$ and $q_4$, and applies Bell decoders to pairs $(q_2,q_3)$ and $(q_4,q_5)$. This realizes Eq.~\othereqref{eq:bob-basis}. The mathematical order of $U_g$ is $B_{L,1}\otimes B_{L,2}$; the archived circuit constructor supplies the corresponding matrix on the ordered Qiskit wires $[3,2]$. It includes the Pauli correction that matches the fixed signs $\mu_g(v)$.

The outer basis rotations measure ordinary Pauli factors: $H$ for an $X$ factor, $S^\dagger$ followed by $H$ for a $Y$ factor, and no rotation for $Z$ or $I$. Identity factors do not enter the reported parity. Alice's transpose sign is applied in the classical decoder described below. After preparation, all entangling gates are within Bob's four wires; the outer rotations are local. Finally, each original wire $q_i$ is measured into classical bit $c_i$.

All four records use the \texttt{compact} native construction with unitary gates \texttt{x}, \texttt{sx}, \texttt{rz}, and \texttt{cz}. The recorded software is Qiskit $1.4.5$ and IBM Runtime $0.44.1$, with QPY format $13$, transpiler optimization level $0$, and seed $271828$. The repetition delay is $250\,\mu\mathrm{s}$. Initialization is enabled; dynamical decoupling and gate and measurement twirling are disabled. The QPY files declare $156$ quantum wires and eight classical bits, but only the stated eight quantum wires are active. The calibration records and the published configuration used for drawing the grid have the same $352$ directed coupling entries, or $176$ undirected couplings.

The archived circuit audit covers all $43\,200$ QPY circuits. It checks their ordering against the setting tables, the readout map, the party boundaries after preparation, a common source preparation, fifteen fixed nominal measurement blocks at each outer party, and $720$ fixed Bob blocks. In the ideal circuit calculation, every signed final score observable propagates to a positive $Z$ stabilizer on the initialized state. The audit also compares Bob's $11\,520$ effects with the mathematical basis projectors. The native circuits contain between fifteen and eighteen \texttt{cz} gates and have depth between thirty and forty four. These ranges and the gate lists agree across all four records.

\subsection{From eight raw bits to one signed score}

IBM count strings are printed as $c_7\cdots c_0$. After the central decoding, the mathematical outcome label is
\begin{equation}
t=(t_{x1},t_{x2},t_{z1},t_{z2})=(c_3,c_5,c_2,c_4).
\label{eq:exp-bob-bits}
\end{equation}
Let $L_A,L_C$ denote the two letter Pauli labels for $gv$ and $v$, respectively, in Table~\ref{tab:s6-labels}. Define bits
\begin{align}
\alpha&=\sum_{i=0}^1\mathbf1[(L_A)_i\ne I]c_i+n_Y(L_A)\pmod2,\nonumber\\
\gamma&=\sum_{i=0}^1\mathbf1[(L_C)_i\ne I]c_{6+i}\pmod2,
\label{eq:exp-outer-bits}
\end{align}
Here $\mathbf1[\mathcal P]$ equals one when the statement $\mathcal P$ is true and zero otherwise, and $n_Y$ counts $Y$ factors. The reported outer outcomes are $a=(-1)^\alpha$ and $c=(-1)^\gamma$. The added $n_Y(L_A)$ supplies $P_{gv}^{\mathsf T}=(-1)^{n_Y(L_A)}P_{gv}$ and is applied exactly once. Charlie has no transpose correction.

For $v=(x_1,x_2,z_1,z_2)$, the score of the raw string is therefore
\begin{equation}
q=\mu_g(v)(-1)^{\alpha+\gamma+c_3z_1+c_5z_2+c_2x_1+c_4x_2}.
\label{eq:exp-raw-score}
\end{equation}
Every raw outcome enters this deterministic conversion, with identity factors summed over in the reported parity. The decoded $(a,t,c)$ contains one bit for Alice, four for Bob, and one for Charlie; each outer party's two qubits form one local system.

\paragraph{Sign conventions.}
In Eq.~\eqref{eq:exp-raw-score}, $n_Y(L_A)$ in $\alpha$ converts the parity for $P_x$ into the outcome for $P_x^{\mathsf T}$ with $x=gv$. Omitting this bit, or adding it twice, flips Alice's output precisely at settings with $\vartheta(x)=-1$. This relabeling is a bijection on strategies for $F_6$, hence preserves both optima. Using $\nu_g$ instead of $\mu_g$ in the score changes the coefficient by $\vartheta(v)^{p(g)}$. Section~\ref{app:gauge} proves that no output relabeling implements this change. Section~\ref{app:s6} gives a different cancellation argument and a matching real strategy for the modified score. Its real maximum is also $3\sqrt{15}$. The ideal circuit uses the unitary signs $\mu_g$ to reach $15$.

The ideal circuit contributes $+1$ to the decoded signed mean in every context. Among the fifteen nonidentity Paulis, nine have even $n_Y$ and six have odd $n_Y$. Omitting Alice's sign therefore gives $9-6=3$ in the ideal strategy. Replacing $\mu_g$ by $\nu_g$ affects only the odd half of the settings and gives $(15+3)/2=9$. Applying each convention separately to the same pooled counts for Runs~1--3 gives
\begin{center}
\begin{tabular}{@{}lrr@{}}
\toprule
Scoring convention & Ideal & Observed\\
\midrule
Equation~\eqref{eq:exp-raw-score} & $15$ & $11.9727$\\
Omit Alice's sign & $3$ & $2.4586$\\
$\nu_g$ in place of $\mu_g$ & $9$ & $7.2513$\\
\bottomrule
\end{tabular}
\end{center}
The last two rows use the same shots as the first. The circuit audit checks the first row's ideal sign for every circuit.

\subsection{Run history and estimators}

The pilot and three subsequent runs were recorded on 2 November 2026. Each contains $n=128$ shots in each of $10\,800$ contexts, or $N_j=1\,382\,400$ shots. A pseudorandom shuffle determines the submitted circuit list; the seed and complete ordered setting table are retained for each run. The original analysis record identifies the pilot as a selected planning run, excluded from its primary pool of Runs 1--3. The four run pool was added retrospectively. We present the three run results separately and retain the pilot and both pooled summaries for comparison.

Let $D_{jr}$ be the signed sum of Eq.~\eqref{eq:exp-raw-score} in run $j$ and context $r$, and $m_{jr}=D_{jr}/n$. For $J$ included runs,
\begin{align}
\widehat F_6
&=\frac1{720J}\sum_{j=1}^J\sum_{r=1}^{10800}m_{jr}\nonumber\\
&=15\,\frac{N_+-N_-}{N},\qquad
N=10800\,nJ,
\label{eq:exp-estimator}
\end{align}
where $N_\pm$ count the signed outcomes. The second equality uses the equal exposure of every context.

\begin{table*}[t]
\caption{Recomputed experimental counts and scores. The pilot and both pools are retained as descriptive summaries. SE is the conditional sampling standard error in Eq.~\eqref{eq:exp-se}. The final column gives simultaneous lower endpoints for the three subsequent runs, using Eq.~\eqref{eq:exp-simultaneous} with total failure probability $\alpha=2.8665157187919455\times10^{-7}$.}
\label{tab:experiment-counts}
\centering\small
\begin{tabular}{@{}lrrrrrr@{}}
\toprule
Dataset & $N$ & $N_+$ & $N_-$ & $\widehat F_6$ & SE & $L_j$\\
\midrule
Pilot & $1\,382\,400$ & $1\,242\,106$ & $140\,294$ & $11.95542535$ & $0.00769380$ & ---\\
Run 1 & $1\,382\,400$ & $1\,243\,073$ & $139\,327$ & $11.97641059$ & $0.00766910$ & $11.90387376$\\
Run 2 & $1\,382\,400$ & $1\,237\,274$ & $145\,126$ & $11.85056424$ & $0.00780689$ & $11.77802740$\\
Run 3 & $1\,382\,400$ & $1\,248\,361$ & $134\,039$ & $12.09116753$ & $0.00753855$ & $12.01863070$\\
Runs 1--3 pooled & $4\,147\,200$ & $3\,728\,708$ & $418\,492$ & $11.97271412$ & $0.00442960$ & ---\\
All four pooled & $5\,529\,600$ & $4\,970\,814$ & $558\,786$ & $11.96839193$ & $0.00383884$ & ---\\
\bottomrule
\end{tabular}
\end{table*}

Sampling inference conditions on the recorded assignment of contexts to submission positions. We assume independent signed shots with a fixed mean within each run and context. The sampling SE describes finite sampling of this record. To compare the conditional expectation with the real bound, the contexts in a run must sample one allowed behavior, which may itself be an input independent mixture. Randomizing the order in the presence of drift gives a related statement averaged over permutations, discussed in Sec.~\ref{app:experiment-quarters}.

The unbiased estimate of the variance of a stratum mean is $(1-m_{jr}^2)/(n-1)$. Propagating the fixed coefficients gives
\begin{equation}
\operatorname{SE}(\widehat F_6)^2
=\frac1{720^2J^2}\sum_{j,r}\frac{1-m_{jr}^2}{n-1}.
\label{eq:exp-se}
\end{equation}
Figure~\otherref{fig:experiment} shows these errors for the individual runs and the two fixed mixtures.

Hoeffding's inequality~\cite{Hoeffding1963} gives, for independent signed shots,
\begin{equation}
\Pr\!\left\{\widehat F_6-\mathbb E\widehat F_6\geq\delta\right\}
\leq \exp\!\left(-\frac{N\delta^2}{450}\right).
\label{eq:exp-hoeffding-tail}
\end{equation}
Thus an individual lower endpoint at failure probability $\alpha$ is
\begin{equation}
L_\alpha=\widehat F_6-\sqrt{\frac{450\ln(1/\alpha)}{N}}.
\label{eq:hoeffding}
\end{equation}
The archived choice $\alpha=2.8665157187919455\times10^{-7}$ equals the one sided standard normal tail beyond five and serves here as a numerical probability convention. For Runs 1--3, Eq.~\eqref{eq:hoeffding} gives $11.90638223$, $11.78053588$, and $12.02113918$.

To cover all three expected run scores simultaneously, apply Eq.~\eqref{eq:exp-hoeffding-tail} with $\alpha/3$ to each run and sum the failure probabilities. Writing $\widehat F_{6,j}$ for the individual run estimate gives
\begin{align}
L_j&=\widehat F_{6,j}-\sqrt{\frac{450\ln(3/\alpha)}{N_j}},\nonumber\\
\Pr\!\left\{\exists j\in\{1,2,3\}:\mathbb E\widehat F_{6,j}<L_j\right\}&\leq\alpha.
\label{eq:exp-simultaneous}
\end{align}
The common radius is $0.07253683$. All three endpoints in Table~\ref{tab:experiment-counts} exceed $3\sqrt{15}\simeq11.61895004$. If a run has a fixed real tripartite state and fixed local measurements for each input, Eq.~\othereqref{eq:skew-bounds} implies, on the simultaneous coverage event,
\begin{equation}
\varepsilon_{AC}^{(j)}\geq\tfrac5{37}(L_j-3\sqrt{15})>0.0214
\quad(j=1,2,3).
\label{eq:exp-skew}
\end{equation}
The smallest lower endpoint is that of Run~2. This is a necessary condition on a real model that reproduces the expected scores.

\subsection{Variation across runs and submitted order}

The run means vary substantially more than their sampling SEs. For a common mean, the inverse variance statistic is
\begin{align}
Q&=\sum_j\frac{(\widehat F_{6,j}-\overline F_w)^2}{s_j^2},\nonumber\\
\overline F_w&=\frac{\sum_j\widehat F_{6,j}/s_j^2}{\sum_j1/s_j^2},
\end{align}
where $s_j$ is the sampling SE. It is $491.54$ on two degrees of freedom for Runs 1--3 and $496.66$ on three degrees of freedom including the pilot. The corresponding sample standard deviations across runs are $0.12034$ and $0.09864$. The pooled sampling SE therefore describes the acquired mixture rather than repeatability of a single common device mean.

The archived analysis also compares the $10\,800$ matched context means between runs. Their pairwise Pearson correlations range from $0.25894$ to $0.29166$. A descriptive model with a common context profile, run dependent offsets, and independent counting noise predicts correlations from $0.27320$ to $0.28085$, using the observed cross covariances and the estimated counting variances. Agreement at this scale is compatible with a shared context profile; it does not identify a unique cause of the run variation.

\subsection{Randomized order and time dependence}\label{app:experiment-quarters}

Each run uses a pseudorandom permutation of the $10\,800$ contexts, with its shuffle seed retained in the archive. To examine drift, model the permutation $\pi$ as uniform and independent of a fixed array $h_{iu}\in[-1,1]$ of mean signed outcomes for context $u$ at position $i$. Put $M=10\,800$. With bars denoting row, column, or grand means, the conditional expected score and its permutation average are
\begin{equation}
f_\pi=\frac{15}{M}\sum_i h_{i,\pi(i)},\qquad
\mathbb E_\pi f_\pi=15\bar h_{\cdot\cdot}.
\end{equation}
If the real behavior in each row has a partial transpose invariant outer marginal, then $15\bar h_{i\cdot}\leq3\sqrt{15}$ for every $i$. This bounds the permutation average. The Hoeffding endpoints instead cover $f_\pi$ at the realized order.

To see the distinction, set $d_{iu}=h_{iu}-\bar h_{i\cdot}-\bar h_{\cdot u}+\bar h_{\cdot\cdot}$. The row and column sums of $d$ vanish. Thus
\begin{equation}
\operatorname{Var}_\pi(f_\pi)
=\frac{15^2\sum_{i,u}d_{iu}^2}{M^2(M-1)}
\leq\frac{15^2}{M-1}.
\label{eq:exp-perm-var}
\end{equation}
Indeed, expanding $\mathbb E_\pi(\sum_i d_{i,\pi(i)})^2$ gives $\sum d_{iu}^2/M$ on the diagonal and $\sum d_{iu}^2/[M(M-1)]$ off the diagonal. Centering is an orthogonal projection, so $\sum d_{iu}^2\leq\sum h_{iu}^2\leq M^2$. Purely additive effects of time and context give $d=0$. With unrestricted interactions the standard deviation bound is about $0.144$ in score units. This bound is independent of the number of shots per context.

We use the four successive quarters $B$ of $2700$ positions as a diagnostic. The estimate $\widehat F_{6,B}=(15/2700)\sum_{r\in B}m_{jr}$ is unbiased over the permutation and shots for the mean of the position scores in that quarter. To estimate its uncertainty, we approximate the context profile as fixed within each quarter. The assigned contexts are then a simple random sample without replacement, and we use
\begin{equation}
\mathrm{SE}_B=\frac{15\,s_B}{\sqrt{2700}},
\label{eq:exp-quarter-se}
\end{equation}
where $s_B$ is the sample standard deviation of the $2700$ context means $m_{jr}$ in $B$. We omit the finite population correction for the between-context variance. Under the fixed profile approximation this gives a conservative variance estimate in expectation. All sixteen quarter estimates exceed $3\sqrt{15}$. The lowest, in the third quarter of Run~2, is $11.677(19)$, about three estimated standard errors above the bound.

Combining the four quarters as strata gives $\tfrac14(\sum_B\mathrm{SE}_B^2)^{1/2}$ when covariances between quarters are neglected. The assignment covariances are nonpositive if the fixed context profiles in different quarters have nonnegative covariance. For Runs~1--3 the resulting estimates are $0.0091$, $0.0094$, and $0.0089$, compared with the conditional sampling errors $0.0077$, $0.0078$, and $0.0075$ in Table~\ref{tab:experiment-counts}. These comparisons give no indication that a favorable assignment explains the observed excess. The estimates cannot exclude arbitrary interactions of context with time or replace the conditional coverage statement in Eq.~\eqref{eq:exp-simultaneous}.

\begin{table}[t]
\caption{Witness estimates for consecutive quarters of $2700$ submitted contexts and the complete record. Each entry is fifteen times the mean signed score. Parentheses give estimated standard errors in units of $10^{-3}$ under the within-quarter approximation of Eq.~\eqref{eq:exp-quarter-se}. The last row treats the quarters as strata. The real bound is $3\sqrt{15}\simeq11.619$.}
\label{tab:experiment-quarters}
\centering\footnotesize
\setlength{\tabcolsep}{3pt}
\begin{tabular}{@{}lcccc@{}}
\toprule
Quarter & Pilot & Run 1 & Run 2 & Run 3\\
\midrule
1 & $11.964(18)$ & $12.055(18)$ & $11.996(18)$ & $12.043(18)$\\
2 & $12.000(18)$ & $11.992(18)$ & $11.786(19)$ & $12.079(18)$\\
3 & $11.917(18)$ & $11.933(18)$ & $11.677(19)$ & $12.113(18)$\\
4 & $11.940(18)$ & $11.926(18)$ & $11.943(19)$ & $12.130(18)$\\[2pt]
All & $11.955(9)$ & $11.976(9)$ & $11.851(9)$ & $12.091(9)$\\
\bottomrule
\end{tabular}
\end{table}

The quarters follow the submitted order. The reported execution windows relate this order to time only approximately and do not resolve individual shot timestamps. The archive supplies the quarter values, finer bins, and comparisons after subtracting the mean of the same context in the other three runs. In Run~2 these context adjusted differences reach $-0.336(18)$ in the third quarter, which identifies the largest dip in submission order. The script \path{analysis/quarter_estimates.py} of the manuscript sources computes Table~\ref{tab:experiment-quarters} from \path{analysis/per_context_summary.csv} of the experiment archive. The manuscript script \path{analysis/verify_marginal_and_signs.py} uses the same file to check the three decodings, correlations, and Eq.~\eqref{eq:exp-skew}.

\subsection{Dependence on remote settings}\label{app:experiment-remote}

The network model requires the outcome statistics of each party to be independent of the inputs of the other parties. Crosstalk on the shared processor could violate this requirement. The independent count checker of the archive tests it with Pearson homogeneity statistics, listed in Table~\ref{tab:experiment-remote}. For each Alice input, the binary outcome mean is compared across the $720$ remote contexts $(g,v)$ in which that input occurs, and Charlie is treated in the same way. For each Bob input, the distribution of his $16$ outcomes is compared across its $15$ outer contexts.

\begin{table}[t]
\caption{Dependence of each party's outcome statistics on the remote settings. Entries are Pearson $\chi^2$ per degree of freedom (df) for homogeneity across remote contexts, with approximate $p$ values. The degrees of freedom are $10\,785$ for Alice and Charlie and $151\,200$ for Bob.}
\label{tab:experiment-remote}
\centering\footnotesize
\setlength{\tabcolsep}{4pt}
\begin{tabular}{@{}lcccccc@{}}
\toprule
& \multicolumn{2}{c}{Alice} & \multicolumn{2}{c}{Charlie} & \multicolumn{2}{c}{Bob}\\
Record & $\chi^2/\mathrm{df}$ & $p$ & $\chi^2/\mathrm{df}$ & $p$ & $\chi^2/\mathrm{df}$ & $p$\\
\midrule
Pilot & $0.992$ & $0.72$ & $0.980$ & $0.93$ & $0.996$ & $0.87$\\
Run 1 & $1.012$ & $0.18$ & $0.994$ & $0.66$ & $1.000$ & $0.50$\\
Run 2 & $1.023$ & $0.048$ & $1.028$ & $0.019$ & $1.005$ & $0.089$\\
Run 3 & $1.011$ & $0.20$ & $0.973$ & $0.98$ & $1.005$ & $0.087$\\
\bottomrule
\end{tabular}
\end{table}

All twelve statistics are consistent with counting noise. The smallest $p$ values, $0.048$ for Alice and $0.019$ for Charlie in Run~2, are not significant once the twelve tests are taken into account. Run~2 also has the largest time variation, which these homogeneity tests do not separate from a dependence on remote settings. Such tests can reveal, but cannot exclude, a violation of source independence or of context independent local measurements.

\subsection{Data and reproduction}

The repository archive \path{05_F6_experiment.zip} extracts to \path{F6_experiment/}. It contains the pilot, three subsequent runs, and the code needed to reconstruct and verify them. Each directory under \path{recorded_project/data/runs/} contains \path{raw_counts.csv}, \path{raw_shots.npz}, \path{settings.csv}, the plan and calibration records, and its QPY circuit file. The raw count tables retain all $256$ bins per context, including zero bins. Manifests bind their byte sizes and SHA256 hashes. The original analysis designation is retained in \path{recorded_project/metadata/analysis_design.json}.

The common command in Sec.~\ref{app:certificates} reconstructs the scores and runs \path{code/verify_raw_data.py}. It matches every count histogram to the shot arrays and checks the full setting coverage and all integer counts before pooling. Fresh \path{paper_results.json} and \path{paper_results.csv} summarize the results in the selected output directory.

The additional script \path{code/analyze_run_variation.py} reconstructs the score from the Pauli edge and sign conventions and generates the diagnostics above. The release includes \path{analysis/per_context_summary.csv}, with one row per run and context: the group permutation and both index conventions, outer labels, submitted index, reported execution windows, integer signed counts, mean, and sampling SE. Its \path{scaled_context_score} field is fifteen times the mean; \path{contribution_to_run_F6} is the mean divided by $720$. The files \path{analysis/per_run_summary.csv}, \path{analysis/context_correlations.csv}, and \path{analysis/submission_order_bins.csv} provide the aggregate calculations. The formulas, scope, input hashes, versions, and fresh measured runtime are recorded in \path{analysis/RUN_VARIATION.md} and \path{analysis/run_variation.json}. The common wrapper reruns this analysis under the selected output directory.

For the complete QPY audit, install \path{requirements-circuits.txt}, which pins Qiskit $1.4.5$, and run from the archive root
\begingroup\footnotesize
\begin{verbatim}
python -B verify_release.py --circuits \
  --output verification_runs/check_02
\end{verbatim}
\endgroup
This invokes \path{code/verify_archived_circuits.py}, using local convention modules in \path{code/theory_bridge/}. Fresh circuit reports are placed under the output directory's \path{circuits/} subdirectory. The nominal matrix comparisons use tolerance $10^{-10}$. The recorded replay covers all $43\,200$ circuits and all $11\,520$ central effects.

Within \path{recorded_project/}, \path{generate_settings.py} and \path{generate_circuits.py} regenerate settings and nominal circuits without hardware access. The manuscript source package supplies the figure generators, numerical summaries, retained topology coordinates, editable SVG sources, and matching PDF exports.

\section{The exact unsigned value for two copies}
\label{app:two-pair}

We prove $R_2=135$ in Eq.~\othereqref{eq:f6-repetition-values}. The lower bound follows by using the real optimizer of Sec.~\ref{app:s6} twice. The issue is whether Bob can improve the joint score by sacrificing some of the score on each pair. We bound the necessary sacrifice from below by a product comparison and from above by a certificate for a slightly modified score. Both bounds concern the same two \emph{actual} marginal scores.

The proof is computer assisted. Page references to the exchange proof refer to \path{certificate/cvr5_R2_exchange.pdf} in archive~07. Its filename retains the earlier draft identifier. The derivations there and in the accompanying notes justify the constraints. The programs verify the finite comparisons with exact arithmetic. All terminating decimals in this section denote rational numbers.

\subsection{The marginal scores}\label{app:two-pair-marginals}

Work in a product component of Eq.~\othereqref{eq:sources}. Dilate the outer binary measurements locally to reflections and group the endpoints into pairs. Write $\rho_i=\rho_{A_i}\otimes\rho_{C_i}$, $a=3\sqrt{15}$, $B=5\sqrt6$, and let $F^{(2)}$ denote the observed two-copy score. Put
\[
 q=|F^{(2)}|/a^2,\qquad q_B=|F^{(2)}|/B^2=.9q .
\]
It suffices to consider $q\geq1$. Choose signs $\epsilon_i$ as in Table~\ref{tab:two-pair-inputs}, so that $\epsilon_1\epsilon_2 F^{(2)}=|F^{(2)}|$. These signs orient the analysis. Bob still reports only the two labels. For setting $g$ and label $t$ set
\[
 H_{i,t}(g)=\frac{\epsilon_i}{a}\sum_{v\ne0}
 \mu_g(v)(-1)^{[t,v]}A^{(i)}_{gv}\otimes C^{(i)}_v .
\]
The two-pair version of Eq.~\eqref{eq:app-assemblage} gives positive conditional states with
\[
 \sum_{t,w}\sigma_{t,w\mid g,g'}=\rho_1\otimes\rho_2 .
\]
Thus $q$ is the average over independent $g,g'$ of the sum of the expectations of $H_{1,t}(g)\otimes H_{2,w}(g')$ in these states. Individual states need not factor.

The first marginal list is
$\omega_{t\mid g}=\mathbb E_{g'}\sum_w\Tr_2\sigma_{t,w\mid g,g'}$.
It sums to $\rho_1$, and similarly for the second pair. Let $f_i$ be the mean of $H_{i,t}$ in its marginal list and $1-u_i$ the maximum over \emph{all} one-pair lists with the same marginal, settings, outer observables and orientation. The one-copy bound and the uniform list give $0\leq u_i\leq1$. In particular,
\[
 f=\tfrac12(f_1+f_2),\qquad s=u_1+u_2,\qquad 1-f\geq s/2 .
\]

\subsection{A lower bound on the loss}\label{app:two-pair-loss}

We first give the local estimate used to compare products. Suppress the pair index and put $\langle V\rangle=\mathbb E_g\Tr(\rho V)$. For faithful marginals there is a positive definite $W$ depending on $g$ but common to all labels. With $J=\sqrt W$, $T_t=J^{-1}H_tJ^{-1}$ and
\[
 p(x)=(x-1/9)(x+1/3),\quad
 G(x)=\frac{p(x)\mathbf1_{x<-1/L}}{\sqrt{1+1.221x^2}},
\]
the estimates are
\[
\begin{gathered}
 -L\id\preceq T_t\preceq\id,\qquad
 \langle W\rangle\leq 1-\eta u,\\
 E=\sum_t JG(T_t)^2J,\quad \langle E\rangle\leq D u,\\
 xy\leq 1+C G(x)^2G(y)^2\quad(-L\leq x,y\leq1),\\
 (\eta,L,C,D)=(.094,2.215,5.37,82).
\end{gathered}
\]
Here the one-pair comparison allows weights in $[-.45,1]$ and we use weight one. To obtain $W$, use the shift majorant $Y$ of the witness note, p.~10, with $\langle Y\rangle=1$ and $.657\id\preceq Y\preceq1.343\id$. Let $Y_*$ be an optimal common majorant of cost $1-u$. Set $W=Y+\eta\psi(Y_*-Y)$ with $\psi(x)=x/(1+.2525x)$. Since $Y_*-Y\succeq-1.343\id$, the denominator is positive on its spectrum, and $\psi(x)\leq x$ gives the cost bound. The bound on $\langle E\rangle$ separates the auxiliary label coinciding with the optimizing output from the other fifteen labels. For the construction and estimates see the witness note, pp.~10--12, the identities note, pp.~7--12, and the refinement note, pp.~9--12, first parameter row. The three checks in \path{certificate/d45def/} verify the identities and scalar bounds.

Apply the scalar inequality on separate tensor factors and conjugate by $J_1\otimes J_2$. Enlarging each positive error term to its sum over all labels gives
\[
 H_{1,t}\otimes H_{2,w}
 \preceq W_1\otimes W_2+C E_1\otimes E_2 .
\]
The right side is independent of both outputs. Summing the conditional states first and then averaging settings therefore gives
\[
\begin{aligned}
 q&\leq (1-\eta u_1)(1-\eta u_2)+CD^2u_1u_2\\
  &=1-\eta s+K u_1u_2,\qquad K=\eta^2+CD^2 .
\end{aligned}
\]
For singular marginals, mix each endpoint with a vanishing fraction of the maximally mixed state. Scale the old lists by the product of the retained fractions and distribute the positive remainder uniformly. The scores converge. Applying this construction to the local optimizers gives the lower limit for the optima, and compactness of the lists in fixed dimension gives the upper limit.

If $q\geq1$ and $s>0$, then $\eta s\leq K u_1u_2\leq Ks^2/4$. Consequently
\[
 1-f\geq s/2\geq\frac{.188}{.094^2+5.37\cdot82^2}
 >5.2066\cdot10^{-6}.
\]
An elementary alternative on pp.~11--12 of the exchange proof uses $\sqrt{2.675}+.88\sqrt2<2.89$. It gives $\eta=.12$, $K=.12^2+1059^2$, hence $1-f>2.14\cdot10^{-7}$, which also suffices.

\begin{table*}[t]
\caption{Ten preliminary inputs to the two-copy proof. The first is unconditional. We use the others only for $q_B\geq .9$, on either pair. Page numbers refer to \texttt{cvr5\_R2\_NAME.pdf} in the background notes of archive~07. Equality and stability use the prefix \texttt{cvr5\_}. The exchange proof is in the parent directory. The last column gives the names in \texttt{verify\_NAME.py} under \texttt{certificate/d45pre/}. Its README lists the supporting moment and normalization checks.}
\label{tab:two-pair-inputs}
\centering\footnotesize
\begin{tabular}{@{}p{.505\textwidth}p{.245\textwidth}p{.19\textwidth}@{}}
\toprule
One-pair input & Derivation & Check\\
\midrule
$b_++b_-<1.64404$ & equality 7--9, tests 10,\newline stability 25--26 & \path{equality}, \path{stability}\\[3pt]
The oriented matching moments and the joint score are positive. & tests 6--11, signs 2--4 & \path{R2_tests}, \path{R2_signs}\\[3pt]
$\phi(z)<.849368+.102|z|$ & moments 5, exchange 17 & \path{R2_moments}\\[3pt]
$f_i>.268$ & moments 6, exchange 17 & \path{R2_moments}\\[3pt]
$U>1.20017$, giving $N_{21}\succeq0$ & commutation 3, slopes 2--3 & \path{R2_commutation}\\[3pt]
$q_B-.118U<.75354$, giving the reversal bound with coefficient $48$ & slopes 2--4, scalar 2--3 & \path{R2_slopes}\\[3pt]
$q_B-.16r<.745009$, $q_B+.40r<1.475233$,\newline
$q_B-.14d<.825189$, $q_B+.8d<1.649548$,\newline
$q_B+.7b<1.551501$ & width 3 & \path{R2_width}\\[3pt]
$q_B-.24h<.706621$ & alignment 4 & \path{R2_alignment}\\[3pt]
$q_B-.12U<.749579$, $q_B-.19b<.795931$,\newline
$q_B-.09h-.17b<.719799$, $q_B+.55h-.19b<1.344914$ & joint 2 & \path{R2_refinement}\\[3pt]
$.42\leq M_i\leq3.59$ & joint 12--13 & \path{R2_cubic}\\
\bottomrule
\end{tabular}
\end{table*}

\subsection{The inputs to the joint comparison}

For fixed outer data let $b_\pm$ be the optima of the two opposite one-pair scores in units of $B$, allowing an outcome weight in $[-.52,1]$. The first row of Table~\ref{tab:two-pair-inputs} follows by convexity in the magnitude of the allowed negative weight, interpolating between $.45$ and $.55$. The half sum is strictly below
$.3\cdot.8174+.7\cdot.824=.82202$. The sign tests select the preferred orientations. A preferred value above $.84$ leaves less than $.80404$ for the opposite orientation.

For a symmetric list $V$ write $\mathcal F(V)$ for the mean one-pair score in units of $B$, so its operators are $(a/B)H_t$. For $|z|\leq1$ let $\phi(z)$ be the maximum of
$.8165\mathcal F(D')+.1835\mathcal F(E')$ over lists with
\[
 S_t\succeq\pm D'_t,\quad S_t\succeq\pm E'_t,\quad
 \sum_t S_t=\rho,\quad \sum_t E'_t=z\rho
\]
at each setting. The two ranges of the moments comparison give the third row of the table. Since
$\phi(z)<.8495+.101868|z|$, concavity gives an affine majorant through height $.8495$ with slope of magnitude at most $.101868$. Indeed, all right quotients about that height lie below all left quotients, and their separating interval meets $[-.101868,.101868]$. The larger endpoint is at most $.951368$.

To define the remaining quantities, absorb the sign, Pauli coefficient and output character into the product reflection $X_e$ for each of the fifteen edges $e$ of Sec.~\ref{app:s6}. For fixed $e$, average $X_jX_{j+e}$ over the six ordered disjoint choices to obtain $D_e$ and over the eight incident choices to obtain $I'_e$. Addition is in $\FF_2^4$. Form the ordinary and root Gram matrices $\mathsf G_i,\mathsf R_i$ of
$(\sqrt{15}\,X_e,D_e,I'_e)$ using, respectively,
\[
 \mathbb E_{g,e}\Tr(\rho UV),\qquad
 \mathbb E_{g,e}\Tr(\sqrt\rho\,U\sqrt\rho\,V) .
\]
The three entries carry the same character, which cancels in each Gram entry. The matrices obey $0\preceq\mathsf R_i\preceq\mathsf G_i$ by the squared commutator with $\sqrt\rho$. Write $M_i=(\mathsf G_i)_{12}$ and, suppressing the pair index, put
\[
\begin{gathered}
 h=\mathsf R_{11}/15,\quad d=\mathsf R_{22},\quad b=\mathsf R_{33},\quad \ell=\mathsf R_{23},\\
 U=d+b,\qquad r=9d/16+b+3\ell/2,\\
 N_{21}=\begin{pmatrix}1-d&21\ell\\21\ell&1-b\end{pmatrix}.
\end{gathered}
\]
The reversal bound in the table puts $48\ell$ off diagonal in the positive two-by-two matrix of disjoint and incident reversal contrasts defined on p.~2 of the scalar note. The ranges follow directly from the affine inequalities at $q_B\geq.9$. For example, $U>(.9-.749579)/.12>1.2535$. Likewise
\[
 .5343<d<.937,\quad .54773<b<.9308,\quad h>.805745 .
\]

\subsection{Exchange of the two pairs}

A bar denotes the average over the two pairs. For quantities independent of their own output, called neutral quantities, summing the states gives the product of the two marginal expectations. Averaging also over exchange of the pairs gives the following identity for any vector $w$ of such quantities.
\[
\begin{aligned}
 \Lambda(w,w)&=\tfrac12(w_1w_2^{\mathsf T}+w_2w_1^{\mathsf T})\\
 &=\bar w\bar w^{\mathsf T}
 -\tfrac14(w_1-w_2)(w_1-w_2)^{\mathsf T}.
\end{aligned}
\]
This need not hold for quantities depending on the outputs. If $w=(x,z^{\mathsf T})^{\mathsf T}$ with $|\bar x|\leq r_0$ and $K_0\succeq\bar z\bar z^{\mathsf T}$, completing the square gives, for $\tau>0$,
\[
\begin{aligned}
 &\operatorname{diag}\big((1+\tau)r_0^2,(1+1/\tau)K_0\big)
 -\Lambda(w,w)\\
 &\hspace{12mm}\succeq(1+\tau)(r_0^2-\bar x^2)e_1e_1^{\mathsf T},
\end{aligned}
\]
where $e_1$ selects the first entry. This uses an interval for the mean alone. For $v=(-2/9,1,0)^{\mathsf T}$ put
\[
 \mu=\bar M,\qquad h_*=\bar h,\qquad P_*=v^{\mathsf T}\bar{\mathsf R}v .
\]
For example, on a branch $P_*\leq p_0$ take $z=\mathsf R_i v$ on pair $i$ and $K_0=p_0\bar{\mathsf R}$, by Cauchy--Schwarz.

The first fourteen rational certificates restrict $q\geq1$ to $3.18<\mu<3.3541$ and $h_*>.975$. The matrices and interval cover are in the root cycles note, pp.~2--33, with the correction on p.~17. The exchange proof, pp.~3--10, adds the preceding bounds and splits according to $P_*$. Four further certificates covering five boxes exclude $P_*\geq.1$, then $\mu\leq3.296$ and finally $P_*\geq.0003$ on the remaining interval. Hence
\[
 3.296<\mu<3.3541,\qquad h_*>.975,\qquad 0\leq P_*<.0003 .
\]

\subsection{The tilted objective and equality}

The nineteenth certificate uses $P_*\leq.0004$ and the matching intervals $[3.294,3.355]$ and $[3.293,3.355]$, both containing the surviving region. Its $1392$ matrices $F_i(y)=\sum_j A_{ij}y_j\succeq0$ have order at most $64$ and use $3239$ free coordinates with $y_0=1$. Independent edge symmetrization and exchange give $f=y_1/3$ and $q=y_{67}/9$ in the zero-based numbering of the exchange proof, p.~14. Thus $q-.01 f=-\sum_j b_j y_j$ with only $b_1=1/300$ and $b_{67}=-1/9$ nonzero.

The file \path{certificate/results/tilt.json} gives integer matrices $L_i$ and a common positive integer $d_0$. Put $Z_i=L_iL_i^{\mathsf T}/d_0^2$. Set $c_j=\sum_i\Tr(Z_i A_{ij})$ and let $m_j$ bound $|y_j|$ as on p.~29 of the root cycles note. Since $\sum_j c_jy_j=\sum_i\Tr(Z_i F_i(y))\geq0$, charging every coefficient error gives
\[
\begin{aligned}
 135\big(q+.01(1-f)\big)
 &\leq135\Big(c_0+.01+\sum_{j>0}m_j|c_j-b_j|\Big)\\
 &\leq135.000000150544227 .
\end{aligned}
\]
Thus $q\geq1$ implies $1-f<1.12\cdot10^{-7}$. The lower bound for $s>0$ exceeds this by a factor greater than $46$. Therefore $s=0$, and the product comparison gives $q\leq1$. Averaging over product components proves the real upper bound. The complex product strategy attains $225$.

At equality both local deficits vanish. For an optimal local list write $\mathcal V_j$ for the range of its $j$th state at a fixed setting. The zero-loss identities on p.~11 of the exchange proof give $H_j=\id$ on $\mathcal V_j$ and $p(H_t)\mathcal V_j=0$ for $t\ne j$. The roots $1/9,-1/3$ make the ranges mutually orthogonal. They span the marginal support. On the corresponding spectral subspaces the only product of two eigenvalues attaining one is $1\cdot1$. Each joint state must therefore lie in the product of its two designated ranges. Projecting the total marginal onto that block recovers the tensor product of the two optimal local states. This conclusion holds in each attaining product component, almost surely for mixtures, and concerns the induced states on the support.

For reproduction, \path{verify_conventions.py} in archive~07 checks all $172\,800$ coefficients after translating each setting's output label. The translation acts separately on the two outputs even for a joint measurement. Run this check separately from the package root.
\begingroup\footnotesize
\begin{verbatim}
python -B verify_conventions.py
\end{verbatim}
\endgroup
The common command in Sec.~\ref{app:certificates} runs the preliminary comparisons and the full certificate verification.

\onecolumngrid
\section{The symplectic Pauli witness in all dimensions}\label{app:symplectic}
\newcommand{\spket}[1]{\lvert #1\rangle}
\newcommand{\spTopic}[1]{\par\smallskip\noindent\textit{#1.}\enspace\ignorespaces}
\newcommand{\spResult}[1]{\par\smallskip\noindent #1\par\smallskip}

We prove the score, rank and white-noise statements of Sec.~\otherref{sec:sp}. In this section $n$ counts the qubits in a Pauli label. Every strategy uses one network block. For $d=2^n$, $N=d^2-1$ and $r_d=\sqrt{(d+2)/(2(d+1))}$, the optimal scores are
\begin{equation}\label{eq:sp-summary}
 \beta_{\CC}(\mathcal F_n)=N,\qquad
 \beta_{\RR}(\mathcal F_n)=Nr_d=(d-1)\sqrt{(d+1)(d+2)/2}.
\end{equation}
The real strategy in Sec.~\ref{app:sp-1} proves attainment without optimizing the dimensions. For the upper bound we average products of labels whose binary sum vanishes. In a product component this average separates into two local averages. A transfer operator then turns a high score into constraints on four weights at each endpoint. The table lists the upper-bound argument for each case. Sections~\ref{app:sp-12}--\ref{app:sp-16} use the equality relations to obtain matching minimum ranks.

\begin{center}
\setlength{\tabcolsep}{6.5pt}
\renewcommand{\arraystretch}{1.17}
\begin{tabular}{@{}rrrrll@{}}
\toprule
$n$ & $d$ & $\beta_{\CC}$ & $\beta_{\RR}$ & Upper bound & Section\\
\midrule
$1$ & $2$ & $3$ & $\sqrt6$ & Triangle reversal & \ref{app:sp-2}\\
$2$ & $4$ & $15$ & $3\sqrt{15}$ & Path squares on six vertices & \ref{app:sp-2}\\
$3$ & $8$ & $63$ & $21\sqrt5$ & Integer Gram certificate & \ref{app:sp-11}, \ref{app:sp-seeds}\\
$4$ & $16$ & $255$ & $45\sqrt{17}$ & Two polynomial matrices of order four & \ref{app:sp-10}\\
$5$ & $32$ & $1023$ & $31\sqrt{561}$ & Scalar quartic inequality & \ref{app:sp-9.2}--\ref{app:sp-9.3}\\
$6$ & $64$ & $4095$ & $63\sqrt{2145}$ & Uniform estimate for $n\ge6$ & \ref{app:sp-9.1}\\
\bottomrule
\end{tabular}
\end{center}

All numerical inputs to the proof appear below. The accompanying \path{analysis/verify_sp_all.py} carries out the finite checks in exact arithmetic using the Python standard library. The largest calculation is the three-qubit Gram identity. The script \path{analysis/verify_sp_tables.py} compares the printed data with the code. The analytical estimates for unbounded $n$ and the rank argument are given here.

\subsection{The witness and an attaining construction}\label{app:sp-1}
Put $d=2^n$, $N=d^2-1$ and $r_d=\sqrt{(d+2)/(2(d+1))}$. Let $L=\FF_2^{2n}$, $L^*=L\setminus\{0\}$, $G=\Sp(2n,2)$, and $v=(x,z)$. Use the symplectic form $[v,v']=x\cdot z'+z\cdot x'$ and write $\chi_v(u)=(-1)^{[u,v]}$. Put
\[
 P_v=i^{\sum_j x_jz_j}\bigotimes_{j=1}^n X^{x_j}Z^{z_j},\qquad
 U_g P_v U_g^\dagger=\mu_g(v) P_{gv}.
\]
Choose a Clifford lift independently for each $g$. To construct it, take the Pauli images of the $n$ generator pairs. The commuting images of the $Z$ generators have simultaneous sign eigenspaces. The images of the $X$ generators flip the corresponding signs and commute with one another. All $2^n$ eigenspaces therefore have the same dimension, here one. Translating an all-positive unit vector by products of the $X$ images gives the columns of the desired unitary. Multiplying two Pauli operators shows that the ratio of the signs for two lifts is multiplicative under label addition. Nondegeneracy of the bracket makes this ratio $\chi_b$ for a unique $b$ at each setting, which translates Bob's label by $b$. The unsigned score is
\[
 \mathcal F_n=\frac1{|G|}\sum_{g\in G}\sum_{t\in L}\sum_{v\in L^*}
 \mu_g(v)\chi_t(v)\,\langle A_{gv}E_{t|g} C_v\rangle .
\]
The algebraic maximum $N$ is attained using two independent complex maximally entangled states of dimension $d$, $A_v=P_v^\mathsf T$, $C_v=P_v$ and Bob's orthonormal basis $d^{-1/2}\sum_{ij}(U_gP_t)_{ij}\spket{i,j}$. Each signed correlator is $1/d^2$ by the trace identity for maximally entangled vectors. Conversely each signed summand is bounded by the outcome probability, which sums to one over $t$.

\spTopic{A real strategy scoring \(N r_d\)}
Write $\vartheta(v)=(-1)^{x\cdot z}$ so $P_v^\mathsf T=\vartheta(v)P_v$. The symmetric Pauli labels $S=\{a:\vartheta(a)=1\}$ include zero. Factoring the sum into $n$ two-bit sums gives $\sum_a\vartheta(a)\chi_v(a)=d\vartheta(v)$. Hence $m=|S|=d(d+1)/2$ and $\sum_{a\in S}\chi_v(a)=d\vartheta(v)/2$ for every $v\ne0$.
In particular, $r_d^2=(m-1)/N$ is exactly the fraction of nonidentity Pauli strings that are symmetric.

Enumerate $S$ as $a_1,\ldots,a_m$. On $m$ auxiliary qubits of total dimension $M=2^m$, set $T_j=X_j\prod_{i<j:\,[a_i,a_j]=0} Z_i$. The real symmetric reflections $\Gamma_j=P_{a_j}\otimes T_j$ anticommute pairwise. Define $D=dM$ and
\[
 U=m^{-1/2}\sum_j\Gamma_j,\quad Z_0=(\id+U)/2+i(\id-U)/2,\quad O_v=P_v\otimes\id_M,\quad
 B_v=\Re(Z_0^\dagger O_v Z_0).
\]
Here $U^2=\id$, $Z_0$ is unitary and $Z_0 Z_0^\mathsf T=U$. Thus $Z_0 B_v Z_0^\dagger=(O_v+U O_v^\mathsf T U)/2$. Since $O_v\Gamma_j O_v=\chi_v(a_j)\Gamma_j$, the anticommutator of the two summands is $2\vartheta(v)\sum_{a\in S}\chi_v(a)\id/m=2\id/(d+1)$. Therefore $B_v^2=r_d^2\id$ for $v\ne0$.

Use independent real maximally entangled states of dimensions $D$ and $2d$ with $A_v=B_v/r_d$ and $C_v=\mathcal R(P_v)$, where $\mathcal R(H)=\left(\begin{smallmatrix}\Re H&-\Im H\\\Im H&\Re H\end{smallmatrix}\right)$. Let $\theta$ be the partial trace over the auxiliary qubits of the projector on $D^{-1/2}\sum_j\spket{j}\otimes Z_0\spket{j}$. With $W=P_t U_g^\dagger$, take
\[
 E_{t|g}=M\,\mathcal R_C\big((\id\otimes W)\theta(\id\otimes W^\dagger)\big).
\]
Here $\mathcal R_C$ applies the realification map to the $d$-dimensional blocks indexed by Alice's basis. A permutation of coordinates identifies it with realification of the full matrix, so it preserves positivity. The Pauli twirl gives $\sum_t E_{t|g}=Md(\id_D/D)\otimes\id_{2d}=\id$. Since $W^\dagger P_v W=\mu_g(v)\chi_t(v)P_{gv}$ and realification doubles the real part of the trace, the signed correlator is $\Tr(A_{gv}^\mathsf T B_{gv})/(d^2D)=r_d/d^2$. Summing gives $\mathcal F_n=Nr_d$.

This construction allows unrestricted real dimensions. For $n=6$, Sections~\ref{app:sp-14}--\ref{app:sp-15} reduce the larger dimension from $2^{2086}$ to $2^{1046}$ and show that this reduced dimension is necessary at equality.

\subsection{Source independence and a transfer operator}\label{app:sp-2}
Write $r=r_d$. Fix a real product strategy. We may dilate each symmetric contraction $D$ to a reflection with diagonal blocks $D,-D$ and off-diagonal blocks $\sqrt{\id-D^2}$, using the same embedding for each local input. The unnormalized real conditional states $\sigma_{t|g}$ on the endpoints satisfy $\sum_t\sigma_{t|g}=\rho_A\otimes\rho_C$ for each $g$.

\spTopic{Averaging words}
Represent the positive functional below by real reflections $X_v$ and a unit vector $\psi$. A direct sum over $g,t$ of the indicated tuples with purifications of $\sigma_{t|g}/|G|$ suffices.
\[
 \langle\psi,p(X)\psi\rangle
 =\frac1{|G|}\sum_{g,t}\Tr\!\left[\sigma_{t|g}\,
 p\big((\mu_g(v)\chi_t(v)A_{gv}\otimes C_v)_{v\ne0}\big)\right].
\]
Write $H=N^{-1}\sum_{v\ne0}X_v$ and $f=\mathcal F_n/N=\langle\psi,H\psi\rangle$. For a label word $w$, use subscripts for ordered products, $hw$ for entrywise relabeling, and define
\[
 q(w)=d^{-1}\Tr P_w,\qquad
 \phi_D(w)=\mathop{\rm Av}_{h\in G}q(hw)\Tr(\rho_D D_{hw}),\qquad D=A,C.
\]
Each $\phi_D$ is positive and invariant, being the average of expectations on $D_{hv}\otimes P_{hv}$ with state $\rho_D\otimes\id/d$. A word is neutral if its labels sum to zero. Then $P_w=q(w)\id$ with $q(w)$ real or purely imaginary of modulus one, and
\begin{equation}\label{eq:sp-A}
 \mathop{\rm Av}_{h\in G}\langle\psi,X_{hw}\psi\rangle
 =\overline{\phi_A(w)}\phi_C(w).
\end{equation}
Indeed, all outcome characters cancel, and $\prod_j\mu_g(hv_j)=q(hw)\overline{q(ghw)}$. Sum over $t$, use the product marginal, then use that $gh,h$ are independent uniform. For a neutral word, $q(w)$ is imaginary precisely when $\sum_{i<j}[v_i,v_j]$ is odd, by reversing the Pauli product. The same holds for every $hw$. As the physical matrices are real, both $\phi_D(w)$ are then purely imaginary. If the reversed word is in the same orbit, invariance makes these values equal to their conjugates and thus zero.

\spTopic{The operator on neighboring labels}
Write $t\sim s$ for $[t,s]=1$. Every vertex has $B=d^2/2$ neighbors. Use the Hilbert space of vector-valued functions on $L^*$ with the uniform inner product. Define
\[
 b_t=X_t\psi,\qquad (J\xi)_t=\xi,\qquad
 (Kz)_t=\frac1B\sum_{s\sim t}X_{t+s}z_s .
\]
Then $\|b\|=1$, $J$ is isometric, $J^*b=H\psi$, and $K$ is a self-adjoint contraction by symmetry and Jensen's inequality. We have
\begin{equation}\label{eq:sp-B}
 J^*KJ=H,\qquad (KJ-JH)^*(KJ-JH)=\frac{\id-H^2}{d^2}.
\end{equation}
In fact $(KJ\xi)_t$ averages $X_v\xi$ over $v\sim t$. The normalized adjacency matrix has square $1/d^2$ on the mean-zero subspace, since distinct vertices have $d^2/4$ common neighbors. Apply this to $X_v\xi-H\xi$ to obtain~\eqref{eq:sp-B}.
\spTopic{What a score at least \(r\) implies}
Write $e=J\psi$ and $M_j=\langle b,K^j b\rangle$. The triple $(t,t+s,s)$ for $s\sim t$ is neutral with imaginary phase, and the symplectic swap of $s,t$ reverses it. Thus $M_1=0$. Let $\mathcal A$ be the normalized adjacency operator of the label graph. The adjacency square gives
\[
 \langle e,Kb\rangle=\langle b,\mathcal A b\rangle
 \ge \|H\psi\|^2-\frac{1-\|H\psi\|^2}{d}
 \ge \frac{(d+1)f^2-1}{d}.
\]
The first identity is the change of variable $v=t+s$. If $f\ge r$, this lower bound is $1/2$. Since $\langle e,b\rangle=f$ and $Kb\perp b$,
\[
 \tfrac14\le|\langle e-fb,Kb\rangle|^2
 \le (1-f^2)M_2\le \tfrac{d}{2(d+1)}M_2,
 \qquad M_2\ge\alpha:=\tfrac{d+1}{2d}.
\]
Assume henceforth that $f\ge r$. We will show that equality is necessary.

\subsubsection*{The two smallest symplectic groups}
The transfer notation, neutral-word rule~\eqref{eq:sp-A} and adjacency estimate~\eqref{eq:sp-B} of Sec.~\ref{app:sp-2} hold also for $d=2,4$. As before assume $f\ge r_d$. Section~\ref{app:sp-1} gives attainment in both cases.

\subsubsection*{One qubit and the triangle graph}
The three nonzero labels form a triangle on which every permutation is symplectic. A path $t_0,\ldots,t_j$ contributes to $M_j$ through the word
\[
 (t_0,t_0+t_1,t_1+t_2,\ldots,t_{j-1}+t_j,t_j).
\]
Backtracking deletes two consecutive equal letters. The remaining path runs around the triangle in a fixed direction, so a permutation reverses it. Indeed equal vertices occur exactly at equal residues modulo three, a condition preserved by reversing the path. For odd $j$ this neutral word has imaginary Pauli phase, since each step combines two anticommuting labels. Rule~\eqref{eq:sp-A} now gives $M_j=0$ after averaging. Thus $\langle b,K(s^2 I+K^2)^{-1}b\rangle=0$ for every $s>0$ by odd polynomial approximation.
Put $s=\sqrt{3/2}$, $A=s^2 I+K^2$, $m=\langle e,Kb\rangle\ge1/2$. By~\eqref{eq:sp-B} and the adjacency estimate $\|Ke\|^2\le(1+m)/2$. Therefore
\[
 0\le\|A^{1/2}e-\tfrac32 A^{-1/2}(sI+K)b\|^2
 \le \tfrac{17}4-\tfrac52 m-3sf\le 3-3sf.
\]
This proves $f\le\sqrt{2/3}$ and $\beta_{\RR}=\sqrt6$. For comparison, Eq.~\othereqref{eq:f3} sums over the six settings. Its three signs for any outcome have product $-\sgn(g)$. The Clifford signs have product $\sgn(g)$ by $XYZ=\mathrm i I$. Flipping Alice's output therefore makes the products agree. At fixed $g$ each list of four sign triples then exhausts the triples with that product, so relabeling Bob's outcomes gives $\mathcal F_1=F_3/6$ in the new output convention.

\subsubsection*{Two qubits and the path squares}
As in Sec.~\ref{app:s6}, identify $L$ with the even-weight subspace of $\FF_2^6$ modulo the all-ones vector, the radical of the binary dot product there. The fifteen nonzero classes are represented by unordered edges of $K_6$. The bracket is one for distinct incident edges. Vertex permutations act faithfully and give the whole group since $|\Sp(4,2)|=15\cdot8\cdot3\cdot2=720$ by counting symplectic bases.

Write $x_{ab}=x_{ba}=X_{ab}$ for the physical reflections. Indices within each ordered tuple are distinct. All free vertex indices run from $1$ to $6$. Let $k=\sqrt{15}$, $H=\sum_{a<b}x_{ab}$ and define
\[
 \begin{aligned}
 h_a&=\sum_b x_{ab}, &
 B_{ab}&=\sum_c x_{ab}x_{bc},&
 C_{ab}&=\sum_c x_{ac}x_{cb},&
 s_a&=\sum_b B_{ab}=\sum_b C_{ab},\\
 U_{ab}&=B_{ab}-k x_{ab},&
 V_{ab}&=C_{ab}+k x_{ab},&
 P_{abd}&=\sum_c x_{ab}x_{bc}x_{cd}.&&
 \end{aligned}
\]
Set $|D|^2=D^*D$ and $D\cdot E=(D^*E+E^*D)/2$, also using a scalar for its multiple of $I$. The path squares are
\[
 \sum_{a,b,d}|P_{abd}+L_{abd}|^2,\qquad
 L_{abd}=4+(k-5)x_{ab}+(1-k)x_{ad}-B_{ab}-C_{ad}+k x_{ab}x_{bd}.
\]
This form groups the three paths with fixed $a,b,d$ in the certificate of Sec.~\ref{app:s6}. We give the remaining terms below and check the coefficients after proving positivity.

\subsubsection*{The two-qubit quadratic form}
Put $R=2k-3$, $T=4k-8$, $c=54-12k$. Add to the path squares the following form
\[
 \begin{aligned}
 \mathcal D={}&(-5760+2160k)+2(-480+56k)H-4|H|^2\\
 &+\sum_a\big[(26-2k)|h_a|^2+2s_a\cdot(c-6h_a)-2|s_a|^2\big]\\
 &+\sum_{a,b}\big[R|U_{ab}|^2+T|V_{ab}|^2+2U_{ab}\cdot V_{ab}+U_{ab}\cdot U_{ba}\big].
 \end{aligned}
\]
\spTopic{Positivity by row averaging}
Write $S=\sum_a s_a$. The sum of $|U_{ab}|^2+U_{ab}\cdot U_{ba}$ equals $\tfrac12\sum_{a,b}|U_{ab}+U_{ba}|^2\ge |S-2kH|^2/15$. The remaining quadratic in $U,V$ has matrix $\left(\begin{smallmatrix}R-1&1\\1&T\end{smallmatrix}\right)\succ0$. Average its five terms at each $a$, using row sums $s_a-kh_a,s_a+kh_a$. For $s_a^\circ=s_a-S/6$, $h_a^\circ=h_a-H/3$, expansion gives
\[
 \begin{aligned}
 \mathcal D\ \ge{}&
 \sum_a\left[\left(\tfrac{6k}5-4\right)|s_a^\circ|^2
 -\tfrac{8k}5 s_a^\circ\cdot h_a^\circ+(16k-16)|h_a^\circ|^2\right]\\
 &+\tfrac{k-3}5|S|^2+2S\cdot(c-\tfrac{2k}5H)
 +(-5760+2160k)+2(-480+56k)H+\tfrac{32k-32}3|H|^2 .
 \end{aligned}
\]
The first line has positive leading coefficient and determinant $(1712-416k)/5>0$. Completing the square in $S$ leaves
$\frac{26k-50}{3}|H-3kI|^2$, which is nonnegative.

\spTopic{Expansion in the reflection algebra}
The table gives the coefficient per word after canceling adjacent repeated letters. Each row includes all vertex permutations and reversals. To reproduce it, take the three columns in order, expand products by reversing the left factor, and identify words with identical edge lists after cancellation. A dot denotes the symmetric product defined above.
\begin{center}
\renewcommand{\arraystretch}{1.05}
\setlength{\tabcolsep}{7pt}
\begin{tabular}{@{}lrrrr@{}}
\toprule
Edge list & Size & $\sum |P|^2$ & $2\sum P\cdot L$ & $\mathcal D+\sum |L|^2$\\
\midrule
empty & 1 & 360 & 0 & $3600k-360$\\
$12$ & 15 & 0 & $-48$ & $-1152$\\
$12,13$ & 120 & 0 & $-30+6k$ & $30-6k$\\
$12,13,23$ & 120 & 0 & $-12+6k$ & $68-6k$\\
$12,13,34$ & 360 & 0 & 4 & $-4$\\
$12,13,34,24$ & 360 & 2 & $2-2k$ & $-4+2k$\\
$12,13,34,14,12$ & 360 & 0 & $-2$ & 0\\
$12,13,34,45,25$ & 720 & 0 & $-2$ & 0\\
\bottomrule
\end{tabular}
\end{center}
All other coefficients vanish. The triangle and the two length-five lists have zero label sum and odd total bracket parity. Their reversals are given respectively by $(13)$, $(34)$ and $(15)(34)$. Rule~\eqref{eq:sp-A} therefore kills their orbit sums. Taking expectation yields $0\le3600k-1200\mathcal F_n$, proving $\beta_{\RR}=3\sqrt{15}$.

\subsubsection{Equality for two qubits}\label{app:sp-2.1}
We need two consequences of equality for the rank bound. Keep its temporary notation $k=\sqrt{15}$ and $H=\sum_{a<b}x_{ab}$. The square left after eliminating $S$ vanishes only at $H\psi=3k\psi$, by substitution into its scalar quadratic. The centered quadratic is positive definite, so
\[
 h_a\psi=H\psi/3=k\psi,\qquad s_a\psi=(k^2-5)\psi=10\psi .
\]
For the second identity, use $s_a=\sum_b x_{ab}h_b-5I$. Equality in the row averaging of the positive definite form gives $V_{ab}\psi=(s_a+kh_a)\psi/5=5\psi$. Thus
\[
 C_{ab}\psi=(5I-kx_{ab})\psi=C_{ba}\psi.
\]
The average over the eight neighbors of edge $ab$ gives
$(Kb)_{ab}=(C_{ab}+C_{ba})\psi/8$.
Restoring the notation of Sec.~\ref{app:sp-2} yields
\[
 e=r b+\delta Kb,\qquad r=\sqrt{3/5},\quad\delta=4/5.
\]
The equality of the two oriented sums of four pair products will also force a certain projection to vanish.

\spTopic{Finite certificates for small cases}
The one-qubit argument uses only the triangle. For two qubits the preceding sum of squares is a rearrangement of the unsigned $F_6$ certificate of Sec.~\ref{app:s6}, using the identification $\Sp(4,2)\cong S_6$. The table can be checked directly on the six vertices.

For three qubits Sec.~\ref{app:sp-11} uses a different, larger Gram identity. Its integer seeds appear in Sec.~\ref{app:sp-seeds}. The proof for four qubits in Sec.~\ref{app:sp-10} uses two polynomial matrices of size four. Neither test requires numerical optimization to verify. Section~\ref{app:sp-9} treats all larger dimensions with scalar inequalities.

\spTopic{Role of source independence}
The common starting point for the rest of the proof is~\eqref{eq:sp-A}. For a neutral word the two endpoint averages factor. In particular a matrix of joint moments of two-letter products is built by multiplying entries of two local matrices. The constant eigenspaces of these matrices describe the case of exact agreement of signed pair products at one endpoint. We will prove that this agreement is necessary at equality for every $n\ge2$.

\subsection{Four weights at each endpoint}\label{app:sp-3}

Assume $d\ge4$. Write $i\sim t$ for $[i,t]=1$, put $I_t=\{i:i\sim t\}$ and set
$B=|I_t|=d^2/2$. We use
\[
 Y_{i,t}=X_iX_{i+t}\qquad(i\in I_t).
\]
The average of this list acting on the state vector is $(Kb)_t$.
Choose $t\sim s$, set $a=t+s$ and put $W=\langle t,s\rangle^\perp$,
so $|W|=w=d^2/4$. Indices $j=(\epsilon,u)$ with $\epsilon\in\{0,1\}$,
$u\in W$ specify two lists of labels
\[
 l_j=s+\epsilon t+u\in I_t,\qquad k_j=t+\epsilon s+u\in I_s.
\]
At endpoint $D\in\{A,C\}$ define real matrices $G_D,N_D$ by
\[
 (G_D)_{ij}=\phi_D(Y_{l_i,t}^*Y_{l_j,t}),\qquad
 \mathrm i(N_D)_{ij}=\phi_D(Y_{l_i,t}^*X_aY_{k_j,s}).
\]
Indeed, the Pauli product for a pair on the first list is
$\pm\mathrm i P_t$, and for a pair on the second it is
$\pm\mathrm i P_s$. The real endpoint observables therefore give the
indicated phases. The symplectic involution exchanging $t,s$ and fixing
$W$ exchanges the lists. Using the adjoint as well gives $N_D^\top=-N_D$.
Positivity on the two lists, the second multiplied on the left by $X_a$,
yields
\[
 \begin{pmatrix}G_D&\mathrm i N_D\\ \mathrm i N_D&G_D\end{pmatrix}
 \succeq 0,\qquad G_D\pm\mathrm i N_D\succeq0 .
\]

Locally in this calculation let $J$ be the all-ones matrix on $W$, $H_{uv}=(-1)^{[u,v]}$,
and $L_\pm=\frac12\left(\begin{smallmatrix}1&\pm1\\\pm1&1\end{smallmatrix}\right)$.
The following four mutually orthogonal projections sum to the identity.
\[
 \begin{array}{ll}
 E_0=L_+\otimes J/w, & E_1=L_+\otimes(I-J/w),\\[2pt]
 E_2=L_-\otimes(I+H/\sqrt w)/2, & E_3=L_-\otimes(I-H/\sqrt w)/2.
 \end{array}
\]
Their ranks are $(m_j)=(1,w-1,(w+\sqrt w)/2,(w-\sqrt w)/2)$ since $H^2=wI$ and
$\operatorname{tr}H=w$. For $d=64$ the ranks are $(1,1023,528,496)$. The stabilizer of $t$ has four orbits
on ordered pairs $i,j\in I_t$. In order, these are equality,
$i+j=t$, and the remaining pairs with bracket zero or one.
Indeed, in the last two cases $t,i,j$ are independent and their
pairings determine their orbit by extension of symplectic isometries.
In a fixed row the four sizes are $n=(1,1,(w-1),(w-1))$.
The values of $B E_j/m_j$ on the four classes form column $j$ of
\[
 F=\begin{pmatrix}
 1&1&1&1\\
 1&1&-1&-1\\
 1&-1/(w-1)&1/(\sqrt w+1)&-1/(\sqrt w-1)\\
 1&-1/(w-1)&-1/(\sqrt w+1)&1/(\sqrt w-1)
 \end{pmatrix}.
\]
In particular, the projections are independent of the auxiliary choice of
$s$ when the rows are identified with $I_t$. They span all matrices
invariant under the stabilizer, including mixed Gram matrices.

Define probability vectors $p,q$ by
\[
 G_A=\sum_{j=0}^3\frac{B p_j}{m_j}E_j,\qquad
 G_C=\sum_{j=0}^3\frac{B q_j}{m_j}E_j .
\]
Nonnegativity follows from positivity, and normalization from the unit
diagonals. By neutral factorization, the averaged physical Gram matrix
is the entrywise product $G_A\circ G_C$. Its weights $P=p*q$ are
\begin{equation}\label{eq:pair-weights}
 P_j=\frac1B\operatorname{tr}\big(E_j(G_A\circ G_C)\big)=p^\top T_j q,
 \qquad T_j=\frac{m_j}{B}
 F^\top\operatorname{diag}\big(n_c F_{cj}:0\le c\le3\big)F .
\end{equation}
In particular $P_0=M_2=\sum_j p_jq_j/m_j$.

\spTopic{Endpoint constraints}
For $d\ge8$ the three nonconstant ranks are at least $m_*=m_3=d(d-2)/8\ge6$. Since $P_0\le\max_j p_j/m_j$ and $P_0\ge\alpha$, we have $p_0,q_0\ge\alpha$. Write $p=p_0$, $q=q_0$ when scalar weights are needed, $W_0=(1-p)(1-q)$. Then
\[
 \alpha\le P_0\le pq+W_0/m_*,\qquad
 pq\ge\alpha-1/(4m_*)\ge1/2,\qquad
 W_0\le(1-\sqrt{pq})^2<0.086 .
\]
Here $p+q\ge2\sqrt{pq}$ gives the last bound. All decimals used in inequalities are exact rational numbers.

\subsection{Two entries of the endpoint skew matrices}\label{app:sp-4}
We first extract the first row of each $N_D$ and its four-dimensional compression. The index $(0,0)$ in the list of Sec.~\ref{app:sp-3} is the label $s$. Its partner $(1,0)$ is $a=t+s$. The entire row $(1,0)$ vanishes. Indeed, cancellation reduces the defining product to $X_sX_{k_j}X_{k_j+s}$, a reversible imaginary triple. Skew-symmetry also makes column $(1,0)$ and the diagonal zero.

The subgroup fixing $t,s$ acts transitively on the nonzero elements of their symplectic complement $W$. Therefore the remaining entries of row $(0,0)$ are
\[
 (N_A)_{(0,0),(0,u)}=\xi,\qquad (N_A)_{(0,0),(1,u)}=\zeta
 \qquad(0\ne u\in W),
\]
with $\xi',\zeta'$ at Charlie's endpoint. Each occurs $w-1$ times. For $d=64$ and the label encoding $64x+z$, take $t=1,s=64,u=2$. Then $\xi$ and $\zeta$ are the imaginary parts of $\phi_A$ evaluated on $(65,64,65,3,67)$ and $(65,64,65,67,3)$, respectively. Their physical orbit averages are $\xi\xi'$ and $\zeta\zeta'$ by~\eqref{eq:sp-A}.

\spTopic{Compression to four coordinates}
Write $\delta_s$ for the coordinate vector at $s$ and form
\[
 R=[E_0\delta_s\ \cdots\ E_3\delta_s],\qquad
 S=R^\top N_A R,\qquad S'=R^\top N_C R .
\]
Each column of $R$ has squared norm $m_j/B$. The columns are mutually orthogonal and $R^\top G_A R=\operatorname{diag}(p_j)$. By Sec.~\ref{app:sp-3},
\[
 \operatorname{diag}(p_j)\pm\mathrm i S\succeq0,\qquad
 \operatorname{diag}(q_j)\pm\mathrm i S'\succeq0.
\]
In particular $|S_{ij}|\le\sqrt{p_i p_j}$ and $|S'_{ij}|\le\sqrt{q_i q_j}$.

Let $\sigma=(1,1,-1,-1)^\top$. By the definition of $L_\pm$, one has $E_j\delta_{t+s}=\sigma_j E_j\delta_s$. Hence $R\sigma=\delta_{t+s}$ and $R\mathbf{1}=\delta_s$. The zero column gives $S\sigma=0$, so $S_{10}=S_{20}+S_{30}$. The first row described above gives, for $v=d/2$ and $n_*=w-1$,
\[
 \begin{aligned}
 2S_{10}=\sum_i S_{i0}&=\delta_s^\top N_A E_0\delta_s=n_*(\xi+\zeta)/B,\\
 2S_{32}=\sum_i S_{i2}&=\delta_s^\top N_A E_2\delta_s
      =n_*m_2(\xi-\zeta)/(B(v+1)).
 \end{aligned}
\]
Here the first equalities follow by skew-symmetry and $S\sigma=0$. Since $m_2=v(v+1)/2$, the mean product of corresponding entries of the two first rows is
\begin{equation}\label{eq:first-row}
 \frac{n_*}{B}(\xi\xi'+\zeta\zeta')
 =\frac{2B}{n_*}S_{10}S'_{10}+\frac{16}{n_*}S_{32}S'_{32}.
\end{equation}
This will relate two tests of opposite pairs in Sec.~\ref{app:sp-8}.

\subsection{Independent symmetries at the endpoints}\label{app:sp-5}
We now move the neutral moments to a tensor product where each endpoint has its own symplectic symmetry. This will give a bound on how much the transfer operator can move a vector out of the independently invariant subspace. The bound decays with the ranks in Sec.~\ref{app:sp-3}.
\spTopic{Replacing the neutral moments}

Realize each positive invariant functional $\phi_D$ on a Hilbert
space with cyclic unit vector $\psi_D$ and reflections $X_{D,i}$.
One construction takes words modulo vectors of zero length under
$\langle w,w'\rangle=\phi_D(w^*w')$, with the empty word as
$\psi_D$ and left multiplication for the reflections.
Relabeling words gives a unitary representation $\pi_D$ of the
symplectic group. Inner products are conjugate linear in the first
entry.

Use fields indexed by nonzero labels with the averaged inner product.
Let $\mathcal E_D$ be the space of equivariant fields, meaning
$y_{gt}=\pi_D(g)y_t$. Evaluation at a fixed $t$ identifies this
space isometrically with the subspace fixed by the stabilizer of $t$.
The operators and vectors
\[
 (K_D y)_t=\frac1B\sum_{s\sim t} X_{D,t+s} y_s,\qquad
 (b_D)_t=X_{D,t}\psi_D
\]
preserve this symmetry in the sense that $K_D$ acts on
$\mathcal E_D$ and $b_D\in\mathcal E_D$. The operators are
self-adjoint contractions by edge symmetry and the squared norm
inequality for averages.

Now use the tensor product of the conjugate Alice space and the
Charlie space, with the diagonal group action. On its equivariant
fields define $\widehat K$ by the same averaging rule with
$\overline{X_{A,i}}\otimes X_{C,i}$, and write
$\widehat b_t=\overline{(b_A)_t}\otimes(b_C)_t$.
In the expansion of a transfer moment the labels are
\[
 t_0,\ t_0+t_1,\ t_1+t_2,\ \ldots,\ t_{j-1}+t_j,\ t_j,
 \qquad t_{i-1}\sim t_i .
\]
Their sum is zero. Averaging the paths already averages all
simultaneous relabelings. Neutral factorization therefore proves
\[
 M_j=\langle\widehat b,\widehat K^j\widehat b\rangle
 \quad(j\ge0).
\]
In particular the norm $\|(K^2-\alpha I)b\|$ is unchanged
by this replacement. At either endpoint the Pauli product along
a path is $\pm\mathrm i^j I$, since each step combines two
anticommuting labels. For odd $j$ the corresponding endpoint moment
is purely imaginary and is also real by self-adjointness. Hence it
vanishes. The physical $M_1$ is zero as well, because the single
step gives a reversible imaginary triple.

\subsubsection{Compressing the path operator}\label{app:sp-5.1}

Within the diagonal equivariant fields, let $\Pi$ project onto the
copy of $\overline{\mathcal E_A}\otimes\mathcal E_C$ obtained by
pointwise tensor products. This is an isometric inclusion, as can be
seen by evaluation at $t$. It selects vectors fixed by the two
stabilizers acting independently. Write
\[
 \widehat K=\begin{pmatrix}B_0&L^*\\ L&T\end{pmatrix}
 \quad\text{on }\operatorname{ran}\Pi\oplus\ker\Pi .
\]
For endpoint fields $y,w\in\mathcal E_D$ form the mixed Gram matrix
\[
 G_D(y,w)_{ij}
 =\langle X_{D,i}y_{t+i},X_{D,j}w_{t+j}\rangle,
 \qquad i,j\in I_t .
\]
It is invariant under the stabilizer of $t$, and so has the expansion
\[
 G_D(y,w)=\sum_{j=0}^3\frac B{m_j}
 \langle y,A_{D,j}w\rangle E_j,\qquad
 \langle y,A_{D,j}w\rangle
 =\frac1B\operatorname{tr}\big(E_jG_D(y,w)\big).
\]
These forms define positive operators with sum $I$. Indeed, each
diagonal form is the squared norm of the projected list divided by
$B$, and the trace of the full Gram matrix is $B\|y\|^2$ for
$w=y$. Averaging the list gives $K_Dy$, so
$A_{D,0}=K_D^2$. The weights are
$p_j=\langle b_A,A_{A,j}b_A\rangle$ and
$q_j=\langle b_C,A_{C,j}b_C\rangle$.

In the compression of one step, a matrix element between product fields
factors into the two averages since each endpoint inner product is
constant over ordered neighboring pairs. Thus
$B_0=\overline{K_A}\otimes K_C$. For two steps, pair the two
averaged lists. This takes the sum of the products of corresponding
mixed Gram entries, conjugating the first list, and divides by $B^2$.
Orthogonality of the $E_j$ gives
\[
 B_0^2+L^*L=\sum_{j=0}^3
 \frac{\overline{A_{A,j}}\otimes A_{C,j}}{m_j}.
\]
The term $j=0$ is $B_0^2$. As the other ranks are at least $m_*$,
adding all terms with unequal positive indices to the rank bound gives
\begin{equation}\label{eq:offdiag-bound}
 L^*L=\sum_{j=1}^3
 \frac{\overline{A_{A,j}}\otimes A_{C,j}}{m_j}
 \preceq\frac{D}{m_*}\preceq\frac{I-B_0^2}{m_*},\qquad D=(I-\overline{K_A}^2)\otimes(I-K_C^2).
\end{equation}

\spTopic{The endpoint weights of the transferred vectors}

Set
\[
 V=L\widehat b,\qquad U=LB_0\widehat b,\qquad
 a_{D,j}=\langle K_D b_D,A_{D,j}K_D b_D\rangle .
\]
Then
\begin{equation}\label{eq:leakage-weights}
 \|V\|^2=\sum_{j=1}^3\frac{p_jq_j}{m_j},\qquad
 \|U\|^2=\sum_{j=1}^3\frac{a_{A,j}a_{C,j}}{m_j}.
\end{equation}
Also $\sum_{j>0}a_{A,j}=p_0-\|K_A^2 b_A\|^2\le p_0(1-p_0)$,
and the same holds for Charlie with $q_0$.

For the mixed forms one needs to track the row used in the skew
compression. Let $S_A=S$, $S_C=S'$, and
$\sigma=(1,1,-1,-1)$. The column of $G_D(b_D,K_D b_D)$
at $a=t+s$ equals $\mathrm i N_D\mathbf 1/B$, by expanding
$(K_Db_D)_s$. The diagonal entries of $E_jG_D(b_D,K_D b_D)$
are constant. Taking the entry at $a$ and using
$E_j\delta_a=\sigma_j E_j\delta_s$ and $E_0\delta_s=\mathbf{1}/B$
therefore gives
\[
 \langle b_D,A_{D,j}K_D b_D\rangle
 =\mathrm i\sigma_j(S_D)_{j0}.
\]
Hence, using also Cauchy--Schwarz for the positive forms,
\begin{equation}\label{eq:skew-link}
 \langle V,U\rangle=\sum_{j>0} S_{j0}S'_{j0}/m_j,\qquad p_j a_{A,j}\ge S_{j0}^2,\qquad
 q_j a_{C,j}\ge (S'_{j0})^2 .
\end{equation}

\subsection{Residual estimates at and above the target score}\label{app:sp-6}
For $d\ge8$, let $p=p_0$ and $q=q_0$ denote scalars. Put $a=1-p$, $b_*=1-q$, $W=ab_*$ (we revert to the other meaning of $W$ locally in Sec.~\ref{app:sp-11.1}). We retain $m_*=d(d-2)/8$ and set
\[
 t=1/d,\quad u=1+t,\quad \delta=1/u,\quad s=ur,\quad
 m=\langle e,Kb\rangle,\quad\Delta=m-1/2\ge0,\qquad \alpha=u/2.
\]
Here $s^2+\alpha=u^2$ and $2s^2=u(1+2t)$. By~\eqref{eq:sp-B} and the adjacency bound of Sec.~\ref{app:sp-2},
\[
 \|Ke\|^2=t^2+(1-t^2)\|H\psi\|^2\le t+(1-t)m.
\]
Let $A=s^2I+K^2$, $\mathcal R=\langle b,KA^{-1}b\rangle$ and put
\[
 E=Ke-se+tb,\qquad Z=A^{1/2}e-uA^{-1/2}(sI+K)b .
\]
Expanding, using $\langle e,Ke\rangle=f$, $M_1=0$ and $\langle b,Ke\rangle=m$, gives
\[
 \begin{aligned}
 \|E\|^2&\le u\Delta-2us(f-r),\\
 \|Z\|^2&=s^2+\|Ke\|^2-2u(sf+m)+u^2+2u^2s\mathcal R\\
 &\le G^2-(1+3t)\Delta-2us(f-r),\qquad G^2:=2u^2s\mathcal R.
 \end{aligned}
\]
In particular $G^2\ge0$. Define the two errors
\[
 \eta=e-rb-\delta Kb,\qquad \omega=(K^2-\alpha I)b.
\]
Direct substitution proves three useful identities.
\begin{equation}\label{eq:res}
 \begin{aligned}
 2s^2\eta&=A^{1/2}Z-(K+sI)E,\\
 (u+t)\omega&=AE-(K-sI)A^{1/2}Z,\\
 \delta^2(M_2-\alpha)&=\|\eta\|^2+2r(f-r)+2\delta\Delta .
 \end{aligned}
\end{equation}

\spTopic{An odd expectation from off-diagonal terms}
By Sec.~\ref{app:sp-5} the two transfer realizations have identical moments. Polynomial approximation on $[-1,1]$ extends this to continuous functions. Write
\[
 R=(\widehat K-\mathrm i s I)^{-1},\quad R_0=(B_0\oplus T-\mathrm i s I)^{-1},\quad
 V_* =\widehat K-(B_0\oplus T).
\]
We have $\mathcal R=\Re\langle\widehat b,R\widehat b\rangle$ and
\[
 R=R_0-R_0V_*R_0+R_0V_*R V_*R_0 .
\]
The first term has zero real expectation because the odd $B_0$ moments vanish. The second term has zero expectation since $V_*$ interchanges the two subspaces. Only the last term can contribute.

\subsubsection{A circle identity and a quadratic bound}\label{app:sp-6.1}
Set $m_*=m_3=d(d-2)/8$,
$G^2=2u^2s\mathcal R$. Put $C=(B_0^2+s^2 I)^{-1}$,
$y=LB_0C\widehat b$ and $v=LC\widehat b$. In the preceding resolvent
identity the surviving term is
\[
 \mathcal R=\operatorname{Re}\langle y-\mathrm i s v,
 R(y+\mathrm i s v)\rangle .
\]
The operator $2sR-\mathrm i I$ is unitary, since its scalar values on
the spectrum have absolute value one. The unitary part contributes at
most $\|y\|^2+s^2\|v\|^2$ to $2s\mathcal R$, by the arithmetic mean
of the squared norms. The remaining part contributes
$-2s\operatorname{Re}\langle y,v\rangle$. Therefore
\[
 G^2\le u^2\|y-sv\|^2
 \le \frac{u^2}{m_*}\langle\widehat b,DC\widehat b\rangle .
\]
For the last inequality, expand $(B_0-sI)^2$ after applying
$L^*L\preceq D/m_*$. The odd term vanishes by independence and the
odd endpoint moment identities, using polynomial approximation.

Write $\langle\cdot\rangle$ for expectation on $\widehat b$ and
$J=B_0^2-\alpha I$. The two commuting operators
$X=\overline{K_A}^2\otimes I$ and $Y=I\otimes K_C^2$ are independent
in this state, with means $p,q$. We have $D=(I-X)(I-Y)$, $J=XY-\alpha I$,
and $\langle D\rangle=W$. Consequently
\[
 \begin{aligned}
 \langle DJ\rangle
 &=\big(p(1-p)-\operatorname{Var}X\big)
   \big(q(1-q)-\operatorname{Var}Y\big)-\alpha W\\
 &\ge -W^2/m_*-\langle J^2\rangle .
 \end{aligned}
\]
Indeed $pq\ge\alpha-W/m_*$, $q(1-q)\le q^2$, $p(1-p)\le p^2$,
and $\langle J^2\rangle\ge q^2\operatorname{Var}X+p^2\operatorname{Var}Y$.
Since $s^2+\alpha=u^2$, we have $u^2C=I-J/u^2+J^2C/u^2$.
Thus
\[
 G^2\le \frac1{m_*}\left[W+\frac{W^2}{m_*}
                  +3\|J\widehat b\|^2\right].
\]
The bound $3$ uses $s^2\ge1/2$ and $u\ge1$.

\spTopic{When one endpoint has constant pair products}
If $W=0$, the bound $G^2\le u^2\langle DC\rangle/m_*$ already gives $G=0$, since $D$ is positive, commutes with $C$ and has zero expectation. Section~\ref{app:sp-6} now implies $f=r$, $m=1/2$, and $\eta=\omega=0$. It remains to rule out $W>0$.

\subsection{Projecting the single reflections}\label{app:sp-7}
For $d\ge8$ put $z=pq$. Write $S_i=S_{i0}$, $S'_i=S'_{i0}$. Let $\mathcal J$ take a field to a list, $(\mathcal J y)_{i,l}=X_i y_{i+l}$ for $i\sim l$, with uniform averages over $l$ and $i\sim l$ for inner products. This is an isometry. The constant projection has norm $\|Ky\|$, so
\[
 \|E_3\mathcal J y\|^2\le\|y\|^2-\|Ky\|^2 .
\]
Let $R$ be the involution $i\mapsto i+l$ on each list. Then $R=2(E_0+E_1)-I$. For $\mathcal X=\mathcal J e$ we have $\langle\mathcal X,R\mathcal X\rangle=m$ and
\[
 D_e=m-u\|H\psi\|^2+t\in[0,\Delta],\qquad
 \|E_3\mathcal X\|^2=\frac{d-1}4 D_e .
\]
In fact if $m_c$ is the mean inner product of $b_i,b_j$ over distinct commuting labels, then $(d^2-1)\|H\psi\|^2=1+Bm+(B-2)m_c$. Counting the four classes for $E_3$ gives $(m_3/B)(1-m+(d/2+1)(m-m_c))$, as claimed. The bounds on $D_e$ follow from Sec.~\ref{app:sp-2}.

\spTopic{Keeping the gap in the adjacency estimate}
The exact identity $\|Ke\|^2=t+(1-t)m-(1-t)D_e$ improves both estimates of Sec.~\ref{app:sp-6}:
\[
 \begin{aligned}
 \|E\|^2&=u\Delta-(1-t)D_e-2us(f-r),\\
 \|Z\|^2&=G^2-(1+3t)\Delta-(1-t)D_e-2us(f-r).
 \end{aligned}
\]
Put $c_E=(1+3t)/u$, $c_D=(1-t)(1+c_E)$. Eliminating $\Delta$ gives
\begin{equation}\label{eq:budget}
 c_D D_e + c_E\|E\|^2 + \|Z\|^2\le G^2.
\end{equation}
Define $Y=\mathcal J(rb+\delta Kb)=\mathcal X-\mathcal J\eta$. For $P>P_*=(d-1)/(4c_D)$,
\begin{equation}\label{eq:Yupper}
 \|E_3 Y\|^2\le P c_D D_e+
 \frac{P}{P-P_*}\langle\eta,(I-K^2)\eta\rangle.
\end{equation}
This is Cauchy--Schwarz with weights $P_*/P$ and $1-P_*/P$.

\spTopic{The endpoint parameters}
To exclude $W>0$, set
\[
 x=p_1/a,\qquad y=q_1/b_*,\qquad \ell=x+y-2xy,\qquad v=\|\eta\|/\sqrt W.
\]
Here $a=1-p$, $b_*=1-q$. The only nonzero coefficients of $T_3$ up to symmetry are $T_3(0,3)=1$, $T_3(1,2)=d/(2(d+2))$, $T_3(1,3)=(d-4)/(2(d-2))$ by \eqref{eq:pair-weights}. Thus with $D_3=p_3 q+q_3 p$ and $k_*=(d-4)/(2(d-2))$ we have $P_3\ge D_3+k_* W\ell$.

\subsubsection{A commutator and a mixed entry}\label{app:sp-7.1}
At the physical endpoints let
\[
 B_a=\frac1B\sum_{i\sim a}\epsilon(i,i+a)A_i A_{i+a},\qquad
 D_t=\frac1B\sum_{i\sim t}\epsilon(i,i+t)C_i C_{i+t}
\]
where $P_iP_j=\mathrm i\epsilon(i,j)P_{i+j}$ for $i\sim j$. They are skew-symmetric. By expanding the constant projection, $\mathbb E_a\operatorname{tr}(B_a^\top B_a\rho_A)=p$ and similarly for $D_t,q$. In the physical block indexed by $g$ and outcome $h$, the vector $(Kb)_t$ is obtained by applying $\mu_g(t)\chi_h(t)L_{g,t}$ to the state vector, with
\[
 L_{g,t}=\frac1B\sum_{i\sim t}\epsilon(gi,g(i+t))\epsilon(i,i+t)
 A_{gi}A_{g(i+t)}\otimes C_i C_{i+t}.
\]
This operator is symmetric by pair reversal. The average over $g$ with $gt=a$ is $B_a\otimes D_t$ by transitivity of the stabilizer.

\spTopic{Using the full matched average}
Let $O_t^C=\mathbb E_{j\sim t} C_j C_t C_j$ and similarly $O_a^A$. The opposite-pair entry of $G_C(b_C,K_C b_C)$ is $\sum_i\sigma_i\,\mathrm i\sigma_i S'_i=2\mathrm i S'_1$, by Sec.~\ref{app:sp-5.1}. Expanding it using the Pauli realization gives $-\mathrm i\mathbb E_t\Tr(\rho_C O_t^C D_t)$ since $P_jP_tP_j=-P_t$.

Apply $B_a^\top\otimes O_t^C$ to the conditional vectors. Pair the resulting vectors with the residual
$rA_a\otimes C_t+\delta L_{g,t}-\mu_g(t)\chi_h(t)I$
applied to the same vectors. Its root mean squared norm is $\|\eta\|$. The scalar term has zero pairing by skew-symmetry. Sum over outcomes to get the product marginal. The $A_a\otimes C_t$ term vanishes after averaging, since $\mathbb E_a\Tr(\rho_A B_a A_a)=0$ by reversal of the signed triple. In the remaining linear expression replace $L_{g,t}$ by its average at fixed $a,t$. The pairing has absolute value $2\delta p|S'_1|$. The test norm is at most $\sqrt p$. Exchanging endpoints as well gives
\[
 |S'_1|\le\frac{\|\eta\|}{2\delta\sqrt p},\qquad
 |S_1|\le\frac{\|\eta\|}{2\delta\sqrt q}.
\]

\spTopic{A mixed entry for the third projection}
Write $T_*=2m_3/m_1$, $U_*=16m_3/(B m_1)$ and $Z_*=16m_3/(d(d-2)m_1)$. Then
\begin{equation}\label{eq:lambda}
 \begin{aligned}
 \|E_3Y\|^2&\ge r^2P_3+2r\delta\Lambda,\\
 \Lambda&=\langle E_3\mathcal J b,E_3\mathcal J Kb\rangle
 =-T_* S_1S'_1-U_* S_{32}S'_{32}+Z_*(S_1S'_{32}+S_{32}S'_1).
 \end{aligned}
\end{equation}
As in Sec.~\ref{app:sp-5.1} the mixed entry equals $-\delta_s^\top E_3(N_A\circ N_C)\mathbf{1}/B$ by~\eqref{eq:sp-A}. The average over ordered neighbors already includes every simultaneous symplectic relabeling, as required by the neutral factorization. On nonzero complementary labels the same-bit blocks vanish by skew-symmetry and the availability of the swap of the two labels. The other two blocks have equal sums and opposite weights. Only the first row and column remain. Their contribution is $-m_3m_1[(1-2/(d-2))\xi\xi'+(1+2/(d-2))\zeta\zeta']/B^2$. Substitute Sec.~\ref{app:sp-4}.

\subsection{Testing opposite pairs}\label{app:sp-8}
For an ordered pair $i\sim j$ put $k=i+j$ and define
\[
 \tau=\mathbb E\langle b_i,X_j b_i\rangle,\qquad
 Q=\mathbb E\langle X_i X_j X_i\psi,b_j\rangle
 =(1-2a(1-x))(1-2b_*(1-y)).
\]
The product formula is the opposite-pair entry of $G_A\circ G_C$ on the list indexed by $k$. Test $I+X_i$ on $\psi,(b_j+b_k)/\sqrt2$ and $I-X_i$ on $(b_j-b_k)/\sqrt2$. Averaging, the terms with the reversible triple vanish and we obtain
\[
 \begin{pmatrix}1+f&\sqrt2(f+m)\\ \sqrt2(f+m)&1+m+\tau\end{pmatrix}\succeq0,
 \qquad 1-m-\tau\ge0 .
\]
Consequently
\begin{equation}\label{eq:tau}
 \tau_0:=\frac{2(r+1/2)^2}{1+r}-\frac32
 \le \frac{2(f+m)^2}{1+f}-1-m\le\tau\le1-m\le1/2 .
\end{equation}
The lower expression is increasing in $f,m$ on the relevant range. The opposite-pair identities in this section also hold at $d=4$ whenever the displayed ratios are defined.

\spTopic{Comparing the tests}
In Sec.~\ref{app:sp-4} take the list labels $t=k,s=j$. Since $Y_{s,t}^*X_{t+s}=X_iX_jX_i$, averaging over the second list gives by \eqref{eq:first-row}
\[
 Y_0:=\mathbb E\langle X_i X_j X_i\psi,(Kb)_j\rangle
 =\frac{2B}{m_1}S_1S'_1+\frac{16}{m_1}S_{32}S'_{32}.
\]
Also $|S_{32}|\le\sqrt{p_2p_3}\le a/2$ by positivity, and similarly at Charlie. Substituting $e=rb+\delta Kb+\eta$ proves
\begin{equation}\label{eq:tautest}
 |\tau-rQ|\le\|\eta\|+\delta|Y_0|,\qquad
 |Y_0|\le\frac{2B}{m_1}|S_1S'_1|+\frac{4W}{m_1}.
\end{equation}

\spTopic{Two possible ranges}
If $\ell<1/2$, the product $(1-2x)(1-2y)=1-2\ell$ is positive. Write $t_1=1-2x,t_2=1-2y$. In the high range $t_1,t_2<0$, expanding $(p+a|t_1|)(q+b_*|t_2|)$ and bounding both absolute values below by their product gives
\[
 Q\ge z+(1-z)(1-2\ell)=1-2(1-z)\ell .
\]
In the low range $t_1,t_2>0$, expand $[p(1+t_1)-t_1][q(1+t_2)-t_2]$ and use the arithmetic--geometric mean inequality on the cross terms:
\[
 Q\le\left(\sqrt{z(1+t_1)(1+t_2)}-\sqrt{t_1t_2}\right)^2
 \le F_z(\ell):=\left(\sqrt{4z(1-\ell)}-\sqrt{1-2\ell}\right)^2 .
\]
Here $(1+t_1)(1+t_2)\le2(1+t_1t_2)$. The function $F_z$ is increasing in $z$ and increasing and convex in $\ell$ for $1/2\le z\le1$, $0\le\ell<1/2$. This follows by differentiation, or by observing that the positive difference inside the square is increasing and convex in $\ell$.

\subsection{A scalar bound for five or more qubits}\label{app:sp-9}
Let $d\ge32$ and assume $W>0$. We first bound the projection from below. Since $|S_i|^2\le p_i a_{A,i}$, Cauchy--Schwarz gives $\sum_{i>0}|S_i|\le a\sqrt p$. As $S_1=S_2+S_3$, each $|S_i|\le a/2$. Similarly $|S'_i|\le b_*/2$. Thus
\[
 |S_{32} S'_{32}|\le\tfrac12\sqrt{W/z}\,D_3,\qquad
 |S_1 S'_{32}+S_{32} S'_1|\le\sqrt{W D_3/2}.
\]
The first bound uses $|S_{32}|^2\le a p_3$ and its primed version. For the second, square the sum of the two bounds and use $a q_3+b_*p_3\le D_3$. In \eqref{eq:lambda}, $T_*=d/(d+2)$, $U_*=16/[d(d+2)]\le1/64$ and $Z_*=2/m_1\le1/120$. Also $2r\delta\le\sqrt2$ since $(1+2t)/(1+t)^3\le1$. Thus the last two products cost at most $.005D_3+\sqrt{W D_3}/120$. Complete the square in $\sqrt{D_3}$ against $r^2D_3$. By Sec.~\ref{app:sp-7.1},
\begin{equation}\label{eq:fixedlower}
 r^2 k_* W\ell\le\|E_3Y\|^2+\beta\|\eta\|^2+.0001W,
 \qquad \beta=\frac{2r\delta T_*}{4\delta^2\sqrt z}.
\end{equation}

\spTopic{Bounds for the two error norms}
Put $N_e=c_E\|E\|^2+\|Z\|^2$. The two linear forms in \eqref{eq:res} give
\[
 \begin{aligned}
 \|\eta\|^2&\le\frac{1+s^2+(1+s)^2/c_E}{4s^4}\,N_e,\\
 \|\omega\|^2&\le\frac{(1+s^2)^2/c_E+(1+s)^2(1+s^2)}{(u+t)^2}\,N_e .
 \end{aligned}
\]
Use the spectral theorem and Cauchy--Schwarz in the coordinates $(\sqrt{c_E} E,Z)$. The first component of $(\widehat K^2-\alpha I)\widehat b$ gives
$\|J\widehat b\|\le\|\omega\|+\sqrt W/m_*$
since $\|V\|^2\le W/m_*$ and $\|L\|^2\le1/m_*$. In particular, if $\|\omega\|^2\le C N_e$, Sec.~\ref{app:sp-6.1} and \eqref{eq:budget} imply
\[
 g^2\le\frac1{m_*}\left(1+\frac{W}{m_*}
                  +3(\sqrt C g+1/m_*)^2\right),
 \qquad g=G/\sqrt W .
\]
We will also use
\[
 z\le M_2\le \alpha+\delta^{-2}(\|\eta\|^2+2G^2)
\]
by \eqref{eq:res} and Sec.~\ref{app:sp-6}. The coefficient $2$ suffices for both nonnegative gaps $f-r$ and $\Delta$.

\subsubsection{All dimensions from 64 onward}\label{app:sp-9.1}
Assume $d\ge64$. Here $1/2\le s^2\le.524$, $s<.724$, $c_E\ge1$, $c_D\ge1.99$. The preceding estimates give
\[
 \|\eta\|^2\le4.5N_e,\qquad \|\omega\|^2\le7 N_e,\qquad
 g\le3/d .
\]
For the last inequality, subtract the right side of the quadratic bound for $g^2$ from the left. The leading coefficient is positive and the constant is negative. At $g=3/d$, multiplying the right side by $d^2$ gives at most
\[
 \frac{8\cdot64}{62}\left(1+\frac{.086}{496}+3\left(\frac{3\sqrt7}{64}+\frac1{496}\right)^2\right)<9 .
\]
Thus $1/2\le z<.51$ and $v\le\sqrt{4.5}\,3/64<.10$.

\spTopic{A projection incompatible with either range}
By the triangle inequality and \eqref{eq:budget},
\[
 \|E_3 Y\|\le\sqrt{P_*}\sqrt{c_D D_e}+\sqrt{4.5N_e}
 \le\sqrt{P_*+4.5}\,G.
\]
Use $\beta\le.52$, $r^2k_*>.24$ in \eqref{eq:fixedlower}. This yields
\[
 .24\ell\le
 \left(\frac{d}{4\cdot1.99}+4.5+.52\cdot4.5\right)\frac{9}{d^2}+.0001
 <.24\cdot.14.
\]
The right side decreases with $d$. In the high range $Q\ge1-\ell>.86$. In the low range $Q\le F_{.51}(.14)<.23$. However, Sec.~\ref{app:sp-7.1} and \eqref{eq:tautest} imply
\[
 |\tau-rQ|\le v\sqrt W+
 \left(\frac{2B}{m_1}\frac{v^2}{4\delta\sqrt z}+\frac{4\delta}{m_1}\right) W
 <.032 ,
\]
using $2B/m_1\le4.01$ and $m_1\ge1023$. Since $.207<\tau\le.5$ and $.707<r<.713$, both possibilities are excluded.

\spResult{This proves $W=0$ for every $n\ge6$. By Sec.~\ref{app:sp-6.1}, $f=r$ follows. The proof uses the same constants for all these dimensions, including the six-qubit case.}

\spTopic{Dependence on dimension}
The ranks grow quadratically with $d$, which forces $G=O(\sqrt W/d)$. The single-reflection projection costs a factor of order $\sqrt d$. The resulting $\ell=O(1/d)$ forces both ratios to the same extreme. The opposite-pair test stays strictly between those extremes. At smaller dimensions we keep more of the dependence between the projection and the error $\eta$.

\subsubsection{Five qubits by a quartic inequality}\label{app:sp-9.2}
Set $d=32$. Then $m_*=120$, $s^2=561/1024$, $\alpha=33/64$, $r^2=17/33$, $\delta=32/33$, $k_*=7/15$. We have $z\ge\alpha-.086/120>.5149$ and hence $W<.080$. Section~\ref{app:sp-9} gives
\[
 \|\eta\|^2\le3.67N_e,\qquad\|\omega\|^2\le6.16N_e,\qquad
 g<.1,\quad z<.521,\quad\beta<.49 .
\]
The quadratic bound is checked at $g=.1$ as before.

\spTopic{Bounding three terms together}
Here $P_*=66/17$. Take $P=33/5$, so $P/(P-P_*)=17/7$. We claim
\begin{equation}\label{eq:joint32}
 \|E_3Y\|^2+1.32\|\eta\|^2+.19\|\omega\|^2\le P G^2.
\end{equation}
Use \eqref{eq:Yupper} and \eqref{eq:budget}. On the spectrum of $K$, write the spectral variable as $s x$. By \eqref{eq:res}, the squared norms of the two coefficient rows for $\eta,\omega$ in the coordinates $(\sqrt{c_E}E,Z)$ are respectively
\[
 A(x)=\frac{1+x^2+(1+x)^2/c_E}{4s^2},\qquad
 B(x)=\frac{s^4}{(u+t)^2}\left(\frac{(1+x^2)^2}{c_E}+(x-1)^2(1+x^2)\right).
\]
It suffices by Cauchy--Schwarz that the polynomial
\[
 L(x)=P-\left(1.32+\tfrac{17}7(1-s^2x^2)\right)A(x)-.19 B(x)
\]
be nonnegative. It is positive even on the whole real line. Divide by $(x-1)^2$ to write $L(x)=Q_2(x)(x-1)^2+L'(1)(x-1)+L(1)$. Direct substitution gives
\[
 Q_2(x)=\tfrac{27131371}{25088000}x^2+
 \tfrac{171041179}{50176000}x+\tfrac{1405820963}{413952000},
 \qquad |L'(1)|<.26,\quad L(1)>.041.
\]
The quadratic $Q_2-.70$ has negative discriminant and positive leading coefficient. Since $.26^2<4\cdot.70\cdot.041$, the claim follows.

\spTopic{A restriction with the error retained}
Section~\ref{app:sp-6.1} gives $PG^2\le .055[(1+.08/120)W+3\|J\widehat b\|^2]$. Use
$\|J\widehat b\|^2\le(8/7)\|\omega\|^2+8W/120^2$. The coefficient $.165\cdot8/7$ is below $.19$. Combining \eqref{eq:fixedlower} with \eqref{eq:joint32} gives
\[
 r^2 k_*\ell+.83 v^2\le.055(1+.08/120)+.165\cdot8/120^2+.0001,
 \qquad\boxed{\ell+3.45v^2<.230}.
\]

\subsubsection{Excluding both five-qubit ranges}\label{app:sp-9.3}
By \eqref{eq:tautest}, Sec.~\ref{app:sp-7.1} and $W<.080$,
\[
 |\tau-rQ|\le v\sqrt W+
 \left(\frac{2B}{m_1}\frac{v^2}{4\delta\sqrt z}+\frac{4\delta}{m_1}\right)W
 <.283v+.119v^2+.00126 .
\]
For $d=32$ we have $.717<r<.718$ and $.2265<\tau\le.5$.

\spTopic{High range}
In this case $Q\ge1-.971\ell$. Consequently
\[
 \tau>.717\big(1-.971(.230-3.45v^2)\big)-.283v-.119v^2-.00126>.54,
\]
where the last inequality follows by minimizing the quadratic. This is impossible.

\spTopic{Low range}
Since $Q\le F_{.521}(\ell)$, convexity and the three values at $0,.12,.23$ give the following bounds.
\[
 Q\le
 \begin{cases}
 .197+.30\ell &0\le\ell\le.12,\\
 .179+.455\ell &.12\le\ell\le.23 .
 \end{cases}
\]
For either row, writing its right side as $c+b\ell$ and substituting the restriction from Sec.~\ref{app:sp-9.2} gives
\[
 \begin{aligned}
 \tau&\le .718(c+.230b)+.00126+.283v-(.718\cdot3.45b-.119)v^2\\
 &\le .718(c+.230b)+.00126+
 \frac{.283^2}{4(.718\cdot3.45b-.119)}<.225.
 \end{aligned}
\]
This contradicts $\tau>.2265$.

\spResult{The five-qubit optimum therefore forces $W=0$. As in Sec.~\ref{app:sp-6.1}, $f=r$, giving $\beta_{\RR}=31\sqrt{561}$. The only spectral inequality specific to this dimension was the scalar quartic.}

\spTopic{What changes at four qubits}
The uniform estimates above replace the two components of $(\widehat K^2-\alpha I)\widehat b$ by a single norm. The next step treats them separately, retaining the mixed terms between the two transfers. This leads to a matrix with four rows whose entries are polynomials of degree at most two.

\subsection{Four qubits and a sharper estimate}\label{app:sp-10}
We specialize to $d=16$, $r=3/\sqrt{17}$, $s=3\sqrt{17}/16$,
$\delta=16/17$, $\alpha=17/32$, $B=128$ and $(m_i)=(1,63,36,28)$.
Suppose $f\ge r$ and $W>0$. We will show
\[
 .5285<z=pq<.55,\qquad W<.075,\qquad
 \ell+1.93\|\eta\|^2/W<.217.
\]
Here $\ell=x+y-2xy$ with $x=p_1/a$, $y=q_1/b_*$,
$a=1-p$, $b_*=1-q$. Only two matrix polynomials of order four are needed.

\spTopic{The vectors and their correlations}
In addition to $V=L\widehat b$, put
\[
 U=LB_0\widehat b,\qquad D_0=(B_0^2-\alpha I)\widehat b .
\]
We can use $K$ on the same space as these vectors. In fact all moments at
$b$ and $\widehat b$ coincide. Identify their cyclic spaces by
$P(K)b\mapsto P(\widehat K)\widehat b$ for polynomials $P$. This map is
isometric and intertwines the operators. Adjoin the physical orthogonal
complement to the diagonal representation to retain $e$. Thus we may
write $b=\widehat b$ and $K=\widehat K$ on the diagonal summand. We have
\[
 \omega=D_0+U+KV,\qquad M_3=2\Re\langle U,V\rangle+\langle V,TV\rangle .
\]
These identities follow by expanding $Kb=B_0b+V$ and using vanishing of the
odd $B_0$ moments. In particular $\langle D_0,KD_0\rangle=0$.
With $a_i=a_{A,i}$, $a'_i=a_{C,i}$, $S_i=S_{i0}$, $S'_i=S'_{i0}$, the
formula for $L^*L$ and the mixed endpoint forms give
\[
 \|U\|^2=\sum_{i>0}\frac{a_i a'_i}{m_i},\qquad
 \|V\|^2=\sum_{i>0}\frac{p_i q_i}{m_i},\qquad
 \langle U,V\rangle=\sum_{i>0}\frac{S_i S'_i}{m_i}.
\]

\spTopic{A rank estimate for one further step}
For $Z=V$ use endpoint fields $h_D=b_D$ and weights $w_i=p_i,w'_i=q_i$.
For $Z=U$ use $h_D=K_D b_D$ and $w_i=a_i,w'_i=a'_i$. We claim
\begin{equation}\label{rr:rank}
 |\langle Z,TZ\rangle|\le
 \sum_{i,j>0}\frac{r_{ij}w_i w'_j}{m_i m_j},\qquad
 (r_{ij})=\begin{pmatrix}0&m_2&m_3\\m_2&0&1\\m_3&1&0\end{pmatrix}.
\end{equation}
Use the lists $Y^D_{i,t}=X_{D,i}(h_D)_{t+i}$ for $i\sim t$. With the same
two orderings as for $N_D$, define
$\mathrm i N^h_{D,ij}=\langle Y^D_{l_i,t},X_{D,t+s}Y^D_{k_j,s}\rangle$.
The inner product is imaginary because the two lists have equal Pauli
phase type ($\pm\mathrm iP_t$ or $\pm P_t$ at $t$), and multiplication by
the extra reflection joins neighboring labels. As before, interchanging
$t,s$ and taking the adjoint makes $N^h_D$ real skew-symmetric.

\subsubsection*{The rank estimate and the polynomial test}
We have $\operatorname{rank}(E_i N^h_D E_j)\le r_{ij}$ for $i,j>0$.
Indeed, on the four-dimensional part with complementary coordinates
constant away from zero, each $E_i$ has rank one. On the orthogonal
complement, fixed by the decomposition into the two first-bit lists
of sum-zero coordinates, the same-bit blocks vanish by skew-symmetry since
one can interchange any two nonzero complementary labels by a symplectic
map of the complement. The between-bit block is symmetric for the same
reason. Thus $N^h_D$ interchanges symmetric and antisymmetric coordinates
on this part. The four-dimensional part and its orthogonal complement
are invariant because the former is the fixed space for that symplectic
group. This proves the claimed ranks, with $r_{12},r_{13}$ also following
from the respective column dimensions.

The $i$-th projected list at Alice has Gram matrix $(B w_i/m_i)E_i$.
Thus $\|E_iN_A^h E_j\|_{\rm op}\le B\sqrt{w_iw_j/(m_i m_j)}$, and similarly
at Charlie. Decompose $Z=\sum_{i>0} Z_i$ by
\[
 (Z_i)_t=\frac1B\sum_{b,c\sim t} E_i(b,c)\,
             \overline{Y^A_{b,t}}\otimes Y^C_{c,t}.
\]
Indeed summing over all $i$ gives one transfer step, and $i=0$ gives its
compression. The other summands have zero independent stabilizer average.
Expanding a step between adjacent lists gives
\[
 \langle Z_i,K Z_j\rangle=
 \frac1{B^2}\operatorname{tr}\big((E_i N^h_A E_j)^\top(E_i N^h_C E_j)\big).
\]
The absolute value is at most
$r_{ij}\sqrt{w_i w'_j w_j w'_i}/(m_i m_j)$ by the rank and norm bounds.
Sum and use $2\sqrt{AB}\le A+B$ to obtain \eqref{rr:rank}.

\spTopic{The two tests}
For $v\in[-1,1]$ set $N=1+c(v-s)$ and $D=c(v-s)^2+v-h-l(1-v^2)$.
The following matrix is positive semidefinite for both columns of parameters.
\[
 \begin{pmatrix}
 D&N&N&vN\\
 N&c+A v-B_c&c+P+P_1v&cv+Q_c+Q_1v\\
 N&c+P+P_1v&c+I_c+\mu v&cv+R_c+1\\
 vN&cv+Q_c+Q_1v&cv+R_c+1&cv^2+J_c+(\nu+1)v
 \end{pmatrix}.
\]
\begin{center}
\small
\setlength{\tabcolsep}{7pt}
\begin{tabular}{@{}crr@{\qquad}crr@{}}
\toprule
 & First & Second & & First & Second\\
\midrule
$c$ &1.13636&1.3696 &$\mu$& .836166&.349554\\
$h$ &.13165&.077856 &$\nu$& .136252&$-.487754$\\
$l$ &0&.231364 &$P$&$-.070564$&$-.056946$\\
$A$ &.655011&.524376 &$Q_c$&.567065&.368232\\
$B_c$ &.059275&.082099 &$P_1$&.643822&.436165\\
$I_c$ &.121881&.072600 &$Q_1$&$-.147321$&$-.155581$\\
$J_c$ &.421966&.124485 &$R_c$&$-.285614$&$-.663303$\\
\bottomrule
\end{tabular}
\end{center}

\subsubsection*{Applying the polynomial tests}
To verify positivity, split $[-1,1]$ into 256 equal intervals $[a,b]$.
In the quadratic matrix substitute $(v,v^2)=(a,a^2),((a+b)/2,ab),(b,b^2)$.
These are the three Bernstein control matrices. The matrix at
$v=(1-t)a+tb$ is their convex combination with weights $(1-t)^2,2t(1-t),t^2$.
The script \path{analysis/verify_sp_all.py} checks positive pivots exactly, enclosing
$s$ between adjacent multiples of $10^{-16}$ and keeping $s^2=153/256$
exact. After this substitution the matrices are affine in $s$.

Write $e_3=\|E_3\mathcal J e\|^2$. Direct expansion gives
\[
 \begin{aligned}
 E&=(K-sI)\eta+\delta\omega,\\
 \|E\|^2&=u\Delta-2us(f-r)-4(1-t)e_3/(d-1),\\
 \langle\eta,K\eta\rangle+2\delta\Re\langle\eta,\omega\rangle
 &=-2r\Delta-\delta^2 M_3 .
 \end{aligned}
\]
Here $t=1/d$. The second identity uses $\|Ke\|^2=t^2+(1-t^2)\|H\psi\|^2$
and the exact single-reflection formula for $e_3$. Apply the matrix at $K$ to
$(\eta,\delta D_0,\delta U,\delta V)$. The terms with $c$ give $c\|E\|^2$,
and those with $M_3$ cancel. The terms with $A,P,Q_c$ vanish by odd
moments or orthogonality. For the other mixed terms use
\[
 2\Re\langle LD_0,P_1U+Q_1V\rangle-B_c\|D_0\|^2
 \le \frac{\|P_1U+Q_1V\|^2}{m_3 B_c}.
\]
Put $(I_*,J_*,R_*)=(I_c,J_c,R_c)+(P_1^2,Q_1^2,P_1 Q_1)/(m_3 B_c)$.
Since $\|E_3\mathcal J\eta\|^2\le\|\eta\|^2-\|K\eta\|^2$, we have proved
\begin{equation}\label{rr:main}
\begin{aligned}
 &(2r-cu)\Delta+2cus(f-r)+\tfrac{4c(1-t)}{d-1}e_3
     +h\|\eta\|^2+l\|E_3\mathcal J\eta\|^2\\
 &\le\delta^2\big(I_*\|U\|^2+J_*\|V\|^2+2R_*\langle U,V\rangle
             +\mu\langle U,TU\rangle+\nu\langle V,TV\rangle\big).
\end{aligned}
\end{equation}

\spTopic{The first column bounds the product of constant weights}
We have $\sum_{i>0}|S_i|\le a\sqrt p$ by Cauchy--Schwarz, and
$\max_i |S_i|\le a\sqrt p/2$ since $S_1=S_2+S_3$. Similarly at Charlie.
Thus $|\langle U,V\rangle|\le W\sqrt z/(2m_3)$.
By \eqref{rr:rank}, $I_*\|U\|^2+\mu\langle U,TU\rangle\le
zW\max(I_*/m_3,|\mu|/m_1)$, since $\sum_{i>0}a_i\le pa$.
The analogous bound for $V$ uses $W$ and $J_*,\nu$.
In the first column $2r-cu\ge2\delta h$ and $2cus\ge2rh$. Hence
\[
 M_2-\alpha\le W\frac{.372z+.436+.343\sqrt z}{m_3h}.
\]
We have $p,q\ge17/32$ and initially $z\ge\alpha-.086/m_3>.528$, hence $W\le(1-\sqrt z)^2<.075$
and $z>.5285$. Inserting $z\le1$ in the fraction bounds it by $.32$, so
$z\le M_2<.556$. Repeating gives $M_2-\alpha<.245W$, $z<.55$ and
$\|\eta\|^2+2\delta\Delta\le .245\delta^2 W$.

\subsubsection*{Joint control of the two skew coordinates}
Put $O_t^C=\mathbb E_{j\sim t} C_j C_t C_j$ and similarly $O_a^A$.
For the two tests of Sec.~\ref{app:sp-7.1} at $(g,t)$, with $a=gt$, use
$B_a^\top\otimes O_t^C$ and $O_a^A\otimes D_t^\top$
using the averaged signed products at the physical endpoints.
We use the exact matched pair operator
\[
 L_{g,t}=\frac1B\sum_{i\sim t}\epsilon(gi,g(i+t))\epsilon(i,i+t)
 A_{gi}A_{g(i+t)}\otimes C_i C_{i+t}
\]
in $r A_a\otimes C_t+\delta L_{g,t}$. It is symmetric by reversing
the pairs. Its average at fixed $a,t$ is $B_a\otimes D_t$. The
root mean square residual from the conditional sign
$\mu_g(t)\chi_\ell(t)$ is exactly $\|\eta\|$. Both tests are
skew-symmetric, so pairing either test applied to the conditional
vectors against this residual gives, up to sign, half the corresponding
averaged commutator trace. In this linear expression we may average
$L_{g,t}$ at fixed $a,t$ after summing the conditional states.
The term with $A_a\otimes C_t$ vanishes by reversal of the signed
triple. Since
$|\mathbb E_t\operatorname{tr}(\rho_C O_t^C D_t)|=2|S'_1|$
and similarly at Alice, the absolute responses are $2\delta p|S'_1|$
and $2\delta q|S_1|$.

Normalize the test vectors by $\sqrt p,\sqrt q$, respectively. Their
squared norms are at most one, and their overlap has absolute value
$4|S_1 S'_1|/\sqrt z$ by the product marginal. Thus, writing
$\theta=1+4|S_1 S'_1|/\sqrt z$, the two-vector Gram bound gives
\[
 4\delta^2(qS_1^2+p(S'_1)^2)\le \theta\|\eta\|^2,\qquad
 |S_1S'_1|\le\frac{\theta\|\eta\|^2}{8\delta^2\sqrt z}.
\]
In particular $\theta\le (1-.245W/(2z))^{-1}<1.03$.

\spTopic{A mixed entry for the third projection}
Set $Y=\mathcal J(rb+\delta Kb)$ and $D_3=p_3 q+q_3 p$.
Write $T_0=2m_3/m_1$, $U_0=16m_3/(B m_1)$ and
$Z_0=4m_3/(8\cdot7\,m_1)$. Then
\[
 \begin{aligned}
 \|E_3Y\|^2&\ge r^2(D_3+\tfrac37W\ell)+2r\delta\Lambda,\\
 \Lambda&=\langle E_3\mathcal J b,E_3\mathcal J Kb\rangle\\
 &=-T_0 S_1S'_1-U_0 S_{32}S'_{32}
       +Z_0(S_1S'_{32}+S_{32}S'_1).
 \end{aligned}
\]
Indeed $\|E_3\mathcal J b\|^2=P_3$ and the two mixed coefficients of
$T_3$ are at least $3/7$. For $\Lambda$ use the same mixed column as in
the endpoint compression, with the physical matrix $N_A\circ N_C$
in place of $\mathrm i N_D$ by neutral factorization. The sign
$\sigma_3=-1$ gives $-\delta_s^\top E_3(N_A\circ N_C)\mathbf{1}/B$.
The two sets of rows with complementary coordinate nonzero have equal
total contributions from the nonzero complementary columns, by skew
symmetry at each endpoint and vanishing same-bit blocks. Their weights
in $E_3\delta_s$ are opposite. Thus only the first row and column
remain, giving $-m_3m_1[(1-1/7)\xi\xi'+(1+1/7)\zeta\zeta']/B^2$.
Substitution of the two first-row identities proves the formula.

\subsubsection*{The second parameter column}
Use $g_*=.138$. Since $2r-cu\ge0$, $e_3\le(d-1)\Delta/4$ and
\[
 g_*\le \left(\frac{d-1}{4(2r-2ct)}+\frac1l\right)^{-1},
\]
the left side of \eqref{rr:main} is at least
$g_*\|E_3Y\|^2+h\|\eta\|^2$ by $Y=\mathcal J e-\mathcal J\eta$ and
Cauchy--Schwarz. For $V$, retain more of \eqref{rr:rank}:
\[
 J_*\|V\|^2+\nu\langle V,TV\rangle\le
 W\left(\frac{J_*}{m_2}(1-\ell)+\frac{|\nu|}{m_1}\ell\right)
 +D_3\left(\frac{J_*}{m_3}+\frac{|\nu|}{m_2m_3}\right).
\]
Here $p_1 q_1+p_2 q_2\le W(1-\ell)$, $p_3q_3\le D_3$,
$p_2q_3+p_3q_2\le D_3$ and the four terms with one index $1$
and the other $2$ or $3$ sum to $W\ell$ before weighting.

Set $z_-=.5285$, $w_+=.075$ and $\theta_+=1.03$. We use
\[
 \begin{aligned}
 |S_3S'_3|&\le\sqrt{w_+}D_3/2,&
 |S_{32}S'_{32}|&\le\sqrt{w_+/z_-}D_3/2,\\
 |S_1S'_3+S'_1S_3|&\le L_0\sqrt{1/(4z_-)},&
 |S_1S'_{32}+S'_1S_{32}|&\le L_0\sqrt{.47/z_-},
 \end{aligned}
\]
where $L_0=\sqrt{\theta_+D_3}\|\eta\|/(2\delta)$. The first row uses
$S_3^2\le p_3pa$, $S_{32}^2\le p_3a$ and their primed versions.
For the second use the joint Gram bound and
$a/q,b_*/p\le1/(4z_-)$, $a,b_*<.47$.
Expanding $S_2=S_1-S_3$ in $\langle U,V\rangle$ and using the first
column's rank argument for $U$, \eqref{rr:main} now gives
\[
 A_* W\ell + D_*D_3 +
 \left(h-\frac{S_*\theta_+}{8\delta^2\sqrt{z_-}}\right)\|\eta\|^2
 \le C_*W + M_*\|\eta\|\sqrt{D_3},
\]
with
\[
\begin{aligned}
 A_*&=\tfrac37 g_*r^2+\delta^2(J_*/m_2-|\nu|/m_1),\\
 C_*&=\delta^2\big(.55\max(I_*/m_3,|\mu|/m_1)+J_*/m_2\big),\\
 S_*&=2r\delta g_*T_0+2\delta^2R_*(1/m_1+1/m_2),\\
 D_*&=g_*r^2-r\delta g_*U_0\sqrt{w_+/z_-}
       -\delta^2|R_*|(1/m_2+1/m_3)\sqrt{w_+}
       -\delta^2\big(|\nu|/(m_2m_3)+J_*/m_3\big),\\
 M_*&=\frac{\sqrt{\theta_+}}{2\delta}
 \left(2r\delta g_* Z_0\sqrt{.47/z_-}
 +\frac{2\delta^2|R_*|}{m_2}\sqrt{1/(4z_-)}\right).
\end{aligned}
\]
All five coefficients are positive. Exact rational bounds give
$C_*<.217A_*$ and
$h-S_*\theta_+/(8\delta^2\sqrt{z_-})-M_*^2/(4D_*)>1.93A_*$.
Completing the square in $\sqrt{D_3}$ proves the claimed restriction.

\subsubsection{Opposite pairs at four qubits}\label{app:sp-10.1}
Use $v=\|\eta\|/\sqrt W$. We have $\ell+1.93v^2<.217$, $W<.075$, $.5285<z<.55$, $.727<r<.728$, and $|S_1 S'_1|\le .201 v^2W$. Hence
\[
 |Y_0|\le (.064+.82v^2)W,\qquad
 |M_3|\le(1+2\sqrt z)W/28<.09 W
\]
by Sec.~\ref{app:sp-8} and the expansion in $U,V$. In the high range $Q\ge1-.944\ell$, so
\[
 \tau\ge .727\big(1-.944(.217-1.93v^2)\big)-.274v-.942\cdot.075(.064+.82v^2)>.55.
\]
This contradicts \eqref{eq:tau}. In the low range we need the following stronger test.

\spTopic{Retaining the first nonconstant projection}
Put $A_1=\mathcal J^* E_1\mathcal J$. Since $R=2(E_0+E_1)-I$ and $\mathcal J^*E_0\mathcal J=K^2$,
\[
 (\mathcal J^*R\mathcal J b)_j=\mathbb E_{i\sim j}X_i X_j X_i\psi,\qquad
 \mathcal J^*R\mathcal J b=2\omega+t b+2A_1b.
\]
Its pairing with $\eta$ is $\tau-rQ-\delta Y_0$. Use the identity for $2\delta\langle\eta,\omega\rangle$ in Sec.~\ref{app:sp-10}, $\langle b,\eta\rangle=f-r$, and $\|E_1\mathcal J\eta\|^2\le\|\eta\|^2-\|K\eta\|^2$. Applying Cauchy--Schwarz to the two terms
$2\langle A_1 b,\eta\rangle-\langle\eta,K\eta\rangle/\delta$
bounds their sum by $\|\eta\|\sqrt{4P_1+\|\eta\|^2/\delta^2}$. Thus
\[
 \tau\le rQ+\delta(Y_0-M_3)+\|\eta\|\sqrt{4P_1+\|\eta\|^2/\delta^2}
       -2r\Delta/\delta+t(f-r).
\]
On the relevant range the derivatives in $f,m$ of $2(f+m)^2/(1+f)-1-m$ are at least $1.83$ and $1.84$, respectively. Combine the lower bound in \eqref{eq:tau} with \eqref{eq:res}, using $1.83-t>2\cdot1.15r$ and $1.84+2r/\delta>2\cdot1.15\delta$. We obtain
\begin{equation}\label{eq:final16}
 \begin{aligned}
 \tau_0+1.15\delta^2(z-\alpha)
 &\le rQ+\delta(|Y_0|+|M_3|)+1.15v^2W\\
 &\quad +v\sqrt W\sqrt{2+2Q-4z+v^2 W/\delta^2}.
 \end{aligned}
\end{equation}
Here $P_1$ denotes the physical weight from Eq.~\eqref{eq:pair-weights}. We have $P_1=(1+Q)/2-M_2$ because $Q$ is the opposite-pair entry and $M_2=P_0\ge z$. The key gain comes from using the weight $P_1$ in the error term.

\subsubsection{The last scalar estimate at four qubits}\label{app:sp-10.2}
In the low range $Q\le F_z(\ell)$. For $.528\le z\le.55$ and $0\le\ell\le.217$,
\[
 \partial_z F_z(\ell)=4(1-\ell)-2\sqrt{(1-\ell)(1-2\ell)/z}<1.35 .
\]
Indeed the derivative increases with $z$ and is convex in $\ell$, so it suffices to check both endpoints at $z=.55$. Since $1.35r<1.15\delta^2$, the expression $rF_z(\ell)-1.15\delta^2(z-\alpha)$ decreases in $z$, as does the square root on the right of \eqref{eq:final16} after replacing $Q$ by $F_z(\ell)$. We may consequently replace $z$ by $.528$ throughout that estimate.

\spTopic{Two linear upper bounds}
The next three evaluations are upper bounds, each obtained by squaring positive rational numbers.
\[
 F_{.528}(0)<.206,\qquad F_{.528}(.13)<.2454,\qquad F_{.528}(.217)<.2848.
\]
Convexity gives the first two numerical columns in the following table. In the last column $L$ bounds the coefficient of $v$ in the square-root term of \eqref{eq:final16}, using $v^2\le.217/1.93$.
\begin{center}
\setlength{\tabcolsep}{7pt}
\begin{tabular}{@{}lrrr@{}}
\toprule
Range of $\ell$ & $c$ & $b$ in $F_{.528}(\ell)\le c+b\ell$ & $L$\\
\midrule
$[0,.13]$ & $.206$ & $.31$ & $.173$\\
$[.13,.217]$ & $.187$ & $.452$ & $.188$\\
\bottomrule
\end{tabular}
\end{center}
For example, the second $L$ exceeds
$\sqrt{.075(2+2\cdot.2848-4\cdot.528+.075\cdot.217/(1.93\delta^2))}$.

\spTopic{Contradiction}
Use $.528<\alpha$ and $1.15\delta^2(\alpha-.528)<.0034$. Substituting $\ell\le.217-1.93v^2$ in \eqref{eq:final16} gives
\[
 \begin{aligned}
 \tau_0&\le .728(c+.217 b)+.0034+.154\cdot.075\cdot.942+L v-Cv^2,\\
 C&=.728\cdot1.93b-.075(.82\cdot.942+1.15).
 \end{aligned}
\]
In both rows $C>0$. Replacing $Lv-Cv^2$ by $L^2/(4C)$ gives a bound below $.241$ in each row. However, substituting $r=3/\sqrt{17}$ in \eqref{eq:tau} gives $\tau_0>.244$.

\spResult{This excludes $W>0$ at four qubits as well. Hence $f=r$ and $\beta_{\RR}=45\sqrt{17}$. All matrix and scalar bounds in Sec.~\ref{app:sp-10} use only the two parameter columns printed above.}

\subsection{Three qubits by an integer Gram certificate}\label{app:sp-11}
Here $d=8$. In this section $\mathcal L(P)=\langle\psi,P(X)\psi\rangle$ and $\overline X=63^{-1}\sum_i X_i$. Let $\mathcal M_w$ denote the average of a word over $G$ and reversal. Fix $t\ne0$ as an auxiliary label and $I_t=\{i:[i,t]=1\}$. For $i\in I_t$ write $Y_{i,t}=X_iX_{i+t}$. The matrix $E_{3,t}$ below is a rank-six orthogonal projector by Sec.~\ref{app:sp-3}.
\[
 16(E_{3,t})_{ij}=\begin{cases}
 3 & i=j,\\
 -3 & i+j=t,\\
 2[i,j]-1 & \text{otherwise}.
 \end{cases}
 \qquad
 \mathcal P=\frac1{63\cdot32}\sum_{t\ne0}\sum_{i,j\in I_t}
 (E_{3,t})_{ij}Y_{i,t}^*Y_{j,t}.
\]
In particular $p_6:=P_3=\mathcal L(\mathcal P)\ge0$. This term will control the five residual terms.

\spTopic{The polynomial identity}
Write each binary label as the integer $8x+z$ with $x,z$ read as three-bit integers, and use $+$ for bitwise addition modulo two on labels. For each $(a,r)$ with $[a,r]=1$, put
$B_j(a,r)=\{b\notin\{a,a+r\}:[b,r]=1,\ [a,b]=j\}$. Locally in this section $m,\Delta,H,N$ denote certificate data. The column $m$ has six row types.
\begin{center}
\renewcommand{\arraystretch}{1.06}
\setlength{\tabcolsep}{7pt}
\begin{tabular}{@{}clrl@{}}
\toprule
Type & Polynomial & Rows & Index \\
\midrule
0 & $1$ & 1 & $()$ \\
1 & $X_a$ & 63 & $a\ne0$ \\
2 & $X_a X_r$ & 2016 & $[a,r]=1$ \\
3 & $\sum_{b\in B_1(a,r)} X_a X_b X_{b+r}$ & 2016 & $[a,r]=1$ \\
4 & $\sum_{b\in B_0(a,r)} X_a X_b X_{b+r}$ & 2016 & $[a,r]=1$ \\
5 & $X_a X_{a+r} X_a$ & 2016 & $[a,r]=1$ \\
\bottomrule
\end{tabular}
\end{center}
Let $\Delta$ be diagonal, equal to $1$ on even-degree rows and $1/\sqrt5$ on odd-degree rows. The integer matrix $H$ encoded in Sec.~\ref{app:sp-seeds} is positive semidefinite. With $N=244944000000000$, $\lambda=69\sqrt5/2000$ and $s=\sqrt5/3$, the identity verified in Sec.~\ref{app:sp-11.3} is
\begin{equation}\label{eq:sp-G}
 \frac{\sqrt5}{3N}\,m^*\Delta H\Delta m
 =s\id-\overline X-\lambda\mathcal P+\frac{1}{4860}\sum_{j=1}^5 c_j\mathcal M_{w_j}+\mathcal N ,
\end{equation}
where $\mathcal N$ is a linear combination of orbit averages of reversible imaginary words. The five remaining representatives and their integer coefficients are
\[
 \begin{array}{c|rrrrr}
 j&1&2&3&4&5\\\hline
 w_j&(9,8,9,3,11)&(9,8,9,11,3)&(11,10,9,11,3)&(11,10,9,13,5)&(11,10,9,25,17)\\
 c_j&18&9&-37&-222&-296
 \end{array}
\]
All five are neutral with imaginary Pauli product. Define real $n_{D,j}$ by $\phi_D(w_j)=\mathrm{i} n_{D,j}$ for $D=A,C$. Applying $\mathcal L$ to~\eqref{eq:sp-G} yields
\begin{equation}\label{eq:sp-H}
 f\le s-\lambda p_6+\frac{1}{4860}\sum_j c_j n_{A,j}n_{C,j}.
\end{equation}
We will show that the sum on the right is at most $372p_6$.

\subsubsection{The five three-qubit moments}\label{app:sp-11.1}
At one endpoint write $n_D=(x,y,z_0,z_1,z_2)$ in the order of the five words in~\eqref{eq:sp-G}. Use a prime for Charlie's copy of each quantity. Here $W$ again denotes the complementary label space of Sec.~\ref{app:sp-3} and $W^*=W\setminus\{0\}$. The entries of the skew matrix $M=N_D$ of Sec.~\ref{app:sp-3} for $u,v\in W^*$ are given by
\[
 \begin{aligned}
 M_{(0,0),(0,u)}&=x,& M_{(0,0),(1,u)}&=y,\\
 M_{(0,u),(1,v)}&=
 \begin{cases}
  z_0 & u=v,\\
  z_1 & u\ne v,\ [u,v]=0,\\
  z_2 & [u,v]=1.
 \end{cases}
 \end{aligned}
\]
All entries not determined by these and skew-symmetry are zero. Indeed, the row $(1,0)$ reduces to a reversible imaginary triple. Equal first bits and two nonzero complementary labels allow the swap $u\leftrightarrow v$ on $W$, forcing zero by skew-symmetry. The other five cases are represented by $u=2$ and $v=2,4,16$ as appropriate. The verifier checks the orientations for all $32^2$ entries.

\spTopic{The block constant on nonzero labels}
Set $\delta_u=1_{u=0}$. Take the four columns of a real $32\times4$ matrix $B$ to be the functions specified by
\[
 32 B_{(p,u),:}=\big(1,\ 16\delta_u-1,\ 2(-1)^p(4\delta_u+1),\ 2(-1)^p(4\delta_u-1)\big).
\]
Then $B^\mathsf T G_A B=\operatorname{diag}(p)$ and $B^\mathsf T G_C B=\operatorname{diag}(q)$. Put $h=z_0+6z_1+8z_2$. Direct multiplication gives a skew matrix $S=B^\mathsf T M B$ whose upper triangular entries are
\begin{equation}\label{eq:sp-I}
 256\begin{pmatrix}S_{01}\\S_{02}\\S_{03}\\S_{12}\\S_{13}\\S_{23}\end{pmatrix}
 =
 \begin{pmatrix}
 -60&-60&0\\ -30&-45&-15\\ -30&-15&15\\
 150&-75&15\\ -90&135&-15\\ -120&120&0
 \end{pmatrix}
 \begin{pmatrix}x\\y\\h\end{pmatrix}.
\end{equation}
In particular $\operatorname{diag}(p)\pm\mathrm{i} S\succeq0$ and $\operatorname{diag}(q)\pm\mathrm{i} S'\succeq0$.

\spTopic{The two nonconstant blocks}
On the sum-zero subspace over $W^*$, the restriction of the sign matrix of Sec.~\ref{app:sp-3} to nonzero rows and columns has eigenvalues $-4,+4$ of multiplicities 5 and 9. Indeed its row sum is $-1$, its square is $16\id-J_{15}$, and its trace is 15. For a unit eigenvector, compress onto its two copies at first bits 0 and 1. The off-diagonal skew entry is respectively
\[
 b=z_0-3z_1+2z_2,\qquad e=z_0+z_1-2z_2 .
\]
This follows by splitting the other labels into commuting and anticommuting classes. In the symmetric and antisymmetric combinations of the two copies the real diagonal entries are $32p_1/15$ and either $32p_3/6$ or $32p_2/10$. The two determinants give
\begin{equation}\label{eq:sp-J}
 b^2\le\frac{1024}{90}p_1p_3,\qquad e^2\le\frac{1024}{150}p_1p_2,
\end{equation}
and the same bounds with primes and $q$.

\subsubsection{Bounding the residual}\label{app:sp-11.2}
Let $R_c=\sum_j c_j n_{A,j} n_{C,j}$. The change of coordinates in Sec.~\ref{app:sp-11.1} gives
\[
 z_0z'_0+6z_1z'_1+8z_2z'_2
 =\frac{hh'}{15}+\frac{bb'}3+\frac{3ee'}5 .
\]
Hence $R_c=R_0-(37/3)bb'-(111/5)ee'$ with $R_0=18xx'+9yy'-(37/15)hh'$.

\spTopic{A six-dimensional tensor estimate}
Take the tensor product of the two positive matrices in~\eqref{eq:sp-I}, using either sign at each endpoint. Its entrywise real part is positive semidefinite on real vectors. Restrict to the ordered six coordinates
\[
 \mathcal J=((0,3),(1,2),(1,3),(2,1),(3,0),(3,1)).
\]
Writing $D_{pq}=\operatorname{diag}(p_i q_j:(i,j)\in\mathcal J)$ and $T=(S\otimes S')_{\mathcal J,\mathcal J}$, we obtain $D_{pq}\pm T\succeq0$. The two $6\times6$ positive matrices $U,V$ in Sec.~\ref{app:sp-11.3} satisfy
\[
 \Tr[(U-V)T]=R_0,\qquad
 \operatorname{diag}(U+V)=(371.8,72.8,53.4,72.8,371.8,53.4).
\]
Both equalities are rational identities. Pair $U$ with $D_{pq}-T$ and $V$ with $D_{pq}+T$. Adding the traces bounds $R_0$ by $\Tr[(U+V)D_{pq}]$.

\spTopic{Combining the three blocks}
Use~\eqref{eq:sp-J} and $2\sqrt{uv}\le u+v$ to obtain
\[
 \frac{37}3|bb'|\le\frac{37\cdot1024}{540}(p_1q_3+p_3q_1),\qquad
 \frac{111}5|ee'|\le\frac{111\cdot1024}{1500}(p_1q_2+p_2q_1).
\]
The coefficient comparison with \eqref{eq:pair-weights} is now direct.
\begin{center}
\renewcommand{\arraystretch}{1.2}
\setlength{\tabcolsep}{7pt}
\begin{tabular}{@{}lrr@{}}
\toprule
Product sum & Upper coefficient for $R_c$ & Coefficient in $372p_6$\\
\midrule
$p_0q_3+p_3q_0$ & $371.8$ & $372$\\
$p_1q_2+p_2q_1$ & $72.8+111\cdot1024/1500$ & $148.8$\\
$p_1q_3+p_3q_1$ & $53.4+37\cdot1024/540$ & $124$\\
\bottomrule
\end{tabular}
\end{center}
Each entry of the middle column is strictly smaller than its counterpart. All product sums are nonnegative, so $R_c\le372p_6$. Inserting this into~\eqref{eq:sp-H} proves
\spResult{
$\displaystyle f\le\frac{\sqrt5}{3}
 -\left(\frac{69\sqrt5}{2000}-\frac{372}{4860}\right)p_6
 \le \frac{\sqrt5}{3}.$}
The coefficient in parentheses is positive by squaring. Thus $\mathcal F_n\le21\sqrt5$ for every real product strategy, and by linearity for their classical mixtures. Equality requires $p_6=0$ in every attaining component. The factorization in~\eqref{eq:sp-A} is essential to this argument.

\subsubsection{Exact verification of the three-qubit certificate}\label{app:sp-11.3}
\spTopic{Matrices for the residual bound}
Use the coordinate order $\mathcal J$ of Sec.~\ref{app:sp-11.2}. The upper triangles below specify symmetric matrices. Every entry is an integer before dividing by 27000.
\[
 \setlength{\arraycolsep}{3.8pt}
 27000 U=\begin{pmatrix}
 945000&-983250&-820800&980135&-902160&820715\\
 &1107000&891000&-1066806&980135&-891445\\
 &&804600&-891445&820715&-764100\\
 &&&1107000&-983250&891000\\
 &&&&945000&-820800\\
 &&&&&804600
 \end{pmatrix}
\]
\[
 \setlength{\arraycolsep}{3.8pt}
 27000 V=\begin{pmatrix}
 9093600&2703150&1698300&-2659535&-9012240&-1835915\\
 &858600&448200&-771894&-2659535&-598955\\
 &&637200&-598955&-1835915&-97200\\
 &&&858600&2703150&448200\\
 &&&&9093600&1698300\\
 &&&&&637200
 \end{pmatrix}
\]
Each matrix gives six positive pivots. Substituting~\eqref{eq:sp-I} in $\Tr[(U-V)T]$ gives the bilinear coefficient matrix $\operatorname{diag}(18,9,-37/15)$ in the variables $(x,y,h)$ and $(x',y',h')$.

\spTopic{Checking the polynomial and its positivity}
Two ordered label tuples are in the same symplectic orbit if and only if all their linear dependencies and pairwise brackets agree. Indeed the induced isometry of spans extends to the full space. Split off a nondegenerate part, choose symplectic partners for a basis of the radical inside the orthogonal complement of the nondegenerate part, then complete both symplectic bases.

For~\eqref{eq:sp-G}, fix the first index in each transitive row type and count second indices, multiplying by the first type's size. Expand one representative of each ordered pair orbit, reverse the left word and cancel adjacent repeats. Invariance makes the sum on each resulting word orbit determine its coefficient. Subtract the specified terms, keeping the two orientations separate. Exactly one cubic and six quintic orbits remain, all reversible and imaginary with zero label sum.

To test $H\succeq0$ let $H_0$ be the subgroup fixing 1 and 8 pointwise. Every row has a translate fixed by $H_0$. If a negative eigenvector existed, translate it to be nonzero at such a row. Its average over $H_0$ would remain nonzero there, still with negative eigenvalue. Thus it suffices to test the matrix on the 168 indicator columns of $H_0$-orbits, found by prepending $(1,8)$ to the label tuple of each type. Exact elimination gives 111 positive pivots and 57 zero residual rows. A positive pivot $d$ replaces a trailing block $A$ by $dA-vv^\mathsf T$, with $v$ the off-diagonal pivot column. Only positive common factors are removed.

\spTopic{An extra rank test at equality}
Let $C$ be the compressed matrix and $I_0$ the matrix of orbit-indicator columns. The checker also verifies
$\operatorname{rank}(C+ww^\top)=111$ with $w=I_0^\top c$, where $c$ has entries $36$ on the empty row, $-60$ on row $X_1$, $-1$ on rows $X_a X_b$ with $a+b=1$, and zero elsewhere. This will give the equality relation used next.

\subsection{Constant signed products at equality}\label{app:sp-12}
For $d\ge16$ we have proved that a strategy reaching $f=r$ must have $p_0=1$ or $q_0=1$, and $e=rb+\delta Kb$. We show the same for $d=4,8$.

\spTopic{Two more vanishing relations}
At $d=8$, equality forces $P_3=0$ by Sec.~\ref{app:sp-11.2}. The rank test in Sec.~\ref{app:sp-11.3} puts $w$ in the range of $C=I_0^\top H I_0$. Thus $c$ is in the range of $H$, since both $c$ and $H I_0$ are invariant under the pair stabilizer and $I_0^\top$ is injective on its fixed space. The expectation of the Gram form in~\eqref{eq:sp-G} vanishes, hence $c^\top\Delta m\psi=0$ in the notation of~\eqref{eq:sp-G}. This is $36\eta_1=0$, since $36r=60/\sqrt5$ and $36\delta/B=1$. Translating the row relation by the symplectic group gives $\eta=0$.

At $d=4$, Sec.~\ref{app:sp-2.1} gives $\eta=0$. The projection $E_3$ has rank one. On the neighbors of $ab$ its sign vector is positive on the four edges $ac$ and negative on the four edges $bc$, as follows from $F$ in Sec.~\ref{app:sp-3}. Thus $C_{ab}\psi=C_{ba}\psi$ is precisely $P_3=0$. In both cases $M_2=\alpha$ by taking the norm of $e-rb=\delta Kb$.

\spTopic{Excluding mixed weights}
For $d=8$ we know $p_0,q_0>0$ by Sec.~\ref{app:sp-3}. If $p_0,q_0>0$, then $p_3=q_3=0$ by $P_3=0$. Both constant weights are at least $\alpha$, since the other remaining ranks exceed one. If $W>0$, the vanishing terms $p_1 q_2=p_2 q_1=0$ force both remaining weights to lie in coordinate 1 or both in coordinate 2. In either case $Y_0=0$ by Sec.~\ref{app:sp-8}, since $S_{32}=0$ and $S_1=0$ by $S_1=S_2+S_3$ and positivity. Thus $\tau=rQ$. Coordinate 1 gives $Q=1$, impossible. Coordinate 2 gives
$Q=2pq-1+2W\le2\alpha-1+2(1-\sqrt\alpha)^2$,
using $p+q\ge2\sqrt{pq}$ and monotonicity of $(2\sqrt{pq}-1)^2$ for $pq\ge1/4$. For both $d=4,8$ this gives $rQ<\tau_0$, impossible.

At $d=4$ another rank-one coordinate needs attention. In this case Eq.~\eqref{eq:pair-weights} gives $P_3=p_0q_3+p_3q_0+(p_1q_2+p_2q_1)/3$. If $p_0=0$, then $M_2=\alpha$ forces $p_3,q_3\ge\alpha$, and $P_3=0$ forces $q_0=0$. The same holds after exchange. Here $p_3q_3\le M_2=\alpha$ and $p_1q_2=p_2q_1=0$. Unless $p_3=1$ or $q_3=1$, coordinate 2 gives $Q=1$ and coordinate 1 gives $Q\le(2\sqrt\alpha-1)^2$, both impossible as above. Here $S_1=0$ because $p_0=0$. Coordinate 1 gives $S_{32}=0$ directly. For coordinate 2, rows 0 and 1 of $S$ vanish, so $S\sigma=0$ kills the remaining skew block and again $S_{32}=0$.

\spTopic{Why the other rank-one sector cannot be pure}
Suppose $d=4$, $p_3=1$. The argument below uses the physical label $t$ and its image $a=gt$. Write $s_t(i)$ for the signs of the rank-one vector just described, choosing either orientation for each edge. On the support of $\rho_A$ all operators
$s_a(j)\epsilon(j,j+a)A_j A_{j+a}$ for $j\sim a$ agree, by equality in the squared norm of their average. Since both signs flip on reversing the pair, adjacent reflections commute on that support.

\subsubsection{The exceptional two-qubit sector}\label{app:sp-12.1}
For fixed $t,a$ and $gt=a$, we have $s_a(gi)=\lambda_g s_t(i)$ for $i\sim t$. Both signs $\lambda_g=\pm1$ occur because the stabilizer contains a swap of the vertices of $t$. By the agreement just proved, $L_{g,t}$ in Sec.~\ref{app:sp-7.1} acts on the product support as
\[
 \lambda_g\widetilde B_a\otimes\widetilde D_t,
 \qquad \widetilde D_t=\frac1B\sum_{i\sim t}s_t(i)\epsilon(i,i+t) C_iC_{i+t},
\]
where $\widetilde B_a$ is any common signed product on Alice's support. The definition of $L_{g,t}$ uses only the Pauli signs and also holds at $d=4$.
Since $\eta=0$, each of
$r A_a\otimes C_t\pm\delta\widetilde B_a\otimes\widetilde D_t$
preserves the product support. Indeed it acts by a scalar sign on every conditional range for its setting, and those ranges span the support. Adding proves that $A_a\otimes C_t$ preserves it, so each local reflection preserves the corresponding marginal support.

\spTopic{A contradiction on four vertices}
Adjacent reflections now commute on the entire restricted space. For four distinct vertices $a,b,c,d$, the common products imply
\[
 \epsilon(ac,bc)A_{ac}A_{bc}=\epsilon(ad,bd)A_{ad}A_{bd}.
\]
In particular $A_{ac}$ commutes with the disjoint reflection $A_{bd}$, since it is a signed product of $A_{bc},A_{ad},A_{bd}$ and the first two each commute with $A_{bd}$. All reflections therefore commute. Multiply the three displayed identities for the three choices of edge $ab,ac,ad$ at the fixed vertex $a$ of this four-vertex set. Every reflection occurs twice and cancels. The product of the six signs is $-1$. Indeed the signs from each of the three triangles at $a$ have opposite values, since
$\epsilon(ac,bc)=-\epsilon(ab,bc)$
by anticommutation and $ab=ac+bc$. This is a contradiction.

\spResult{Thus for every $n\ge2$, equality forces one endpoint into the constant sector. In particular $W=0$ and $e=rb+\delta Kb$. The vanishing of the first error vector alone would not have selected this sector at two qubits.}

\spTopic{Values for every number of qubits}
Together with Sections~\ref{app:sp-1}--\ref{app:sp-2} and~\ref{app:sp-9}--\ref{app:sp-11} this proves the score formula for all $n\ge1$. The ratio obeys $R_n^2=2-2/(2^n+2)$. It increases strictly from $\sqrt{3/2}$ toward $\sqrt2$. We next determine the minimum real outer marginal ranks at equality.

\subsection{Pauli commutation relations at equality}\label{app:sp-13}
\spResult{\textbf{Necessary condition.} For a product-source strategy attaining $Nr$ for $n\ge2$, one endpoint obeys the Pauli commutation relations on the support of its marginal. In particular its observables restrict to reflections on that support.}

\spTopic{Constant pair products at equality}
By Sections~\ref{app:sp-6}--\ref{app:sp-12} we must have $p_0=1$ or $q_0=1$, as well as $e=rb+\delta Kb$ and $M_2=\alpha$.
Assume $p_0=1$ and thus $q_0=\alpha$. One can exchange Alice and Charlie by replacing $g$ by $g^{-1}$ and relabeling Bob's outcomes. For $i\sim j$ write $P_iP_j=\mathrm i\,\epsilon(i,j)P_{i+j}$, with $\epsilon(i,j)=\pm1$. Define
\[
 B_a=\epsilon(i,i+a) A_i A_{i+a}\quad(i\sim a),\qquad
 D_t=\frac1B\sum_{i\sim t}\epsilon(i,i+t) C_iC_{i+t}.
\]
Here we use one representative product for $B_a$ in place of its average. All choices agree on the support of $\rho_A$. Indeed $p_0$ equals the average over $a$ of the squared Hilbert--Schmidt norm of the average of $\epsilon(i,i+a) A_i A_{i+a}\sqrt{\rho_A}$. This follows by expanding $\phi_A$ in the constant projection. Each summand is a unit vector, so equality forces agreement. Likewise $\mathop{\rm Av}_t\Tr(D_t\rho_C D_t^\mathsf T)=q_0$.

\spTopic{The marginal is preserved}
For each $g$ and $t\ne0$ set $a=gt$. On the range of $\sigma_{\ell|g}$ the relation $e=rb+\delta Kb$ gives
\[
 I=\mu_g(t)\chi_\ell(t)\,F_{g,t},\qquad
 F_{g,t}=r A_a\otimes C_t+\delta B_a\otimes D_t .
\]
This follows componentwise from the direct sum in Sec.~\ref{app:sp-2}, since $\mu_g(i)\mu_g(i+t)=\mu_g(t)\epsilon(i,i+t)\epsilon(gi,g(i+t))$ and the conditional ranges lie in the product support. Thus $F_{g,t}(\rho_A\otimes\rho_C)F_{g,t}^\mathsf T=\rho_A\otimes\rho_C$ after summing over $\ell$. Trace out Charlie and average over $g$ with $a$ fixed and $t=g^{-1}a$. The cross term vanishes since $\mathop{\rm Av}_t\Tr(C_t\rho_C D_t^\mathsf T)=0$. Indeed interchanging $t$ and $i+t$ preserves $\Tr(\rho_C C_{i+t}C_i C_t)$ by transposition and changes the sign of $\epsilon(i,i+t)$. Consequently
\[
 \rho_A=r^2 A_a\rho_A A_a+\delta^2\alpha B_a\rho_A B_a^\mathsf T .
\]
The coefficients are positive and sum to one. The two conjugates have the same Hilbert--Schmidt norm as $\rho_A$, so both equal $\rho_A$ by strict convexity. In particular $A_a$ preserves its support.

\spTopic{Commutation on the support}
Reversing the pair defining $B_a$ gives $A_iA_j=-A_jA_i$ when $i\sim j$. For $i\sim j$ the signs on the cyclic pairs of $(i,j,i+j)$ agree, so $B_i A_i=B_j A_j$ by moving one reflection past the other two. The graph is connected, hence $J_*=B_i A_i$ is independent of $i$, commutes with every $A_i$ and squares to $-I$. For distinct orthogonal $i,j$ choose $k$ neighboring both. Then $A_i=\pm J_* A_k A_{i+k}$ commutes with $A_j$ since both factors anticommute with $A_j$. This proves the claim. The support argument applies after the common dilation in Sec.~\ref{app:sp-2} and therefore also to the original observables.

\subsection{Equality forces a large real dimension}\label{app:sp-14}
\spResult{\textbf{Dimension theorem.} For $n\ge3$, in every attaining product-source strategy, up to exchanging the endpoints, the real marginal ranks are positive multiples of $2d$ and $d\,2^{d(d+1)/4}$, respectively. The same holds for $n=2$ with minimum ranks $8$ and $16$. Each pair of minima can be attained together. The statement applies separately to each attaining component of an input-independent mixture.}

\spTopic{A second Pauli system}
Use the notation of Sec.~\ref{app:sp-13} with $p_0=1$, and work on the real marginal supports $H_A,H_C$. At the identity setting choose the identity lift, relabeling the outcomes if necessary. Write $F_t=F_{\mathrm{id},t}$ and $F_0=I$. The ranges of $\sigma_{\ell|\mathrm{id}}$ span $H_A\otimes H_C$, since their sum is the product marginal. On each range $F_t$ acts by the character $\chi_\ell(t)$. Thus $F_t$ preserves this product support and
\[
 F_uF_v=F_{u+v}.
\]
For $t\ne0$, $B_t=J_*A_t$ on $H_A$. Since $J_*$ is orthogonal and squares to $-I$, the vectors $A_t x,B_t x$ are orthogonal for any unit $x\in H_A$. Taking their components in $F_t(x\otimes y)$ shows that $C_t,D_t$ preserve $H_C$. In particular these restrictions work even for the common dilations of Sec.~\ref{app:sp-2}, which leave marginal ranks unchanged.

Give $H_A$ its complex structure $\mathrm i=J_*$. In this structure all $A_t$ are complex-linear Hermitian reflections. We use the following elementary fact. On a complex space, $k$ pairs of Hermitian reflections with the commutation rules of the $k$ individual $X,Z$ pairs are unitarily equivalent to those pairs tensored with an identity. Indeed the mutually commuting $Z$ reflections have simultaneous sign eigenspaces, and the commuting $X$ reflections translate an orthonormal basis of the all-positive space to bases of all sign spaces. Thus $\dim_\RR H_A$ is divisible by $2d$.

On $H_A\otimes_\CC (H_C\otimes_\RR\CC)$, identified with the real product support equipped with complex structure $J_*\otimes I$, we now have
\[
 F_t=A_t\otimes T_t,\qquad T_t=r C_t+\mathrm i\delta D_t,\qquad T_0=A_0=I .
\]
Pair reversal gives $D_t^\mathsf T=-D_t$, so $T_t$ is Hermitian and $F_t^2=I$ gives $T_t^2=I$. Commutation of the $F_t$ implies $T_uT_v=\chi_u(v)T_vT_u$. Moreover $T_uT_v$ is proportional to $T_{u+v}$ by equality of the nonzero simple tensors in $F_uF_v=F_{u+v}$. Applying the fact above to $n$ generator pairs, then multiplying generators, gives a unitary $V$ such that
\[
 VT_vV^\dagger=\pm O_v,\qquad O_v=P_v\otimes I_M,\qquad \dim_\RR H_C=dM .
\]
The remaining phases are signs by Hermiticity. In the original real basis $T_v+\overline T_v=2r C_v$, so squaring gives $\{T_v,\overline T_v\}=2I/(d+1)$ for $v\ne0$. With $U=VV^\mathsf T$, a symmetric unitary, this becomes
\[
 \{O_v,U O_v^\mathsf T U^\dagger\}=2I/(d+1)\qquad (v\ne0).
\]

\spTopic{Extracting the symmetric Pauli coefficients}
Put $R_v=O_v U O_v^\mathsf T$ for every label, so $R_0=U$. Then
\[
 \frac{R_uR_v^\dagger+R_vR_u^\dagger}{2}
   =\frac{d\mathbf{1}_{u=v}+\chi_u(v)}{d+1}\,I .
\]
For $u=0$ this is the preceding identity or unitarity. Congruence by $O_u$ sends $R_w$ to $\chi_u(w)R_{u+w}$, since the phase of $P_uP_w$ squares to $\chi_u(w)$. This gives the general case. Put $m_S=d(d+1)/2$. For $a\in S$ define
\[
 G_a=\frac{\sqrt{m_S}}{d^2}\sum_v\vartheta(v)\chi_a(v)R_v .
\]
The coefficient functions $f_a(v)=\vartheta(v)\chi_a(v)$ are orthogonal of squared norm $d^2$ and satisfy $\sum_v\chi_u(v)f_a(v)=d f_a(u)$ by Sec.~\ref{app:sp-1}. Consequently
$G_aG_b^\dagger+G_bG_a^\dagger=2\mathbf{1}_{a=b}I$.
Expanding $U$ in the Pauli basis of its first factor shows $G_a=P_a\otimes U_a$, since $O_v(P_b\otimes X)O_v^\mathsf T=f_b(v)(P_b\otimes X)$. Each $U_a$ is unitary and symmetric, using $R_v^\mathsf T=R_v$ and $a\in S$.

\subsection{Divisibility and a matching construction}\label{app:sp-15}

\spTopic{A family of $k=m_S-1$ real reflections}
By a common unitary congruence on the multiplicity factor we may arrange $U_0=I$ while preserving the identities for the $G_a$. Indeed $x\mapsto U_0\overline x$ is an antiunitary involution, so its fixed real space has an orthonormal basis spanning $\CC^M$ over $\CC$ (decompose any vector into its fixed real and imaginary parts). In this basis the involution acts by ordinary conjugation.

For $a\in S^*=S\setminus\{0\}$ the relation with $G_0$ now gives $U_a^\dagger=-U_a$. Thus $U_a=\mathrm i H_a$ for real symmetric reflections $H_a$ on $\RR^M$. For distinct $a,b\in S^*$ their relations are
\[
 H_aH_b=-\chi_a(b)H_bH_a .
\]
For $n\ge3$ put $\Omega_{ab}=[a,b]$ over $\FF_2$ and let $\mathbf{1}$ be the column of $k$ ones. The alternating matrix of commutation exponents is
\[
 E=I+\mathbf{1}\mathbf{1}^\mathsf T+\Omega,\qquad
 E\mathbf{1}=0,\qquad E^2=I+\mathbf{1}\mathbf{1}^\mathsf T .
\]
Indeed $\sum_{a\in S^*}a=0$ and $\sum_{a\in S^*}aa^\mathsf T=0$ over $\FF_2$. To see this sum each coordinate monomial over all $2n$ bits after multiplying by the indicator $1+x\cdot z$ of $S$. The degree is at most four, so every monomial omits a bit and has even sum. These identities give $\Omega\mathbf{1}=0$ and $\Omega^2=0$. Hence $E$ has rank $k-1$ with radical spanned by $\mathbf{1}$.

The ordered product $J_H$ of the $k$ reflections is central by $E\mathbf{1}=0$. To see why it squares to $-I$, note that each label in $S^*$ has $d^2/4$ neighbors in $S^*$ by the character sum of Sec.~\ref{app:sp-1}, so the number of anticommuting pairs of reflections is
\[
 \binom{k}{2}-kd^2/8\equiv 1\pmod2 ,
\]
since $k\equiv 3\pmod4$ and $d^2/8$ is even. Thus $J_H$ gives $\RR^M$ a complex structure commuting with all $H_a$.

For a binary vector $w$ take the ordered product of the $H_a$ selected by $w$. Two such products have commutation sign $(-1)^{w^\mathsf T E w'}$. Choose representatives of a symplectic basis in the quotient by the radical of $E$. Each selected product is unitary with square $\pm I$ and can be made a Hermitian reflection by a scalar phase using $\mathrm i=J_H$. These $(k-1)/2$ pairs have the commutation rules of the individual Pauli generators. By Sec.~\ref{app:sp-14}, $2^{(k-1)/2}$ divides the complex dimension $M/2$. This proves $d\,2^{m_S/2}\mid\dim_\RR H_C$.

\spTopic{Attainment with these ranks}
Conversely, identify the quotient by the radical of $E$ with the standard $(k-1)$-dimensional symplectic space over $\FF_2$. Map each coordinate vector to its image in this space. The associated $(k-1)/2$-qubit Pauli matrices have precisely the prescribed commutation exponents $E_{ab}$. Their realifications give the required $H_a$ with $M=2^{m_S/2}$.

Use the construction of Sec.~\ref{app:sp-1} with $D=dM=d\,2^{m_S/2}$, replacing its $U,Z_0$ by
\[
 W_*=\sum_{a\in S^*}P_a\otimes H_a,\qquad
 U=\frac{I+\mathrm i W_*}{\sqrt{m_S}},\qquad
 Z_0=\exp\!\left(\frac{\mathrm i\theta_* W_*}{2\sqrt{k}}\right),
 \quad \theta_*=\arccos(1/\sqrt{m_S}).
\]
The summands of $W_*$ are real symmetric and anticommute pairwise, so $W_*^2=kI$ and $Z_0 Z_0^\mathsf T=U$. For $v\ne0$ this gives
\[
 \{O_v,U O_v^\mathsf T U^\dagger\}
 =\frac{\vartheta(v)}{m_S}\big(2I+\{W_*,O_vW_*O_v\}\big)
 =\frac{2\vartheta(v)}{m_S}\sum_{a\in S}\chi_v(a)I=\frac2{d+1}I .
\]
Thus $B_v=\Re(Z_0^\dagger O_v Z_0)$ still satisfies $B_v^2=r^2 I$, since $Z_0 B_v Z_0^\dagger=(O_v+U O_v^\mathsf T U^\dagger)/2$. The POVM and correlation calculation in Sec.~\ref{app:sp-1} apply unchanged. This attains $Nr$ with real maximally entangled links of dimensions $d\,2^{m_S/2}$ and $2d$, in the exchanged order.

\spTopic{Multiplicities of positive eigenvalues}
In fact the divisibilities hold separately on each eigenspace of a positive marginal eigenvalue. Alice's marginal commutes with the reflections and $J_*$. The product marginal commutes with $F_t$ since the latter acts as a scalar sign on every conditional range and is self-adjoint on the support. Thus $T_t$ commutes with Charlie's real marginal, and the same proof applies to each real eigenspace after complexification.

\subsection{The two smallest dimension pairs}\label{app:sp-16}
\spTopic{Two qubits}
The argument through the construction of $H_a$ in Sec.~\ref{app:sp-15} works at $n=2$. Identify a binary label with the matrix
$\left(\begin{smallmatrix}x_1&x_2\\z_2&z_1\end{smallmatrix}\right)$,
whose determinant is $x\cdot z$. The nine nonzero symmetric labels are rank-one matrices $u v^\top$ with nonzero binary two-vectors $u,v$. Two distinct labels commute exactly when the determinant of their sum is zero, i.e. when they share a row or column of this $3\times3$ array.

Index rows and columns by residues modulo three. The bijection $(i,j)\mapsto(i+j,i-j)$ interchanges sharing an index and differing in both. Consequently the required commutation signs $-\chi_a(b)$ are those of these same nine real Pauli matrices after this permutation. They include two generator pairs, so $4\mid M$ by complexification and the generator argument of Sec.~\ref{app:sp-14}. Conversely the permuted real Paulis realize $M=4$. The construction with $W_*$ gives the minimum ranks $8,16$.

\spTopic{One qubit}
Use the residual notation with $t=1/2$, $u=3/2$, $s=\sqrt{3/2}$ and $\alpha=3/4$. The triangle proof gives $G=0$ in the residual identities of Sec.~\ref{app:sp-6}, which require only~\eqref{eq:sp-B} and $M_1=0$. Hence $\eta=0$ and $K^2 b=3b/4$. Expanding the last relation gives
$X_jX_iX_j\psi+X_kX_iX_k\psi=X_i\psi$
for the three distinct labels. For each fixed label at each endpoint, let $a_0$ be its reflection acting on $\sqrt{\rho_A}$ and $a_1,a_2$ its two conjugates by the other reflections acting on $\sqrt{\rho_A}$. Use $c_0,c_1,c_2$ at Charlie. The identity gives
\[
 a_1\otimes c_1+a_2\otimes c_2=a_0\otimes c_0
 =a_1\otimes c_2+a_2\otimes c_1
\]
as the permutations allow both matchings and the conditional ranges span the product support. Thus $a_1=a_2$ or $c_1=c_2$. The two matchings occur for every fixed pair of labels $a,t$ with $gt=a$. If $a_1\ne a_2$ for even one Alice label, then $c_1=c_2$ for every Charlie label. Thus, after exchange if needed, Alice has coincident conjugates for each label. They equal the original vector up to sign by the tensor identity and unit norms. The signs are the same for all labels, by multiplying on the left by the conjugating reflection and comparing the pair in reverse order.

For $d=2$ define $p_0,q_0$ directly by the averaged squared norms in Sec.~\ref{app:sp-13}. For a negative sign Alice's two signed products per label agree, so $p_0=1$. Then $L_{g,t}=B_{gt}\otimes D_t$ on the product support, so $q_0=M_2=3/4$. Section~\ref{app:sp-13} gives support preservation. The three anticommuting reflections force a multiple of four as below. If positive, Alice's reflections commute on her support. Here $L_{g,t}$ is the product of Alice's two other reflections tensored with half the anticommutator of Charlie's other two, times the parity sign of $g$. Both parities occur at fixed $gt$. As in Sec.~\ref{app:sp-12.1}, the sum of the two operators preserving the product support proves that each reflection preserves its marginal support.

\subsubsection{One qubit with a commuting endpoint}\label{app:sp-16.1}
Restrict to a common eigenvector of Alice. Write $T_i=\{C_j,C_k\}/2$ for cyclic $i,j,k$, $r=\sqrt{2/3}$ and $\delta=2/3$. The operators $F_i^\pm=rC_i\pm\delta T_i$ are commuting reflections for each fixed choice of sign. Indeed, for each setting $g$, $\eta=0$ makes the signed operators diagonal on the spanning conditional ranges, with scalar signs there. Restricting to Alice's eigenvector and absorbing its signs leaves the common sign equal to the parity of $g$ times the product of the three eigenvalues. Hence both choices occur.

Squaring both signs gives $T_i^2=3I/4$. Put $D_i=2T_i/\sqrt3$. Adding the commutation equations for the two signs gives
$[D_i,D_j]=-2[C_i,C_j]$.
For reflections $C_i,C_j$, $[C_i,C_j]^2=\{C_i,C_j\}^2-4I=-I$.
Thus $[D_i,D_j]^2=-4I$, so $\{D_i,D_j\}=0$. Three real symmetric anticommuting reflections give a rank divisible by four. Their product is a commuting complex structure and the first two form a Pauli pair in that structure.

\spTopic{Attaining ranks one and four}
For clarity, the following is an explicit realization. On two real qubits take
\[
 D_1=X\otimes I,\quad D_2=Z\otimes I,\quad D_3=Y\otimes Y,\quad
 J=D_1D_2D_3,\quad S=(XZ)\otimes X.
\]
The real skew matrix $S$ squares to $-I$ and anticommutes with each $D_i$. Put $S_i=\exp(2\pi(i-1)J/3)S$ and $C_i=S_iD_i$ for $i=1,2,3$. These $C_i$ are real symmetric reflections. For cyclic $i,j,k$ direct multiplication gives
\[
 C_iC_j=-D_iD_j/2+\sqrt3D_k/2,\qquad
 C_i D_j+D_i C_j=\sqrt3 C_k.
\]
Indeed $C_iC_j=\exp(-2\pi J/3)D_iD_j$ and $D_iD_j=JD_k$. Hence
$F_i^\pm=r C_i\pm D_i/\sqrt3$ are reflections with
$F_i^\pm F_j^\pm=\pm F_k^\pm$.

Alice returns $+1$ on a one-dimensional space. Bob shares a maximally entangled real state of dimension four with Charlie. At setting $g$ he jointly measures $F_i^{\operatorname{sgn}(g)}$ and labels the joint signs as $\mu_g(i)\chi_t(i)$, since their product is $\operatorname{sgn}(g)$. Each signed contribution after summing outcomes equals $\Tr(F_i^{\operatorname{sgn}(g)} C_i)/4=r$, because $C_i$ anticommutes with $D_i$. This attains $\sqrt6$ with ranks $1,4$, in agreement with Table~\otherref{tab:f3-dimensions}.

\clearpage
\subsection{Integer seeds for the three-qubit Gram matrix}\label{app:sp-seeds}
Each index gives the row type and its labels. Type $0$ has no label. Extend the $104$ entries by simultaneous $G$-action on $(i,j)$ and by transposition. All other entries of $H$ vanish.
\par\medskip
\begingroup\centering
\fontsize{8.6}{10.5}\selectfont
\renewcommand{\arraystretch}{0.96}
\setlength{\tabcolsep}{4pt}
\resizebox*{!}{0.858\textheight}{\begin{tabular*}{\linewidth}{@{\extracolsep{\fill}}llr@{\hspace{20pt}}llr@{}}
\toprule
$i$ & $j$ & $H_{ij}$ & $i$ & $j$ & $H_{ij}$\\
\midrule
$(0)$ & $(0)$ & $49285342923264$ & $(2,1,8)$ & $(2,10,5)$ & $58786560$\\
$(0)$ & $(1,1)$ & $-2514820276224$ & $(2,1,8)$ & $(2,10,9)$ & $-122472$\\
$(0)$ & $(2,1,8)$ & $-10643392224$ & $(2,1,8)$ & $(2,10,13)$ & $-64052856$\\
$(0)$ & $(3,1,8)$ & $2462894208$ & $(2,1,8)$ & $(2,10,16)$ & $-54622512$\\
$(0)$ & $(4,1,8)$ & $397167840$ & $(2,1,8)$ & $(2,10,24)$ & $41150592$\\
$(0)$ & $(5,1,8)$ & $-1668558528$ & $(2,1,8)$ & $(2,11,8)$ & $-80096688$\\
$(1,1)$ & $(1,1)$ & $12846154521600$ & $(2,1,8)$ & $(2,11,12)$ & $-11512368$\\
$(1,1)$ & $(1,2)$ & $-18752912640$ & $(2,1,8)$ & $(2,11,25)$ & $27433728$\\
$(1,1)$ & $(1,8)$ & $-91936425600$ & $(2,1,8)$ & $(3,1,8)$ & $782449032$\\
$(1,1)$ & $(2,1,8)$ & $-102422449728$ & $(2,1,8)$ & $(3,1,9)$ & $-315732816$\\
$(1,1)$ & $(2,2,16)$ & $2704181760$ & $(2,1,8)$ & $(3,1,10)$ & $-221184432$\\
$(1,1)$ & $(2,2,24)$ & $-1194705504$ & $(2,1,8)$ & $(3,1,11)$ & $-53152848$\\
$(1,1)$ & $(2,8,1)$ & $-399993552$ & $(2,1,8)$ & $(3,3,10)$ & $-37816856$\\
\addlinespace[3pt]
$(1,1)$ & $(2,8,3)$ & $-2486163888$ & $(2,1,8)$ & $(3,8,1)$ & $39366288$\\
$(1,1)$ & $(2,8,9)$ & $74249370864$ & $(2,1,8)$ & $(3,10,3)$ & $-115000000$\\
$(1,1)$ & $(2,8,11)$ & $2378651184$ & $(2,1,8)$ & $(4,1,8)$ & $712284864$\\
$(1,1)$ & $(3,1,8)$ & $816888240$ & $(2,1,8)$ & $(4,1,9)$ & $-378928368$\\
$(1,1)$ & $(3,8,1)$ & $-189219240$ & $(2,1,8)$ & $(4,1,10)$ & $-116838288$\\
$(1,1)$ & $(3,8,3)$ & $26331480$ & $(2,1,8)$ & $(4,1,11)$ & $137903472$\\
$(1,1)$ & $(3,8,9)$ & $-4267303200$ & $(2,1,8)$ & $(4,3,10)$ & $-17500000$\\
$(1,1)$ & $(3,8,11)$ & $-73483200$ & $(2,1,8)$ & $(4,8,1)$ & $19683144$\\
$(1,1)$ & $(4,1,8)$ & $-1804012560$ & $(2,1,8)$ & $(4,10,3)$ & $-54683144$\\
$(1,1)$ & $(4,8,1)$ & $-70727580$ & $(2,1,8)$ & $(5,1,8)$ & $642120696$\\
$(1,1)$ & $(4,8,3)$ & $139924260$ & $(2,1,8)$ & $(5,1,9)$ & $-442123920$\\
$(1,1)$ & $(4,8,9)$ & $-1872480060$ & $(2,1,8)$ & $(5,1,10)$ & $-12492144$\\
$(1,1)$ & $(4,8,11)$ & $13778100$ & $(2,1,8)$ & $(5,1,11)$ & $328959792$\\
\addlinespace[3pt]
$(1,1)$ & $(5,1,8)$ & $-4424913360$ & $(2,1,8)$ & $(5,3,10)$ & $2816856$\\
$(1,1)$ & $(5,8,1)$ & $47764080$ & $(2,1,8)$ & $(5,10,3)$ & $5633712$\\
$(1,1)$ & $(5,8,3)$ & $253517040$ & $(3,1,8)$ & $(3,1,8)$ & $208202400$\\
$(1,1)$ & $(5,8,9)$ & $522343080$ & $(3,1,8)$ & $(3,1,9)$ & $-58786560$\\
$(1,1)$ & $(5,8,11)$ & $101039400$ & $(3,1,8)$ & $(3,1,10)$ & $-6123600$\\
$(2,1,8)$ & $(2,1,8)$ & $13482896337$ & $(3,1,8)$ & $(3,1,11)$ & $45314640$\\
$(2,1,8)$ & $(2,1,9)$ & $-2484222048$ & $(3,1,8)$ & $(4,1,8)$ & $56337120$\\
$(2,1,8)$ & $(2,1,10)$ & $264049632$ & $(3,1,8)$ & $(4,1,9)$ & $-9797760$\\
$(2,1,8)$ & $(2,1,11)$ & $3241588896$ & $(3,1,8)$ & $(4,1,10)$ & $-7348320$\\
$(2,1,8)$ & $(2,2,16)$ & $27433728$ & $(3,1,8)$ & $(4,1,11)$ & $8573040$\\
$(2,1,8)$ & $(2,2,17)$ & $-45804528$ & $(3,1,8)$ & $(5,1,8)$ & $-95528160$\\
$(2,1,8)$ & $(2,2,24)$ & $-68400612$ & $(3,1,8)$ & $(5,1,9)$ & $39191040$\\
$(2,1,8)$ & $(2,2,25)$ & $24433164$ & $(3,1,8)$ & $(5,1,10)$ & $-8573040$\\
\addlinespace[3pt]
$(2,1,8)$ & $(2,3,8)$ & $25351704$ & $(3,1,8)$ & $(5,1,11)$ & $-28168560$\\
$(2,1,8)$ & $(2,3,9)$ & $-45192168$ & $(4,1,8)$ & $(4,1,8)$ & $79606800$\\
$(2,1,8)$ & $(2,3,10)$ & $1047506589$ & $(4,1,8)$ & $(4,1,9)$ & $-56337120$\\
$(2,1,8)$ & $(2,3,12)$ & $17513496$ & $(4,1,8)$ & $(4,1,10)$ & $-13471920$\\
$(2,1,8)$ & $(2,3,13)$ & $-97610184$ & $(4,1,8)$ & $(4,1,11)$ & $14696640$\\
$(2,1,8)$ & $(2,8,1)$ & $1810899423$ & $(4,1,8)$ & $(5,1,8)$ & $102876480$\\
$(2,1,8)$ & $(2,8,3)$ & $17513496$ & $(4,1,8)$ & $(5,1,9)$ & $-102876480$\\
$(2,1,8)$ & $(2,8,9)$ & $-35271936$ & $(4,1,8)$ & $(5,1,10)$ & $-19595520$\\
$(2,1,8)$ & $(2,8,11)$ & $-72748368$ & $(4,1,8)$ & $(5,1,11)$ & $20820240$\\
$(2,1,8)$ & $(2,9,3)$ & $-67482072$ & $(5,1,8)$ & $(5,1,8)$ & $301281120$\\
$(2,1,8)$ & $(2,9,8)$ & $-86955120$ & $(5,1,8)$ & $(5,1,9)$ & $-244944000$\\
$(2,1,8)$ & $(2,9,10)$ & $-70298928$ & $(5,1,8)$ & $(5,1,10)$ & $-30618000$\\
$(2,1,8)$ & $(2,10,3)$ & $284113755$ & $(5,1,8)$ & $(5,1,11)$ & $69809040$\\
\bottomrule
\end{tabular*}}\par
\endgroup
\clearpage
\subsection{Optimality against white noise for the Pauli reference behavior}\label{app:sp-white-noise}

Let $x,z\in L^*$ denote the two endpoint inputs, $g\in G$ Bob's input and $t\in L$ his outcome. With the tensor-product Pauli corrections $P_t$ and $V_t=U_gP_t$, the overlap in the coefficient rule of Sec.~\ref{app:ratio-weyl} is
\begin{equation}\label{eq:sp-overlap}
 s(x,g,z,t):=\frac1d\Tr(P_x V_t P_z V_t^\dagger)
 =\delta_{x,gz}\,\mu_g(z)\chi_t(z).
\end{equation}
Indeed $P_tP_zP_t=\chi_t(z)P_z$, and the Pauli strings are orthogonal in normalized trace. Averaging $x,z$ independently and uniformly contributes $1/N^2$. The prefactor $N$ in the overlap rule therefore gives the score $\mathcal F_n/N$ for uniform $g$.

In the complex strategy of Sec.~\ref{app:sp-1}, Bob's outcomes are uniform. Conditional on $t$, the two outer systems are maximally entangled, so each binary marginal is unbiased and the correlation is $s(x,g,z,t)$. This fixes the entire reference behavior, including the inputs $x\ne gz$. Write
\begin{equation}\label{eq:sp-white-line}
 p_*(a,t,c\mid x,g,z)=\frac{1+ac\,s(x,g,z,t)}{4d^2},\qquad
 p_{\mathrm u}(a,t,c\mid x,g,z)=\frac{1}{4d^2},\qquad
 p_\nu=\nu p_*+(1-\nu)p_{\mathrm u},\quad 0\le\nu\le1 .
\end{equation}

\spResult{\textbf{White-noise threshold.}
In the real model of Eq.~\othereqref{eq:sources}, $p_\nu$ is attainable if and only if $\nu\le r_d$. In fact, independent sources suffice throughout this interval. Every linear functional $W$ of the full probability table with $W[p_{\mathrm u}]=0$ and $W[p_*]=1$ satisfies
\begin{equation}\label{eq:sp-white-opt}
 \beta_{\RR}(W)\ \ge\ r_d\ =\ \beta_{\RR}(\mathcal F_n/N).
\end{equation}}

\spTopic{Proof}
Since $\mathcal F_n[p_\nu]/N=\nu$, Eq.~\eqref{eq:sp-summary} excludes $\nu>r_d$. To reach the boundary, start with the finite real strategy of Sec.~\ref{app:sp-1}. For every $g,z,t$ it has
\[
 \langle A_{gz}E_{t|g} C_z\rangle=\mu_g(z)\chi_t(z)\,\frac{r_d}{d^2}.
\]
We can keep all these correlations while removing any extra information in the other probabilities. Let the left source send a uniform classical label $u\in L$ to Alice and Bob, and the right source send an independent uniform label $v\in L$ to Bob and Charlie. These finite labels can be stored in orthogonal real states. Relabel the three outputs by
\[
 a\longmapsto a\chi_u(x),\qquad
 t\longmapsto t+g^{-1}u+v,\qquad
 c\longmapsto c\chi_v(z).
\]
For fixed inputs, expand the output probabilities in the characters $a^i c^j\chi_w(t)$, with $i,j\in\{0,1\}$ and $w\in L$. Each character acquires the factor $\chi_u(ix+gw)\chi_v(jz+w)$. Averaging over the two independent labels kills it unless $ix=gw$ and $jz=w$. Since $x,z\ne0$, only the constant survives for $x\ne gz$. For $x=gz$ the sole additional character is $ac\,\chi_z(t)$, whose expectation is
\[
 \sum_{t\in L}\chi_z(t)\langle A_{gz}E_{t|g}C_z\rangle=\mu_g(z)r_d .
\]
Fourier inversion now gives exactly $p_{r_d}$ in Eq.~\eqref{eq:sp-white-line}. Replacing Alice's recorded outcome by an independent fair coin with probability $1-\nu/r_d$ produces every smaller visibility. Finally $W[p_{r_d}]=r_d$ proves Eq.~\eqref{eq:sp-white-opt}.

The optimality statement fixes the reference behavior and the uniform noise in Eq.~\eqref{eq:sp-white-line}. A common attenuation of the scored correlators alone need not fix the remaining entries of the probability table.
\clearpage
\twocolumngrid

\onecolumngrid
\section{Real simulation and the two-source bound}\label{app:ratio-sim}

We prove the sharp bound of Sec.~\otherref{sec:sharp-ratio} of the main paper for linear combinations of the correlators in Eq.~\othereqref{eq:correlator}. Sections~\ref{app:ratio-weyl} and \ref{app:ratio-cert} establish optimality. Section~\ref{app:ratio-strict} separates the universal visibility from the visibility possible for each fixed strategy.

\subsection{Setting and statements}\label{ratio:sec:strategies}
\begin{figure}[htbp]
\centering
\includegraphics[width=.83\linewidth]{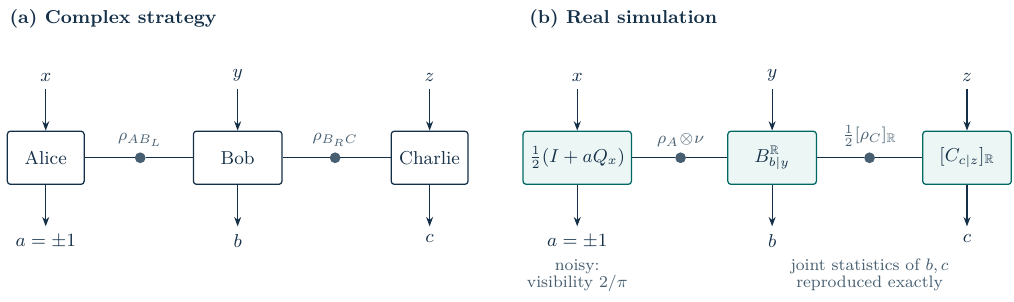}
\caption{(a) The network. Dots are sources, labeled by the states that they emit. (b) The real simulation of this section. The two sources emit real purifications of the indicated marginals. Alice holds an ancilla in a state $\nu$ and measures a real observable $Q_x$. Charlie's matrices are replaced by real matrices of twice the size, see \eqref{ratio:eq:realification}.}
\label{ratio:fig:network}
\end{figure}

Two independent sources feed three parties, as in Figure~\ref{ratio:fig:network}(a). The first source sends a state $\rho_{AB_L}$ to Alice and Bob, the second a state $\rho_{B_RC}$ to Bob and Charlie. The parties receive inputs $x,y,z$ and return outputs $a,b,c$. All alphabets are finite, and $a\in\{+1,-1\}$. In the literature on network nonlocality this is the bilocal, or entanglement swapping, scenario \cite{Branciard2012,Tavakoli2022}.

\noindent\textbf{Strategy.}
Let $\raF$ be $\raR$ or $\raC$. A \emph{strategy over $\raF$} consists of finite-dimensional Hilbert spaces $\raHH_A,\raHH_{B_L},\raHH_{B_R},\raHH_C$ over $\raF$, of density operators $\rho_{AB_L}$ on $\raHH_A\otimes\raHH_{B_L}$ and $\rho_{B_RC}$ on $\raHH_{B_R}\otimes\raHH_C$, and of a measurement for every input: $\{A_{a|x}\}_a$ on $\raHH_A$, $\{B_{b|y}\}_b$ on $\raHH_{B_L}\otimes\raHH_{B_R}$ and $\{C_{c|z}\}_c$ on $\raHH_C$. A measurement is a family of positive semidefinite operators with sum $I$ (a POVM). Its \emph{behavior} is
\begin{equation}\label{ratio:eq:behaviour}
 p(a,b,c|x,y,z)=\ratr\big[(\rho_{AB_L}\otimes\rho_{B_RC})\,(A_{a|x}\otimes B_{b|y}\otimes C_{c|z})\big].
\end{equation}
A strategy over $\raR$ is called real, a strategy over $\raC$ complex.

All states and effects in a real strategy are real symmetric matrices in orthonormal bases. We use the ordinary tensor product over the field in question. In the notation of the main text, $B_{b|y}=E_{b|y}$. We first work with one product component of Eq.~\othereqref{eq:sources}. Shared classical randomness independent of the inputs can be restored by mixing the simulations of the components.

Write $A_x=A_{+1|x}-A_{-1|x}$. This is a Hermitian contraction, that is, a Hermitian operator with $\ranorm{A_x}\le1$. Conversely, every Hermitian contraction $A_x$ defines a binary measurement with the effects $\frac12(I\pm A_x)$. If Charlie's outcome is binary too, $C_z$ is defined in the same way.

Let $c\in\{+1,-1\}$ as well. For real weights $w_{xyzb}$ consider
\begin{equation}\label{ratio:eq:witness}
 F=\sum_{x,y,z,b}w_{xyzb}\,\racorr{A_xB_{b|y}C_z},\qquad
 \racorr{A_xB_{b|y}C_z}=\sum_{a,c=\pm1}ac\;p(a,b,c|x,y,z).
\end{equation}
We call such a functional a \emph{correlation witness}. The outcomes of Alice and Charlie enter only through their product $ac$, and Bob's outcome $b$ takes any finite number of values. Let $\beta_\raF(F)$ be the supremum of $F$ over all strategies over $\raF$, of any finite dimension. We call $\beta_\raC(F)$ the \emph{complex bound} and $\beta_\raR(F)$ the \emph{real bound} of the witness. The suprema need not be attained. We have $\beta_\raF(F)\ge0$, because Alice may ignore her system and toss a fair coin. A value above $\beta_\raR(F)$ refutes real quantum theory in this network.

Throughout,
\begin{equation}\label{ratio:eq:v}
 v:=\frac2\pi=0.63661\ldots,\qquad \ravb:=1-v=0.36338\ldots
\end{equation}

\begin{ratheorem}[Sharp two-source ratio]\label{ratio:thm:ratio}
Every correlation witness satisfies $\beta_\raC(F)\le\frac\pi2\,\beta_\raR(F)$, and the constant is optimal. In fact
\[
 \sup_F\,\frac{\beta_\raC(F)}{\beta_\raR(F)}=\frac\pi2 ,
\]
where the supremum is over all correlation witnesses with $\beta_\raR(F)>0$.
\end{ratheorem}

The two halves of the theorem follow from two results that are of independent interest. The first concerns the complete behavior.

\begin{ratheorem}[Real simulation]\label{ratio:thm:simulation}
Let $p$ be the behavior of a complex strategy, where $a\in\{\pm1\}$ and where $b$ and $c$ take any finite number of values. For every $\varepsilon>0$ there is a real strategy with a behavior $p_\raR$ such that, for all $a,b,c,x,y,z$,
\begin{equation}\label{ratio:eq:simulation}
 \Big|\,p_\raR(a,b,c|x,y,z)-\big[\,v\,p(a,b,c|x,y,z)+(1-v)\,\tfrac12\,p(b,c|y,z)\big]\Big|\le\varepsilon .
\end{equation}
Here $p(b,c|y,z)=\sum_ap(a,b,c|x,y,z)$, which does not depend on $x$. The simulation may be chosen so that $p_\raR(b,c|y,z)=p(b,c|y,z)$ exactly. The visibility $v=2/\pi$ cannot be replaced by a larger number.
\end{ratheorem}

This theorem states an approximation result. The target replaces Alice's outcome by a fair coin with probability $1-v$ and keeps the joint statistics of Bob and Charlie fixed. Sec.~\ref{ratio:sec:interior} strengthens the approximation to equality for every fixed finite-dimensional strategy. The upper bound on the ratio needs only the approximation.

\begin{ratheorem}[Witnesses that approach the sharp ratio]\label{ratio:thm:sharp}
For every even $d\ge2$ let ${F_d^{\mathrm{Weyl}}}$ be the correlation witness \eqref{ratio:eq:Fd}, which has finitely many inputs and $d^2$ outcomes at Bob. Then
\[
 \beta_\raC({F_d^{\mathrm{Weyl}}})=1,\qquad \beta_\raR({F_d^{\mathrm{Weyl}}})\ge\frac2\pi,\qquad \lim_{d\to\infty}\beta_\raR({F_d^{\mathrm{Weyl}}})=\frac2\pi .
\]
\end{ratheorem}

\begin{raProof}[Proof of Theorem~\ref{ratio:thm:ratio} from Theorems~\ref{ratio:thm:simulation} and \ref{ratio:thm:sharp}]
Multiply the bracket in \eqref{ratio:eq:simulation} by $ac$ and sum over $a,c=\pm1$. The second term cancels, and $v\,\racorr{A_xB_{b|y}C_z}$ remains. So for every complex strategy with the value $F_\raC$ there are real strategies whose values converge to $vF_\raC$. Taking the supremum over complex strategies gives
\begin{equation}\label{ratio:eq:universal}
 \beta_\raR(F)\ \ge\ \frac2\pi\,\beta_\raC(F)\qquad\text{for every correlation witness.}
\end{equation}
By Theorem~\ref{ratio:thm:sharp} the ratio $\beta_\raC({F_d^{\mathrm{Weyl}}})/\beta_\raR({F_d^{\mathrm{Weyl}}})$ tends to $\pi/2$.
\end{raProof}

The last statement of Theorem~\ref{ratio:thm:simulation} follows in the same way. If \eqref{ratio:eq:simulation} were true for all complex strategies with a visibility $V>2/\pi$ in place of $v$, then $\beta_\raR(F)\ge V\beta_\raC(F)$ would hold for all correlation witnesses, in contradiction to Theorem~\ref{ratio:thm:sharp}.

For experiments the two theorems have the following meaning. Let $0\le V\le1$. We say that a behavior $p_V$ is obtained from $p$ by reducing the visibility of Alice's outcome to $V$ if this outcome is replaced by a fair coin with probability $1-V$, that is, $p_V(a,b,c|x,y,z)=V\,p(a,b,c|x,y,z)+(1-V)\,\frac12\,p(b,c|y,z)$.

\begin{racorollary}[Critical visibility]\label{ratio:cor:visibility}
\textup{(a)} For $V\le 2/\pi$, every $p_V$ from a finite-dimensional complex strategy lies in the closure of the finite-dimensional real behaviors. In particular no continuous statistic separates it from those behaviors by a positive margin.
\textup{(b)} If $V>2/\pi$, then for every sufficiently large even $d$ the optimal complex strategy for ${F_d^{\mathrm{Weyl}}}$ still exceeds the real bound of ${F_d^{\mathrm{Weyl}}}$ after the visibility of Alice's outcome has been reduced to $V$.
\end{racorollary}
\begin{raProof}
(a) By Theorem~\ref{ratio:thm:simulation} there are real strategies whose behaviors converge to $p_v$ with $v=2/\pi$. In these strategies Alice replaces her outcome by a fair coin with the probability $1-V/v$. The resulting behaviors converge to $p_V$. (b) The value of a correlation witness is multiplied by $V$. The optimal complex strategy reaches ${F_d^{\mathrm{Weyl}}}=1$, see Proposition~\ref{ratio:prop:complex}, so $V$ remains, and $\beta_\raR({F_d^{\mathrm{Weyl}}})\to2/\pi<V$.
\end{raProof}

\noindent\textbf{Refinements.} Three further statements will be useful.
\begin{itemize}
 \item Sec.~\ref{ratio:sec:haarrate} gives a real strategy whose Haar mean is $2/\pi+1/(2d)+O(\log d/d^2)$. Every admissible finite input law permits at least this mean.
 \item Sec.~\ref{ratio:sec:strict} proves that for each fixed number $r$ of Alice inputs there is a constant $\delta_r>0$ with $\beta_\raR(F)\ge(v+\delta_r)\beta_\raC(F)$. The same holds at Charlie by symmetry. Thus no finite correlation witness attains the supremum, even when its complex bound is not attained.
 \item Sec.~\ref{ratio:sec:interior} proves that each fixed finite-dimensional complex behavior has a real simulation at some visibility strictly above $v$. The visibility can depend on the behavior. There is no single larger visibility that works for all behaviors.
\end{itemize}

\subsubsection{Origin of the constant}\label{ratio:sec:origin}

Both directions rest on the same integral. Let $D$ be a reflection that Alice measures in a complex strategy. In the simulation we use the real part $\frac12(D+\bar D)$, where the complex conjugation may refer to any orthonormal basis of a larger space. The modulus of this matrix has the eigenvalues $|\cos(\theta/2)|$, where $e^{\raii\theta}$ are the eigenvalues of the unitary $D\bar D$. In the simulation Alice chooses the basis in such a way that $D$ and its conjugate become free in the limit of their moments in the enlarged state. If her outcome is unbiased, the corresponding limiting spectral measure of $\theta$ is uniform, and she keeps the fraction
\begin{equation}\label{ratio:eq:origin}
 \frac1{2\pi}\int_0^{2\pi}\Big|\cos\frac\theta2\Big|\,d\theta=\frac2\pi
\end{equation}
of the correlation. Biased outcomes need an additional argument, but the fraction is the same. In the sharpness proof the inputs are random reflections $D$ in a large dimension. Then $D$ and $\bar D$ are nearly free from the start, and the local test in Sec.~\ref{ratio:sec:signs} bounds the response to a reflection by a phase average, up to a vanishing error. This gives the same constant as an upper bound.

\subsubsection{Conventions}

\textbf{Matrices.} Traces $\ratr$ are unnormalized, and $\ratr_X$ is the partial trace over the system $X$. For matrices of size $m$ we write $\tau$ or $\tau_m=\frac1m\ratr$ for the normalized trace. $\ranorm\cdot$ is the operator norm, $\ranorm X_1=\ratr|X|$ the trace norm, $\ranorm X_2=(\ratr X^\dagger X)^{1/2}$ the Hilbert--Schmidt norm, and $\ranorm X_\tau=\tau(X^\dagger X)^{1/2}$ the normalized Hilbert--Schmidt norm. $X\preceq Y$ means that $Y-X$ is positive semidefinite, and $X\prec Y$ that it is positive definite. An operator on one tensor factor also stands for its extension by the identity. For real $x$ we put $x_+=\max(x,0)$ and $x_-=\max(-x,0)$, and $X_\pm$ is defined accordingly for Hermitian $X$.

\textbf{Reflections and real parts.} A \emph{reflection} is a Hermitian operator $D$ with $D^2=I$. A bar over a matrix denotes the entrywise complex conjugate, and $\rareal X=\frac12(X+\bar X)$ is the entrywise real part. A Hermitian matrix $X$ is \emph{purely imaginary} if $\bar X=-X$. The number $\ravb$ is defined in \eqref{ratio:eq:v}, here the bar is only a part of the name.

\textbf{Errors.} In Secs.~\ref{app:ratio-weyl} and \ref{app:ratio-cert}, $o(1)$ stands for a quantity with $|o(1)|\le\varepsilon_d$, where $\varepsilon_d\to0$ as $d\to\infty$ through even numbers. The sequence $\varepsilon_d$ may depend on parameters that are named. It never depends on the strategy, that is, on its dimensions, states and measurements. In matrix inequalities $o(1)$ stands for $o(1)I$. The notation $O_n(1/d)$ means a bound $C_n/d$ in the same sense.

\textbf{Notation.} Table~\ref{ratio:tab:notation1} collects notation for the simulation. Table~\ref{ratio:tab:notation2} gives the notation for the sharpness proof, where some letters are reused.

\subsection{Preliminaries}\label{ratio:sec:prelim}

\subsubsection{Conditional operators}

For a strategy over $\raF$ put
\begin{equation}\label{ratio:eq:assemblage}
 \sigma_{b|y}=\ratr_{B_LB_R}\big[(\rho_{AB_L}\otimes\rho_{B_RC})\,(I\otimes B_{b|y}\otimes I)\big].
\end{equation}
This operator on $\raHH_A\otimes\raHH_C$ is the unnormalized state of Alice and Charlie after Bob has obtained $b$ for the input $y$. In the literature on quantum steering such a family is called an assemblage \cite{Cavalcanti2017,Uola2020}.

\begin{ralemma}\label{ratio:lem:assemblage}
\textup{(a)} The operators \eqref{ratio:eq:assemblage} are positive semidefinite, they satisfy $\sum_b\sigma_{b|y}=\rho_A\otimes\rho_C$ for every $y$, where $\rho_A$ and $\rho_C$ are the marginals of the two sources, and
\begin{equation}\label{ratio:eq:psigma}
 p(a,b,c|x,y,z)=\ratr\big[\sigma_{b|y}\,(A_{a|x}\otimes C_{c|z})\big].
\end{equation}
\textup{(b)} Conversely, let $\rho_A,\rho_C$ be density operators over $\raF$ and let $\sigma_{b|y}\succeq0$ be operators over $\raF$ with $\sum_b\sigma_{b|y}=\rho_A\otimes\rho_C$ for every $y$. Then there are two sources and measurements of Bob, all over $\raF$, that produce these $\sigma_{b|y}$ through \eqref{ratio:eq:assemblage}.
\end{ralemma}
\begin{raProof}
Part (a) follows from the definitions and from $\sum_bB_{b|y}=I$. For (b) take the spectral decompositions $\rho_A=\sum_kr_k\raket k\rabra k$ and $\rho_C=\sum_ls_l\raket l\rabra l$ with $r_k,s_l>0$. Over $\raR$ the eigenvectors can be chosen real. Let the sources emit the purifications $\sum_k\sqrt{r_k}\,\raket k_A\raket k_{B_L}$ and $\sum_l\sqrt{s_l}\,\raket l_{B_R}\raket l_C$, where Bob's two spaces are spanned by the vectors $\raket k$ and $\raket l$ that occur here. Put $\rho=\rho_A\otimes\rho_C$, take its inverse on its support, and let
\[
 B_{b|y}=\big(\rho^{-1/2}\sigma_{b|y}\,\rho^{-1/2}\big)^{\raT},
\]
where the transpose refers to the product eigenbasis. Since $0\preceq\sigma_{b|y}\preceq\rho$, the support of $\sigma_{b|y}$ is contained in that of $\rho$. So the $B_{b|y}$ are positive semidefinite and sum to the identity on $\raHH_{B_L}\otimes\raHH_{B_R}$. If $\raket\psi$ is the product of the two purifications and $M$ an operator of Bob, then $\ratr_{B_LB_R}[\raket\psi\rabra\psi(I\otimes M)]=\rho^{1/2}M^{\raT}\rho^{1/2}$. For $M=B_{b|y}$ this is $\sigma_{b|y}$.
\end{raProof}

This is the argument of Hughston, Jozsa and Wootters \cite{HJW1993} for a marginal that is a product. By the lemma, a strategy may be described by $\rho_A$, $\rho_C$, the conditional operators $\sigma_{b|y}$ and the measurements of Alice and Charlie. We use this description in both parts.

\subsubsection{Real structures}

Which operators on a complex Hilbert space $\raHH$ are real depends on a choice. A \emph{conjugation} is a conjugate-linear map $\raCj$ on $\raHH$ with $\raCj^2=I$ and $\langle\raCj\xi,\raCj\eta\rangle=\langle\eta,\xi\rangle$ \cite[Sect.~2.1]{Garcia2014}. Entrywise complex conjugation in an orthonormal basis is an example, and every conjugation has this form. To see this, let $\raHH_\raCj=\{\xi:\raCj\xi=\xi\}$. For $\xi,\eta\in\raHH_\raCj$ we have $\langle\xi,\eta\rangle=\langle\raCj\xi,\raCj\eta\rangle=\langle\eta,\xi\rangle$, so inner products in $\raHH_\raCj$ are real. Moreover,
\[
 \xi=\tfrac12(\xi+\raCj\xi)+\raii\,\tfrac1{2\raii}(\xi-\raCj\xi)
\]
writes every $\xi\in\raHH$ as $\xi_1+\raii\xi_2$ with $\xi_1,\xi_2\in\raHH_\raCj$. An orthonormal basis of the real space $\raHH_\raCj$ is therefore an orthonormal basis of $\raHH$, and in this basis $\raCj$ is entrywise conjugation. We call it a \emph{$\raCj$-real basis}.

An operator $X$ is \emph{$\raCj$-real} if $\raCj X\raCj=X$, which means that its matrix in a $\raCj$-real basis is real. Sums, products and real multiples of $\raCj$-real operators are $\raCj$-real. Every operator $X$ has the \emph{$\raCj$-real part} $\frac12(X+\raCj X\raCj)$.

\subsubsection{Doubling at one endpoint}

If the doubling of the introduction is applied to all systems of the network, the additional index has to be shared by all parties, and this would correlate the two sources. The index can be kept at Charlie alone if Alice's marginal state and her observables are already real.

\begin{ralemma}[One real endpoint suffices]\label{ratio:lem:realify}
Let $\rho_A,\rho_C,\sigma_{b|y}$ be as in Lemma~\ref{ratio:lem:assemblage}(b) over $\raC$ and let $\{C_{c|z}\}_c$ be measurements on $\raHH_C$. Let $\nu$ be a density operator on a finite-dimensional space $\raHH_{A'}$ and $\raCj$ a conjugation on $\raHH_A\otimes\raHH_{A'}$ such that $\rho_A\otimes\nu$ is $\raCj$-real. Let $Q_x$ be $\raCj$-real Hermitian contractions on $\raHH_A\otimes\raHH_{A'}$. Then there is a real strategy with the behavior
\begin{equation}\label{ratio:eq:pR}
 p_\raR(a,b,c|x,y,z)=\ratr\Big[(\sigma_{b|y}\otimes\nu)\,\big(\tfrac12(I+aQ_x)\otimes C_{c|z}\big)\Big].
\end{equation}
\end{ralemma}
\begin{raProof}
For a complex matrix $X$ let
\begin{equation}\label{ratio:eq:realification}
 \rarl X=\begin{pmatrix}\rareal X&-\raimag X\\\raimag X&\rareal X\end{pmatrix}.
\end{equation}
The map $X\mapsto\rarl X$ is linear over $\raR$ and satisfies $\rarl{XY}=\rarl X\rarl Y$, $\rarl{X^\dagger}=\rarl X^{\raT}$ and $\ratr\rarl X=2\rareal\ratr X$. It maps positive semidefinite matrices to positive semidefinite matrices, since $\rarl{Y^\dagger Y}=\rarl Y^{\raT}\rarl Y$. If $Y$ is real, then $\rarl{Y\otimes Z}=Y\otimes\rarl Z$, where the additional two-valued index is counted with the second factor.

Choose a $\raCj$-real basis of $\raHH_A\otimes\raHH_{A'}$ and any orthonormal basis of $\raHH_C$, and let $H_{b|y}$ be the matrix of $\sigma_{b|y}\otimes\nu$. Alice now holds the real space of dimension $\dim(\raHH_A\otimes\raHH_{A'})$ and Charlie the real space of dimension $2\dim\raHH_C$. The real symmetric matrices $\sigma^\raR_{b|y}=\frac12\rarl{H_{b|y}}$ are positive semidefinite. Because $\rho_A\otimes\nu$ has a real matrix,
\[
 \sum_b\sigma^\raR_{b|y}=\tfrac12\rarl{(\rho_A\otimes\nu)\otimes\rho_C}=(\rho_A\otimes\nu)\otimes\tfrac12\rarl{\rho_C}.
\]
This is a product of two real density matrices, so Lemma~\ref{ratio:lem:assemblage}(b) with $\raF=\raR$ provides two independent real sources and real measurements of Bob. Alice measures $\frac12(I+aQ_x)$ and Charlie $\rarl{C_{c|z}}$. Then
\[
 \ratr\Big[\sigma^\raR_{b|y}\big(\tfrac12(I+aQ_x)\otimes\rarl{C_{c|z}}\big)\Big]
 =\tfrac12\ratr\Big[H_{b|y}\big(\tfrac12(I+aQ_x)\otimes C_{c|z}\big)\Big]_{\raR}
 =\rareal\ratr\Big[H_{b|y}\big(\tfrac12(I+aQ_x)\otimes C_{c|z}\big)\Big].
\]
The last trace is real, because it is the trace of a product of two Hermitian matrices. This is \eqref{ratio:eq:pR}.
\end{raProof}

\subsection{Reduction to Alice's observables}\label{ratio:sec:reductions}

This section proves the first statement of Theorem~\ref{ratio:thm:simulation}, the existence of the real simulation.

\subsubsection{Idea of the construction}

By Lemma~\ref{ratio:lem:realify} we only have to make Alice's marginal state and her observables real. Her marginal state is real in its eigenbasis, but her observables are in general not. She can, however, add an ancilla in a state $\nu$ and then decide which orthonormal basis of the larger space counts as real. In other words, she can choose a conjugation $\raCj$ on the larger space, as long as $\rho_A\otimes\nu$ is real with respect to it. Each of her observables $D$ then has a real part $R_D=\frac12(D+\raCj D\raCj)$, and she can measure a function of $R_D$, for example its sign.

How well this works depends on the position of $\raCj D\raCj$ relative to $D$. We construct $\raCj$ such that, for a large ancilla, the reflections $D$ and $\raCj D\raCj$ become free. If $\ratr\rho_AD=0$, the spectral measure of $D\cdot\raCj D\raCj$ in the state $\omega$ then converges to the uniform law on the circle. Since $R_D^2=\frac14(2+D\cdot\raCj D\raCj+\raCj D\raCj\cdot D)$, the eigenvalues of $|R_D|$ are $|\cos(\theta/2)|$ with $\theta$ asymptotically uniform, and the overlap $\ratr(\omega D\rasgn R_D)$ with respect to the state $\omega=\rho_A\otimes\nu$ tends to the integral \eqref{ratio:eq:origin}. If $\ratr\rho_AD\ne0$, the sign has to be replaced by another function, and the value $2/\pi$ can still be reached.

Section~\ref{ratio:sec:conjugation} constructs $\raCj$. Section~\ref{ratio:sec:altwords} shows that short alternating products of $D$ and $\raCj D\raCj$ vanish in the relevant sense, and Section~\ref{ratio:sec:law} derives the spectral law of $R_D$ from this. Section~\ref{ratio:sec:rounding} chooses the function of $R_D$ and fixes the order in which all parameters are chosen.

\subsubsection{Reflections and an invertible marginal}

The construction uses $\rho_A^{-1}$ in Section~\ref{ratio:sec:altwords} and $A_x^2=I$ in Section~\ref{ratio:sec:law}. Both can be assumed.

\begin{ralemma}\label{ratio:lem:reflections}
It is enough to prove the existence statement of Theorem~\ref{ratio:thm:simulation} for complex strategies in which every $A_x$ is a reflection and $\rho_A$ is invertible.
\end{ralemma}
\begin{raProof}
First restrict Alice to the support of $\rho_A$. For each $y$, all $\sigma_{b|y}$ are positive and sum to $\rho_A\otimes\rho_C$. Hence each is supported on $\operatorname{ran}\rho_A\otimes\raHH_C$. Compression of every $A_x$ to this support preserves the behavior and gives Hermitian contractions on a space where $\rho_A$ is invertible.

Next diagonalize a compressed $A_x=\sum_j\lambda_j P_j$. For independent signs $\epsilon_j$ with $\Pr(\epsilon_j=1)=(1+\lambda_j)/2$,
\[
 A_x=\raE_{\epsilon}\,D_{x,\epsilon},\qquad D_{x,\epsilon}=\sum_j\epsilon_jP_j,\qquad D_{x,\epsilon}^2=I .
\]
Regard all pairs $(x,\epsilon)$ as a finite enlarged input alphabet. One simulation for that whole alphabet suffices. For input $x$ Alice can sample the signs locally, or equivalently average her real effects with those probabilities. This preserves the same error bound for each probability and leaves the joint distribution of Bob and Charlie unchanged. The argument also works for exact simulations.
\end{raProof}

\subsubsection{The statement about Alice's observables}

For a density operator $\nu$ on $\raHH_{A'}$ and an operator $X$ on $\raHH_A\otimes\raHH_{A'}$ let
\begin{equation}\label{ratio:eq:Lambda}
 \Lambda_\nu(X)=\ratr_{A'}\big[(I\otimes\nu)X\big],\qquad\text{equivalently}\qquad
 \ratr[Y\Lambda_\nu(X)]=\ratr[(Y\otimes\nu)X]\ \text{ for all $Y$ on $\raHH_A$.}
\end{equation}
If $Q$ is a Hermitian contraction that is measured on Alice's system together with an ancilla in the state $\nu$, then the outcome has the statistics of the measurement $\frac12(I\pm\Lambda_\nu(Q))$ on her system alone. We call $\Lambda_\nu(Q)$ the \emph{effective observable}.

\begin{raproposition}\label{ratio:prop:observables}
Let $\rho_A$ be an invertible density operator on a finite-dimensional complex Hilbert space $\raHH_A$, let $\mathcal D$ be a finite set of reflections on $\raHH_A$, and let $\varepsilon>0$. There are a finite-dimensional space $\raHH_{A'}$, a density operator $\nu$ on it, a conjugation $\raCj$ on $\raHH_A\otimes\raHH_{A'}$ for which $\rho_A\otimes\nu$ is $\raCj$-real, and $\raCj$-real Hermitian contractions $Q_D$ such that
\begin{equation}\label{ratio:eq:mainprop}
 \Big\|\Lambda_\nu(Q_D)-\frac2\pi\,D\Big\|\le\varepsilon\qquad\text{for all }D\in\mathcal D.
\end{equation}
\end{raproposition}

In words, the noisy observables $\frac2\pi D$ can be measured with arbitrary accuracy by operators that are real in a common real structure, in which $\rho_A\otimes\nu$ is real as well.

\begin{raProof}[Proof of the existence statement of Theorem~\ref{ratio:thm:simulation} from Proposition~\ref{ratio:prop:observables}]
By Lemma~\ref{ratio:lem:reflections} we may assume that the $A_x$ are reflections and that $\rho_A$ is invertible. Apply the proposition to the set of all $A_x$, and Lemma~\ref{ratio:lem:realify} with $Q_x=Q_{A_x}$. By \eqref{ratio:eq:pR} and \eqref{ratio:eq:Lambda},
\[
 p_\raR(a,b,c|x,y,z)=\tfrac12\,p(b,c|y,z)+\tfrac a2\,\ratr\big[\sigma_{b|y}\,(\Lambda_\nu(Q_x)\otimes C_{c|z})\big].
\]
If $\Lambda_\nu(Q_x)$ is replaced by $vA_x$, the last term changes by at most $\varepsilon/2$ and becomes
\[
 \tfrac{v}{2}\,a\sum_{a'=\pm1}a'\,p(a',b,c|x,y,z)=v\,\big[p(a,b,c|x,y,z)-\tfrac12p(b,c|y,z)\big].
\]
Summing over $a$ cancels the last term exactly. This proves \eqref{ratio:eq:simulation} and the marginal assertion.
\end{raProof}

The rest of Sec.~\ref{app:ratio-sim} proves Proposition~\ref{ratio:prop:observables}. Table~\ref{ratio:tab:notation1} lists the notation.

\begin{table}[htbp]
\centering\small
\renewcommand{\arraystretch}{1.18}
\begin{tabular}{@{}lll@{}}
\toprule
Symbol & Meaning & Defined in\\
\midrule
$\Lambda_\nu(Q)$ & effective observable & \eqref{ratio:eq:Lambda}\\
$r_k,\raket k$, $k=1,\dots,q$ & eigenvalues and eigenvectors of $\rho_A$ on $\raHH_A=\raC^q$ & Section~\ref{ratio:sec:conjugation}\\
$m$, $L$ & number of copies of $\rho_A$, bound on the length of words & Section~\ref{ratio:sec:conjugation}\\
$\ratype=(m_1,\dots,m_q)$ & type of a string of length $m$ & Section~\ref{ratio:sec:conjugation}\\
$G$, $g_i$ & finite group and its marked elements, $i\in\mathcal I$, $|\mathcal I|=q^m$ & Lemma~\ref{ratio:lem:group}\\
$\omega=\rho_A\otimes\nu$ & state of Alice's system and ancilla & \eqref{ratio:eq:space}\\
$\raCj=U\raK$, $D'=\raCj D\raCj$ & twisted conjugation and the image of a reflection $D$ & Lemma~\ref{ratio:lem:J}\\
$t=\ratr\rho_AD$, $s=(1-t^2)^{1/2}$ & bias of $D$ & Section~\ref{ratio:sec:altwords}\\
$Z=D-tI$, $Z'=D'-tI$ & centered letters & Section~\ref{ratio:sec:altwords}\\
$R_D=\frac12(D+D')$ & $\raCj$-real part of $D$ & Section~\ref{ratio:sec:law}\\
$\mu_t$, $h_t$ & limiting spectral law of $R_D$ and its density & \eqref{ratio:eq:law}\\
$f_t$ & rounding function & Lemma~\ref{ratio:lem:rounding}\\
\bottomrule
\end{tabular}
\caption{Notation for the real simulation.}\label{ratio:tab:notation1}
\end{table}

\subsection{A conjugation from many copies and a finite group}\label{ratio:sec:conjugation}

Let $\rho_A$ be invertible on $\raHH_A=\raC^q$, with an orthonormal eigenbasis $\rho_A\raket k=r_k\raket k$, $k=1,\dots,q$. The construction has two integer parameters: the number $m$ of copies of $\rho_A$, and a bound $L$ on the length of the products that will have to vanish. The space is
\begin{equation}\label{ratio:eq:space}
 \raHH=(\raC^q)^{\otimes m}\otimes\raC^G\otimes\raC^2,\qquad
 \omega=\rho_A^{\otimes m}\otimes\frac I{|G|}\otimes\frac I2 .
\end{equation}
Here $G$ is a finite group that is chosen below, and $\raC^G$ has the orthonormal basis $\raket g$, $g\in G$. The first factor $\raC^q$ is $\raHH_A$ and all other factors together are $\raHH_{A'}$. So $\omega=\rho_A\otimes\nu$ with $\nu=\rho_A^{\otimes(m-1)}\otimes I/|G|\otimes I/2$. An operator $D$ on $\raHH_A$ is also written $D$ when it acts as $D\otimes I$ on $\raHH$.

The copies and the group have different tasks. A conjugation for which $\omega$ is real maps every eigenspace of $\omega$ to itself. With many copies these eigenspaces are large, and in a suitable basis almost all diagonal elements of $D$ are close to $\ratr\rho_AD$. The group makes $D$ and $\raCj D\raCj$ nearly independent of each other.

\subsubsection{Types and flat bases}

The \emph{type} of a string $\mathbf k=(k_1,\dots,k_m)\in\{1,\dots,q\}^m$ is the vector $\ratype=(m_1,\dots,m_q)$, where $m_k$ counts the positions with the letter $k$ \cite[Sect.~11.1]{CoverThomas}. Let $T_\ratype$ be the set of strings of type $\ratype$ and $\raHH_\ratype$ the span of the vectors $\raket{\mathbf k}$ with $\mathbf k\in T_\ratype$. On $\raHH_\ratype$ the operator $\rho_A^{\otimes m}$ is the scalar $\prod_kr_k^{m_k}$. In every $\raHH_\ratype$ choose an orthonormal basis that is \emph{flat}, which means that $|\rabraket{\mathbf k}{f}|^2=1/|T_\ratype|$ for each basis vector $f$ and each $\mathbf k\in T_\ratype$. The discrete Fourier basis is an example. Together these vectors form an orthonormal basis $\raket{f_i}$, $i\in\mathcal I$, of $(\raC^q)^{\otimes m}$ with $|\mathcal I|=q^m$. Let $\ratype(i)$ be the type to which $f_i$ belongs, and let
\begin{equation}\label{ratio:eq:Dij}
 D_{ij}=\rabra{f_i}D\otimes I^{\otimes(m-1)}\raket{f_j}.
\end{equation}

\begin{ralemma}[Constant diagonals]\label{ratio:lem:diagonal}
For every operator $D$ on $\raC^q$ and every $i\in\mathcal I$,
\[
 D_{ii}=t_{\ratype(i)}(D),\qquad\text{where}\quad t_\ratype(D)=\sum_{k=1}^q\frac{m_k}m\,\rabra kD\raket k .
\]
\end{ralemma}
\begin{raProof}
Let $\ratype=\ratype(i)$. The matrix element of $D\otimes I^{\otimes(m-1)}$ between two strings vanishes unless they agree in the positions $2,\dots,m$. If both have type $\ratype$, they then agree in the first position as well. So within $\raHH_\ratype$ only the diagonal elements $\rabra{k_1}D\raket{k_1}$ occur, and flatness gives
\[
 D_{ii}=\frac1{|T_\ratype|}\sum_{\mathbf k\in T_\ratype}\rabra{k_1}D\raket{k_1}.
\]
By permutation symmetry, a fraction $m_k/m$ of the strings in $T_\ratype$ begins with the letter $k$.
\end{raProof}

\subsubsection{A finite group without short relations}

A \emph{reduced word} of length $n\ge1$ in letters $g_i^{\pm1}$ is a product $g_{i_1}^{\epsilon_1}g_{i_2}^{\epsilon_2}\cdots g_{i_n}^{\epsilon_n}$, $\epsilon_j=\pm1$, in which no letter is followed by its own inverse.

\begin{ralemma}\label{ratio:lem:group}
For every finite set $\mathcal I$ and every integer $\ell\ge1$ there are a finite group $G$ and elements $g_i\in G$, $i\in\mathcal I$, such that no reduced word of length $1,\dots,\ell$ in the letters $g_i^{\pm1}$ is the unit element of $G$.
\end{ralemma}
\begin{raProof}
Let $\mathcal B$ be the finite set of all reduced words of length at most $\ell$ in formal letters $g_i^{\pm1}$, including the empty word. For fixed $i$ consider the map $w\mapsto wg_i$ on those $w\in\mathcal B$ for which the reduced form of $wg_i$ is again in $\mathcal B$. It is injective, so it extends to a permutation of the finite set $\mathcal B$. Let $G$ be the group generated by these permutations, multiplied in the order in which they are applied, and let $g_i\in G$ be the permutation that belongs to the letter $g_i$. A reduced word of length $n\le\ell$, applied letter by letter to the empty word, runs through its own initial segments and ends with itself. For $n\ge1$ the result is not the empty word, so the corresponding element of $G$ is not the unit.
\end{raProof}

This argument is well known. In group theory it shows that free groups are residually finite \cite[Theorem~2.3.1]{CSC2023}. In graph theory a variant of it, due to Biggs \cite{Biggs1989}, gives Cayley graphs of large girth, see \cite[Appendix~A.2]{ExooJajcay}. An abelian group would not do. The reduced word $g_1^{-1}g_2\,g_3^{-1}g_1\,g_2^{-1}g_3$, which is of the kind that occurs in \eqref{ratio:eq:groupword} below, is trivial in every abelian group.

\subsubsection{The conjugation}

Fix $L\ge1$ and apply Lemma~\ref{ratio:lem:group} to the index set $\mathcal I$ of the flat basis with $\ell=L+1$. The vectors $\raket{i,g,\chi}=\raket{f_i}\otimes\raket g\otimes\raket\chi$ with $i\in\mathcal I$, $g\in G$, $\chi\in\{0,1\}$ form an orthonormal basis of $\raHH$. Let $\raK$ be entrywise complex conjugation in this basis, and let $U$ be the permutation matrix
\begin{equation}\label{ratio:eq:U}
 U\raket{i,g,0}=\raket{i,\,gg_i^{-1},\,1},\qquad U\raket{i,g,1}=\raket{i,\,gg_i,\,0}.
\end{equation}

\begin{ralemma}\label{ratio:lem:J}
The map $\raCj=U\raK$ is a conjugation, and $\omega$ is $\raCj$-real. For a Hermitian operator $D$ on $\raHH_A$ let $D'=\raCj D\raCj$. Then
\begin{equation}\label{ratio:eq:Dprime}
\begin{aligned}
 D\raket{j,g,\chi}&=\sum_{i\in\mathcal I}D_{ij}\raket{i,g,\chi},\\
 D'\raket{j,g,0}&=\sum_{i\in\mathcal I}\overline{D_{ij}}\,\raket{i,\,gg_j^{-1}g_i,\,0},\qquad
 D'\raket{j,g,1}=\sum_{i\in\mathcal I}\overline{D_{ij}}\,\raket{i,\,gg_jg_i^{-1},\,1}.
\end{aligned}
\end{equation}
\end{ralemma}
\begin{raProof}
$U$ is a real symmetric permutation matrix with $U^2=I$, and it commutes with $\raK$. So $\raCj^2=U^2\raK^2=I$, and $\raCj$ is conjugate-linear with $\langle\raCj\xi,\raCj\eta\rangle=\langle\eta,\xi\rangle$. In the chosen basis $\omega$ is diagonal, with real entries that depend only on $i$. Since $U$ does not change $i$, we get $\raCj\omega\raCj=\omega$. The first line of \eqref{ratio:eq:Dprime} is \eqref{ratio:eq:Dij}. For the second, $\raCj$ maps $\raket{j,g,0}$ to $\raket{j,gg_j^{-1},1}$, then $D$ gives $\sum_iD_{ij}\raket{i,gg_j^{-1},1}$, and the second $\raCj$ conjugates the coefficients and maps $\raket{i,gg_j^{-1},1}$ to $\raket{i,gg_j^{-1}g_i,0}$. The case $\chi=1$ is the same.
\end{raProof}

So $D'$ acts like the complex conjugate of $D$, but it also records every transition $j\to i$ in the group register. If $D$ is a reflection, so is $D'$. The register $\chi$ is there because $\raCj$ has to square to $I$. With right multiplication by $g_i$ alone this would fail.

\subsection{Short alternating products vanish}\label{ratio:sec:altwords}

Fix a reflection $D$ on $\raHH_A$, let $t=\ratr\rho_AD$, and put
\[
 Z=D-tI,\qquad Z'=D'-tI .
\]
An \emph{alternating word} of length $n$ is a product $W=Z_1Z_2\cdots Z_n$ whose factors are $Z$ and $Z'$ in turn. Let $r_{\min}$ and $r_{\max}$ be the extreme eigenvalues of $\rho_A$, and let $\gamma=(r_{\max}/r_{\min})^{1/2}$.

\begin{ralemma}\label{ratio:lem:altwords}
Let $W$ be an alternating word of length $n\le L$ that contains $Z'$ at least once. Then
\begin{equation}\label{ratio:eq:altwords}
 \ranorm{\Lambda_\nu(W)}\le\frac{C_n}{\sqrt m},\qquad C_n=\frac{n\,\gamma\,(\gamma+3)^{n-1}}{r_{\min}} .
\end{equation}
The bound does not depend on the group $G$.
\end{ralemma}
\begin{raProof}
\emph{Step 1, the diagonal parts.} By \eqref{ratio:eq:Dprime}, the parts of $D$ and $D'$ that keep the index $i$ also keep $g$ and $\chi$. They multiply $\raket{i,g,\chi}$ by $D_{ii}$, which is real and equals $t_{\ratype(i)}(D)$ by Lemma~\ref{ratio:lem:diagonal}. Hence
\[
 Z=\Delta+Z_{\rm off},\qquad Z'=\Delta+Z'_{\rm off},\qquad
 \Delta\raket{i,g,\chi}=\big(t_{\ratype(i)}(D)-t\big)\raket{i,g,\chi},
\]
where $Z_{\rm off}$ and $Z'_{\rm off}$ contain only the transitions $j\to i$ with $i\ne j$.

\emph{Step 2, without diagonal parts the word contributes nothing.} Let $W_{\rm off}$ be the word $W$ with every factor replaced by its off-diagonal part, and apply it to $\raket{j,g,\chi}$. A factor $Z_{\rm off}$ changes the index and leaves $g$ fixed. A factor $Z'_{\rm off}$ makes a transition $j\to i$ with $i\ne j$ and multiplies $g$ from the right by $g_j^{-1}g_i$ if $\chi=0$, or by $g_jg_i^{-1}$ if $\chi=1$. Suppose that $Z'_{\rm off}$ occurs $n'\ge1$ times. Then for $\chi=0$ the register $g$ is multiplied in total by
\begin{equation}\label{ratio:eq:groupword}
 g_{j_1}^{-1}g_{i_1}\;g_{j_2}^{-1}g_{i_2}\cdots g_{j_{n'}}^{-1}g_{i_{n'}},\qquad i_l\ne j_l,\quad j_{l+1}\ne i_l ,
\end{equation}
because between two consecutive factors $Z'_{\rm off}$ there is exactly one factor $Z_{\rm off}$, which changes the index from $i_l$ to $j_{l+1}\ne i_l$. For $\chi=1$ all exponents change sign. In both cases this is a reduced word of length $2n'\le n+1\le L+1$, so it is not the unit of $G$. Therefore $W_{\rm off}\raket{j,g,\chi}$ is a combination of vectors $\raket{i,\tilde g,\chi}$ with $\tilde g\ne g$. For any $Y$ on $\raHH_A$ the operator $Y\otimes\nu$ does not change the register $g$, and we conclude that $\ratr[(Y\otimes\nu)W_{\rm off}]=0$.

\emph{Step 3, the error.} Let $Y$ be an operator on $\raHH_A$ with $\ranorm Y_1\le1$, and write $Y\otimes\nu=\omega(\tilde Y\otimes I)$ with $\tilde Y=\rho_A^{-1}Y$. The telescoping sum
\[
 W-W_{\rm off}=\sum_{l=1}^nZ_1\cdots Z_{l-1}\,\Delta\,(Z_{l+1})_{\rm off}\cdots(Z_n)_{\rm off}
\]
expresses $\ratr[(Y\otimes\nu)W]$ as a sum of $n$ terms $\ratr[\omega W_1\Delta W_2]$, where $W_1=(\tilde Y\otimes I)Z_1\cdots Z_{l-1}$ and $W_2=(Z_{l+1})_{\rm off}\cdots(Z_n)_{\rm off}$. By the Cauchy--Schwarz inequality for the Hilbert--Schmidt inner product,
\begin{equation}\label{ratio:eq:CS}
 |\ratr(\omega W_1\Delta W_2)|
 =\big|\ratr\big[(\omega^{1/2}W_1\omega^{-1/2})(\omega^{1/2}\Delta)(W_2\omega^{1/2})\big]\big|
 \le\ranorm{\omega^{1/2}W_1\omega^{-1/2}}\,\ranorm{\omega^{1/2}\Delta}_2\,\ranorm{W_2},
\end{equation}
since $\ranorm{\omega^{1/2}}_2=1$. We estimate the three factors.

\begin{itemize}
\item \emph{Middle factor.} Its square is $\ratr\omega\Delta^2=\sum_\ratype|T_\ratype|\prod_kr_k^{m_k}\,(t_\ratype(D)-t)^2$. This is the variance of the average of $m$ independent random variables, each of which takes the value $\rabra kD\raket k\in[-1,1]$ with probability $r_k$ and has the mean $t$. So $\ranorm{\omega^{1/2}\Delta}_2\le m^{-1/2}$.
\item \emph{First factor.} For an operator $X$ on $\raHH_A$ we have $\omega^{1/2}(X\otimes I)\omega^{-1/2}=\rho_A^{1/2}X\rho_A^{-1/2}\otimes I$, with norm at most $\gamma\ranorm X$. Since $\raCj$ commutes with $\omega^{\pm1/2}$, also $\ranorm{\omega^{1/2}D'\omega^{-1/2}}=\ranorm{\omega^{1/2}D\,\omega^{-1/2}}\le\gamma$. So each factor $Z_j$ contributes at most $\gamma+|t|\le\gamma+1$, and the first factor is at most $\gamma\ranorm{\tilde Y}(\gamma+1)^{l-1}$.
\item \emph{Last factor.} From $\ranorm Z=\ranorm{Z'}\le2$ and $\ranorm\Delta\le2$ we get $\ranorm{W_2}\le4^{n-l}$.
\end{itemize}

As $\gamma\ge1$, both $\gamma+1$ and $4$ are at most $\gamma+3$. Hence each of the $n$ terms is at most $\gamma\ranorm{\tilde Y}(\gamma+3)^{n-1}m^{-1/2}$, and $\ranorm{\tilde Y}\le\ranorm Y/r_{\min}\le1/r_{\min}$. Finally, $\ranorm{\Lambda_\nu(W)}$ is the maximum of $|\ratr[Y\Lambda_\nu(W)]|=|\ratr[(Y\otimes\nu)W]|$ over $\ranorm Y_1\le1$.
\end{raProof}

For $Y=\rho_A$ the lemma implies that $\ratr(\omega W)\to0$ as $m\to\infty$ for the alternating words of length at most $L$ that contain $Z'$. For the word $Z$ we have $\ratr\omega Z=0$ by definition. In free probability, $D$ and $D'$ are called free if the expectations of all alternating words in the centered letters vanish, see \cite[Lecture~5]{NicaSpeicher} or the freely available lecture notes \cite[Sect.~1]{SpeicherNotes}. So $D$ and $D'$ become free with respect to the state $\ratr(\omega\,\cdot\,)$, up to words of length $L$. The proof below uses only the lemma, not the general theory.

\subsection{Functions of the real part}\label{ratio:sec:law}

From now on let $0\le t<1$ and $s=(1-t^2)^{1/2}>0$. The $\raCj$-real part of the reflection $D$ is
\[
 R_D=\tfrac12(D+D').
\]
It is a $\raCj$-real Hermitian contraction. If $f$ is a real polynomial with $|f|\le1$ on $[-1,1]$, then $f(R_D)$ is again a $\raCj$-real Hermitian contraction. We now compute the effective observable $\Lambda_\nu(f(R_D))$ in the limit of many copies.

\subsubsection{Normal form}

The normalized letters $\hat Z=Z/s$ and $\hat Z'=Z'/s$ satisfy, because of $D^2=D'^2=I$,
\begin{equation}\label{ratio:eq:relations}
 \hat Z^2=I-\frac{2t}s\,\hat Z,\qquad \hat Z'^2=I-\frac{2t}s\,\hat Z' .
\end{equation}
With these rules every polynomial in $\hat Z$ and $\hat Z'$ can be written as a linear combination of $I$ and of alternating words in $\hat Z,\hat Z'$, with coefficients that depend on $t$ but not on $m$ or $G$. To make this precise, let $\mathfrak A$ be the complex algebra with unit $1$ that is generated by two symbols $\rasz,\rasz'$ with the relations $\rasz^2=1-\frac{2t}s\rasz$ and $\rasz'^2=1-\frac{2t}s\rasz'$. The alternating words in $\rasz,\rasz'$, together with the empty word $1$, form a linear basis of $\mathfrak A$. Indeed, in terms of $\rasd=t+s\rasz$ and $\rasd'=t+s\rasz'$ the relations are $\rasd^2=\rasd'^2=1$. So $\mathfrak A$ is the group algebra of the infinite dihedral group, the free product of two groups of order two, whose elements are the alternating words in $\rasd,\rasd'$ and the empty word. An alternating word of length $n$ in $\rasd,\rasd'$ equals $s^n$ times the corresponding word in $\rasz,\rasz'$ plus a combination of shorter words, so the words in $\rasz,\rasz'$ form a basis too.

For $P\in\mathfrak A$ let $\varphi_0(P)$ be the coefficient of the empty word and $\varphi_1(P)$ the coefficient of the word $\rasz$. These functionals have two properties.

\begin{itemize}
\item[(i)] $\varphi_0(P)$ does not change if $\rasz$ and $\rasz'$ are exchanged in $P$, because the relations are symmetric.
\item[(ii)] $\varphi_1(P)=\varphi_0(\rasz P)$. It is enough to check this for a word $P$. For $P=1$ and $P=\rasz$ use $\varphi_0(\rasz)=0$ and $\varphi_0(\rasz^2)=1$. If $P$ begins with $\rasz'$, then $\rasz P$ is an alternating word. If $P=\rasz P_1$ with a nonempty word $P_1$ that begins with $\rasz'$, then $\rasz P=P_1-\frac{2t}sP$. In the last two cases $\rasz P$ does not contain the empty word and $P\ne\rasz$, so both sides are zero.
\end{itemize}

\subsubsection{The spectral law}

\begin{ralemma}\label{ratio:lem:law}
Let $\mu_t$ be the measure on $[-1,1]$
\begin{equation}\label{ratio:eq:law}
 \mu_t=t\,\delta_1+h_t(\lambda)\,d\lambda,\qquad
 h_t(\lambda)=\begin{cases}\dfrac{\sqrt{s^2-\lambda^2}}{\pi(1-\lambda^2)},&|\lambda|<s,\\[6pt]0,&\text{otherwise.}\end{cases}
\end{equation}
It is a probability measure, and for $\rasr=\frac12(\rasd+\rasd')=t+\frac s2(\rasz+\rasz')$ and every polynomial $f$
\begin{equation}\label{ratio:eq:phif}
 \varphi_0(f(\rasr))=\int f\,d\mu_t,\qquad
 \varphi_1(f(\rasr))=\frac1s\int(\lambda-t)\,f(\lambda)\,d\mu_t(\lambda).
\end{equation}
\end{ralemma}
\begin{raProof}
\emph{Second formula.} By (ii), $s\,\varphi_1(f(\rasr))=\varphi_0((\rasd-t)f(\rasr))$. By (i), $\varphi_0(\rasd\,f(\rasr))=\varphi_0(\rasd'f(\rasr))=\varphi_0(\rasr\,f(\rasr))$, since $\rasr$ is symmetric in $\rasd$ and $\rasd'$. So the second formula follows from the first.

\emph{First formula, reduction to a tridiagonal matrix.} Let $u_0=1$, and for $n\ge1$ let $u_n$ be the sum of the two alternating words of length $n$, divided by $\sqrt2$. Multiplying from the left by $\rasz+\rasz'$ either extends a word or shortens it by the relations of $\mathfrak A$. This gives
\[
 (\rasz+\rasz')u_0=\sqrt2\,u_1,\quad (\rasz+\rasz')u_1=\sqrt2\,u_0+u_2-\tfrac{2t}su_1,\quad (\rasz+\rasz')u_n=u_{n-1}+u_{n+1}-\tfrac{2t}su_n\ (n\ge2),
\]
and therefore
\begin{equation}\label{ratio:eq:jacobi}
 \rasr\,u_0=t\,u_0+\tfrac s{\sqrt2}\,u_1,\qquad \rasr\,u_1=\tfrac s{\sqrt2}\,u_0+\tfrac s2\,u_2,\qquad \rasr\,u_n=\tfrac s2\,u_{n-1}+\tfrac s2\,u_{n+1}\quad(n\ge2).
\end{equation}
So $\rasr$ acts on $u_0,u_1,\dots$ by the infinite symmetric tridiagonal matrix $M$ with the diagonal $t,0,0,\dots$ and the off-diagonal $\frac s{\sqrt2},\frac s2,\frac s2,\dots$. Since $\rasr^k=\rasr^ku_0$ and only $u_0$ contains the empty word, $\varphi_0(\rasr^k)=(M^k)_{00}$.

\emph{Generating function.} For real $z>\ranorm M$ let $S(z)=\sum_{k\ge0}\varphi_0(\rasr^k)z^{-k-1}=\big((z-M)^{-1}\big)_{00}$. If the first row and column of $M$ are deleted, the matrix $M_1$ with zero diagonal and constant off-diagonal $\frac s2$ remains, and deleting the first row and column of $M_1$ gives $M_1$ again. By the Schur complement formula, $S_1(z)=\big((z-M_1)^{-1}\big)_{00}$ and $S(z)$ satisfy
\[
 S_1(z)=\frac1{z-\frac{s^2}4S_1(z)},\qquad S(z)=\frac1{z-t-\frac{s^2}2S_1(z)} .
\]
The solution with $S_1(z)\to0$ for $z\to\infty$ has $\frac{s^2}2S_1(z)=z-\sqrt{z^2-s^2}$, so
\begin{equation}\label{ratio:eq:S}
 S(z)=\frac1{\sqrt{z^2-s^2}-t}.
\end{equation}

\emph{Comparison with $\mu_t$.} The substitution $\lambda=s\cos\theta$ gives
\begin{equation}\label{ratio:eq:semicircle}
 \int_{-s}^s\frac{\sqrt{s^2-\lambda^2}}{\pi(z-\lambda)}\,d\lambda=z-\sqrt{z^2-s^2}\qquad(z\ge s).
\end{equation}
We use this for a given $z>1$ and also for $z=1$, where the right side is $1-t$ because $t\ge0$. With the partial fractions
\[
 \frac{z^2-1}{(z-\lambda)(1-\lambda^2)}=\frac{z+1}{2(1-\lambda)}+\frac{z-1}{2(1+\lambda)}-\frac1{z-\lambda}
\]
and the symmetry $\lambda\to-\lambda$,
\[
 (z^2-1)\int\frac{h_t(\lambda)}{z-\lambda}\,d\lambda=z(1-t)-\big(z-\sqrt{z^2-s^2}\big)=\sqrt{z^2-s^2}-tz .
\]
Adding the contribution $\frac t{z-1}=\frac{t(z+1)}{z^2-1}$ of the atom, we obtain
\[
 \int\frac{d\mu_t(\lambda)}{z-\lambda}=\frac{\sqrt{z^2-s^2}+t}{z^2-1}=\frac1{\sqrt{z^2-s^2}-t}=S(z),
\]
since $z^2-1=(z^2-s^2)-t^2$. Both sides are power series in $1/z$ for large $z$. Comparing the coefficients of $z^{-k-1}$ gives $\varphi_0(\rasr^k)=\int\lambda^k\,d\mu_t$ for all $k\ge0$. The case $k=0$ shows that $\mu_t$ has total mass one.
\end{raProof}

\begin{figure}[htbp]
\centering
\includegraphics[width=0.85\linewidth]{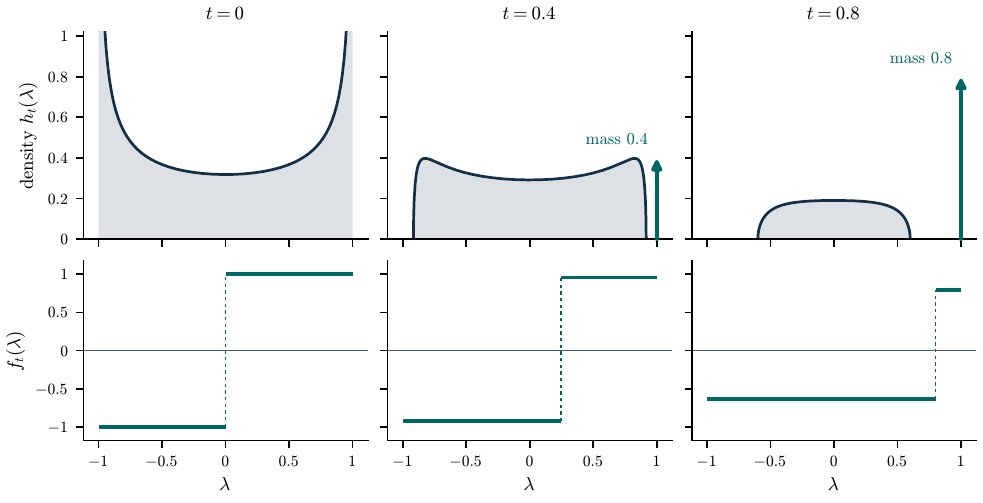}
\caption{Top: the limiting spectral law $\mu_t$ of $R_D$ for the biases $t=0$, $0.4$ and $0.8$. The curve is the density $h_t$. The arrow stands for the atom at $\lambda=1$, its height is the mass $t$. Bottom: the rounding function $f_t$ of Lemma~\ref{ratio:lem:rounding}. For $t=0$ it is the sign function. For $0.8>2/\pi$ it separates the atom from the rest of the spectrum.}
\label{ratio:fig:law}
\end{figure}

The law \eqref{ratio:eq:law} is known. It is the distribution of the average of two free reflections with mean $t$. For background on free additive convolution see \cite{VDN1992,NicaSpeicher}. An explicit formula is given in \cite[Proposition~4.6]{Heinosaari2020}, where one has to take $T=2$ and two projections of trace $(1+t)/2$, and subtract one from their sum. For $t=0$ it is the arcsine law \cite{SpeicherNotes}. Figure~\ref{ratio:fig:law} shows three examples.

\begin{raproposition}\label{ratio:prop:limit}
For every real polynomial $f$ of degree at most $L$ there is a constant $C$, which depends on $f$, $t$ and $\rho_A$ but not on $m$ or $G$, such that
\begin{equation}\label{ratio:eq:limit}
 \big\|\Lambda_\nu(f(R_D))-c_1(f)\,D-c_0(f)\,I\big\|\le\frac C{\sqrt m},
\end{equation}
where
\begin{equation}\label{ratio:eq:Phi}
 c_1(f)=\int\frac{\lambda-t}{1-t^2}\,f(\lambda)\,d\mu_t(\lambda),\qquad
 c_0(f)=\int\frac{1-t\lambda}{1-t^2}\,f(\lambda)\,d\mu_t(\lambda).
\end{equation}
\end{raproposition}
\begin{raProof}
Write $f(\rasr)=\varphi_0(f(\rasr))\,1+\varphi_1(f(\rasr))\,\rasz+\sum_wc_ww$, where $w$ runs over alternating words of length at most $L$ that contain $\rasz'$. Substitute $\hat Z$ for $\rasz$ and $\hat Z'$ for $\rasz'$, which turns $\rasr$ into $R_D$, and apply $\Lambda_\nu$. Since $\hat Z$ acts on $\raHH_A$ only, $\Lambda_\nu(I)=I$ and $\Lambda_\nu(\hat Z)=(D-tI)/s$. A word $w$ of length $n$ becomes $s^{-n}W$ with $W$ as in Lemma~\ref{ratio:lem:altwords}, so its contribution is at most $|c_w|s^{-n}C_nm^{-1/2}$. The remaining terms are
\[
 \varphi_0(f(\rasr))\,I+\varphi_1(f(\rasr))\,\frac{D-tI}s .
\]
By \eqref{ratio:eq:phif} the coefficient of $D$ is $c_1(f)$. The coefficient of $I$ is $\int f\,d\mu_t-t\,c_1(f)$, which equals $c_0(f)$ because $(1-t^2)-t(\lambda-t)=1-t\lambda$.
\end{raProof}

\subsection{Rounding, and the end of the simulation proof}\label{ratio:sec:rounding}

\subsubsection{The rounding function}

By Proposition~\ref{ratio:prop:limit} we need a function with $c_1(f)=v$ and $c_0(f)=0$. This holds if
\begin{equation}\label{ratio:eq:conditions}
 \int f\,d\mu_t=vt\qquad\text{and}\qquad\int\lambda f(\lambda)\,d\mu_t(\lambda)=v,
\end{equation}
since then $c_1(f)=(v-vt^2)/(1-t^2)=v$ and $c_0(f)=(vt-vt)/(1-t^2)=0$.

\begin{ralemma}\label{ratio:lem:rounding}
For every $t\in[0,1)$ there is a function $f_t:[-1,1]\to[-1,1]$ that satisfies \eqref{ratio:eq:conditions} and is continuous except at one point. The exceptional point is not the atom of $\mu_t$.
\end{ralemma}
\begin{raProof}
The density $h_t$ is even and has the mass $1-t$.

\emph{Large bias, $v\le t<1$.} Let $f_t=v/t$ on $\big(\frac{1+s}2,1\big]$ and $f_t=-v$ on $\big[-1,\frac{1+s}2\big]$. Then $|f_t|\le1$. Since $s<\frac{1+s}2<1$, the function has the value $v/t$ at the atom and $-v$ on the support of $h_t$. The two integrals in \eqref{ratio:eq:conditions} are $v-v(1-t)=vt$ and $v-0=v$.

\emph{Small bias, $0\le t<v$.} We shift the threshold of the sign function. For $\lambda_0\in[0,\frac12]$ the function $\rasgn(\lambda-\lambda_0)$ has the integrals
\begin{equation}\label{ratio:eq:AB}
 \int\rasgn(\lambda-\lambda_0)\,d\mu_t=t-2\int_0^{\lambda_0}h_t\,d\lambda,\qquad
 \int\lambda\,\rasgn(\lambda-\lambda_0)\,d\mu_t=\int|\lambda|\,d\mu_t-2\int_0^{\lambda_0}\lambda h_t\,d\lambda .
\end{equation}

(1) With $\eta=\sqrt{s^2-\lambda^2}$ we find
\begin{equation}\label{ratio:eq:abs}
 \int|\lambda|\,d\mu_t=t+\frac2\pi\int_0^s\frac{\eta^2}{t^2+\eta^2}\,d\eta=t+\frac2\pi\,(s-t\arccos t)=\frac2\pi\,(s+t\arcsin t)\ \ge\ v+\frac{t^2}\pi .
\end{equation}
For the inequality note that $s+t\arcsin t$ has the value $1$ at $t=0$ and the derivative $\arcsin t\ge t$, so it is at least $1+t^2/2$.

(2) From $t<2/\pi$ we get $s^2>1-4/\pi^2>\frac47$ and $s>\frac34$. For $0\le\lambda\le\frac12$ this gives $s^2(2-\lambda^2)\ge\frac47\cdot\frac74=1$, and therefore $s^2-\lambda^2-s^2(1-\lambda^2)^2=\lambda^2\big(s^2(2-\lambda^2)-1\big)\ge0$. Taking square roots,
\begin{equation}\label{ratio:eq:hlower}
 h_t(\lambda)\ge\frac s\pi\qquad\text{for }0\le\lambda\le\tfrac12 .
\end{equation}
In particular $2\int_0^{1/2}h_t\,d\lambda\ge s/\pi>0.238$, while $(1-v)t<(1-v)v<0.232$. By continuity there is a $\lambda_0\in[0,\frac12)$ with
\begin{equation}\label{ratio:eq:threshold}
 2\int_0^{\lambda_0}h_t\,d\lambda=(1-v)t,\qquad\text{and}\qquad \lambda_0\le\frac{\pi(1-v)t}{2s}
\end{equation}
by \eqref{ratio:eq:hlower}. With this $\lambda_0$ the first integral in \eqref{ratio:eq:AB} is $vt$.

(3) The term that is subtracted in the second integral of \eqref{ratio:eq:AB} is
\[
 2\int_0^{\lambda_0}\lambda h_t\,d\lambda\le\lambda_0\,(1-v)t\le\frac{\pi(1-v)^2t^2}{2s}=\frac{(\pi-2)^2}{2s}\cdot\frac{t^2}\pi\le\frac{t^2}\pi,
\]
because $(\pi-2)^2/2<0.66<s$. By \eqref{ratio:eq:abs} the second integral is therefore still at least $v$.

(4) The constant function $vt$ has the integrals $vt$ and $vt^2\le v$. So for a suitable $\alpha\in[0,1]$ the function
\[
 f_t=\alpha\,\rasgn(\lambda-\lambda_0)+(1-\alpha)\,vt
\]
satisfies both conditions in \eqref{ratio:eq:conditions}, and $|f_t|\le1$.
\end{raProof}

\begin{ralemma}\label{ratio:lem:polynomial}
For every $t\in[0,1)$ and $\varepsilon'>0$ there is a real polynomial $f$ with $|f|\le1$ on $[-1,1]$, $|c_1(f)-v|\le\varepsilon'$ and $|c_0(f)|\le\varepsilon'$.
\end{ralemma}
\begin{raProof}
Let $\delta>0$. The function $f_t$ has a single jump, at a point of $\mu_t$-measure zero. Replacing the jump by a steep linear piece gives a continuous $f_1:[-1,1]\to[-1,1]$ with $\int|f_1-f_t|\,d\mu_t\le\delta$. By Weierstrass' theorem there is a real polynomial $f_2$ with $|f_2-f_1|\le\delta$ on $[-1,1]$. Then $f=f_2/(1+\delta)$ satisfies $|f|\le1$ and $|f-f_2|\le\delta$ on $[-1,1]$, so $\int|f-f_t|\,d\mu_t\le3\delta$. The weights in \eqref{ratio:eq:Phi} are at most $(1+t)/(1-t^2)=1/(1-t)$ in absolute value. Hence $c_1(f)$ and $c_0(f)$ differ from $c_1(f_t)=v$ and $c_0(f_t)=0$ by at most $3\delta/(1-t)$. Choose $\delta=(1-t)\varepsilon'/3$.
\end{raProof}

\subsubsection{End of the proof}

\begin{raProof}[Proof of Proposition~\ref{ratio:prop:observables}]
Let $\rho_A$, $\mathcal D$ and $\varepsilon$ be given. The choices are made in the following order.

\begin{enumerate}
\item \emph{Signs.} If $\Lambda_\nu(Q)$ is close to $vD$, then $\Lambda_\nu(-Q)$ is close to $v(-D)$. So we may replace $D$ by $-D$ where necessary and assume $t_D:=\ratr\rho_AD\ge0$ for all $D\in\mathcal D$. If $t_D=1$, then $\ratr\rho_A(I-D)=0$ with $I-D\succeq0$ and $\rho_A$ invertible, so $D=I$. In this case $Q_D=vI$ satisfies \eqref{ratio:eq:mainprop} exactly for every $\raCj$.
\item \emph{Polynomials.} For each of the remaining $D$ choose a polynomial $f_D$ by Lemma~\ref{ratio:lem:polynomial} with $t=t_D$ and $\varepsilon'=\varepsilon/4$.
\item \emph{Length.} Let $L\ge1$ be at least the degree of all $f_D$.
\item \emph{Copies and group.} For every $m$, Section~\ref{ratio:sec:conjugation} provides a finite group $G$, which depends on $m$ and $L$, and a conjugation $\raCj$ on $\raHH$ that serves all $D\in\mathcal D$ at once. Put $Q_D=f_D(R_D)$. These are $\raCj$-real Hermitian contractions. By Proposition~\ref{ratio:prop:limit},
\[
 \ranorm{\Lambda_\nu(Q_D)-vD}\le\frac{C_D}{\sqrt m}+|c_1(f_D)-v|+|c_0(f_D)|\le\frac{C_D}{\sqrt m}+\frac\varepsilon2,
\]
where $C_D$ does not depend on $m$ or $G$. Choose $m$ so large that $C_D\,m^{-1/2}\le\varepsilon/2$ for all $D\in\mathcal D$.
\end{enumerate}
\end{raProof}

This completes the proof of the existence statement of Theorem~\ref{ratio:thm:simulation} and of the inequality \eqref{ratio:eq:universal}.

\textbf{Size of the ancilla.} The proof of Theorem~\ref{ratio:thm:simulation} shows existence and does not optimize the dimension. The dimension of the space \eqref{ratio:eq:space} is $2q^m|G|$, and the group from Lemma~\ref{ratio:lem:group} is very large.

\subsection{Extensions of the simulation bound}\label{ratio:sec:extensions}

\textbf{More general witnesses.} Theorem~\ref{ratio:thm:simulation} concerns the complete behavior. So the bound \eqref{ratio:eq:universal} holds for every linear functional that is odd in Alice's outcome,
\[
 F=\sum w_{xyzbc}\sum_{a=\pm1}a\,p(a,b,c|x,y,z),
\]
and Charlie's outcome need not be binary. This class contains the witnesses ${F_d^{\mathrm{Weyl}}}$, and therefore its supremum of ratios is $\pi/2$ as well. The roles of Alice and Charlie can be exchanged. Terms that do not contain $a$, such as $\racorr{B_{b|y}C_z}$ or $p(b|y)$, are reproduced with visibility one. For a functional $F+F_0$ with such an additional part $F_0$ the simulation yields $vF+F_0$, and a bound on the ratio can no longer be expected without a condition on $F_0$.

\textbf{Shared randomness and infinite dimensions.} A witness is linear in $p$. So $\beta_\raF(F)$ does not change if the parties also share classical randomness that is independent of the inputs. It does not change either if separable Hilbert spaces of infinite dimension are admitted. The state of each source can be approximated in the trace norm by states on tensor products of finite-dimensional subspaces, and the measurements can be compressed to these subspaces.

\textbf{Star networks.} Let $n\ge2$ independent sources connect Bob with the parties $A_1,\dots,A_n$, where the outcomes of $A_1,\dots,A_{n-1}$ are binary, and consider witnesses that are linear in the correlators $\racorr{A^{(1)}_{x_1}\cdots A^{(n-1)}_{x_{n-1}}A^{(n)}_{c|x_n}B_{b|y}}$.

\begin{racorollary}\label{ratio:cor:star}
For such witnesses $\beta_\raC(F)\le\left(\frac\pi2\right)^{n-1}\beta_\raR(F)$.
\end{racorollary}
\begin{raProof}
Lemmas~\ref{ratio:lem:assemblage} and \ref{ratio:lem:reflections} hold for a product of $n$ marginals, with the same proofs. Use the finite enlarged input alphabets from Lemma~\ref{ratio:lem:reflections}, then apply Proposition~\ref{ratio:prop:observables} to each of the parties $A_1,\dots,A_{n-1}$, with ancillas $\nu_i$ and conjugations $\raCj_i$. In the $\raCj_i$-real bases double the operators $\sigma_{b|y}\otimes\nu_1\otimes\dots\otimes\nu_{n-1}$ as in Lemma~\ref{ratio:lem:realify}, with the additional index at $A_n$. Their sum over $b$ is again a real product. The correlators of the resulting real strategy are
\[
 \ratr\big[\sigma_{b|y}\big(\Lambda_{\nu_1}(Q^{(1)}_{x_1})\otimes\dots\otimes\Lambda_{\nu_{n-1}}(Q^{(n-1)}_{x_{n-1}})\otimes A^{(n)}_{c|x_n}\big)\big],
\]
and they tend to $v^{n-1}$ times the complex ones.
\end{raProof}

In star networks the gap between the two theories is known to grow without bound with $n$ for functionals that are optimized under an additional operational condition \cite{Sarkar2026}. The corollary limits the growth for the full correlations just defined. We do not know whether this limit is sharp for $n\ge3$.

\clearpage
\section{Weyl witnesses and analytic estimates}\label{app:ratio-weyl}

\subsection{Construction and complex bound}\label{ratio:sec:witnesses}

Here and in Sec.~\ref{app:ratio-cert} we prove Theorem~\ref{ratio:thm:sharp}. We first construct ${F_d^{\mathrm{Weyl}}}$ and compute its complex bound. We then reduce the real optimization to three estimates and prove them uniformly in the dimension of the real strategy. Section~\ref{app:ratio-cert} combines the estimates.

\subsubsection{Finite input distributions}\label{ratio:sec:Fd}

Let $d\ge2$ be even. A reflection $D$ on $\raC^d$ is \emph{balanced} if $\ratr D=0$. The \emph{Weyl operators}
\[
 W_{pq}\raket j=e^{2\pi\raii qj/d}\,\raket{j+p\bmod d},\qquad \ell=(p,q)\in\mathbb Z_d^2,
\]
are $d^2$ unitaries that are orthonormal for the inner product $\tau_d(S^\dagger T)$.

Alice and Charlie receive balanced reflections $D$ and $E$ as inputs. Bob receives a unitary $U\in\mathrm U(d)$. Bob's outcome is $\ell\in\mathbb Z_d^2$. The inputs are independent and have finite distributions, $\mu_d$ for $D$ and for $E$, and $\eta_d$ for $U$. The witness is
\begin{equation}\label{ratio:eq:Fd}
 {F_d^{\mathrm{Weyl}}}=(d^2-1)\ \raE_{D,E,U}\ \sum_\ell \tau_d\big(D\,V_\ell\,E\,V_\ell^\dagger\big)\,\racorr{A_DB_{\ell|U}C_E},\qquad V_\ell=UW_\ell .
\end{equation}
The weight $t_\ell=\tau_d(DV_\ell EV_\ell^\dagger)$ is the correlation of the ideal strategy. If Alice and Charlie share the maximally entangled state $(V_\ell\otimes I)\raket{\Phi_d}$, $\raket{\Phi_d}=d^{-1/2}\sum_j\raket{jj}$, and measure $D$ and $E^\raT$, then the mean of the product of their outcomes is $t_\ell$.

A balanced reflection has $d/2$ eigenvalues of each sign. To choose its measurement basis uniformly, start with $D_{\star}=\operatorname{diag}(I_{d/2},-I_{d/2})$ and set $D(R)=R D_{\star}R^\dagger$. Write $\mathrm dH(R)$ for normalized Haar measure on $\mathrm U(d)$. Uniformity means that changing the basis before or after the rotation has no effect on any average. For fixed unitaries $S,T$ and any integrable function $g$,
\[
 \int \mathrm dH(R)=1,\qquad
 \int g(SRT)\,\mathrm dH(R)=\int g(R)\,\mathrm dH(R).
\]
Thus the Haar mean of a function $f$ of the measurement setting is
\[
 \raE_{\mathrm{Haar}}f(D)=\int f(RD_{\star}R^\dagger)\,\mathrm dH(R).
\]
For $d=2$ this is the familiar spherical average of $f(\boldsymbol n\cdot\boldsymbol\sigma)$, where $\boldsymbol\sigma=(X,Y,Z)$ is the vector of Pauli matrices and $\boldsymbol n$ a unit vector.

\noindent\textbf{Finite settings.}
Let the common list for Alice and Charlie contain $D^{(s)}$ with probabilities $\lambda_s$, and Bob's list contain $U^{(r)}$ with probabilities $\gamma_r$. The weights are nonnegative and $\sum_s\lambda_s=\sum_r\gamma_r=1$. The three choices are independent, so for any function $G$ the average in \eqref{ratio:eq:Fd} means
\[
 \raE_{D,E,U} G(D,E,U)=
 \sum_{s,t,r}\lambda_s\lambda_t\gamma_r\,
 G\big(D^{(s)},D^{(t)},U^{(r)}\big).
\]
We impose the following two conditions, called (I1) and (I2) in the standalone report in archive~08.

\noindent\textbf{(W1) Alice and Charlie.}
First, the \emph{second moment} collects the averages of products $D_{ij}D_{kl}$ of two matrix elements of the same setting. We require exact agreement for every choice of indices. In tensor notation,
\[
 \sum_s\lambda_s\,D^{(s)}\otimes D^{(s)}
   =\int D(R)\otimes D(R)\,\mathrm dH(R)
   =\frac{d\,\raSwap-I}{d^2-1},
\]
as derived in \eqref{ratio:eq:second} below. For a qubit, writing $D^{(s)}=\boldsymbol n_s\cdot\boldsymbol\sigma$, this reduces to
\[
 \sum_s\lambda_s\, n_{s,i} n_{s,j}
   =\int_{S^2} n_i n_j\,\frac{\mathrm d\Omega}{4\pi}
   =\frac{\delta_{ij}}{3},\qquad i,j\in\{x,y,z\}.
\]
This condition fixes the normalization of the witness. For fixed $E,U,\ell$, the matrix $M=V_\ell E V_\ell^\dagger$ has $\ratr M=0$ and $M^2=I$. Taking the trace against $M\otimes M$ gives
\[
  \raE_D\,t_\ell^2
  =\raE_D\big[\tau_d(DM)^2\big]
  =\frac{d\,\ratr M^2-(\ratr M)^2}{d^2(d^2-1)}
  =\frac{1}{d^2-1}.
\]
This explains the factor $d^2-1$ in \eqref{ratio:eq:Fd}.

Second, we need control of averages beyond these quadratic expressions. The distance between two settings has a direct physical meaning. It is the largest absolute difference between their expectation values in the same quantum state,
\[
 \max_{\rho\succeq0,\ \ratr\rho=1}
 \big|\ratr[\rho(D-D')]\big|=\ranorm{D-D'}_{\mathrm{op}}.
\]
Indeed, an eigenstate of $D-D'$ with eigenvalue of largest absolute value attains the maximum. We write $\ranorm{\cdot}_{\mathrm{op}}=\ranorm{\cdot}$ as in Sec.~\ref{app:ratio-sim}. A real function $f$ is called \emph{1-Lipschitz} in this norm if its change never exceeds that distance. For every such function we require
\[
 \big|f(D)-f(D')\big|\leq\ranorm{D-D'}\quad\text{for all }D,D'
 \quad\Longrightarrow\quad
 \left|\sum_s\lambda_s f(D^{(s)})-
      \int f(D(R))\,\mathrm dH(R)\right|\leq\frac1d .
\]
For example, $f(D)=|\ratr(\rho D)|$ for any fixed state $\rho$ satisfies the condition. We use this error bound in Sec.~\ref{ratio:sec:majorant} to pass from the finite settings to a Haar average in the bound for real strategies.

\noindent\textbf{(W2) Bob.}
Choose any $a$ matrix elements and $b$ complex conjugate matrix elements, with $0\leq a,b\leq d$ independently. Indices may repeat. The corresponding moment is the average of their product. We require exact agreement,
\[
 M(U)=\prod_{\alpha=1}^{a} U_{i_\alpha j_\alpha}
      \prod_{\beta=1}^{b}\overline{U_{k_\beta l_\beta}},
 \qquad
 \sum_r\gamma_r M(U^{(r)})=\int M(U)\,\mathrm dH(U).
\]
For example, setting $a=b=1$ and taking the same entry in both factors gives the mean transition probability
\[
 \sum_r\gamma_r |U^{(r)}_{ij}|^2=\int |U_{ij}|^2\,\mathrm dH(U)=\frac1d .
\]
All rows have the same mean by symmetry, and the probabilities in a column sum to one. The numbers $a$ and $b$ are the degrees in the entries and their conjugates, respectively. A product with $d$ entries and $d$ conjugates is included.

\begin{ralemma}\label{ratio:lem:inputs}
Finite distributions with the properties \textup{(W1)} and \textup{(W2)} exist for every even $d$.
\end{ralemma}

\begin{raProof}
Divide the compact set of balanced reflections into finitely many Borel sets of diameter at most $1/d$ in operator norm. Let $\mathcal Q$ be one of them, with Haar probability $m>0$. The conditional mean of $D\otimes D$ on $\mathcal Q$ lies in the convex hull of the image of the closure of $\mathcal Q$ under $D\mapsto D\otimes D$, because the convex hull of a compact set in a finite-dimensional space is compact. So it is a finite convex combination of values at points of this closure. Give these points the weights of the combination, multiplied by $m$. Doing this for every $\mathcal Q$ preserves the mean of $D\otimes D$. Within a cell the change of any 1-Lipschitz function is at most $1/d$. Weighting these errors by the cell probabilities $H_D(\mathcal Q)$ gives a total error at most $\sum_{\mathcal Q}H_D(\mathcal Q)/d=1/d$, which proves (W1). For (W2), the vector of the Haar means of all monomials in question lies in the convex hull of the values of this vector on the compact group $\mathrm U(d)$.
\end{raProof}

A distribution with the property (W2) is a weighted unitary design. General existence theorems for such averages are in \cite{Seymour1984,Putinar1997}. From now on we fix distributions with (W1) and (W2) for every even $d$. Theorem~\ref{ratio:thm:sharp} holds for every such choice.

\subsubsection{Coefficients of the observables}

Let $N=d^2-1$, and let $P_0=I,P_1,\dots,P_N$ be Hermitian $d\times d$ matrices with $\tau_d(P_iP_j)=\delta_{ij}$. They form a basis of all $d\times d$ matrices, and $P_1,\dots,P_N$ are traceless. The Haar average of $D\otimes D$ commutes with all $V\otimes V$. So it is a combination of $I$ and of the operator $\raSwap$ that exchanges the two factors. The traces $\ratr(D\otimes D)=0$ and $\ratr[\raSwap\,(D\otimes D)]=\ratr D^2=d$ determine it,
\begin{equation}\label{ratio:eq:second}
 \raE\,D\otimes D=\frac{d\,\raSwap-I}{d^2-1}.
\end{equation}
By (W1) this also holds for the mean under $\mu_d$. For $1\le i\le N$ let $D_i=\sqrt N\,\tau_d(P_iD)$ and $E_i=\sqrt N\,\tau_d(P_iE)$. These real numbers are the coordinates of the traceless matrices $D$ and $E$, that is, $D=N^{-1/2}\sum_{i\ge1}D_iP_i$. Formula \eqref{ratio:eq:second} shows that they are orthonormal functions of the input,
\begin{equation}\label{ratio:eq:orthonormal}
 \raE\,D_iD_j=\delta_{ij}.
\end{equation}
For the observables of a strategy define the coefficients
\begin{equation}\label{ratio:eq:coefficients}
 \hat A_i=\raE_D\,D_iA_D,\qquad \hat C_j=\raE_E\,E_jC_E\qquad(1\le i,j\le N).
\end{equation}
For a unitary $V$ let
\begin{equation}\label{ratio:eq:witnessoperator}
 O_{ij}(V)=\tau_d(P_iVP_jV^\dagger),\qquad S(V)=\sum_{i,j=1}^NO_{ij}(V)\,\hat A_i\otimes\hat C_j .
\end{equation}
The matrix $O(V)$ is real and orthogonal, because conjugation with $V$ is an isometry of the real space of traceless Hermitian matrices. We call $S(V)$ the \emph{witness operator}.

By Lemma~\ref{ratio:lem:assemblage} a strategy enters only through the marginals, the observables $A_D$ and $C_E$, and Bob's conditional operators $\sigma_{\ell|U}$ on $\raHH_A\otimes\raHH_C$, which are arbitrary up to
\begin{equation}\label{ratio:eq:sigma}
 \sigma_{\ell|U}\succeq0,\qquad \sum_\ell\sigma_{\ell|U}=\rho_A\otimes\rho_C\ \text{ for every }U,\qquad \racorr{A_DB_{\ell|U}C_E}=\ratr[\sigma_{\ell|U}(A_D\otimes C_E)].
\end{equation}

\begin{ralemma}\label{ratio:lem:operator}
\textup{(a)} $\sum_i\hat A_i^2\preceq I$ and $\sum_j\hat C_j^2\preceq I$. \textup{(b)} $\ranorm{S(V)}\le1$ for every unitary $V$. \textup{(c)} ${F_d^{\mathrm{Weyl}}}=\raE_U\sum_\ell\ratr[\sigma_{\ell|U}S(UW_\ell)]$. \textup{(d)} $\raE_U\sum_\ell S(UW_\ell)^2=\frac{d^2}{d^2-1}\sum_{i}\hat A_i^2\otimes\sum_j\hat C_j^2\preceq\frac43I$.
\end{ralemma}

\begin{raProof}
(a) For a vector $\xi$ the $\hat A_i\xi$ are the coefficients of the function $D\mapsto A_D\xi$ with respect to the orthonormal functions $D_i$. Bessel's inequality gives $\sum_i\ranorm{\hat A_i\xi}^2\le\raE\ranorm{A_D\xi}^2\le\ranorm\xi^2$. (b) $S(V)=\sum_i(\hat A_i\otimes I)(I\otimes\sum_jO_{ij}\hat C_j)$ is a row of matrices times a column. The norm of the row is $\ranorm{\sum_i\hat A_i^2}^{1/2}\le1$, and that of the column is $\ranorm{\sum_j\hat C_j^2}^{1/2}\le1$, because $O$ is orthogonal. (c) The expansion of $D$ and $E$ in the $P_i$ gives $(d^2-1)\,\tau_d(DVEV^\dagger)=\sum_{ij}D_iO_{ij}(V)E_j$. Insert this in \eqref{ratio:eq:Fd}. (d) For Haar distributed $V$ the average of $(VP_jV^\dagger)\otimes(VP_lV^\dagger)$ is found like \eqref{ratio:eq:second}, and the result is
\begin{equation}\label{ratio:eq:Omoment}
 \raE\,O_{ij}(V)O_{kl}(V)=\frac{\delta_{ik}\delta_{jl}}{d^2-1}.
\end{equation}
By (W2) this holds for $V=UW_\ell$ and every fixed $\ell$. There are $d^2$ values of $\ell$, and $d^2/(d^2-1)\le\frac43$.
\end{raProof}

\subsubsection{The complex bound}

\begin{raproposition}\label{ratio:prop:complex}
$\beta_\raC({F_d^{\mathrm{Weyl}}})=1$ for every even $d$.
\end{raproposition}

\begin{raProof}
By Lemma~\ref{ratio:lem:operator} and $\sum_\ell\ratr\sigma_{\ell|U}=1$ the value is at most $1$. To reach $1$, let $\raHH_A=\raHH_C=\raC^d$, $A_D=D$, $C_E=E^\raT$ and
\[
 \sigma_{\ell|U}=\frac1{d^2}\,(V_\ell\otimes I)\raket{\Phi_d}\rabra{\Phi_d}(V_\ell\otimes I)^\dagger,\qquad V_\ell=UW_\ell .
\]
For fixed $U$ the $d^2$ vectors $(V_\ell\otimes I)\raket{\Phi_d}$ form an orthonormal basis, because the $V_\ell$ are orthonormal for $\tau_d(S^\dagger T)$. So $\sum_\ell\sigma_{\ell|U}=I/d^2=\rho_A\otimes\rho_C$ with $\rho_A=\rho_C=I/d$. This is the Bell measurement of teleportation \cite{Werner2001}. By \eqref{ratio:eq:orthonormal}, $\hat A_i=N^{-1/2}P_i$ and $\hat C_j=N^{-1/2}P_j^\raT$. Since $\rabra{\Phi_d}S\otimes T^\raT\raket{\Phi_d}=\tau_d(ST)$, we get $\ratr[\sigma_{\ell|U}(\hat A_i\otimes\hat C_j)]=O_{ij}(V_\ell)/(d^2N)$. Therefore each $\ell$ contributes $\sum_{ij}O_{ij}(V_\ell)^2/(d^2N)=1/d^2$ to the value.
\end{raProof}

With \eqref{ratio:eq:universal} this gives $\beta_\raR({F_d^{\mathrm{Weyl}}})\ge2/\pi$. What remains to be shown is the upper bound on $\beta_\raR({F_d^{\mathrm{Weyl}}})$ for large $d$.

\subsubsection{A simple real strategy}\label{ratio:sec:simple}

Let Alice measure $\rasgn(\rareal D)$ with no auxiliary system at her end. Apply Lemma~\ref{ratio:lem:realify} to the ideal conditional operators, doubling at Charlie. The same second-moment calculation gives $\raE_{\mu_d}\tau_d|\rareal D|$. A common rotation of Alice's basis allows us to reach at least the Haar mean $a_d=\raE_{\mathrm{Haar}}\tau_d|\rareal D|$ for any allowed finite law. The proof is in Sec.~\ref{ratio:sec:haarrate}. For $d=2$ the three Pauli coefficients are uniform on the unit sphere, so $a_2=\tfrac12\int_{-1}^1\sqrt{1-y^2}\,dy=\pi/4$. Table~\ref{ratio:tab:haar} illustrates the Haar mean.
\begin{table}[htbp]
\caption{Haar mean for the explicit real strategy. The two endpoints are analytic values rounded to five places. The intermediate entries are Monte Carlo estimates.}\label{ratio:tab:haar}
\centering
\small\setlength{\tabcolsep}{4.5pt}\begin{tabular}{@{}lcccccccc@{}}
\toprule
$d$ & 2 & 4 & 8 & 16 & 32 & 64 & 128 & $\infty$\\
\midrule
$a_d$ & 0.78540 & 0.73035 & 0.68895 & 0.66543 & 0.65156 & 0.64394 & 0.64048 & 0.63662\\
Samples & -- & 24000 & 12000 & 5000 & 2400 & 900 & 450 & --\\
Std.\ error & -- & 0.00085 & 0.00067 & 0.00054 & 0.00040 & 0.00034 & 0.00022 & --\\
\bottomrule
\end{tabular}
\end{table}
The script \path{tests_extensions.py} gives the sampling procedure and seed. Sec.~\ref{ratio:sec:haarrate} proves
\[
 \beta_\raR({F_d^{\mathrm{Weyl}}})\ge a_d\ge\frac2\pi+\frac{2}{3\pi(d+1)},\qquad
 a_d=\frac2\pi+\frac1{2d}+O\!\left(\frac{\log d}{d^2}\right).
\]
The expansion concerns the particular Haar mean. It gives a lower bound on the real optimum.

\subsection{Three estimates for real strategies}\label{ratio:sec:model}

\subsubsection{Idea of the proof}\label{ratio:sec:idea}

We have to show that no real strategy does essentially better than $2/\pi$, whatever its dimensions are. The proof has three analytic ingredients.

\emph{Bob is eliminated} (Proposition~\ref{ratio:prop:model}). For fixed measurements of Alice and Charlie and fixed marginal states, Bob's best conditional operators solve a semidefinite program for every input $U$. For large $d$ the average of these optima is bounded from above, up to $o(1)$, by the optimum of a single program. It maximizes $\ratr\Theta(J_A\otimes J_C)$ over one positive matrix $\Theta$. The matrices $J_A$ and $J_C$ describe the average response of Alice's and Charlie's devices to their inputs. Of the marginal of $\Theta$ only the real part is fixed, and it is $\rho_A\otimes\rho_C$.

\emph{Local majorants} (Proposition~\ref{ratio:prop:majorant}). Because Alice's observables are real, $J_A\preceq vI+\ravb X_A$ up to a small error, with a purely imaginary Hermitian contraction $X_A$ on her system. The same holds for Charlie. If $J_A$ and $J_C$ were positive, this would finish the proof. Since $(I-X_A)\otimes(I-X_C)\succeq0$, we would have
\[
 J_A\otimes J_C\ \preceq\ (vI+\ravb X_A)\otimes(vI+\ravb X_C)\ \preceq\ vI+\ravb\,X_A\otimes X_C .
\]
The matrix $X_A\otimes X_C$ is real, and its expectation value in the product state $\rho_A\otimes\rho_C$ is zero. So the value of the witness would be at most $v$.

\emph{Spectral budget} (Proposition~\ref{ratio:prop:budget}). The matrices $J_A$ and $J_C$ do have negative eigenvalues, and products of two negative eigenvalues count in favor of the strategy. The budget limits the total weight of all eigenvalues that are not close to zero. It is twice as strict as the obvious bound, again because the devices are real.

It remains to bound two matrices $J_A$, $J_C$ with these properties. We distinguish three cases by the shares of the budget that are spent on negative eigenvalues and on eigenvalues close to $1$, see Fig.~\ref{ratio:fig:cases}. In two of the cases the bound follows from a matrix inequality for $J_A\otimes J_C$, which is certified by finitely many positive matrices with rational entries. For bounded normalized marginals, approaching $2/\pi$ forces the square weight away from zero at one endpoint to concentrate near $1$, after a choice of sign, endpoint and subsequence. Section~\ref{ratio:sec:discussion} gives the precise statement. In this limit the matrix inequality has to be an equality, and for this reason the first certificate is preceded by a congruence transformation.

\begin{table}[htbp]
\centering\small
\renewcommand{\arraystretch}{1.18}
\begin{tabular}{@{}lll@{}}
\toprule
Symbol & Meaning & Defined in\\
\midrule
$D,E,U$ and $\ell$ & inputs of Alice, Charlie and Bob, outcome of Bob & \eqref{ratio:eq:Fd}\\
$v=2/\pi$, $\ravb=1-v$ & limit of the real bound and its complement & \eqref{ratio:eq:v}\\
$P_i$, $D_i$, $N=d^2-1$ & basis of the $d\times d$ matrices, coordinates of $D$ & Section~\ref{ratio:sec:witnesses}\\
$\hat A_i,\hat C_j$ and $S(V)$ & coefficients of the observables, witness operator & \eqref{ratio:eq:coefficients}, \eqref{ratio:eq:witnessoperator}\\
$J_A,J_C$ and $\kappa$ & response matrices, $\kappa=(1-d^{-2})^{1/2}$ & \eqref{ratio:eq:response}\\
$\Theta$ and $\raavg Z=\ratr\Theta Z$ & positive matrix in place of Bob, expectation values & \eqref{ratio:eq:marginal}, Section~\ref{ratio:sec:shares}\\
$X,G$ and $\raAm(t)$ & matrices and constant in the local majorants & Proposition~\ref{ratio:prop:majorant}\\
$w_A(\psi),w_C(\psi)$ & weights of a function of the eigenvalue & \eqref{ratio:eq:weights}\\
$\varphi=\rafL+\rafH$, $\rafm$ & test functions, $\mathcal K$ is the set of their $27$ knots & \eqref{ratio:eq:tangents}--\eqref{ratio:eq:testprop}\\
$p_A,s_A$ and $p_C,s_C$ & negative shares and high shares & Lemma~\ref{ratio:lem:shares}\\
$g_A,g_C$ & expectation values of $G$ in the third case & Section~\ref{ratio:sec:case3}\\
$\raMM_{\lambda\mu}$, $\raDD^A_\lambda$, $\raDD^C_\mu$ & matrices of a certificate & Lemma~\ref{ratio:lem:certificate}\\
\bottomrule
\end{tabular}
\caption{Notation for the proof of sharpness.}\label{ratio:tab:notation2}
\end{table}

\subsubsection{Response matrices}

From now on the strategy is real. So $A_D$, $C_E$, $\rho_A$, $\rho_C$ and $\sigma_{\ell|U}$ are real symmetric matrices, which we also regard as matrices over $\raC$. Let $n_A$ and $n_C$ be the dimensions of $\raHH_A$ and $\raHH_C$. With $\kappa=(1-d^{-2})^{1/2}$ define the \emph{response matrices}
\begin{equation}\label{ratio:eq:response}
 J_A=\kappa\,\raE_D\,A_D\otimes D=\frac1d\sum_{i=1}^N\hat A_i\otimes P_i,\qquad
 J_C=\kappa\,\raE_E\,C_E\otimes\bar E=\frac1d\sum_{j=1}^N\hat C_j\otimes\bar P_j .
\end{equation}
They act on $\raHH_A\otimes\raC^d$ and on $\raHH_C\otimes\raC^d$. We call the factor $\raC^d$ the \emph{auxiliary space} and write $\ratraux$ for the partial trace over all auxiliary spaces that are present. The response matrices are Hermitian, $\ranorm{J_A},\ranorm{J_C}\le\kappa<1$, and
\begin{equation}\label{ratio:eq:rowbound}
 \ratraux J_A=0,\qquad d\,\ratraux J_A^2=\sum_i\hat A_i^2\preceq I,
\end{equation}
and likewise for $J_C$.

Let $M\ge1$. We call the strategy \emph{$M$-bounded} if $n_A\ranorm{\rho_A}\le M$ and $n_C\ranorm{\rho_C}\le M$. So the largest eigenvalue of each marginal is at most $M$ times the mean of its eigenvalues.

\subsubsection{Statement of the estimates}

\begin{raproposition}[One positive matrix instead of Bob]\label{ratio:prop:model}
For every $M$-bounded real strategy
\begin{equation}\label{ratio:eq:model}
 {F_d^{\mathrm{Weyl}}}\ \le\ \max_\Theta\ \ratr\Theta\,(J_A\otimes J_C)+o(1).
\end{equation}
The maximum is over the Hermitian matrices $\Theta\succeq0$ on $(\raHH_A\otimes\raC^d)\otimes(\raHH_C\otimes\raC^d)$ with
\begin{equation}\label{ratio:eq:marginal}
 \rareal\ratraux\Theta=\rho_A\otimes\rho_C ,
\end{equation}
and $o(1)$ depends only on $d$ and $M$.
\end{raproposition}

\begin{raproposition}[Local majorants]\label{ratio:prop:majorant}
Let $0\le t<1$ and
\begin{equation}\label{ratio:eq:angular}
 \raAm(t)=\frac1{2\pi}\int_0^{2\pi}\sqrt{\cos^2\theta+t^2\sin^2\theta}\,d\theta .
\end{equation}
Let $J$ be one of the four matrices $\pm J_A$, $\pm J_C$ of a real strategy. On the corresponding space $\raHH_A$ or $\raHH_C$ there are a purely imaginary Hermitian matrix $X$ and a real symmetric matrix $G$ such that
\begin{equation}\label{ratio:eq:majorant}
 \pm X\preceq G\preceq I,\qquad
 J\ \preceq\ \raAm(t)\,I+\frac{1-\raAm(t)}{1-t}\,(X-tG)+o(1),
\end{equation}
where $o(1)$ depends only on $d$ and $t$.
\end{raproposition}

For $t=0$ we have $\raAm(0)=v$, and \eqref{ratio:eq:majorant} says that $J\preceq vI+\ravb X+o(1)$ with $\ranorm X\le1$. The matrices $X$ and $G$ for $J$ and for $-J$ are in general unrelated. Since $X-tG\preceq(1-t)G\preceq(1-t)I$, the right side of \eqref{ratio:eq:majorant} does not decrease if $\raAm(t)$ is replaced in both places by a number $f$ with $\raAm(t)\le f\le1$.

\begin{raproposition}[Spectral budget]\label{ratio:prop:budget}
Let $M\ge1$ and let $\psi$ be a continuous function on $[-1,1]$ with $0\le\psi(x)\le x^2$ that vanishes in a neighborhood of $0$. For every $M$-bounded real strategy
\begin{equation}\label{ratio:eq:budget}
 2d\,\ratr\big[(\rho_A\otimes I)\,\psi(J_A)\big]\le1+o(1),\qquad 2d\,\ratr\big[(\rho_C\otimes I)\,\psi(J_C)\big]\le1+o(1),
\end{equation}
where $o(1)$ depends only on $d$, $M$ and $\psi$.
\end{raproposition}

Without the factor $2$ this is immediate from \eqref{ratio:eq:rowbound}, even for $\psi(x)=x^2$. The factor $2$ is correct only for real devices and only away from the eigenvalue $0$. For instance, the complex observables $A_D=\bar D$ on $\raC^d$ with $\rho_A=I/d$ have $J_A=\kappa\,(d^2\raket{\Phi_d}\rabra{\Phi_d}-I)/(d^2-1)$. Here the single eigenvalue $\kappa$ contributes $\kappa^2$ to $d\,\ratr[(\rho_A\otimes I)J_A^2]$, nearly twice as much as \eqref{ratio:eq:budget} allows.

The last ingredient removes the assumption on the marginals.

\begin{ralemma}[Bounded marginals suffice]\label{ratio:lem:bounded}
For every $s>0$ the value $\beta_\raR({F_d^{\mathrm{Weyl}}})$ is at most $4/\sqrt{3s}$ plus the supremum of ${F_d^{\mathrm{Weyl}}}$ over all $e^s$-bounded real strategies.
\end{ralemma}

Proposition~\ref{ratio:prop:budget} is proved in Sec.~\ref{ratio:sec:haar}, Proposition~\ref{ratio:prop:model} in Sec.~\ref{ratio:sec:modelproof}, Lemma~\ref{ratio:lem:bounded} at the beginning of Sec.~\ref{ratio:sec:majorant}, and Proposition~\ref{ratio:prop:majorant} in Secs.~\ref{ratio:sec:signs} to \ref{ratio:sec:majorant}. Sections~\ref{ratio:sec:shares} to \ref{ratio:sec:end} derive Theorem~\ref{ratio:thm:sharp} from these four statements.

\subsection{Haar averages and the spectral budget}\label{ratio:sec:haar}

The rest of this section proves the four statements of Section~\ref{ratio:sec:model}. We first collect the common tools and prove Proposition~\ref{ratio:prop:budget}. The tools concern sums over many indices $i\in\{1,\dots,N\}$ of products of matrices $\hat A_i$, with coefficients that are traces of products of the $P_i$.

\subsubsection{Permutation operators}

For $\sigma\in S_n$ let $|\sigma|=n-(\text{number of cycles of }\sigma)$. This is the smallest number of transpositions whose product is $\sigma$. Let $P_\sigma$ be the operator on $(\raC^d)^{\otimes n}$ with the matrix elements $\prod_{s=1}^n\delta(\alpha_s,\beta_{\sigma(s)})$ in the row $(\alpha_1,\dots,\alpha_n)$ and the column $(\beta_1,\dots,\beta_n)$. For $d\times d$ matrices $S_1,\dots,S_n$
\begin{equation}\label{ratio:eq:permtrace}
 \ratr\big[(S_1\otimes\cdots\otimes S_n)P_\sigma\big]=\prod_{(s_1s_2\dots s_r)}\ratr\big(S_{s_1}S_{s_2}\cdots S_{s_r}\big),
\end{equation}
where the product runs over the cycles of $\sigma$, written such that $\sigma(s_k)=s_{k+1}$. In the same way $\ratr(P_\sigma^\dagger P_\pi)=d^{\,n-|\sigma^{-1}\pi|}$.

\begin{ralemma}\label{ratio:lem:haar}
Let $d\ge n$. For every matrix $S$ on $(\raC^d)^{\otimes n}$ the Haar average of $V^{\otimes n}S\,V^{\dagger\otimes n}$ is
\begin{equation}\label{ratio:eq:weingarten}
 \sum_{\sigma,\pi\in S_n}(\mathcal G^{-1})_{\sigma\pi}\,d^{-n}\ratr(P_\pi^\dagger S)\,P_\sigma,\qquad
 \mathcal G_{\sigma\pi}=d^{-|\sigma^{-1}\pi|},\qquad \mathcal G^{-1}=I+O_n(1/d).
\end{equation}
\end{ralemma}

\begin{raProof}
The average is the orthogonal projection of $S$, for the Hilbert--Schmidt inner product, onto the matrices that commute with all $V^{\otimes n}$. These are the combinations of the $P_\sigma$ by Schur--Weyl duality \cite[Chapter~4]{Goodman2009}. For a direct proof, commuting with all $V^{\otimes n}$ implies commuting with $B^{\otimes n}$ for every matrix $B$. Differentiate on one-parameter unitary groups, extend by complex linearity to all generators, exponentiate and use polar decomposition and continuity. Diagonal unitaries force the image of $e_1\otimes\cdots\otimes e_n$ to be a combination of permutations of that tensor. Applying arbitrary $B$ gives the same combination for every simple tensor. The permutations of the displayed tensor are distinct basis elements, which also proves independence. Their normalized Gram matrix is $\mathcal G$, and $\mathcal G=I+O_n(1/d)$.
\end{raProof}

The entries of the inverse Gram matrix are known as Weingarten functions. For the general theory see \cite{Collins2006} and the introduction \cite{Collins2022}.

\subsubsection{Bounds from cutting a word}

We need bounds for sums of the form $\sum_{a_1,\dots,a_n}t(a_1,\dots,a_n)\,Z_{a_1}B_1Z_{a_2}B_2\cdots Z_{a_n}B_n$. The positions $1,\dots,n$ are regarded as cyclically ordered. An \emph{arc} $I$ is a nonempty set of consecutive positions that does not contain all of them. Its complement $I^c$ is then also an arc.

\begin{ralemma}[Cut bound]\label{ratio:lem:cut}
Let $(Z_a)_{a\in\mathcal I}$ be finitely many $m\times m$ matrices with $\sum_aZ_a^\dagger Z_a\preceq I$ and $\sum_aZ_aZ_a^\dagger\preceq I$. Let $B_1,\dots,B_n$ be $m\times m$ matrices with $\ranorm{B_s}\le1$, $n\ge2$, and let $t$ be a complex function on $\mathcal I^n$. For an arc $I$ let $\ranorm t_I$ be the operator norm of $t$, regarded as a matrix whose rows are labeled by $(a_s)_{s\in I}$ and whose columns are labeled by $(a_s)_{s\in I^c}$. Then
\begin{equation}\label{ratio:eq:cut}
 \Big\|\sum_{a_1,\dots,a_n}t(a_1,\dots,a_n)\,Z_{a_1}B_1\cdots Z_{a_n}B_n\Big\|_\tau\le\ranorm t_I\qquad\text{for every arc }I .
\end{equation}
\end{ralemma}

\begin{raProof}
Let $R$ be the sum. Then $\ranorm R_\tau$ is the maximum of $|\tau(RT)|$ over the matrices $T$ with $\ranorm T_\tau\le1$. Cut the cyclic word $Z_{a_1}B_1\cdots Z_{a_n}B_nT$ into two pieces that contain the positions of $I$ and of $I^c$. This gives $\tau(RT)=\sum_at(a)\,\tau(Y_{a_I}Y'_{a_{I^c}})$, where the piece $Y_{a_I}$ depends on the indices in $I$ only and the piece $Y'_{a_{I^c}}$ on the others. One of the pieces contains $T$. By the Cauchy--Schwarz inequality
\[
 |\tau(RT)|\le\ranorm t_I\Big(\sum_{a_I}\ranorm{Y_{a_I}}_\tau^2\Big)^{1/2}\Big(\sum_{a_{I^c}}\ranorm{Y'_{a_{I^c}}}_\tau^2\Big)^{1/2},
\]
and it remains to show that both sums are at most $1$. A piece without $T$ is a product $Y$ of matrices $Z_a$ and contractions. Summing $Y^\dagger Y$ first over the index of the leftmost $Z_a$, then over the next one, and so on, gives $\sum Y^\dagger Y\preceq I$. The same argument from the right gives $\sum YY^\dagger\preceq I$. A piece with $T$ has the form $Y=Y_1TY_2$ with two such products, one of which may be empty. Hence
\[
 \sum\tau(Y^\dagger Y)\le\sum\tau(Y_2^\dagger T^\dagger TY_2)=\sum\tau(T^\dagger T\,Y_2Y_2^\dagger)\le\tau(T^\dagger T)\le1.
\]
\end{raProof}

The lemma is applied to functions $t$ that are products of traces. For $\sigma\in S_n$ and $i_1,\dots,i_n\in\{1,\dots,N\}$ let
\begin{equation}\label{ratio:eq:tsigma}
 t_\sigma(i_1,\dots,i_n)=d^{\,1-n}\prod_{(s_1s_2\dots s_r)}\ratr\big(P_{i_{s_1}}P_{i_{s_2}}\cdots P_{i_{s_r}}\big),
\end{equation}
with the product over the cycles of $\sigma$ as in \eqref{ratio:eq:permtrace}. Since $P_1,\dots,P_N$ are traceless, $t_\sigma=0$ if $\sigma$ has a fixed point. For an arc $I$ let $c_\sigma(I)$ be the number of positions $s$ such that exactly one of $s$ and $\sigma(s)$ belongs to $I$.

\begin{ralemma}\label{ratio:lem:tensor}
$\ranorm{t_\sigma}_I\le d^{\,1-c_\sigma(I)/2}$ for every arc $I$.
\end{ralemma}

\begin{raProof}
Let the indices also take the value $0$. This adds rows and columns and cannot decrease the norm. Now the $P_i$ form an orthonormal basis of all $d\times d$ matrices for the inner product $\tau_d(S^\dagger T)$. Another such basis consists of the matrices $\sqrt d\,\raket\alpha\rabra\beta$. A change of basis acts on every index as a unitary matrix and does not change the norm. In the new basis $t_\sigma$ becomes $d^{1-n}d^{n/2}\prod_s\delta(\beta_s,\alpha_{\sigma(s)})$. This is a tensor product of $n$ Kronecker symbols. If $s$ and $\sigma(s)$ lie on the same side of the cut, the symbol is a vector $\sum_\alpha\raket{\alpha\alpha}$ of norm $\sqrt d$. If they lie on different sides, it is an identity matrix. So the norm is $d^{\,1-n/2}\,d^{\,(n-c_\sigma(I))/2}$.
\end{raProof}

Let $\gamma=(1\,2\,\dots\,n)$ be the cycle that moves every position to the next one. We call $\gamma$ and $\gamma^{-1}$ the \emph{natural cycles}. They are different for $n\ge3$.

\begin{ralemma}\label{ratio:lem:arcs}
Let $\sigma\in S_n$ have no fixed point. \textup{(a)} $c_\sigma(I)\ge2$ if $I$ consists of a single position. \textup{(b)} If $\sigma$ is not a natural cycle, there is an arc $I$ with $c_\sigma(I)\ge4$.
\end{ralemma}

\begin{raProof}
(a) For $I=\{s\}$ the arrows $s\mapsto\sigma(s)$ and $\sigma^{-1}(s)\mapsto s$ cross the cut. (b) Every cycle that has positions in $I$ and in $I^c$ contributes at least $2$ to $c_\sigma(I)$. Suppose that $\sigma$ has two different cycles. Choose a position $s$ of the first and a position $s'$ of the second cycle. Consider the arc from $s$ to $s'$, where we may include or exclude $s$ and $s'$ independently. If the other positions of the first cycle do not already lie on both sides, then one of the two choices for $s$ splits this cycle. The same is true for $s'$ and the second cycle. So we can split both. Now let $\sigma$ be a single cycle that is not natural. Then there are neighboring positions $s,s+1$ in the cyclic order that are not neighbors in the cycle $\sigma$, and four arrows cross the cut for $I=\{s,s+1\}$.
\end{raProof}

General bounds for sums of this kind, with exponents that are determined by the connectivity of a graph, are proved in \cite{MingoSpeicher2012}.

\subsubsection{Proof of the spectral budget}\label{ratio:sec:budgetproof}

\begin{raProof}[Proof of Proposition~\ref{ratio:prop:budget}]
We treat $J=J_A$ with $\rho=\rho_A$ and $n=n_A$. For $J_C$ replace $P_i$ by $\bar P_i$. Let $\Gamma$ denote the transposition of the first factor of $\raHH_A\otimes\raC^d$. It preserves $\ranorm\cdot_\tau$, and $J^\Gamma=J$ because the $\hat A_i$ are symmetric. From \eqref{ratio:eq:rowbound} we have $d^2\tau(J^2)\le1$.

\emph{Step 1.} Let $f(x)=xg(x)$ with a continuous real function $g$ on $[-1,1]$, $g(0)=0$. We claim
\begin{equation}\label{ratio:eq:orthogonal}
 d^2\,\tau\big[B\,f(J)\,f(J)^\Gamma\big]=o(1)
\end{equation}
for all real matrices $B$ on $\raHH_A$ with $\ranorm B\le1$, where $o(1)$ depends only on $d$ and $g$. First replace $f(J)$ by $J^k$ and $f(J)^\Gamma$ by $(J^l)^\Gamma$ with $k,l\ge2$, and put $m=k+l$. Transposition reverses the order of the second group of the $\hat A_i$, but not the order of the corresponding $P_i$. Numbering the positions in the order of the $\hat A_i$ gives
\[
 d^2\,\tau\big[B\,J^k(J^l)^\Gamma\big]=\tau_n\Big[B\sum_{i_1,\dots,i_m}t_\sigma(i_1,\dots,i_m)\,\hat A_{i_1}\cdots\hat A_{i_m}\Big],\qquad
 \sigma=(1\,2\,\dots\,k\ m\ m{-}1\,\dots\,k{+}1).
\]
Since $k,l\ge2$, this is not a natural cycle. By Lemmas~\ref{ratio:lem:cut}, \ref{ratio:lem:tensor} and \ref{ratio:lem:arcs} the absolute value is at most $1/d$. For general $g$ and $\varepsilon>0$ choose a polynomial $\tilde g$ with $\tilde g(0)=0$ and $|g-\tilde g|\le\varepsilon$ on $[-1,1]$. Then $d\,\ranorm{f(J)-J\tilde g(J)}_\tau\le\varepsilon d\ranorm J_\tau\le\varepsilon$, and $d\,\ranorm{f(J)}_\tau\le\max|g|$. So the replacement of $g$ by $\tilde g$ in both factors changes the left side of \eqref{ratio:eq:orthogonal} by at most a constant times $\varepsilon$, and $x\tilde g(x)$ is a combination of the powers $x^k$ with $k\ge2$.

\emph{Step 2.} Let in addition $0\preceq B\preceq I$ and write $f$ for $f(J)$. Then
\begin{equation}\label{ratio:eq:square}
 0\le d^2\,\tau\big[B\,(J-f-f^\Gamma)^2\big].
\end{equation}
For matrices $S,T$ on $\raHH_A\otimes\raC^d$ a comparison of the blocks shows $\ratraux(S^\Gamma T^\Gamma)=(\ratraux TS)^\raT$, and therefore $\tau(BS^\Gamma T^\Gamma)=\tau(BTS)$ for real symmetric $B$. With $J^\Gamma=J$ we get $\tau(Bf^\Gamma f^\Gamma)=\tau(Bf^2)$ and $\tau(BJf^\Gamma)=\tau(Bf^\Gamma J)=\tau(BJf)$. The two products of $f$ and $f^\Gamma$ contribute $o(1)$ by Step~1. So \eqref{ratio:eq:square} becomes
\begin{equation}\label{ratio:eq:doubled}
 2d^2\,\tau\big[B\,(2Jf-f^2)\big]\le d^2\,\tau[BJ^2]+o(1)\le\tau_n(B)+o(1).
\end{equation}

\emph{Step 3.} Let $\zeta>0$ be such that $\psi(x)=0$ for $|x|\le\zeta$. Choose a continuous $g:[-1,1]\to[0,1]$ with $g(0)=0$ and $g(x)=1$ for $|x|\ge\zeta$. Then $2xf(x)-f(x)^2=x^2(2g-g^2)$ is nonnegative and equal to $x^2$ for $|x|\ge\zeta$, so it is at least $\psi(x)$. Apply \eqref{ratio:eq:doubled} to $B=\rho/\ranorm\rho$ and multiply by $n\ranorm\rho\le M$. Since $d^2n\,\tau=d\,\ratr$ on $\raHH_A\otimes\raC^d$, the result is $2d\,\ratr[(\rho\otimes I)\psi(J)]\le\ratr\rho+M\,o(1)$.
\end{raProof}

Equation \eqref{ratio:eq:orthogonal} says that $f(J)$ and its partial transpose are asymptotically orthogonal. For real devices $J$ equals its own partial transpose. So the part of $J$ away from the eigenvalue $0$ occurs in $J$ twice, and this is the reason for the factor $2$.

\subsection{One positive matrix instead of Bob}\label{ratio:sec:modelproof}

Here we prove Proposition~\ref{ratio:prop:model}. We may restrict $\raHH_A$ and $\raHH_C$ to the supports of $\rho_A$ and $\rho_C$. This changes neither the value of the witness nor the assumptions, and a matrix $\Theta$ on the smaller space is also admissible on the larger one. Put
\[
 \rho=\rho_A\otimes\rho_C,\qquad m=n_An_C,\qquad R=m\rho,\qquad \ranorm R\le M^2,\qquad \mathcal J=J_A\otimes J_C .
\]
On $\raHH_A\otimes\raHH_C$ let $\tau=\tau_m$, and on $\raHH_A\otimes\raHH_C\otimes\raC^d\otimes\raC^d$ let $\tilde\tau$ be the normalized trace. For a matrix $B$ on $\raHH_A\otimes\raHH_C$ we write $\tilde B=B\otimes I$ for its extension.

\subsubsection{Words in the witness operator}

\begin{ralemma}\label{ratio:lem:words}
Let $n\ge3$ and let $B_1,\dots,B_n$ be real matrices on $\raHH_A\otimes\raHH_C$ with $\ranorm{B_s}\le1$. Then
\begin{equation}\label{ratio:eq:words}
 \raE_U\sum_\ell\tau\big[S(V_\ell)B_1\,S(V_\ell)B_2\cdots S(V_\ell)B_n\big]
 =2d^4\,\rareal\tilde\tau\big[\mathcal J\tilde B_1\,\mathcal J\tilde B_2\cdots\mathcal J\tilde B_n\big]+O_n(1/d).
\end{equation}
\end{ralemma}

\begin{raProof}
Both sides are bounded by $2$, because of $|\tau[SB_1\cdots SB_n]|\le\tau(S^2)$ for a Hermitian contraction $S$, Lemma~\ref{ratio:lem:operator}(d) and \eqref{ratio:eq:rowbound}. So we may assume $d\ge n$. By (W2) we may replace $V_\ell=UW_\ell$ by a Haar distributed unitary $V$, and there are $d^2$ values of $\ell$. The product $\prod_sO_{i_sj_s}(V)$ is $d^{-n}\ratr[(\bigotimes_sP_{i_s})V^{\otimes n}(\bigotimes_sP_{j_s})V^{\dagger\otimes n}]$. Its average follows from Lemma~\ref{ratio:lem:haar} and \eqref{ratio:eq:permtrace}. With \eqref{ratio:eq:tsigma} we get
\[
 \raE\prod_sO_{i_sj_s}(V)=d^{-2n}\,d^{2n-2}\sum_{\sigma,\pi}(\mathcal G^{-1})_{\sigma\pi}\,t_\sigma(i_1,\dots,i_n)\,\overline{t_\pi(j_1,\dots,j_n)} .
\]
So the sum in \eqref{ratio:eq:words}, without the trace $\tau$, has the average $\sum_{\sigma,\pi}(\mathcal G^{-1})_{\sigma\pi}H_{\sigma\pi}$ with
\begin{equation}\label{ratio:eq:Hsigmapi}
 H_{\sigma\pi}=\sum_{i,j}t_\sigma(i_1,\dots,i_n)\,\overline{t_\pi(j_1,\dots,j_n)}\ (\hat A_{i_1}\otimes\hat C_{j_1})B_1\cdots(\hat A_{i_n}\otimes\hat C_{j_n})B_n .
\end{equation}
Lemma~\ref{ratio:lem:cut} applies to the family $\hat A_i\otimes\hat C_j$, since $\sum_{ij}(\hat A_i\otimes\hat C_j)^2=\sum_i\hat A_i^2\otimes\sum_j\hat C_j^2\preceq I$. For a common arc $I$ the norm of the product function is $\ranorm{t_\sigma}_I\ranorm{t_\pi}_I$. By Lemma~\ref{ratio:lem:tensor}
\[
 \ranorm{H_{\sigma\pi}}_\tau\le d^{\,2-(c_\sigma(I)+c_\pi(I))/2}\qquad\text{for every arc }I .
\]
$H_{\sigma\pi}$ vanishes if $\sigma$ or $\pi$ has a fixed point. Otherwise Lemma~\ref{ratio:lem:arcs}(a) gives $\ranorm{H_{\sigma\pi}}_\tau\le1$, and part (b) gives $\ranorm{H_{\sigma\sigma}}_\tau\le d^{-2}$ if $\sigma$ is not a natural cycle. Since $(\mathcal G^{-1})_{\sigma\pi}=\delta_{\sigma\pi}+O_n(1/d)$, all contributions except those of $\sigma=\pi=\gamma$ and $\sigma=\pi=\gamma^{-1}$ add up to $O_n(1/d)$. By \eqref{ratio:eq:response} $\mathcal J=d^{-2}\sum_{ij}\hat A_i\otimes\hat C_j\otimes P_i\otimes\bar P_j$. Comparing with \eqref{ratio:eq:tsigma} we find $\tau(H_{\gamma\gamma})=d^4\,\tilde\tau[\mathcal J\tilde B_1\cdots\mathcal J\tilde B_n]$. The matrices $\hat A_i,\hat C_j,B_s$ are real and $t_{\gamma^{-1}}=\overline{t_\gamma}$, so $H_{\gamma^{-1}\gamma^{-1}}=\overline{H_{\gamma\gamma}}$. The two terms together give the right side of \eqref{ratio:eq:words}.
\end{raProof}

The matrices $B_s$ may be arbitrary. In particular they need not be products of a matrix on $\raHH_A$ and a matrix on $\raHH_C$. This is important, because the lemma will be applied to functions of a joint operator $T$ of both parties.

\subsubsection{Duality}

For a real symmetric matrix $T$ on $\raHH_A\otimes\raHH_C$ and a unitary $U$ put $H_\ell=R^{1/2}S(V_\ell)R^{1/2}$ with $V_\ell=UW_\ell$, $H=\tilde R^{1/2}\mathcal J\tilde R^{1/2}$ and
\begin{equation}\label{ratio:eq:duals}
 \Psi_U(T)=\tau(T)+\sum_\ell\tau\big[(H_\ell-T)_+\big],\qquad
 \Psi(T)=\tau(T)+2d^4\,\tilde\tau\big[(H-\tilde T)_+\big].
\end{equation}
All $H_\ell$ and $H$ have norm at most $M^2$. Let $q$ be the maximum in \eqref{ratio:eq:model}.

\begin{ralemma}\label{ratio:lem:dual}
\textup{(a)} ${F_d^{\mathrm{Weyl}}}\le\raE_U\Psi_U(T)$ for every real symmetric $T$. \textup{(b)} There is a real symmetric $T_0\succeq0$ with $\Psi(T_0)\le q$. \textup{(c)} For every $\delta>0$ there is a real symmetric $T$ with $\delta I\preceq T\preceq(M^2+M^4/\delta+\delta)I$ and $\Psi(T)\le q+\delta$.
\end{ralemma}

\begin{raProof}
(a) Write $\sigma_{\ell|U}=\rho^{1/2}Z_\ell\rho^{1/2}$ with $Z_\ell\succeq0$ and $\sum_\ell Z_\ell=I$. Then $\ratr[\sigma_{\ell|U}S(V_\ell)]=\tau(Z_\ell H_\ell)$, and $0\preceq Z_\ell\preceq I$ implies
\[
 \sum_\ell\tau(Z_\ell H_\ell)=\tau(T)+\sum_\ell\tau\big(Z_\ell(H_\ell-T)\big)\le\tau(T)+\sum_\ell\tau\big((H_\ell-T)_+\big).
\]
(b) Consider the maximum of $2d^4\,\tilde\tau(ZH)$ over the Hermitian matrices $Z$ with $0\preceq Z\preceq I$ and $2d^4\,\rareal\mathcal E(Z)\preceq I$, where $\mathcal E=d^{-2}\ratraux$. It is at most $q$. To see this put $\Theta_0=2d^2\,\tilde\rho^{\,1/2}Z\tilde\rho^{\,1/2}$. Then $\ratr\Theta_0\mathcal J=2d^4\,\tilde\tau(ZH)$ and $\rareal\ratraux\Theta_0\preceq\rho$. The matrix $\Theta=\Theta_0+d^{-2}(\rho-\rareal\ratraux\Theta_0)\otimes I$ satisfies \eqref{ratio:eq:marginal}, and $\ratr\Theta\mathcal J=\ratr\Theta_0\mathcal J$ because $\ratraux\mathcal J=0$. Now $Z=\eta I$ with small $\eta>0$ satisfies all constraints strictly. By the duality theorem for semidefinite programs \cite{Watrous2018,Tavakoli2024} there is a multiplier $T_0\succeq0$ for the second constraint, real symmetric because the constraint is, such that the maximum equals
\[
 \max_{0\preceq Z\preceq I}\Big\{2d^4\,\tilde\tau(ZH)+\tau\big[T_0\big(I-2d^4\,\rareal\mathcal E(Z)\big)\big]\Big\}
 =\max_{0\preceq Z\preceq I}\Big\{\tau(T_0)+2d^4\,\tilde\tau\big[Z(H-\tilde T_0)\big]\Big\}=\Psi(T_0).
\]
(c) Let $r=M^2+M^4/\delta$ and $T=\min(T_0,r)+\delta I$, with the minimum taken for each eigenvalue. Let $P$ be the spectral projection of $\tilde T_0$ for $[0,r]$. In the block decomposition with respect to $P$ and $I-P$
\[
 P(H-\tilde T_0)P-(H-\tilde T)=\begin{pmatrix}\delta&-PH(I-P)\\-(I-P)HP&r+\delta-(I-P)H(I-P)\end{pmatrix}\succeq0,
\]
because the off-diagonal blocks have norm at most $M^2$, the lower right block is at least $r-M^2=M^4/\delta$, and $\delta\cdot M^4/\delta=M^4$. The trace of the positive part is monotone and does not increase under compression. So $\tilde\tau[(H-\tilde T)_+]\le\tilde\tau[(H-\tilde T_0)_+]$, and $\tau(T)\le\tau(T_0)+\delta$.
\end{raProof}

By part (a) we may insert any fixed $T$, in particular one that is good for the function $\Psi$. So it suffices to compare $\raE_U\Psi_U(T)$ with $\Psi(T)$.

\subsubsection{Comparison for a fixed threshold}

\begin{ralemma}\label{ratio:lem:compare}
Let $f$ be a real $C^\infty$ function on $\raR$ with $f(x)=0$ for $x\le0$, and let $0<\delta<c$. For all real symmetric $T$ with $\delta I\preceq T\preceq cI$
\begin{equation}\label{ratio:eq:compare}
 \raE_U\sum_\ell\tau\big[f(H_\ell-T)\big]=2d^4\,\tilde\tau\big[f(H-\tilde T)\big]+o(1),
\end{equation}
where $o(1)$ depends only on $d$, $f$, $\delta$, $c$ and $M$.
\end{ralemma}

\begin{raProof}
First, two bounds. Lemma~\ref{ratio:lem:operator}(d) and \eqref{ratio:eq:rowbound} give
\begin{equation}\label{ratio:eq:quadratic}
 \raE_U\sum_\ell\tau(H_\ell^2)\le\tfrac43M^4,\qquad 2d^4\,\tilde\tau(H^2)\le2M^4 .
\end{equation}
For the first one use $\tau(H_\ell^2)\le\ranorm R^2\tau(S(V_\ell)^2)$. For the second one use $\tilde\tau(H^2)\le\ranorm R^2\,\tilde\tau(\mathcal J^2)$ and $d^4\,\tilde\tau(\mathcal J^2)=d^2\tau(J_A^2)\cdot d^2\tau(J_C^2)\le1$.

Let $Y$ stand for one of the matrices $H_\ell$ or for $H$, and let $\tau$ and $T$ also stand for $\tilde\tau$ and $\tilde T$ in the second case. For $0\le s\le1$ the spectrum of $sY-T$ lies in $[-c-M^2,M^2]$. Let $g$ be a real $C^\infty$ function with compact support that agrees with $f$ on this interval, and write $g(x)=\int\hat g(\xi)e^{\raii\xi x}d\xi$ with a rapidly decreasing function $\hat g$. Put $h(s)=\tau[g(sY-T)]$. Since $T\succeq\delta I$ and $g=0$ on $[-c-M^2,0]$, the function $h$ vanishes for small $s$. So $h(0)=h'(0)=h''(0)=0$, and Taylor's formula gives
\begin{equation}\label{ratio:eq:taylor}
 \tau[f(Y-T)]=h(1)=\int_0^1(1-s)\big[h''(s)-h''(0)\big]ds .
\end{equation}
For a differentiable matrix path $B(s)$ the identity
\[
 \frac{d}{ds}e^B=\int_0^1 e^{wB}B'e^{(1-w)B}\,dw
\]
follows by expanding both exponentials and integrating powers of $w$ and $1-w$ term by term \cite{Higham2008}. By cyclicity $h'(s)=\tau[g'(sY-T)Y]$. Differentiating once more gives
\begin{equation}\label{ratio:eq:duhamel}
 h''(s)=-\int\hat g(\xi)\,\xi^2\int_0^1\tau\big[Y\,e^{\raii\xi w(sY-T)}\,Y\,e^{\raii\xi(1-w)(sY-T)}\big]\,dw\,d\xi .
\end{equation}
This trace has the form $\tau(YZ_1YZ_2)$, and $|\tau(YZ_1YZ_2)|\le\ranorm{Z_1}\ranorm{Z_2}\,\tau(Y^2)$ by the Cauchy--Schwarz inequality. So errors that are uniformly small in the norms of $Z_1$ and $Z_2$ stay small after $\raE_U\sum_\ell$ for $Y=H_\ell$, and after multiplication by $2d^4$ for $Y=H$, because of \eqref{ratio:eq:quadratic}. This allows two approximations whose error depends neither on the strategy nor on $T$ or $d$. First restrict the integral to $|\xi|\le\xi_0$. Then replace both exponential functions by Taylor polynomials of a sufficiently high degree. This is possible because the arguments are bounded.

After these replacements $h''(s)-h''(0)$ is a finite sum of terms $c_j(s)\,\tau[\text{word}]$, where the words are products of factors $Y$ and $T$. The number of terms, their degrees and the size of the coefficients are bounded independently of $d$ and of the strategy. The coefficients are real, because $\hat g(-\xi)=\overline{\hat g(\xi)}$ and the interval $|\xi|\le\xi_0$ is symmetric. The terms with exactly two factors $Y$ do not depend on $s$ and cancel in the difference. So every word contains $Y$ at least three times. Now insert $H_\ell=R^{1/2}S(V_\ell)R^{1/2}$ or $H=\tilde R^{1/2}\mathcal J\tilde R^{1/2}$. After a cyclic permutation each word is as in Lemma~\ref{ratio:lem:words}, up to bounded factors, with real matrices $B_s$ of the form $R^{1/2}T^aR^{1/2}$, $a\ge0$. By that lemma the sums over $\ell$, averaged over $U$, agree up to $O(1/d)$ with the corresponding expressions $2d^4\,\rareal\tilde\tau[\cdots]$ for $Y=H$. Since the coefficients and $\tilde\tau[g(H-\tilde T)]$ are real, this proves \eqref{ratio:eq:compare}.
\end{raProof}

\subsubsection{Conclusion}

\begin{raProof}[Proof of Proposition~\ref{ratio:prop:model}]
Let $\delta,\varepsilon\in(0,1)$ and let $T$ be the matrix from Lemma~\ref{ratio:lem:dual}(c). Choose a $C^\infty$ function $f$ on $\raR$ with $f=0$ on $(-\infty,0]$, $0\le f'\le1$ and $f'=1$ on $[\varepsilon,\infty)$. Then $0\le x_+-f(x)\le\varepsilon$ for $x>0$. Since $T\succeq\delta I$, the number of positive eigenvalues of $H_\ell-T$ is at most the number of eigenvalues of $H_\ell$ above $\delta$, which is at most $\delta^{-2}\ratr H_\ell^2$. With \eqref{ratio:eq:quadratic}
\[
 \raE_U\sum_\ell\tau\big[(H_\ell-T)_+-f(H_\ell-T)\big]\le\frac\varepsilon{\delta^2}\,\raE_U\sum_\ell\tau(H_\ell^2)\le\frac{2M^4\varepsilon}{\delta^2}.
\]
Therefore Lemma~\ref{ratio:lem:dual}(a), Lemma~\ref{ratio:lem:compare} and $f(x)\le x_+$ give
\[
 {F_d^{\mathrm{Weyl}}}\le\tau(T)+\raE_U\sum_\ell\tau\big[f(H_\ell-T)\big]+\frac{2M^4\varepsilon}{\delta^2}
 \le\Psi(T)+\frac{2M^4\varepsilon}{\delta^2}+o(1)\le q+\delta+\frac{2M^4\varepsilon}{\delta^2}+o(1),
\]
where $o(1)$ depends on $d$, $M$, $\delta$ and $\varepsilon$. Given a tolerance, choose first $\delta$, then $\varepsilon$ and finally a bound for $d$.
\end{raProof}

In this argument one threshold $T$ is used for all inputs $U$. This is a legitimate upper bound by Lemma~\ref{ratio:lem:dual}(a). The converse inequality ${F_d^{\mathrm{Weyl}}}\ge q-o(1)$ for the best Bob is not needed.

\subsection{Random signs and a random phase}\label{ratio:sec:signs}

Secs.~\ref{ratio:sec:signs} to \ref{ratio:sec:majorant} prove Proposition~\ref{ratio:prop:majorant}. For a square matrix $\omega$ let
\begin{equation}\label{ratio:eq:circlefunction}
 \racircnorm\omega=\frac1{2\pi}\int_0^{2\pi}\ranorm{\rareal(e^{\raii\theta}\omega)}_1\,d\theta .
\end{equation}
We call this the \emph{circle norm}. The central statement is the following bound.

\begin{raproposition}[Circle bound]\label{ratio:prop:circle}
Let $D$ be a Haar distributed balanced reflection. For all $n$ and all density matrices $\Omega$ on $\raC^n\otimes\raC^d$ with $\omega=\ratraux\Omega$
\begin{equation}\label{ratio:eq:circle}
 \raE\,\ranorm{\rareal\ratraux[\Omega\,(I\otimes D)]}_1\le\racircnorm\omega+o(1),
\end{equation}
where $o(1)$ depends only on $d$.
\end{raproposition}

So the random reflection does no better than a random phase. The proof has three steps. We first treat two \emph{independent} reflections in place of $D$ and its complex conjugate. Sec.~\ref{ratio:sec:decoupling} shows that the conjugate may be replaced by an independent copy if $\Omega$ satisfies a bound. Sec.~\ref{ratio:sec:majorant} removes the bound.

It is convenient to use another form of the left side. Write $\Omega=\sum_a\raket{\omega_a}\rabra{\omega_a}$ and reshape the vectors $\raket{\omega_a}$ into $n\times d$ matrices $K_a$. For the row $K=(K_1,\dots,K_k)$ of these matrices
\begin{equation}\label{ratio:eq:Kraus}
 \ratraux[\Omega(I\otimes D^\raT)]=\Phi(D),\qquad \Phi(D)=K(I_k\otimes D)K^\dagger,\qquad \omega=KK^\dagger .
\end{equation}
Since $D^\raT$ has the same distribution as $D$, we have to bound $\raE\ranorm{\rareal\Phi(D)}_1$.

\subsubsection{Determinants with random signs}

\begin{ralemma}\label{ratio:lem:signs}
Let $\Pi_1,\dots,\Pi_m$ be orthogonal projections with $\sum_j\Pi_j=I$, let $\epsilon_1,\dots,\epsilon_m$ be independent signs that are $\pm1$ with probability $\frac12$ each, and put $D_\epsilon=\sum_j\epsilon_j\Pi_j$, $\Pi_+=\frac12(I+D_\epsilon)$. For a square matrix $M$ let $\det_+M$ be the determinant of its compression to the range of $\Pi_+$, with $\det_+M=1$ if $\Pi_+=0$.\\
\textup{(a)} If $M\succ0$, then $\raE\log\det_+M\le\log\det\frac12(I+M)$.\\
\textup{(b)} If $A$ and $B$ are invertible, then
\begin{equation}\label{ratio:eq:unitarymax}
 \raE\log\big|\det\big(A\Pi_++B(I-\Pi_+)\big)\big|\le\max_{W\ \mathrm{unitary}}\log\big|\det\tfrac12(A+BW)\big|,
\end{equation}
where $\log0=-\infty$.
\end{ralemma}

\begin{raProof}
(a) We have $\det_+M=\det(M\Pi_++I-\Pi_+)$, and
\[
 M\Pi_++I-\Pi_+=\tfrac12(I+M)+\tfrac12(M-I)D_\epsilon=\tfrac12(I+M)(I+CD_\epsilon),\qquad C=(I+M)^{-1}(M-I).
\]
$C$ is Hermitian with $\ranorm C<1$. We show $\raE\log\det(I+CD_\epsilon)\le0$ by replacing the signs one after the other by $0$. Let $D'=\sum_{i\ne j}\epsilon_i'\Pi_i$ with fixed numbers $\epsilon_i'\in\{-1,0,1\}$. For $-1\le s\le1$
\[
 \frac{\det(I+C(D'+s\Pi_j))}{\det(I+CD')}=\det\big(I+s\,(I+CD')^{-1}C\,\Pi_j\big),
\]
which is the determinant of the compression of $I+sC_0$ to the range of $\Pi_j$, with $C_0=(I+CD')^{-1}C=C(I+D'C)^{-1}$. The two expressions for $C_0$ show that $C_0$ is Hermitian. The numerator does not vanish for $-1\le s\le1$, because $\ranorm{C(D'+s\Pi_j)}<1$. So this compression is positive definite for all these $s$, and the logarithm of its determinant is a concave function of $s$. Its mean over $s=\pm1$ is at most its value at $s=0$, which is $0$. Hence averaging over $\epsilon_j$ can be replaced by $\epsilon_j=0$ in an upper bound. Repeat this for all signs.

(b) First let $B=I$. By the polar decomposition the block matrix $\begin{pmatrix}|A^\dagger|&A\\A^\dagger&|A|\end{pmatrix}$ is positive semidefinite. So are its compressions, and therefore $|\det_+A|^2\le\det_+|A|\,\det_+|A^\dagger|$. The matrices $|A|$ and $|A^\dagger|$ have the same eigenvalues, which are the singular values $a_j$ of $A$. Part (a) gives $\raE\log|\det_+A|\le\sum_j\log\frac12(1+a_j)$. For general $B$ apply this to $B^{-1}A$. The right side then becomes $\log|\det B|+\sum_j\log\frac12(1+a_j)$ with the singular values $a_j$ of $B^{-1}A$. If $B^{-1}A=W_1\,\mathrm{diag}(a_j)\,W_2$ is the singular value decomposition, then $W=W_1W_2$ gives this value on the right side of \eqref{ratio:eq:unitarymax}.
\end{raProof}

\subsubsection{A fixed reflection in a second block}

\begin{ralemma}\label{ratio:lem:blocks}
Let $Y\succ0$ be a matrix on $\raC^{q_1}\oplus\raC^{q_2}$, let $D_\epsilon$ be a random reflection on $\raC^{q_1}$ as in Lemma~\ref{ratio:lem:signs}, and let $D_0$ be a fixed reflection on $\raC^{q_2}$. Then
\begin{equation}\label{ratio:eq:gmax}
 \raE\log|\det(I+\raii Y(D_\epsilon\oplus D_0))|\le\sup_Zg(Z),\qquad g(Z)=\log\det(I+YZ)-\tfrac12\log\det(I+Z^2),
\end{equation}
where the supremum is over the block diagonal matrices $Z=Z_1\oplus Z_2\succ0$.
\end{ralemma}

\begin{raProof}
Write $Y^{-1}=\begin{pmatrix}a&c\\c^\dagger&e\end{pmatrix}$ in blocks. Elimination of the second block gives
\[
 \det\big(Y^{-1}+\raii(D_\epsilon\oplus D_0)\big)=\det(e+\raii D_0)\,\det(S_1+\raii D_\epsilon),\qquad S_1=a-c\,(e+\raii D_0)^{-1}c^\dagger .
\]
Here $S_1+\raii D_\epsilon=(S_1+\raii I)\Pi_++(S_1-\raii I)(I-\Pi_+)$. The matrices $S_1\pm\raii I$ are invertible, because $Y^{-1}+\raii(\pm I\oplus D_0)$ has the positive definite Hermitian part $Y^{-1}$. The unitary matrices $W=(I-\raii T)(I+\raii T)^{-1}$ with Hermitian $T$ are dense in the unitary group, and
\[
 \tfrac12\big[(S_1+\raii I)+(S_1-\raii I)W\big]=(S_1-T)(I+\raii T)^{-1}.
\]
With \eqref{ratio:eq:unitarymax}, and $T$ replaced by $-T$, we obtain
\[
 \raE\log|\det(Y^{-1}+\raii(D_\epsilon\oplus D_0))|\le\sup_{T=T^\dagger}\Big\{\log\big|\det\big(Y^{-1}+(T\oplus\raii D_0)\big)\big|-\tfrac12\log\det(I+T^2)\Big\}.
\]
It suffices to consider $T$ for which $a+T$ is invertible. Elimination of the first block gives the factor $\det(a+T)\det(S_2+\raii D_0)$ with the Hermitian matrix $S_2=e-c^\dagger(a+T)^{-1}c$. Let $\lambda_j$ be its eigenvalues. In an eigenbasis of $S_2$ the diagonal elements of $(S_2+\raii D_0)(S_2+\raii D_0)^\dagger=S_2^2+I+\raii(D_0S_2-S_2D_0)$ are $\lambda_j^2+1$. So Hadamard's inequality gives $|\det(S_2+\raii D_0)|\le\prod_j(1+\lambda_j^2)^{1/2}$. This product is the value of $|\det(S_2+T')|\,\det(I+T'^2)^{-1/2}$ for $T'=S_2^{-1}$, or its limit if some $\lambda_j=0$. With $Z=T\oplus T'$ and the factor $\det Y$ restored we get the bound
\[
 \raE\log|\det(I+\raii Y(D_\epsilon\oplus D_0))|\le\sup_{Z=Z_1\oplus Z_2=Z^\dagger}\big\{\log|\det(I+YZ)|-\tfrac12\log\det(I+Z^2)\big\}.
\]
In a basis that diagonalizes $Z_1$ and $Z_2$, $\det(I+YZ)$ is the sum over all sets of basis vectors of the corresponding principal minor of $Y$ times the product of the eigenvalues of $Z$ in this set. The minors are positive. So replacing $Z$ by $|Z|$ does not decrease the expression, and by continuity we may restrict it to $Z\succ0$.
\end{raProof}

\subsubsection{The optimal block matrix}

For $0\le\theta<2\pi$ let
\begin{equation}\label{ratio:eq:Vtheta}
 V_\theta=(I_{q_1}\otimes X_0)\oplus(I_{q_2}\otimes X_\theta),\qquad X_\theta=\begin{pmatrix}0&e^{\raii\theta}\\e^{-\raii\theta}&0\end{pmatrix}.
\end{equation}

\begin{ralemma}\label{ratio:lem:stationary}
For $Y\succ0$ on $\raC^{q_1}\oplus\raC^{q_2}$ and $g$ as in \eqref{ratio:eq:gmax}
\begin{equation}\label{ratio:eq:stationary}
 \sup_Zg(Z)=\frac1{4\pi}\int_0^{2\pi}\log|\det(I+\raii\,(Y\otimes I_2)V_\theta)|\,d\theta .
\end{equation}
\end{ralemma}

\begin{raProof}
\emph{The supremum is attained.} Write the eigenvalues of $Z$ as $\tan\alpha_j$ with $0<\alpha_j<\pi/2$. By the expansion in principal minors, $e^{g(Z)}$ is a sum of products of the numbers $\sin\alpha_j$ and $\cos\alpha_j$ with positive coefficients. It extends continuously to $0\le\alpha_j\le\pi/2$, so the supremum is attained for some eigenbases and some angles in this closed range. As a function of a single $\alpha_j$ it has the form $a'\cos\alpha_j+b'\sin\alpha_j$. Here $a',b'>0$, because for any values of the other angles at least one product of their sines and cosines is positive. So no angle of a maximum is $0$ or $\pi/2$.

\emph{Stationarity.} Let $Z\succ0$ be a maximum. The derivative of $g$ in the direction of a block diagonal Hermitian matrix $Z'$ is $\ratr[(Y^{-1}+Z)^{-1}Z']-\ratr[Z(I+Z^2)^{-1}Z']$. So the diagonal blocks of $M=(Y^{-1}+Z)^{-1}$ are those of $Z(I+Z^2)^{-1}$. With $\Lambda=(I+Z^2)^{1/2}$ this means
\begin{equation}\label{ratio:eq:offdiagonal}
 \Lambda M\Lambda-Z=\begin{pmatrix}0&C\\ C^\dagger&0\end{pmatrix}=:Q .
\end{equation}

\emph{Comparison.} In the following $Y,Z,\Lambda,M,Q$ also stand for $Y\otimes I_2$ etc. The matrix $V_\theta$ commutes with $Z$ and $\Lambda$, and $V_\theta^2=I$. We have
\begin{equation}\label{ratio:eq:factorisation}
 \Lambda\,(I+YZ)^{-1}(I+\raii YV_\theta)=(I+\raii QV_\theta)\,\Lambda^{-1}(I+\raii ZV_\theta).
\end{equation}
Indeed, $(I+YZ)^{-1}(I+\raii YV_\theta)=M(Y^{-1}+\raii V_\theta)=I+M(\raii V_\theta-Z)$. On the right side insert $Q=\Lambda M\Lambda-Z$ and use $(I-\raii ZV_\theta)(I+\raii ZV_\theta)=I+Z^2=\Lambda^2$ and $V_\theta(I+\raii ZV_\theta)=V_\theta+\raii Z$. Both sides are equal to $\Lambda+\Lambda M(\raii V_\theta-Z)$. The matrix $\Lambda^{-1}(I+\raii ZV_\theta)$ is unitary. Taking absolute values of determinants, and counting the factor $I_2$, we get
\[
 \log|\det(I+\raii YV_\theta)|=2g(Z)+\log|\det(I+\raii QV_\theta)| .
\]
By \eqref{ratio:eq:offdiagonal} $\det(I+\raii QV_\theta)=\det(I+C^\dagger C\otimes X_0X_\theta)$, and $X_0X_\theta=\mathrm{diag}(e^{-\raii\theta},e^{\raii\theta})$. If $c_j\ge0$ are the eigenvalues of $C^\dagger C$, then $\log|\det(I+\raii QV_\theta)|=2\sum_j\log|1+c_je^{\raii\theta}|$. In fact $c_j<1$. Since $0\prec M\prec Z^{-1}$, the definition of $Q$ gives $-Z\prec Q\prec Z^{-1}$. Taking Schur complements in the two inequalities gives
\[
 C^\dagger Z_1^{-1} C\prec Z_2,\qquad C Z_2 C^\dagger\prec Z_1^{-1}.
\]
Thus $(C^\dagger C)Z_2(C^\dagger C)\preceq C^\dagger Z_1^{-1}C\prec Z_2$. Testing eigenvectors of $C^\dagger C$ proves the assertion. Consequently the real part of the uniformly convergent series for $\log(1+c_je^{\raii\theta})$ has mean zero. The mean of $\log|\det(I+\raii YV_\theta)|$ is exactly $2g(Z)$.
\end{raProof}

\subsubsection{From determinants to trace norms}

\begin{raproposition}\label{ratio:prop:phase}
Let $D_\epsilon$ be a random reflection on $\raC^{q_1}$ as in Lemma~\ref{ratio:lem:signs}, $D_0$ a fixed reflection on $\raC^{q_2}$, and let $W_1$, $W_2$ be matrices of the sizes $q_1\times n$ and $q_2\times n$. Then
\begin{equation}\label{ratio:eq:phase}
 \raE\,\ranorm{W_1^\dagger D_\epsilon W_1+W_2^\dagger D_0W_2}_1\le\frac1{2\pi}\int_0^{2\pi}\ranorm{W_1^\dagger W_1+e^{\raii\theta}W_2^\dagger W_2}_1\,d\theta .
\end{equation}
\end{raproposition}

\begin{raProof}
Let $W$ be the $(q_1+q_2)\times n$ matrix with the blocks $W_1,W_2$ and let $t>0$. Lemmas~\ref{ratio:lem:blocks} and \ref{ratio:lem:stationary} give
\[
 \raE\log|\det(I+\raii Y(D_\epsilon\oplus D_0))|\le\frac1{4\pi}\int_0^{2\pi}\log|\det(I+\raii(Y\otimes I_2)V_\theta)|\,d\theta
\]
for $Y\succ0$. By continuity this also holds for $Y=tWW^\dagger$, since the determinants have absolute value at least $1$. With $\det(I+AB)=\det(I+BA)$ it becomes
\begin{equation}\label{ratio:eq:logdet}
 \raE\log|\det(I+\raii tH_\epsilon)|\le\frac1{4\pi}\int_0^{2\pi}\log|\det(I+\raii tH_\theta)|\,d\theta,
\end{equation}
where $H_\epsilon=W_1^\dagger D_\epsilon W_1+W_2^\dagger D_0W_2$ and
\[
 H_\theta=(W\otimes I_2)^\dagger V_\theta(W\otimes I_2)=\begin{pmatrix}0&C_\theta\\ C_\theta^\dagger&0\end{pmatrix},\qquad C_\theta=W_1^\dagger W_1+e^{\raii\theta}W_2^\dagger W_2 .
\]
For real $s$ we have $|s|=\frac2\pi\int_0^\infty\log|1+\raii ts|\,t^{-2}dt$. Applied to the eigenvalues of a Hermitian matrix $H$ this gives $\ranorm H_1=\frac2\pi\int_0^\infty\log|\det(I+\raii tH)|\,t^{-2}dt$. Integrate \eqref{ratio:eq:logdet} with this weight and use $\ranorm{H_\theta}_1=2\ranorm{C_\theta}_1$.
\end{raProof}

\begin{racorollary}\label{ratio:cor:independent}
Let $\Phi$ and $\omega$ be as in \eqref{ratio:eq:Kraus} with $\ratr\omega=1$. For independent Haar distributed balanced reflections $D$ and $E$
\begin{equation}\label{ratio:eq:independent}
 \raE\,\ranorm{\tfrac12(\Phi(D)+\overline{\Phi(E)})}_1\le\racircnorm\omega+d^{-1/2}.
\end{equation}
\end{racorollary}

\begin{raProof}
Let $W_1=K^\dagger/\sqrt2$ and $W_2=K^\raT/\sqrt2$. Since $\bar E=E^\raT$,
\[
 W_1^\dagger(I_k\otimes D)W_1=\tfrac12\Phi(D),\qquad W_2^\dagger(I_k\otimes E^\raT)W_2=\tfrac12\overline{\Phi(E)},\qquad W_1^\dagger W_1=\tfrac12\omega,\quad W_2^\dagger W_2=\tfrac12\bar\omega .
\]
Let $e_1,\dots,e_d$ be a Haar distributed orthonormal basis, let $\epsilon_j$ be independent random signs, and let $D_\epsilon=\sum_j\epsilon_j\raket{e_j}\rabra{e_j}$. For fixed $E$ and a fixed basis Proposition~\ref{ratio:prop:phase} applies to $I_k\otimes D_\epsilon$ and $D_0=I_k\otimes E^\raT$. The right side of \eqref{ratio:eq:phase} is the mean of $\ranorm{\frac12(\omega+e^{\raii\theta}\bar\omega)}_1=\ranorm{\rareal(e^{-\raii\theta/2}\omega)}_1$. Since $\ranorm{\rareal(e^{\raii\theta}\omega)}_1$ has the period $\pi$, this mean is $\racircnorm\omega$.

The number of positive signs in $D_\epsilon$ differs from $d/2$ by a number $r$ with $\raE|r|\le(\raE r^2)^{1/2}=\sqrt d/2$. Flip $|r|$ randomly chosen signs of the type that is in excess. The result is a Haar distributed balanced reflection $D$. The matrix $|D-D_\epsilon|$ is twice the projection onto the span of $|r|$ basis vectors. The choice of these vectors is independent of the Haar distributed basis, so $\raE|D-D_\epsilon|=\frac{2\raE|r|}dI\preceq d^{-1/2}I$. Therefore $\raE\ranorm{\frac12(\Phi(D)-\Phi(D_\epsilon))}_1\le\frac12\ratr K(I\otimes\raE|D-D_\epsilon|)K^\dagger\le\frac12d^{-1/2}$.
\end{raProof}

\subsection{Replacing the complex conjugate by an independent copy}\label{ratio:sec:decoupling}

For Haar distributed $D$ the matrices $D$ and $D^\raT=\bar D$ are not independent. It is known that a unitarily invariant random matrix and its transpose are asymptotically free \cite{MingoPopa2016}. We need a version of this statement that is uniform in the size of an additional tensor factor.

\begin{ralemma}[Decoupling]\label{ratio:lem:decoupling}
Let $D$ and $E$ be independent Haar distributed balanced reflections and let $m\ge1$. Assign to every position $j\in\{1,\dots,m\}$ one of the types $D$ and $D^\raT$. Put $D^{(j)}=\tilde D^{(j)}=D$ if $j$ has the type $D$, and $D^{(j)}=D^\raT$, $\tilde D^{(j)}=E^\raT$ if $j$ has the type $D^\raT$. Then for all $k$ and all contractions $B_1,\dots,B_m$ on $\raC^k\otimes\raC^d$
\begin{equation}\label{ratio:eq:decoupling}
 \Big|\raE\,\tau\Big[\prod_{j=1}^m(I_k\otimes D^{(j)})B_j\Big]-\raE\,\tau\Big[\prod_{j=1}^m(I_k\otimes\tilde D^{(j)})B_j\Big]\Big|\le\frac{C_m}d,
\end{equation}
where $C_m$ depends only on $m$.
\end{ralemma}

\begin{raProof}
The left side is at most $2$, so we may assume $d\ge m$. We may also assume that both types occur. A permutation $\pi\in S_m$ is called \emph{pure} if $j$ and $\pi(j)$ always have the same type, and \emph{mixed} otherwise.

\emph{Step 1, coefficients.} By Lemma~\ref{ratio:lem:haar} $\raE D^{\otimes m}=\sum_\pi a_\pi P_\pi$ with coefficients $a_\pi$. Let $b_\pi=d^{|\pi|}a_\pi$. Taking the trace with $P_\sigma^\dagger$ and dividing by $d^{m-|\sigma|}$ gives
\begin{equation}\label{ratio:eq:triangular}
 \sum_\pi d^{\,|\sigma|-|\pi|-|\pi^{-1}\sigma|}\,b_\pi=\begin{cases}1,&\text{if all cycles of }\sigma\text{ have even length,}\\0,&\text{otherwise,}\end{cases}
\end{equation}
because $\ratr D^r$ is $0$ for odd $r$ and $d$ for even $r$. The exponents are at most $0$ by the triangle inequality for the length. So the matrix of this linear system converges for $d\to\infty$, with an error $O_m(1/d)$. In the limit only the $\pi$ with $|\pi|+|\pi^{-1}\sigma|=|\sigma|$ contribute. We write $\pi\le\sigma$ in this case. If the permutations are ordered by their length, the limiting matrix is triangular with diagonal $1$. Hence $b_\pi=b_\pi^\infty+O_m(1/d)$, where $b^\infty$ solves the limiting system.

If $\pi\le\sigma$, then every cycle of $\pi$ is contained in a cycle of $\sigma$. Indeed, $\sigma$ is obtained from $\pi$ by $|\sigma|-|\pi|$ transpositions, and each of them must increase the length, that is, join two cycles. In particular, $\pi$ is pure if $\sigma$ is pure. A pure permutation is a pair of permutations of the positions of the two types, and the length is additive. So for pure $\sigma$ the limiting system is the product of the limiting systems for the two types, and its solution is $b_\pi^\infty=b^\infty_{\pi_1}b^\infty_{\pi_2}$ for $\pi=(\pi_1,\pi_2)$. The products of the coefficients for the two types are exactly the coefficients of the expansion for independent $D$ and $E$. There only pure permutations occur. So the coefficients of the two expansions differ by $O_m(d^{-|\pi|-1})$ for pure $\pi$ and by $O_m(d^{-|\pi|})$ for mixed $\pi$.

\emph{Step 2, contractions.} Let $\alpha_j$ and $\beta_j$ be the row and the column index of $B_j$ in $\raC^d$, so that $B_j$ has the $k\times k$ blocks $(B_j)_{\alpha_j\beta_j}$. The factor $D^{(j)}$ stands between $B_{j-1}$ and $B_j$ and has the row index $\beta_{j-1}$ and the column index $\alpha_j$, where $\beta_0=\beta_m$. Before the transposition the row and column indices of $D$ are therefore $(\beta_{j-1},\alpha_j)$ for the type $D$ and $(\alpha_j,\beta_{j-1})$ for the type $D^\raT$. Replace the product of the elements of the $D^{(j)}$ by $P_\pi$, that is, by Kronecker symbols that identify the row index at $j$ with the column index at $\pi(j)$. This identifies the $2m$ indices in $m$ pairs. Let $T_\pi$ be the resulting value of $\ratr\prod_j(I_k\otimes D^{(j)})B_j$. We claim
\begin{equation}\label{ratio:eq:contraction}
 |T_\pi|\le k\,d^{|\pi|+1}\ \text{ for pure }\pi,\qquad |T_\pi|\le k\,d^{|\pi|}\ \text{ for mixed }\pi .
\end{equation}
Together with Step~1 this proves the lemma after division by $kd$.

Cut the cyclic product before one of the $B_j$ and read the factors in the order of the product. Each pair of identified indices is \emph{opened} where it is met first and \emph{closed} where it is met for the second time. Consider $B_j$ as a matrix whose rows are labeled by the index in $\raC^k$ and by those of the indices $\alpha_j,\beta_j$ that are closed at $j$, and whose columns are labeled by the index in $\raC^k$ and by those that are opened. It is extended by the identity on all other open indices. If $\alpha_j$ is closed and $\beta_j$ is opened, this matrix is $B_j$ and has norm at most $1$. If both are opened or both are closed, the norm is at most $\sqrt d$, because $\sum_{\alpha\beta}(B_j)_{\alpha\beta}(B_j)_{\alpha\beta}^\dagger\preceq d\,I$ and the same with the factors exchanged. If $\alpha_j$ is opened and $\beta_j$ is closed, it is a $d\times d$ array of blocks of norm at most $1$ and has norm at most $d$. If $\alpha_j,\beta_j$ form one pair at the same vertex, open $\alpha_j$ first and close $\beta_j$ immediately. The resulting factor is $\sum_\alpha(B_j)_{\alpha\alpha}$, with norm at most $d$ by the triangle inequality. In each case the exponent of $d$ is $\frac12$ plus half the number of opened $\alpha$ minus half the number of opened $\beta$ at $j$. Every pair is opened once, so $m$ indices are opened in total. The sum of all exponents is therefore the number of pairs that are opened at an index $\alpha$. The remaining trace over $\raC^k$ contributes the factor $k$. This gives
\begin{equation}\label{ratio:eq:opened}
 |T_\pi|\le k\,d^{\,N_\alpha},\qquad N_\alpha=\text{number of pairs opened at an index }\alpha .
\end{equation}

\emph{Step 3, choice of the cut.} Average $N_\alpha$ over the $m$ possible cuts. A pair of two indices $\alpha$ contributes $1$ and a pair of two indices $\beta$ contributes $0$. For a pair of $\alpha$ at the position $j$ and $\beta$ at the position $j+\delta$, $0\le\delta<m$, the index $\alpha$ is met first except for $\delta$ cuts. So it contributes $1-\delta/m$. By the rule for $P_\pi$, an arrow $j\mapsto\pi(j)$ between two positions of type $D$ gives a pair with $\delta\equiv j-1-\pi(j)$, and between two positions of type $D^\raT$ a pair with $\delta\equiv\pi(j)-1-j$ modulo $m$. An arrow from type $D$ to type $D^\raT$ gives a pair of two $\beta$, and an arrow in the other direction a pair of two $\alpha$.

Consider a cycle of $\pi$ of length $r$. If all its positions have the same type, the sum of the $\delta$ is congruent to $-r$ modulo $m$. Since it is not negative, it is at least $m-r$. So the cycle contributes at most $r-(m-r)/m=r-1+r/m$. If both types occur, there are equally many arrows in both directions, say $a\ge1$, and the contribution is at most $(r-2a)+a\le r-1$. The sum over all cycles is at most $\sum(r-1)+\sum r/m=|\pi|+1$, with strict inequality if $\pi$ is mixed. For at least one cut $N_\alpha$ does not exceed its mean. Since $N_\alpha$ is an integer, this proves \eqref{ratio:eq:contraction}.
\end{raProof}

\begin{ralemma}\label{ratio:lem:boundedcase}
Let $\Phi$, $\omega$ and $k$ be as in \eqref{ratio:eq:Kraus} with $\ratr\omega=1$, and suppose $2kd\,\ranorm{\rareal\omega}\le c$. Then $\raE\ranorm{\rareal\Phi(D)}_1\le\racircnorm\omega+o(1)$, where $o(1)$ depends only on $d$ and $c$.
\end{ralemma}

\begin{raProof}
Let $W_1=K^\dagger/\sqrt2$, $W_2=K^\raT/\sqrt2$ and $W$ be as in Sec.~\ref{ratio:sec:signs}, and let $Y=2kd\,WW^\dagger$, a matrix of size $2kd$. For $\Delta=(I_k\otimes D)\oplus(I_k\otimes E^\raT)$ we have $\frac12(\Phi(D)+\overline{\Phi(E)})=W^\dagger\Delta W$ and
\[
 \ranorm{W^\dagger\Delta W}_1=\ranorm{(WW^\dagger)^{1/2}\Delta\,(WW^\dagger)^{1/2}}_1=\tau\big|Y^{1/2}\Delta Y^{1/2}\big| .
\]
Moreover $\ranorm Y=2kd\ranorm{W^\dagger W}=2kd\ranorm{\rareal\omega}\le c$. Let $\varepsilon>0$ and choose a real polynomial $p$ with $||x|-p(x)|\le\varepsilon$ on $[-c,c]$. Up to an error $\varepsilon$ we may replace $\tau|Y^{1/2}\Delta Y^{1/2}|$ by $\tau[p(Y^{1/2}\Delta Y^{1/2})]$. This is a combination of a constant and of $\tau[(\Delta Y)^m]$ with $m\ge1$. Expanding $(\Delta Y)^m$ with respect to the two blocks gives words as in Lemma~\ref{ratio:lem:decoupling}, where the $B_j$ are the blocks of $Y/c$. So replacing $E=D$ by an independent copy $E$ changes the mean by at most $2\varepsilon+O(1/d)$, with a constant that depends on $p$ and $c$. For $E=D$ the left side is $\ranorm{\rareal\Phi(D)}_1$. For independent $E$ use Corollary~\ref{ratio:cor:independent}.
\end{raProof}

\subsection{Arbitrary marginals and the proof of the majorants}\label{ratio:sec:majorant}

\subsubsection{Logarithmic bins}

The following lemma is used twice, for the marginals $\rho_A,\rho_C$ of a strategy and for the test states of Proposition~\ref{ratio:prop:circle}.

\begin{ralemma}\label{ratio:lem:bins}
Let $p_1,\dots,p_n>0$ with $\sum_up_u=1$, and let $s>0$. For $\vartheta\in[0,s)$ say that $u$ and $w$ belong to the same bin if $\lfloor(\log p_u+\vartheta)/s\rfloor=\lfloor(\log p_w+\vartheta)/s\rfloor$, and write $u\not\sim w$ otherwise. If the numbers $a_{uw}\ge0$ satisfy $\sum_wa_{uw}\le1$ for all $u$ and $\sum_ua_{uw}\le1$ for all $w$, then
\begin{equation}\label{ratio:eq:bins}
 \frac1s\int_0^s\ \sum_{u\not\sim w}\sqrt{p_up_w}\,a_{uw}\ d\vartheta\ \le\ \frac2s .
\end{equation}
\end{ralemma}

\begin{raProof}
The fraction of all $\vartheta$ for which $u$ and $w$ belong to different bins is $\min(1,|\log(p_u/p_w)|/s)$. We have $\sqrt{xy}\,|\log(x/y)|\le x+y$ for $x,y>0$. So the left side of \eqref{ratio:eq:bins} is at most $\frac1s\sum_{u,w}(p_u+p_w)\,a_{uw}\le\frac2s$.
\end{raProof}

The ratio of two numbers $p_u$ in the same bin is less than $e^s$. Consider a density matrix with the eigenvalues $p_u$ and its normalized restriction to a bin with $n'$ elements. The mean of the eigenvalues of the restriction is $1/n'$. So its norm is at most $e^s/n'$.

\begin{raProof}[Proof of Lemma~\ref{ratio:lem:bounded}]
Take a real strategy, and restrict $\raHH_A$ and $\raHH_C$ to the supports of the marginals. Choose real eigenbases of $\rho_A$ and $\rho_C$ with eigenvalues $p_u$ and $q_x$, and bins for both with independent uniform $\vartheta$ and $\vartheta'$. Let $A_D'$ and $C_E'$ be the block diagonal parts of $A_D$ and $C_E$. They are real symmetric contractions. Denote the corresponding coefficients and witness operators by $\hat A_i'$, $\hat C_j'$, $S'(V)$, and let ${F_d^{\mathrm{Weyl}}}'=\raE_U\sum_\ell\ratr[\sigma_{\ell|U}S'(V_\ell)]$.

\emph{The change of the value.} Let $\rho=\rho_A\otimes\rho_C$ and use the inner product $(S,T)_\rho=\ratr(\rho^{1/2}S^\dagger\rho^{1/2}T)$ with the norm $|S|_\rho$. In the eigenbasis of $\rho$, $|S|_\rho^2$ is the sum of $|S_{uw}|^2$ times the square root of the product of the two eigenvalues. Write $\sigma_{\ell|U}=\rho^{1/2}Z_\ell\rho^{1/2}$ with $0\preceq Z_\ell$ and $\sum_\ell Z_\ell=I$. Then $\sum_\ell|Z_\ell|_\rho^2\le\sum_\ell\ratr\rho Z_\ell^2\le1$. By the Cauchy--Schwarz inequality and \eqref{ratio:eq:Omoment}
\[
 |{F_d^{\mathrm{Weyl}}}-{F_d^{\mathrm{Weyl}}}'|^2\le\raE_U\sum_\ell|S(V_\ell)-S'(V_\ell)|_\rho^2=\frac{d^2}{d^2-1}\sum_{i,j}|\hat A_i\otimes\hat C_j-\hat A_i'\otimes\hat C_j'|_\rho^2 .
\]
A matrix element of $\hat A_i\otimes\hat C_j$ is removed only if it lies outside the bins at Alice or at Charlie. Let $a_{uw}=\sum_i|(\hat A_i)_{uw}|^2$ and define $c_{xy}$ in the same way for Charlie. By Lemma~\ref{ratio:lem:operator}(a) the rows and columns of both arrays have sums of at most $1$. So $\sum_{u,w}\sqrt{p_up_w}\,a_{uw}\le\frac12\sum_{u,w}(p_u+p_w)a_{uw}\le1$. Together with Lemma~\ref{ratio:lem:bins} the mean of the last sum over $\vartheta$ and $\vartheta'$ is at most $\frac2s+\frac2s$. Hence $|{F_d^{\mathrm{Weyl}}}-{F_d^{\mathrm{Weyl}}}'|\le(\frac43\cdot\frac4s)^{1/2}=4/\sqrt{3s}$ for at least one choice of $\vartheta$ and $\vartheta'$.

\emph{The new strategy.} Let $\Pi_\alpha$ and $\Pi_\beta$ be the projections onto the bins of Alice and Charlie, $m_\alpha=\ratr\rho_A\Pi_\alpha$ and $m_\beta=\ratr\rho_C\Pi_\beta$. Only the diagonal blocks of $\sigma_{\ell|U}$ contribute to ${F_d^{\mathrm{Weyl}}}'$. For fixed $\alpha,\beta$ the operators $(\Pi_\alpha\otimes\Pi_\beta)\sigma_{\ell|U}(\Pi_\alpha\otimes\Pi_\beta)/(m_\alpha m_\beta)$ and the observables $\Pi_\alpha A_D\Pi_\alpha$, $\Pi_\beta C_E\Pi_\beta$ satisfy \eqref{ratio:eq:sigma} with the marginals $\Pi_\alpha\rho_A\Pi_\alpha/m_\alpha$ and $\Pi_\beta\rho_C\Pi_\beta/m_\beta$. So they define a real strategy, and it is $e^s$-bounded. ${F_d^{\mathrm{Weyl}}}'$ is the mean of the values of these strategies with the weights $m_\alpha m_\beta$.
\end{raProof}

\subsubsection{Proof of the circle bound}

\begin{raProof}[Proof of Proposition~\ref{ratio:prop:circle}]
Let $\Phi(D)=K(I_k\otimes D)K^\dagger$ and $\omega=KK^\dagger$ as in \eqref{ratio:eq:Kraus}, and let $\omega_\raR=\rareal\omega$. We have $\omega\preceq2\omega_\raR$, so we may restrict $\raC^n$ to the support of $\omega_\raR$. Let $s>0$ and $0<\delta<1$.

\emph{Step 1, bins.} From $-\omega\preceq\Phi(D)\preceq\omega$ we get $-\omega_\raR\preceq\rareal\Phi(D)\preceq\omega_\raR$. So $\rareal\Phi(D)=\omega_\raR^{1/2}B_D\,\omega_\raR^{1/2}$ with a real symmetric contraction $B_D$. Let $\mathcal S_D=\rasgn\rareal\Phi(D)$. In a real eigenbasis of $\omega_\raR$ with eigenvalues $p_u$
\[
 \ranorm{\rareal\Phi(D)}_1=\ratr\,\mathcal S_D\rareal\Phi(D)=\sum_{u,w}\sqrt{p_up_w}\,(\mathcal S_D)_{uw}(B_D)_{wu} .
\]
The numbers $a_{uw}=|(\mathcal S_D)_{uw}(B_D)_{wu}|$ satisfy the assumptions of Lemma~\ref{ratio:lem:bins} by the Cauchy--Schwarz inequality. So for a suitable $\vartheta$ the terms with $u\not\sim w$ contribute at most $2/s$ to the mean over $D$. With the projections $\Pi_\alpha$ onto the bins and $m_\alpha=\ratr\Pi_\alpha\omega$
\[
 \raE\ranorm{\rareal\Phi(D)}_1\le\frac2s+\sum_\alpha\raE\ranorm{\Pi_\alpha\rareal\Phi(D)\Pi_\alpha}_1=\frac2s+\sum_\alpha m_\alpha\,\raE\ranorm{\rareal\Phi_\alpha(D)}_1 ,
\]
where $\Phi_\alpha$ is defined by $K_\alpha=m_\alpha^{-1/2}\Pi_\alpha K$. Let $\omega_\alpha=K_\alpha K_\alpha^\dagger$. Since the trace norm does not increase when only the diagonal blocks are kept, $\sum_\alpha m_\alpha\racircnorm{\omega_\alpha}\le\racircnorm\omega$. Hence it suffices to prove the bound for each $\Phi_\alpha$, with an error that does not depend on the bin. So from now on we assume $n\,\ranorm{\omega_\raR}\le e^s$.

\emph{Step 2, few ancilla modes.} The number $k$ in \eqref{ratio:eq:Kraus} can be arbitrarily large. We reduce it. Let $K=\omega^{1/2}Q$ be the polar decomposition, where $QQ^\dagger$ is the projection onto the range of $\omega$, and let $P=Q^\dagger Q$. This is a projection on $\raC^k\otimes\raC^d$ of rank at most $n$. The matrix $\mathcal B=d^{-1}\ratraux P$ on $\raC^k$ has the trace $\ratr\mathcal B\le n/d$. Let $\Pi$ be its spectral projection for the interval $[0,\delta]$, and write $\Pi$ also for $\Pi\otimes I_d$. It commutes with $I_k\otimes D$. By \eqref{ratio:eq:second} the mean of $DSD$ is $(d(\ratr S)I_d-S)/(d^2-1)$, and therefore
\[
 \raE\,(I\otimes D)\,\Pi P\Pi\,(I\otimes D)=\frac{d^2\,\Pi(\mathcal B\otimes I)\Pi-\Pi P\Pi}{d^2-1}\preceq\frac{d^2\delta}{d^2-1}\,I\preceq\frac{4\delta}3I .
\]
Let $\Phi_0(D)=\omega^{1/2}Q\,\Pi(I\otimes D)\Pi\,Q^\dagger\omega^{1/2}$ and $\Phi_1(D)=\Phi(D)-\Phi_0(D)$, which has the same form with $I-\Pi$ in place of $\Pi$. By the Cauchy--Schwarz inequality for the Hilbert--Schmidt norm and $\ratr\omega=1$
\[
 \raE\ranorm{\Phi_0(D)}_1\le\Big(\raE\ratr\big[\omega^{1/2}Q\Pi(I\otimes D)\Pi P\Pi(I\otimes D)\Pi Q^\dagger\omega^{1/2}\big]\Big)^{1/2}\le\sqrt{4\delta/3} .
\]
So we may drop $\Phi_0$ at this cost. The matrix $I-\Pi$ has the rank $k'$ on $\raC^k$ with $k'\delta<n/d$, because $\ratr\mathcal B\le n/d$. If $k'=0$, then $\Phi_1=0$ and we are done. Otherwise $n>\delta d$. After a change of basis in $\raC^k$ the map $\Phi_1$ has the form \eqref{ratio:eq:Kraus} with $k'$ matrices, but its marginal is only $\omega-\omega_0$ with $\omega_0=\omega^{1/2}Q\Pi Q^\dagger\omega^{1/2}$. We restore the marginal. Since $\omega_0$ has rank at most $n$, we can write $\omega_0=\sum_{a=1}^{k''}K_a'K_a'^\dagger$ with $n\times d$ matrices $K_a'$ and $k''=\lceil n/d\rceil$. For unitary $U_1,\dots,U_{k''}\in\mathrm U(d)$ let
\[
 \Phi'(D)=\Phi_1(D)+\sum_aK_a'U_aDU_a^\dagger K_a'^\dagger .
\]
This has the form \eqref{ratio:eq:Kraus} with $k'+k''$ matrices and the marginal $\omega$. If the $U_a$ are independent and Haar distributed, the mean of the additional sum is $0$, because $\ratr D=0$. By convexity $\raE_D\ranorm{\rareal\Phi_1(D)}_1\le\raE_U\raE_D\ranorm{\rareal\Phi'(D)}_1$, so there is a fixed choice of the $U_a$ with $\raE_D\ranorm{\rareal\Phi_1(D)}_1\le\raE_D\ranorm{\rareal\Phi'(D)}_1$.

\emph{Step 3, conclusion.} From $n>\delta d$ we get $(k'+k'')d\le n/\delta+n+d\le n(1+2/\delta)$. With Step~1
\[
 2(k'+k'')d\,\ranorm{\omega_\raR}\le2e^s(1+2/\delta).
\]
Lemma~\ref{ratio:lem:boundedcase} gives $\raE\ranorm{\rareal\Phi'(D)}_1\le\racircnorm\omega+o(1)$, where $o(1)$ depends only on $d$, $s$ and $\delta$. Altogether the left side of \eqref{ratio:eq:circle} is at most
\[
 \racircnorm\omega+\frac2s+\sqrt{\frac{4\delta}3}+o(1).
\]
Given a tolerance, choose first $s$ and $\delta$ and then a bound for $d$.
\end{raProof}

\subsubsection{From the circle norm to a majorant}

Let $\mathcal X$ be the set of all pairs $(X,G)$ of Hermitian $n\times n$ matrices with $X$ purely imaginary, $G$ real and $\pm X\preceq G\preceq I$. It is convex and compact.

\begin{ralemma}\label{ratio:lem:secant}
For every density matrix $\omega$ on $\raC^n$ and $0\le t<1$
\begin{equation}\label{ratio:eq:secant}
 \racircnorm\omega\le\raAm(t)+\frac{1-\raAm(t)}{1-t}\,\max_{(X,G)\in\mathcal X}\ratr\omega(X-tG).
\end{equation}
\end{ralemma}

\begin{raProof}
Let $m$ be the maximum. Write $\omega=\omega_\raR+\raii\omega_{\mathrm I}$ with $\omega_\raR$ symmetric and $\omega_{\mathrm I}$ antisymmetric, both real. Fix $\theta$. The real matrix $\rareal(e^{\raii\theta}\omega)=\cos\theta\,\omega_\raR-\sin\theta\,\omega_{\mathrm I}$ has the trace norm $\ratr O(\cos\theta\,\omega_\raR-\sin\theta\,\omega_{\mathrm I})$ with a suitable real orthogonal matrix $O$. In a suitable real orthonormal basis $O$ is block diagonal with blocks $\pm1$ and rotations of the plane \cite{HornJohnson2013}. Indeed the real and imaginary parts of a nonreal eigenvector span an invariant real plane, and orthogonality leaves its complement invariant. Only the corresponding diagonal blocks of $\omega_\raR$ and $\omega_{\mathrm I}$ contribute to the trace. For a block let $w$ be the trace of the block of $\omega_\raR$ and $q$ the trace norm of the block of $\omega_{\mathrm I}$. We claim $0\le q\le w$. For blocks of size $1$ we have $q=0$. For blocks of size $2$ let $\pm s$ be the off-diagonal elements of the block of $\omega_{\mathrm I}$. The determinant of the block of $\omega$ is that of the block of $\omega_\raR$ minus $s^2$. It is not negative, so $s^2\le w^2/4$ and $q=2|s|\le w$.

When $w=0$ we also have $q=0$. Such blocks contribute zero, and we set $q/w=0$ there. A rotation by the angle $\alpha$ contributes at most $w|\cos\theta\cos\alpha|+q|\sin\theta\sin\alpha|\le w\,r_\theta(q/w)$ with $r_\theta(x)=\sqrt{\cos^2\theta+x^2\sin^2\theta}$. A block $\pm1$ contributes at most $w|\cos\theta|$, which is $w\,r_\theta(0)$. The function $r_\theta$ is increasing and convex on $[0,1]$ with $r_\theta(1)=1$. Therefore
\[
 r_\theta(x)\le r_\theta(t)+\frac{1-r_\theta(t)}{1-t}\,(x-t)_+\qquad(0\le x\le1).
\]
Define a pair $(X,G)$ block by block. On blocks with $q>tw$ let $X$ be the sign of the block of $\raii\omega_{\mathrm I}$ and $G=I$. Such a block has size $2$, and $X$ is Hermitian, purely imaginary and satisfies $X^2=I$. On all other blocks let $X=G=0$. In the original basis this is an element of $\mathcal X$. It gives $\ratr\omega(X-tG)=\sum(q-tw)$, where the sum is over the blocks with $q>tw$, because the symmetric matrix $\omega_\raR$ has no overlap with $X$. So $\sum_{\text{blocks}}w\,(q/w-t)_+\le m$. The blocks satisfy $\sum w=1$, and we get
\[
 \ranorm{\rareal(e^{\raii\theta}\omega)}_1\le r_\theta(t)+\frac{1-r_\theta(t)}{1-t}\,m .
\]
The pair depends on $\theta$, but $m$ does not. The mean of $r_\theta(t)$ over $\theta$ is $\raAm(t)$.
\end{raProof}

\begin{raProof}[Proof of Proposition~\ref{ratio:prop:majorant}]
Let $J=J_A$ and let $\Omega$ be a density matrix on $\raHH_A\otimes\raC^d$ with $\omega=\ratraux\Omega$. Put $\Phi_\Omega(D)=\ratraux[\Omega(I\otimes D)]$. Since $A_D$ is real, symmetric and a contraction,
\[
 \ratr\Omega J=\kappa\,\raE_{\mu_d}\ratr[A_D\Phi_\Omega(D)]=\kappa\,\raE_{\mu_d}\ratr[A_D\rareal\Phi_\Omega(D)]\le\raE_{\mu_d}\ranorm{\rareal\Phi_\Omega(D)}_1 .
\]
The function $D\mapsto\ranorm{\rareal\Phi_\Omega(D)}_1$ changes by at most $\ranorm{D-D'}$ between $D$ and $D'$. Indeed the factorization \eqref{ratio:eq:Kraus} and the trace norm inequality for a product of two Hilbert--Schmidt matrices give
\[
 \ranorm{\Phi_\Omega(D)-\Phi_\Omega(D')}_1
 =\ranorm{K(I\otimes(D-D')^\raT)K^\dagger}_1
 \le\ranorm K_2^2\ranorm{D-D'}=\ranorm{D-D'} .
\]
Taking the entrywise real part is contractive in trace norm. By (W1) its mean under $\mu_d$ is at most $1/d$ larger than the Haar average. With Proposition~\ref{ratio:prop:circle} and Lemma~\ref{ratio:lem:secant} we get, with $c_t=(1-\raAm(t))/(1-t)$,
\[
 \max_\Omega\ \min_{(X,G)\in\mathcal X}\ \ratr\Omega\big[J-\raAm(t)I-c_t(X-tG)\otimes I\big]\le o(1).
\]
The expression is affine in $\Omega$ and in $(X,G)$, and both sets are convex and compact. By the minimax theorem \cite{Sion1958} maximum and minimum may be exchanged. So there is a pair $(X,G)\in\mathcal X$ for which the largest eigenvalue of the bracket is at most $o(1)$. This is \eqref{ratio:eq:majorant}. The proof for $-J_A$ is the same with $-A_D$. For $\pm J_C$ the matrix $D$ is replaced by $\bar E$, which has the same Haar distribution, and the function $E\mapsto\ranorm{\rareal\Phi_\Omega(\bar E)}_1$ has the same Lipschitz constant.
\end{raProof}

This completes the proof of the four statements of Section~\ref{ratio:sec:model}, and with them the proof of Theorem~\ref{ratio:thm:sharp}.

\clearpage
\section{Rational certificates and proof of sharpness}\label{app:ratio-cert}

\subsection{Spectral weights and the first case}\label{ratio:sec:shares}

\subsubsection{Expectation values}

Fix an $M$-bounded real strategy, let $\Theta$ be a matrix that attains the maximum in \eqref{ratio:eq:model}, and write $\raavg Z=\ratr\Theta Z$. So ${F_d^{\mathrm{Weyl}}}\le\raavg{J_A\otimes J_C}+o(1)$. For a function $\psi\ge0$ on $[-1,1]$ define the \emph{weights}
\begin{equation}\label{ratio:eq:weights}
 w_A(\psi)=2d\,\ratr[(\rho_A\otimes I)\psi(J_A)],\qquad w_C(\psi)=2d\,\ratr[(\rho_C\otimes I)\psi(J_C)].
\end{equation}

\begin{ralemma}\label{ratio:lem:expect}
\textup{(a)} $\ratr\Theta=1$, and $\raavg Z=\ratr[(\rho_A\otimes\rho_C)Z]$ for every real symmetric matrix $Z$ on $\raHH_A\otimes\raHH_C$. In particular $\raavg{X\otimes Y}=0$ if $X$ on $\raHH_A$ and $Y$ on $\raHH_C$ are Hermitian and purely imaginary.\\
\textup{(b)} $\ratraux\Theta\preceq2\,\rho_A\otimes\rho_C$ and $\Theta\preceq2d^2\,\rho_A\otimes\rho_C\otimes I$.\\
\textup{(c)} For functions $\psi,\psi'\ge0$ on $[-1,1]$ and Hermitian matrices $Q\succeq0$ on $\raHH_C$, $Q'\succeq0$ on $\raHH_A$,
\begin{equation}\label{ratio:eq:products}
\begin{gathered}
 \raavg{\psi(J_A)\otimes\psi'(J_C)}\le\tfrac12\,w_A(\psi)\,w_C(\psi'),\\
 \raavg{\psi(J_A)\otimes Q}\le w_A(\psi)\ratr\rho_CQ,\qquad
 \raavg{Q'\otimes\psi(J_C)}\le w_C(\psi)\ratr\rho_AQ' .
\end{gathered}
\end{equation}
\end{ralemma}

\begin{raProof}
Let $\omega=\ratraux\Theta$. (a) $\raavg Z=\ratr\omega Z=\ratr(\rareal\omega)Z$, because $\raimag\omega$ is antisymmetric. Take $Z=I$ for the trace. If $X$ and $Y$ are Hermitian and purely imaginary, then $X\otimes Y$ is real symmetric, and $\ratr\rho_AX=0$ because $\rho_A$ is symmetric and $X$ antisymmetric. (b) Since $\bar\omega\succeq0$, we have $\omega\preceq\omega+\bar\omega=2\rareal\omega$. For every positive semidefinite matrix $Z$ on a space $\raHH\otimes\raC^m$
\begin{equation}\label{ratio:eq:partialtrace}
 Z\preceq m\,(\ratr_{\raC^m}Z)\otimes I .
\end{equation}
To see this, write the blocks of $Z$ as $Z_{ij}=V_i^\dagger V_j$. For $x=(x_1,\dots,x_m)$ the quadratic form is $\ranorm{\sum_iV_ix_i}^2\le m\sum_i\ranorm{V_ix_i}^2=m\sum_i\langle x_i,Z_{ii}x_i\rangle$, and $Z_{ii}\preceq\sum_jZ_{jj}$. Here $m=d^2$. (c) The first inequality follows from (b), with $2d^2=\frac12(2d)^2$. For the second, let $\Theta'$ be the partial trace of $(I\otimes\sqrt Q)\,\Theta\,(I\otimes\sqrt Q)$ over $\raHH_C$ and its auxiliary space. Then $\raavg{\psi(J_A)\otimes Q}=\ratr\Theta'\psi(J_A)$. By (b) $\ratraux\Theta'\preceq2\rho_A\ratr\rho_CQ$, and \eqref{ratio:eq:partialtrace} with $m=d$ gives $\Theta'\preceq2d\,(\rho_A\otimes I)\ratr\rho_CQ$. The third inequality is the second one with the parties exchanged.
\end{raProof}

\subsubsection{Test functions and shares}

\begin{figure}[htbp]
\centering
\includegraphics[width=.83\linewidth]{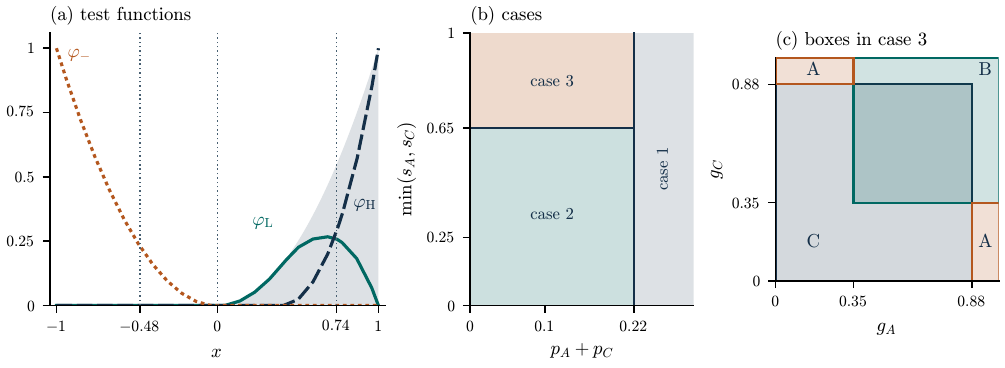}
\caption{(a) The test functions $\rafL$, $\rafH$ and $\rafm$. The sum $\rafL+\rafH$ is the maximum of twelve tangents of $x_+^2$ (gray). Dotted lines separate the four cells that are used in the certificates. (b) The three cases of the proof, for $p_A,p_C\le0.19$. (c) In the third case the square of the possible values of $g_A=\ratr\rho_AG_A$ and $g_C=\ratr\rho_CG_C$ is covered by the boxes A, B, C and by the box A with the parties exchanged.}
\label{ratio:fig:cases}
\end{figure}

We approximate the square $x_+^2$ from below by twelve of its tangents,
\begin{equation}\label{ratio:eq:tangents}
 \varphi(x)=\max_{0\le j\le11}\Big(\frac{2j}{11}\,x-\frac{j^2}{121}\Big).
\end{equation}
Neighbouring tangents meet at the points $(2j+1)/22$. Let $\mathcal K$ be the set of the $27$ points
\begin{equation}\label{ratio:eq:knots}
 -1,\ -0.48,\ 0,\ 0.74,\ 1,\qquad \pm\frac{2j+1}{22}\quad(0\le j\le10).
\end{equation}
Then $\varphi$ is affine between neighboring points of $\mathcal K$. We split $\varphi=\rafL+\rafH$ into a low and a high part. The function $\rafH$ is affine between neighboring points of $\mathcal K$ and has at these points the values
\[
 \rafH(x)=\varphi(x)\,\max\Big(0,\frac{x-0.45}{0.55}\Big)\qquad(x\in\mathcal K).
\]
Finally $\rafm(x)=\varphi(-x)$. Figure~\ref{ratio:fig:cases}(a) shows these functions. They have the properties
\begin{equation}\label{ratio:eq:testprop}
 \rafL,\rafH,\rafm\ge0,\quad \rafL+\rafH=\varphi\le x_+^2,\quad \rafm\le x_-^2,\quad \rafL(1)=0,\quad \rafH(1)=1,
\end{equation}
and all of them vanish for $|x|\le1/22$.

\begin{ralemma}[Shares]\label{ratio:lem:shares}
Let $\chi:[-1,1]\to[0,1]$ be an even continuous function with $\chi(x)=0$ for $|x|\le1/200$ and $\chi(x)=1$ for $|x|\ge1/100$, and let $a_\pm(x)=x_\pm^2\chi(x)$. For every $M$-bounded real strategy there are numbers $p_A,p_C,s_A,s_C\in[0,1]$ with $p_A+p_C\le1$ such that, after replacing all $A_D$ and $C_E$ by $-A_D$ and $-C_E$ if necessary,
\begin{gather*}
 w_A(\rafL)\le(1-p_A)(1-s_A)+o(1),\quad w_A(\rafH)\le(1-p_A)s_A+o(1),\quad w_A(\rafm)\le p_A+o(1),\\
 w_A(a_+)\le1-p_A+o(1),\qquad w_A(a_-)\le p_A+o(1),
\end{gather*}
and the same inequalities hold for Charlie.
\end{ralemma}

We call $p_A$ the \emph{negative share} and $s_A$ the \emph{high share} of Alice. The replacement changes $J_A$ and $J_C$ into $-J_A$ and $-J_C$. It changes neither the value of the witness nor $J_A\otimes J_C$ nor the set of admissible $\Theta$.

\begin{raProof}
Proposition~\ref{ratio:prop:budget} with $\psi=a_++a_-$ gives $w_A(a_+)+w_A(a_-)\le1+\varepsilon$ and $w_C(a_+)+w_C(a_-)\le1+\varepsilon$ with $0\le\varepsilon=o(1)$. The replacement exchanges $a_+$ and $a_-$, so we may assume $w_A(a_-)+w_C(a_-)\le w_A(a_+)+w_C(a_+)$. Put $p_A=w_A(a_-)/(1+\varepsilon)$ and $p_C=w_C(a_-)/(1+\varepsilon)$. Then $p_A+p_C\le1$ and $w_A(a_+)\le(1+\varepsilon)(1-p_A)$. Since $\varphi$ and $\rafm$ vanish for $|x|\le1/22$, we have $\varphi\le a_+$ and $\rafm\le a_-$. This gives the bound for $\rafm$ and $w_A(\rafL)+w_A(\rafH)\le(1+\varepsilon)(1-p_A)$. If $p_A<1$, define $s_A$ by $w_A(\rafH)=(1+\varepsilon)(1-p_A)s_A$. If $p_A=1$, both weights vanish and any $s_A$ will do.
\end{raProof}

\subsubsection{First case: large negative shares}

\begin{ralemma}\label{ratio:lem:square}
If $p_A+p_C\ge0.22$ or $\max(p_A,p_C)\ge0.19$, then $\raavg{J_A\otimes J_C}\le v-10^{-4}+o(1)$.
\end{ralemma}

\begin{raProof}
Since $\ratr\Theta=1$, the Cauchy--Schwarz inequality gives $\raavg{J_A\otimes J_C}\le\raavg{(J_A\otimes J_C)_+}\le\raavg{(J_A\otimes J_C)_+^2}^{1/2}$. For $x,y\in[-1,1]$
\[
 (xy)_+^2\le a_+(x)a_+(y)+a_-(x)a_-(y)+10^{-4}.
\]
For $xy\le0$ the left side vanishes. For $xy>0$ it equals the sum of the first two terms if $|x|,|y|\ge1/100$, and otherwise it is at most $10^{-4}$. With \eqref{ratio:eq:products} and Lemma~\ref{ratio:lem:shares} we get
\[
 \raavg{(J_A\otimes J_C)_+}^2\le\tfrac12\big[(1-p_A)(1-p_C)+p_Ap_C\big]+10^{-4}+o(1).
\]
Let $m=\frac12[(1-p_A)(1-p_C)+p_Ap_C]=\frac12(1-p_A-p_C)+p_Ap_C$ and $u=\frac12(p_A+p_C)\le\frac12$. Since $p_Ap_C\le u^2$, we have $m\le\frac12-u+u^2$, which is at most $0.4021$ for $u\ge0.11$. Now let $p_C\ge0.19$. If $p_C\le\frac12$, then $m=\frac12(1-p_C)-p_A(\frac12-p_C)\le0.405$. If $p_C>\frac12$, then $p_A\le1-p_C$ gives $m\le p_C(1-p_C)\le\frac14$. The case $p_A\ge0.19$ is the same. In all cases $\raavg{J_A\otimes J_C}\le\sqrt{0.4051}+o(1)$, and $\sqrt{0.4051}<0.63648<v-10^{-4}$.
\end{raProof}

In the remaining cases $p_A,p_C\le0.19$ and $p_A+p_C\le0.22$.

\subsection{A certificate for matrix inequalities}\label{ratio:sec:certificates}

Both remaining cases are settled by a matrix inequality. This section describes the common method of proof. It uses no property of the strategy.

\subsubsection{Setting}

Let $Q_A$ and $Q_C$ be Hermitian matrices on finite-dimensional spaces $\mathcal U$ and $\mathcal V$. The interval $[\alpha_0,\alpha_4]$ contains the spectrum of $Q_A$ and is divided into four \emph{cells} $[\alpha_{i-1},\alpha_i]$, $i=1,\dots,4$. In the same way $[\gamma_0,\gamma_4]$ contains the spectrum of $Q_C$ and is divided into the cells $[\gamma_{j-1},\gamma_j]$. Neighbouring cells share an endpoint.

On $\mathcal U$ we have positive semidefinite \emph{base operators} $R_l$, $l\in\mathcal L$, and two \emph{dependent operators}
\begin{equation}\label{ratio:eq:dependent}
 R_e=r_e(Q_A)-\sum_{l\in\mathcal L}a_{le}R_l\qquad(e=1,2),
\end{equation}
which are assumed to be positive semidefinite as well. Here $\mathcal L$ is a finite set of labels that does not contain $1$ and $2$, the $a_{le}$ are real numbers, and $r_1,r_2$ are real functions. On $\mathcal V$ we have in the same way $S_l\succeq0$, $l\in\mathcal L$, and $S_e=s_e(Q_C)-\sum_la_{le}S_l\succeq0$, with the same numbers $a_{le}$. These operators need not commute with $Q_A$, $Q_C$ or with each other. We look for a sufficient condition for the positivity of
\begin{equation}\label{ratio:eq:target}
 \mathcal T=\sum_{l,h\in\mathcal L}\Omega_{lh}\,R_l\otimes S_h+\sum_{l\in\mathcal L}R_l\otimes c^A_l(Q_C)+\sum_{h\in\mathcal L}c^C_h(Q_A)\otimes S_h+c(Q_A,Q_C),
\end{equation}
with real numbers $\Omega_{lh}$ and real functions $c^A_l$, $c^C_h$ of one variable and $c$ of two variables. The last term is defined by the joint functional calculus of the commuting matrices $Q_A\otimes I$ and $I\otimes Q_C$.

\subsubsection{The certificate}

The labels $\lambda,\mu$ run over $\mathcal L\cup\{1,2\}$, the labels $l,h$ over $\mathcal L$, and $e,e'$ over $\{1,2\}$. The rows and columns of a $16\times16$ matrix $\raMM$ are labeled by pairs $(i,j)$ of cells. We write $\raMM^{(\cdot j)}$ for the $4\times4$ matrix with the entries $\raMM[ij,kj]$ and $\raMM^{(i\cdot)}$ for the one with the entries $\raMM[ij,im]$. By $\raones$ we denote a matrix all of whose entries are $1$.

\begin{ralemma}\label{ratio:lem:certificate}
Suppose that there are real symmetric positive semidefinite matrices $\raMM_{\lambda\mu}$ of size $16$ and $\raDD^A_\lambda(j,y)$, $\raDD^C_\mu(i,x)$ of size $4$, for all $y\in[\gamma_{j-1},\gamma_j]$ and $x\in[\alpha_{i-1},\alpha_i]$, such that
\begin{align}
 \raMM_{lh}&=\Omega_{lh}\raones+\sum_ea_{le}\raMM_{eh}+\sum_ea_{he}\raMM_{le}-\sum_{e,e'}a_{le}a_{he'}\raMM_{ee'},\label{ratio:eq:c1}\\
 \raDD^A_l(j,y)&=c^A_l(y)\raones+\sum_ea_{le}\raDD^A_e(j,y)-\sum_{e'}s_{e'}(y)\Big[\raMM_{le'}-\sum_ea_{le}\raMM_{ee'}\Big]^{(\cdot j)},\label{ratio:eq:c2}\\
 \raDD^C_h(i,x)&=c^C_h(x)\raones+\sum_ea_{he}\raDD^C_e(i,x)-\sum_{e}r_{e}(x)\Big[\raMM_{eh}-\sum_{e'}a_{he'}\raMM_{ee'}\Big]^{(i\cdot)},\label{ratio:eq:c3}
\end{align}
and
\begin{equation}\label{ratio:eq:c4}
 c(x,y)-\sum_{e,e'}r_e(x)s_{e'}(y)\raMM_{ee'}[ij,ij]-\sum_er_e(x)\raDD^A_e(j,y)[i,i]-\sum_es_e(y)\raDD^C_e(i,x)[j,j]\ \ge\ 0
\end{equation}
for all $i,j$ and all $x\in[\alpha_{i-1},\alpha_i]$, $y\in[\gamma_{j-1},\gamma_j]$. Then $\mathcal T\succeq0$.
\end{ralemma}

\begin{raProof}
Choose projections $\Pi^A_1+\dots+\Pi^A_4=I$ on $\mathcal U$ that commute with $Q_A$, such that $Q_A$ has its spectrum in the $i$-th cell on the range of $\Pi^A_i$. An eigenvalue at a common endpoint of two cells may be assigned to either of them. Choose $\Pi^C_1+\dots+\Pi^C_4=I$ for $Q_C$ in the same way. Let $\Pi^A_i(x)$ be the projection onto the eigenspace of $Q_A$ for $x$ within the range of $\Pi^A_i$, and define $\Pi^C_j(y)$ accordingly. The sum
\begin{equation}\label{ratio:eq:multipliers}
\begin{aligned}
 &\sum_{\lambda,\mu}\ \sum_{i,j,k,m}\raMM_{\lambda\mu}[ij,km]\,(\Pi^A_i\otimes\Pi^C_j)(R_\lambda\otimes S_\mu)(\Pi^A_k\otimes\Pi^C_m)\\
 &+\sum_{\lambda,j,y}\sum_{i,k}\raDD^A_\lambda(j,y)[i,k]\,\Pi^A_iR_\lambda\Pi^A_k\otimes\Pi^C_j(y)
 +\sum_{\mu,i,x}\sum_{j,m}\raDD^C_\mu(i,x)[j,m]\,\Pi^A_i(x)\otimes\Pi^C_jS_\mu\Pi^C_m
\end{aligned}
\end{equation}
is positive semidefinite. Indeed, $\raMM_{\lambda\mu}$ is a sum of matrices $zz^\raT$ with real vectors $z$, and for $\raMM_{\lambda\mu}=zz^\raT$ the inner sum in the first line is $K(R_\lambda\otimes S_\mu)K^\dagger$ with $K=\sum_{ij}z_{ij}\Pi^A_i\otimes\Pi^C_j$. The second line is treated in the same way for each $y$ and $x$.

We show that $\mathcal T$ minus \eqref{ratio:eq:multipliers} is the function \eqref{ratio:eq:c4} of $Q_A$ and $Q_C$, on the range of each $\Pi^A_i\otimes\Pi^C_j$. Insert \eqref{ratio:eq:dependent} into \eqref{ratio:eq:multipliers} and collect terms. The operator $(\Pi^A_i\otimes\Pi^C_j)(R_l\otimes S_h)(\Pi^A_k\otimes\Pi^C_m)$ appears with the coefficient $\raMM_{lh}-\sum_ea_{le}\raMM_{eh}-\sum_ea_{he}\raMM_{le}+\sum_{e,e'}a_{le}a_{he'}\raMM_{ee'}$ at the position $[ij,km]$. By \eqref{ratio:eq:c1} this is $\Omega_{lh}$ for all positions, and since the projections add up to the identity, these terms give $\Omega_{lh}R_l\otimes S_h$. Since $s_{e'}(Q_C)$ commutes with the $\Pi^C_j$, the operator $\Pi^A_iR_l\Pi^A_k\otimes\Pi^C_j(y)$ has the coefficient
\[
 \Big(\raDD^A_l(j,y)-\sum_ea_{le}\raDD^A_e(j,y)+\sum_{e'}s_{e'}(y)\Big[\raMM_{le'}-\sum_ea_{le}\raMM_{ee'}\Big]^{(\cdot j)}\Big)[i,k],
\]
which is $c^A_l(y)$ by \eqref{ratio:eq:c2}. So these terms give $R_l\otimes c^A_l(Q_C)$. In the same way \eqref{ratio:eq:c3} gives $c^C_h(Q_A)\otimes S_h$. What is left in \eqref{ratio:eq:multipliers} are the products of the functions $r_e(Q_A)$ and $s_e(Q_C)$, and these are subtracted from $c$ in \eqref{ratio:eq:c4}.
\end{raProof}

\begin{ralemma}[Finitely many checks]\label{ratio:lem:finite}
Let $\mathcal K_A\subset[\alpha_0,\alpha_4]$ and $\mathcal K_C\subset[\gamma_0,\gamma_4]$ be finite sets that contain the endpoints of all cells. Suppose that $r_e$ and $c^C_h$ are affine between neighboring points of $\mathcal K_A$, that $s_e$ and $c^A_l$ are affine between neighboring points of $\mathcal K_C$, and that $c$ is affine in each of its two variables between neighboring points. Let the matrices $\raMM_{\lambda\mu}$ with at least one label in $\{1,2\}$ be given, the $\raDD^A_e(j,y)$ for $y\in\mathcal K_C$ in the $j$-th cell, and the $\raDD^C_e(i,x)$ for $x\in\mathcal K_A$ in the $i$-th cell, $e=1,2$. Define the other matrices at these points by \eqref{ratio:eq:c1}--\eqref{ratio:eq:c3}. If all these matrices are positive semidefinite and \eqref{ratio:eq:c4} holds at these points, then $\mathcal T\succeq0$.
\end{ralemma}

\begin{raProof}
Extend $\raDD^A_e(j,\cdot)$ and $\raDD^C_e(i,\cdot)$ to the cells by linear interpolation between neighboring points, and define $\raDD^A_l$ and $\raDD^C_h$ everywhere by \eqref{ratio:eq:c2} and \eqref{ratio:eq:c3}. Their right sides are affine between neighboring points, so all matrices remain positive semidefinite. The left side of \eqref{ratio:eq:c4} is affine in $x$ and in $y$ separately. On a rectangle between neighboring points it is therefore at least the smallest of its four corner values.
\end{raProof}

In both applications $\mathcal K_A$ and $\mathcal K_C$ have $27$ points. The three inner division points belong to two cells, so there are $30$ labeled points on each side. With $|\mathcal L|=1$ this requires the positivity of $9+2\cdot3\cdot30=189$ matrices, with $|\mathcal L|=2$ of $16+2\cdot4\cdot30=256$ matrices, and in both cases $900$ inequalities \eqref{ratio:eq:c4}.

The data were found with a numerical solver for semidefinite programs \cite{CVXPY,Clarabel} that maximizes the smallest margin, and were then rounded to decimal fractions. For this approach compare \cite{Peyrl2008}. The proof uses only the rounded data. Section~\ref{ratio:sec:exact} describes how they are checked.

\subsubsection{Approximate hypotheses}

Proposition~\ref{ratio:prop:majorant} provides upper bounds for $J_A$ and $J_C$ up to $o(1)$. The following remark allows us to use exact bounds.

\begin{ralemma}\label{ratio:lem:perturb}
Let $-I\preceq J\preceq I$ and $J\preceq Q+\varepsilon I$ with $Q\succeq0$ and $\varepsilon\ge0$. Then $J'=(J-\varepsilon I)/(1+\varepsilon)$ satisfies $-I\preceq J'\preceq I$ and $J'\preceq Q$. If $\psi$ is a function on $[-1,1]$ with Lipschitz constant $\ell$, then $\ranorm{\psi(J)-\psi(J')}\le2\ell\varepsilon$.
\end{ralemma}

\begin{raProof}
$J'\preceq Q/(1+\varepsilon)\preceq Q$. The matrices $J$ and $J'$ commute, and $|x-(x-\varepsilon)/(1+\varepsilon)|=\varepsilon(1+x)/(1+\varepsilon)\le2\varepsilon$ for $|x|\le1$.
\end{raProof}

\subsection{Second case: one party with a small high share}\label{ratio:sec:case2}

\subsubsection{The inequality}

\begin{raproposition}\label{ratio:prop:onesided}
Let $\varepsilon_0=5\cdot10^{-7}$. For each of the fifteen intervals $[p',p'']$ between neighboring points of
\begin{equation}\label{ratio:eq:pgrid}
\begin{gathered}
 0,\ \ 0.055,\ \ 0.07,\ \ 0.085,\ \ 0.095,\ \ 0.105,\ \ 0.115,\ \ 0.125,\\
 0.13,\ \ 0.135,\ \ 0.14,\ \ 0.145,\ \ 0.15,\ \ 0.155,\ \ 0.17,\ \ 0.19
\end{gathered}
\end{equation}
there are numbers $0\le\raeL\le\raeH\le1$ and $k,\radL,\radH\ge0$ with
\begin{equation}\label{ratio:eq:prices}
 kp''+2\varepsilon_0\le2\ravb\,\raeH,\qquad (1-p')\max\{\radL,\,0.35\,\radL+0.65\,\radH\}+2\varepsilon_0\le2\ravb\,(\raeH-\raeL)
\end{equation}
such that the following holds. If $J$ and $X$ are Hermitian matrices on a space $\mathcal U$ and $K$ and $Y$ on a space $\mathcal V$, with $-I\preceq J,K,X,Y\preceq I$ and
\begin{equation}\label{ratio:eq:hyp1}
 J\preceq vI+\ravb X,\qquad K\preceq vI+\ravb Y,
\end{equation}
then
\begin{equation}\label{ratio:eq:onesided}
\begin{aligned}
 J\otimes K\ \preceq\ &(v-\ravb\raeH)I+\ravb(1-\raeH)\,X\otimes Y+\ravb\,\big[\raeH\rafH(J)+\raeL\rafL(J)\big]\otimes(I+Y)\\
 &+\rafL(J)\otimes\big[\radL\rafL(K)+\radH\rafH(K)\big]+k\,\rafm(J)\otimes\rafm(K).
\end{aligned}
\end{equation}
\end{raproposition}

This is an inequality for arbitrary matrices of arbitrary size. For $J=K=X=Y=I$ both sides are equal to $I$. The matrix $X$ in the application is $X\otimes I$ on $\raHH_A\otimes\raC^d$, and similarly for $Y$.

\begin{racorollary}\label{ratio:cor:case2}
If $p_C\le0.19$ and $s_C\le0.65$, then
\[
 \raavg{J_A\otimes J_C}\ \le\ v-\varepsilon_0\big[1-(1-p_A)s_A\big]+o(1)\ \le\ v+o(1).
\]
The same holds with the parties exchanged, that is, for $p_A\le0.19$ and $s_A\le0.65$.
\end{racorollary}

\begin{raProof}
Proposition~\ref{ratio:prop:majorant} with $t=0$ gives $J_A\preceq vI+\ravb X+o(1)$ and $J_C\preceq vI+\ravb Y+o(1)$, with purely imaginary Hermitian contractions $X$ on $\raHH_A$ and $Y$ on $\raHH_C$. Since $vI+\ravb X\succeq(2v-1)I\succ0$, Lemma~\ref{ratio:lem:perturb} applies. All functions in \eqref{ratio:eq:onesided} have a bounded Lipschitz constant. So \eqref{ratio:eq:onesided} holds for $J=J_A$ and $K=J_C$ with an additional $o(1)$ on the right, for the interval $[p',p'']$ that contains $p_C$. Take expectation values. By Lemma~\ref{ratio:lem:expect} $\raavg{X\otimes Y}=0$ and $\raavg{\psi(J_A)\otimes(I+Y)}\le w_A(\psi)$, since $\ratr\rho_CY=0$. With the bounds for products and Lemma~\ref{ratio:lem:shares} we get
\[
\begin{aligned}
 \raavg{J_A\otimes J_C}\le{}&v-\ravb\raeH+\ravb(1-p_A)\big[\raeH s_A+\raeL(1-s_A)\big]+\tfrac12kp_Ap_C\\
 &+\tfrac12(1-p_A)(1-s_A)(1-p_C)\big[(1-s_C)\radL+s_C\radH\big]+o(1).
\end{aligned}
\]
Since $\ravb\raeH=\ravb\raeH p_A+\ravb\raeH(1-p_A)$, the right side without $o(1)$ is $v$ plus
\[
 p_A\big[\tfrac12kp_C-\ravb\raeH\big]+(1-p_A)(1-s_A)\Big[\tfrac12(1-p_C)\big((1-s_C)\radL+s_C\radH\big)-\ravb(\raeH-\raeL)\Big].
\]
The expression $(1-s_C)\radL+s_C\radH$ is affine in $s_C$, so for $0\le s_C\le0.65$ it is at most the maximum in \eqref{ratio:eq:prices}. Hence both square brackets are at most $-\varepsilon_0$. Finally $p_A+(1-p_A)(1-s_A)=1-(1-p_A)s_A$. All statements that we used are symmetric in the two parties.
\end{raProof}

\subsubsection{Proof of the inequality}

At $J=K=X=Y=I$ the inequality \eqref{ratio:eq:onesided} is an equality, so a direct application of Lemma~\ref{ratio:lem:certificate} with strictly positive matrices is impossible. We therefore multiply the difference of the two sides by $(I-J)^{-1/2}\otimes I$ from both sides.

\begin{raProof}[Proof of Proposition~\ref{ratio:prop:onesided}]
Since $0\prec vI+\ravb X$, the hypotheses remain true if $J$ is replaced by $(1-\varepsilon)J$ with $0<\varepsilon<1$. All functions of $J$ are continuous, so we may assume $J\prec I$. Put
\[
 T_0=(I-J)^{-1},\quad T=\min(T_0,320),\quad R_0=T_0^{1/2}(I-vI-\ravb X)\,T_0^{1/2},\quad S_0=I-vI-\ravb Y .
\]
The minimum is taken for each eigenvalue. We claim, with $\hat v=0.363381>\ravb$,
\begin{equation}\label{ratio:eq:local1}
 0\preceq R_0\preceq I,\qquad R_0\preceq0.729887\,T,\qquad 0\preceq S_0\preceq2\hat vI,\qquad S_0\preceq I-K .
\end{equation}
The matrices $I-vI-\ravb X=\ravb(I-X)$ and $S_0=\ravb(I-Y)$ lie between $0$ and $2\ravb I$. By \eqref{ratio:eq:hyp1} they are at most $I-J=T_0^{-1}$ and $I-K$, respectively. This gives $R_0\preceq I$ and the statements about $S_0$. Moreover $R_0\preceq2\ravb T_0$, which is equivalent to $\ranorm{T_0^{-1/2}R_0^{1/2}}^2\le2\ravb$ and to $R_0^{1/2}T_0^{-1}R_0^{1/2}\preceq2\ravb I$. Since $T^{-1}\preceq T_0^{-1}+\frac1{320}I$, we get $R_0^{1/2}T^{-1}R_0^{1/2}\preceq(2\ravb+\frac1{320})I$. This is equivalent to $R_0\preceq(2\ravb+\frac1{320})T$, and $2\ravb+\frac1{320}<0.729887$.

As the variable at Alice we use $u=1/(1-x)$ instead of the eigenvalue $x\in[-1,1)$ of $J$. So $u\ge\frac12$ and $x=1-1/u$. Define
\[
 f_1(u)=u\,\big[\raeH-\raeH\rafH(x)-\raeL\rafL(x)\big],\qquad f_2(u)=u\,\rafm(x),\qquad f_3(u)=u\,\rafL(x).
\]
These functions are nonnegative, because $\raeH\rafH+\raeL\rafL\le\raeH\varphi\le\raeH$. They are constant for $u\ge22$, that is, for $x\ge21/22$. Indeed, on $[21/22,1]$ the functions of $x$ that are multiplied by $u$ are affine and vanish at $x=1$, so they are multiples of $1-x=1/u$.

Let $\mathcal D$ be the right side of \eqref{ratio:eq:onesided} minus the left side. In $\mathcal D$ replace $\ravb X$ by $\ravb I-\ravb(I-X)$ and $\ravb Y$ by $\ravb I-S_0$, and use $T_0^{1/2}JT_0^{1/2}=T_0-I$. The result is
\[
\begin{aligned}
 (T_0^{1/2}\otimes I)\,\mathcal D\,(T_0^{1/2}\otimes I)={}&I\otimes K+T_0\otimes(I-K-S_0)-2\ravb\,f_1(T_0)\otimes I+f_1(T_0)\otimes S_0\\
 &+k\,f_2(T_0)\otimes\rafm(K)+f_3(T_0)\otimes[\radL\rafL(K)+\radH\rafH(K)]\\
 &-(1-\raeH)R_0\otimes I+\tfrac{1-\raeH}{\ravb}\,R_0\otimes S_0 .
\end{aligned}
\]
The right side does not increase if $T_0$ is replaced by $T$ in the second term, because $I-K-S_0\succeq0$. The matrices $f_i(T_0)=f_i(T)$ do not change. It does not increase either if $\ravb$ is replaced by $\hat v$ in the two places where it appears, since $f_1\ge0$ and $R_0\otimes S_0\succeq0$. After these replacements it has the form \eqref{ratio:eq:target} with
\begin{equation}\label{ratio:eq:instance1}
\begin{gathered}
 Q_A=T,\quad Q_C=K,\quad\mathcal L=\{0\},\quad a_{01}=a_{02}=1,\\
 r_1=1,\quad r_2(u)=0.729887\,u,\quad s_1=2\hat v,\quad s_2(y)=1-y,\\
 \Omega_{00}=\frac{1-\raeH}{\hat v},\quad c^A_0=-(1-\raeH),\quad c^C_0(u)=f_1(u)-u,\\
 c(u,y)=y+u(1-y)-2\hat vf_1(u)+k\,f_2(u)\rafm(y)+f_3(u)\big[\radL\rafL(y)+\radH\rafH(y)\big].
\end{gathered}
\end{equation}
By \eqref{ratio:eq:local1} the dependent operators $R_1=I-R_0$, $R_2=r_2(T)-R_0$, $S_1=2\hat vI-S_0$ and $S_2=I-K-S_0$ are positive semidefinite. The division points are $-1,-0.48,0,0.74,1$ for $K$, and the values of $u$ at $x=-1,-0.48,0,0.74$ together with $320$ for $T$. For Lemma~\ref{ratio:lem:finite} take $\mathcal K_C=\mathcal K$ from \eqref{ratio:eq:knots}, and for $\mathcal K_A$ the values of $u$ at the points $x\ne1$ of $\mathcal K$ together with $320$. If a function of $x$ is affine, then its product with $u$ is affine in $u$. So all assumptions about affine functions are satisfied. The ancillary file for the second case contains, for each of the fifteen intervals, numbers $\raeH,\raeL,k,\radL,\radH$ with \eqref{ratio:eq:prices} and matrices as in Lemma~\ref{ratio:lem:finite}. The check of the $189$ matrices and $900$ inequalities succeeds for each interval, see Section~\ref{ratio:sec:exact}.
\end{raProof}

\subsection{Third case: two large high shares}\label{ratio:sec:case3}

\subsubsection{The inequality}

In this case $s_A,s_C\ge0.65$, and the first two cases allow us to assume $u:=\frac12(p_A+p_C)\le0.11$. We use Proposition~\ref{ratio:prop:majorant} for a small positive $t$. Fix
\begin{equation}\label{ratio:eq:constants2}
 t_0=0.018,\qquad f_0=0.637126,\qquad b_0=\frac{1-f_0}{1-t_0}.
\end{equation}

\begin{ralemma}\label{ratio:lem:angularmean}
$\raAm(t_0)<f_0$.
\end{ralemma}

\begin{raProof}
Put $z=1-t^2$. Then $\raAm(t)$ is the mean of $\sqrt{1-z\sin^2\theta}$, which is $\frac2\pi$ times the complete elliptic integral $E(k)$ with $k^2=z$. Expand the root in powers of $z\sin^2\theta$ and use that the mean of $\sin^{2j}\theta$ is $\binom{2j}j4^{-j}$,
\begin{equation}\label{ratio:eq:series}
 \raAm(t)=1-\sum_{j\ge1}a_j,\qquad a_j=\frac{\binom{2j}j^2z^j}{16^j(2j-1)}>0,\qquad a_1=\frac z4,\quad \frac{a_{j+1}}{a_j}=\frac{z\,(4j^2-1)}{4(j+1)^2} .
\end{equation}
This is the series (19.5.2) of \cite{DLMF}. Every partial sum gives an upper bound for $\raAm(t)$. In integer arithmetic start with $\lfloor10^{18}a_1\rfloor$ and round down after each multiplication by the ratio in \eqref{ratio:eq:series}. The results are at most $10^{18}a_j$. The first $10^4$ terms for $t=t_0$ give $\raAm(t_0)\le159281420221318621/250000000000000000<0.6371257$.
\end{raProof}

\begin{raproposition}\label{ratio:prop:angularineq}
There are fifteen sets of real numbers $L_{00},L_{02},L_{20},L_{22},L_{11}$, entrywise nonnegative $2\times2$ matrices $B^A,B^C,\Gamma$ and numbers $k\ge0$ such that the following holds for each of them. Let $J$, $X_A$, $G_A$ be Hermitian matrices on a space $\mathcal U$ and $K$, $X_C$, $G_C$ on a space $\mathcal V$ with $-I\preceq J,K\preceq I$, $\pm X_A\preceq G_A\preceq I$, $\pm X_C\preceq G_C\preceq I$ and
\begin{equation}\label{ratio:eq:hyp2}
 J\preceq f_0I+b_0(X_A-t_0G_A),\qquad K\preceq f_0I+b_0(X_C-t_0G_C).
\end{equation}
Then
\begin{equation}\label{ratio:eq:angularineq}
\begin{aligned}
 J\otimes K\ \preceq\ {}&L_{00}I+L_{02}\,I\otimes(I-G_C)+L_{20}\,(I-G_A)\otimes I+L_{22}\,(I-G_A)\otimes(I-G_C)\\
 &+L_{11}\,X_A\otimes X_C+\sum_{\nu}\varphi_\nu(J)\otimes\big[B^A_{\nu1}(G_C+X_C)+B^A_{\nu2}(I-G_C)\big]\\
 &+\sum_{\nu}\big[B^C_{\nu1}(G_A+X_A)+B^C_{\nu2}(I-G_A)\big]\otimes\varphi_\nu(K)\\
 &+\sum_{\nu,\nu'}\Gamma_{\nu\nu'}\,\varphi_\nu(J)\otimes\varphi_{\nu'}(K)+k\,\rafm(J)\otimes\rafm(K),
\end{aligned}
\end{equation}
where $\nu,\nu'\in\{\mathrm L,\mathrm H\}$ label the first index of $B^A$, $B^C$ and both indices of $\Gamma$.
\end{raproposition}

\subsubsection{Expectation values}

Apply this with the matrices $X_A,G_A$ and $X_C,G_C$ that Proposition~\ref{ratio:prop:majorant} gives for $J_A$ and $J_C$ and $t=t_0$. By Lemma~\ref{ratio:lem:angularmean} and the remark after that proposition, \eqref{ratio:eq:hyp2} holds up to $o(1)$. Since $f_0-b_0(1+t_0)>0$, the right sides are positive and Lemma~\ref{ratio:lem:perturb} applies. So \eqref{ratio:eq:angularineq} holds for $J_A$ and $J_C$ up to $o(1)$. Let
\[
 g_A=\ratr\rho_AG_A\in[0,1],\qquad g_C=\ratr\rho_CG_C\in[0,1],
\]
and define the vectors $(s^A_{\mathrm L},s^A_{\mathrm H})=(1-s_A,s_A)$ and $(s^C_{\mathrm L},s^C_{\mathrm H})=(1-s_C,s_C)$. The five terms of \eqref{ratio:eq:angularineq} with coefficients $L_{ij}$ form a real operator on $\raHH_A\otimes\raHH_C$, because $X_A\otimes X_C$ is real. With Lemma~\ref{ratio:lem:expect} and Lemma~\ref{ratio:lem:shares} we obtain
\begin{equation}\label{ratio:eq:price}
 \raavg{J_A\otimes J_C}\le e_0+(1-p_A)e_A+(1-p_C)e_C+\tfrac12\big[(1-p_A)(1-p_C)\,e_\Gamma+p_Ap_C\,k\big]+o(1)
\end{equation}
with
\begin{align*}
 e_0&=L_{00}+L_{02}(1-g_C)+L_{20}(1-g_A)+L_{22}(1-g_A)(1-g_C), & e_\Gamma&=\textstyle\sum_{\nu\nu'}s^A_\nu\Gamma_{\nu\nu'}s^C_{\nu'},\\
 e_A&=\textstyle\sum_\nu s^A_\nu\big[B^A_{\nu1}g_C+B^A_{\nu2}(1-g_C)\big], &
 e_C&=\textstyle\sum_\nu s^C_\nu\big[B^C_{\nu1}g_A+B^C_{\nu2}(1-g_A)\big].
\end{align*}

For fixed $p_A$, $p_C$ the right side of \eqref{ratio:eq:price} is affine in each of the variables $g_A$, $g_C$, $s_A$, $s_C$. On a box it is largest at one of the $16$ corners. At a corner write $p_A=u+q$ and $p_C=u-q$. The terms with $q$ are $(e_C-e_A)q-\frac12(k+e_\Gamma)q^2\le(e_A-e_C)^2/(2(k+e_\Gamma))$, if $k+e_\Gamma>0$. Hence
\begin{equation}\label{ratio:eq:pricebound}
 \raavg{J_A\otimes J_C}\le\max_{\text{corners}}\Big\{e_0+(1-u)(e_A+e_C)+\frac{(1-u)^2e_\Gamma+u^2k}2+\frac{(e_A-e_C)^2}{2(k+e_\Gamma)}\Big\}+o(1).
\end{equation}
The expression in braces is convex in $u$, so on an interval for $u$ it is largest at an endpoint.

The fifteen sets belong to the five intervals $[0,0.02]$, $[0.02,0.04]$, $[0.04,0.06]$, $[0.06,0.08]$, $[0.08,0.11]$ for $u$ and to the three boxes
\[
 \mathrm A:\ (g_A,g_C)\in[0.88,1]\times[0,0.35],\qquad \mathrm B:\ [0.35,1]^2,\qquad \mathrm C:\ [0,0.88]^2 .
\]
For $s_A$ and $s_C$ the interval is always $[0.65,1]$. The boxes A, B, C and the box A with the parties exchanged cover the square $[0,1]^2$. Indeed, a point outside B has a coordinate below $0.35$, and a point outside C has a coordinate above $0.88$, see Figure~\ref{ratio:fig:cases}(c). Exchanging the parties is allowed, because the hypotheses are symmetric. Table~\ref{ratio:tab:bounds} lists the values of \eqref{ratio:eq:pricebound}.

\begin{table}[htbp]
\centering
\begin{tabular}{@{}lccccc@{}}
\toprule
Box & $[0,0.02]$ & $[0.02,0.04]$ & $[0.04,0.06]$ & $[0.06,0.08]$ & $[0.08,0.11]$\\
\midrule
A & 0.636330 & 0.636122 & 0.635462 & 0.626987 & 0.616995\\
B & 0.635173 & 0.635846 & 0.635592 & 0.632205 & 0.627359\\
C & 0.629541 & 0.630473 & 0.630613 & 0.629399 & 0.625576\\
\bottomrule
\end{tabular}
\caption{Upper bounds \eqref{ratio:eq:pricebound} for the intervals of $u=\frac12(p_A+p_C)$, rounded up. The limit to stay below is $2/\pi=0.636619\ldots$}
\label{ratio:tab:bounds}
\end{table}

\begin{racorollary}\label{ratio:cor:case3}
If $s_A,s_C\ge0.65$ and $p_A+p_C\le0.22$, then $\raavg{J_A\otimes J_C}\le0.636330+o(1)$.
\end{racorollary}

The exact largest value of \eqref{ratio:eq:pricebound} over all corners and all fifteen sets is
\[
 \frac{7237471420276242304277736289}{11373786922460000000000000000}<0.636330 .
\]

\subsubsection{Proof of the inequality}

\begin{raProof}[Proof of Proposition~\ref{ratio:prop:angularineq}]
Take $Q_A=J$, $Q_C=K$, $\mathcal L=\{0,3\}$ and the operators
\[
 R_0=\tfrac12(G_A-X_A),\quad R_1=\tfrac12(G_A+X_A),\quad R_3=I-G_A,\quad R_2=f_0I+b_0(X_A-t_0G_A)-J .
\]
By hypothesis they are positive semidefinite. $R_0,R_1,R_3$ are the elements of a measurement with three outcomes, since $R_0+R_1+R_3=I$. With $X_A=I-2R_0-R_3$, $G_A=I-R_3$ and $f_0+b_0(1-t_0)=1$ we find
\begin{equation}\label{ratio:eq:dependent2}
 R_1=I-R_0-R_3,\qquad R_2=(I-J)-2b_0R_0-(1-f_0)R_3 .
\end{equation}
So $r_1(x)=1$, $r_2(x)=1-x$ and $a_{01}=a_{31}=1$, $a_{02}=2b_0$, $a_{32}=1-f_0$. Define $S_0,\dots,S_3$ in the same way with $K,X_C,G_C$. The difference of the two sides of \eqref{ratio:eq:angularineq} becomes an operator $\mathcal T$ of the form \eqref{ratio:eq:target}. To write down its coefficients, let
\begin{equation}\label{ratio:eq:vectors}
 z=\begin{pmatrix}1\\1\\0\end{pmatrix},\quad
 \beta_0=\begin{pmatrix}0\\-2\\0\end{pmatrix},\quad
 \beta_3=\begin{pmatrix}0\\-1\\1\end{pmatrix},\quad
 L=\begin{pmatrix}L_{00}&0&L_{02}\\0&L_{11}&0\\L_{20}&0&L_{22}\end{pmatrix},\quad
 \Xi=\begin{pmatrix}1&1&-1\\0&0&1\end{pmatrix}.
\end{equation}
Then $(I,X_A,I-G_A)^\raT=zI+\beta_0R_0+\beta_3R_3$, and $\Xi$ maps this vector to $(G_A+X_A,\,I-G_A)^\raT$. Collecting terms and writing $\vec\varphi=(\rafL,\rafH)^\raT$ gives
\begin{equation}\label{ratio:eq:instance2}
\begin{gathered}
 \Omega_{lh}=\beta_l^\raT L\beta_h,\qquad
 c^A_l(y)=\beta_l^\raT Lz+\vec\varphi(y)^\raT B^C\Xi\beta_l,\qquad
 c^C_h(x)=z^\raT L\beta_h+\vec\varphi(x)^\raT B^A\Xi\beta_h,\\
 c(x,y)=z^\raT Lz-xy+\vec\varphi(x)^\raT B^A\Xi z+\vec\varphi(y)^\raT B^C\Xi z+\vec\varphi(x)^\raT\Gamma\vec\varphi(y)+k\,\rafm(x)\rafm(y),
\end{gathered}
\end{equation}
with $\Xi z=(2,0)^\raT$. The division points of both spectra are $-1,-0.48,0,0.74,1$, and $\mathcal K_A=\mathcal K_C=\mathcal K$. All functions are affine between neighboring points of $\mathcal K$. The ancillary file for the third case contains the numbers and the matrices of Lemma~\ref{ratio:lem:finite} for each of the fifteen sets. The check of the $256$ matrices and $900$ inequalities succeeds for each set, see Section~\ref{ratio:sec:exact}.
\end{raProof}

\subsection{End of the proof of sharpness}\label{ratio:sec:end}

\begin{raProof}[Proof of Theorem~\ref{ratio:thm:sharp}]
The complex bound is Proposition~\ref{ratio:prop:complex}, and $\beta_\raR({F_d^{\mathrm{Weyl}}})\ge2/\pi$ follows from \eqref{ratio:eq:universal}. Let $M\ge1$. We claim that every $M$-bounded real strategy satisfies ${F_d^{\mathrm{Weyl}}}\le v+o(1)$, where $o(1)$ depends only on $d$ and $M$. By Proposition~\ref{ratio:prop:model} it is enough to bound $\raavg{J_A\otimes J_C}$ for the optimal $\Theta$. Choose the shares as in Lemma~\ref{ratio:lem:shares}. If $p_A+p_C\ge0.22$ or one of $p_A,p_C$ is at least $0.19$, use Lemma~\ref{ratio:lem:square}. Otherwise use Corollary~\ref{ratio:cor:case2} if $s_C\le0.65$ or $s_A\le0.65$, and Corollary~\ref{ratio:cor:case3} if $s_A,s_C\ge0.65$. This proves the claim.

Now let $s>0$ and $M=e^s$. With Lemma~\ref{ratio:lem:bounded} we get $\beta_\raR({F_d^{\mathrm{Weyl}}})\le v+4/\sqrt{3s}+o(1)$, where $o(1)$ depends on $d$ and $s$. So $\limsup_{d\to\infty}\beta_\raR({F_d^{\mathrm{Weyl}}})\le v+4/\sqrt{3s}$ for every $s$. Let $s\to\infty$.
\end{raProof}

\subsubsection{The computer-assisted part}\label{ratio:sec:exact}

The proof uses a computer only for the finite certificates of Propositions~\ref{ratio:prop:onesided} and \ref{ratio:prop:angularineq} and for the elementary numerical bounds that belong to them. The data are in the ancillary files \texttt{second\_case.json} and \texttt{third\_case.json}, with fifteen rows each. The numerical entries are integers. They have to be divided by the number \texttt{scale}, which is $10^{13}$ in the first and $10^{11}$ in the second file. Only the endpoints of intervals are divided by the number \texttt{interval\_scale}, which is $1000$.
\begin{itemize}
 \item A row of \texttt{second\_case.json} contains the interval \texttt{p} $=[p',p'']$ and the numbers $\raeH$, $\raeL$, $k$, $\radL$, $\radH$ under the names \texttt{eta\_H}, \texttt{eta\_L}, \texttt{k}, \texttt{delta\_L}, \texttt{delta\_H}.
 \item A row of \texttt{third\_case.json} contains the intervals \texttt{u}, \texttt{g\_A}, \texttt{g\_C} and the numbers $L$, $B^A$, $B^C$, $k$ and $\Gamma$ under the names \texttt{L}, \texttt{B\_A}, \texttt{B\_C}, \texttt{k}, \texttt{Gamma}. Matrices are stored row by row.
 \item In both files \texttt{M} contains the matrices $\raMM_{\lambda\mu}$ with at least one label in $\{1,2\}$. The pair $(i,j)$ of cells has the number $4i+j$, if cells are numbered from $0$. \texttt{D\_A} contains the pairs $\raDD^A_1,\raDD^A_2$ for the $30$ labeled points $y$ in increasing cell and then node order, and \texttt{D\_C} the pairs $\raDD^C_1,\raDD^C_2$ for those of $x$ or $u$.
\end{itemize}
The other matrices follow from \eqref{ratio:eq:c1}--\eqref{ratio:eq:c3}. What has to be verified is the positivity of $15\,(189+256)=6675$ matrices, $27000$ inequalities \eqref{ratio:eq:c4}, the conditions \eqref{ratio:eq:prices}, the bounds in Table~\ref{ratio:tab:bounds}, Lemma~\ref{ratio:lem:angularmean}, the covering of all intervals and boxes, and rational bounds for $\pi$. The program \texttt{check\_certificates.py} does this in exact rational arithmetic, without floating-point decisions. It uses only the standard library of Python and tests positivity by an exact $LDL^\raT$ decomposition. Run \path{python3 -I -S check_certificates.py} in \path{analysis/sharp_ratio/} of the manuscript sources or in \path{anc/} of archive~08. In the standalone report and programs of archive~08, Propositions~\ref{ratio:prop:onesided} and \ref{ratio:prop:angularineq} are numbered 30 and 33, respectively. All checks succeed. The matrices are positive definite, and the left side of \eqref{ratio:eq:c4} is at least $1.28\cdot10^{-6}$ in the second and at least $2.65\cdot10^{-6}$ in the third case.

\subsection{Consequences of the estimates}\label{ratio:sec:discussion}

\textbf{Where reality enters the upper bound.} The argument uses reality when combining the two cycles in Lemma~\ref{ratio:lem:words} and when evaluating the marginal of $\Theta$. There are also two local uses. The majorants of Proposition~\ref{ratio:prop:majorant} exist because a real observable $A_D$ sees only the real part of $\ratraux[\Omega(I\otimes D)]$. The budget of Proposition~\ref{ratio:prop:budget} has the factor $2$ because $J_A$ and $J_C$ are equal to their partial transposes. For complex strategies both statements fail, and the value is $1$. On the other hand, \eqref{ratio:eq:marginal} fixes only the real part of the marginal of $\Theta$. This can make the maximum in \eqref{ratio:eq:model} larger, and for this reason purely imaginary operators such as $X_A\otimes I$ need not have the expectation value zero. In the inequalities \eqref{ratio:eq:onesided} and \eqref{ratio:eq:angularineq} they appear only in the real product $X_A\otimes X_C$ and in positive operators that are controlled by \eqref{ratio:eq:products}.

\textbf{Strategies close to the limit.} Let $d\to\infty$ and suppose that the values of ${F_d^{\mathrm{Weyl}}}$ for a sequence of $M$-bounded real strategies tend to $2/\pi$. By Lemma~\ref{ratio:lem:square} and Corollaries~\ref{ratio:cor:case2} and \ref{ratio:cor:case3}, after exchanging the parties if necessary, $(1-p_A)s_A\to1$ along a subsequence. So $w_A(\rafH)\to1$, with the sign convention of Lemma~\ref{ratio:lem:shares}. Let $\psi\ge0$ be a continuous function that vanishes in neighborhoods of $0$ and of $1$. Since $\rafH(x)<x^2$ except at $x=0$ and $x=1$, the function $\rafH+\eta\psi$ satisfies the assumptions of Proposition~\ref{ratio:prop:budget} for small $\eta>0$. This gives $w_A(\psi)\to0$. In particular the rescaled weights vanish on compact subsets separated from both $0$ and $1$. This assertion concerns the weights in \eqref{ratio:eq:weights}, with the indicated subsequence and sign choice. The simple strategy of Section~\ref{ratio:sec:simple} has this property for Charlie. The statement does not determine the strategy uniquely.

\textbf{Finite dimensions.} Sec.~\ref{ratio:sec:haarrate} gives $\liminf_{d\to\infty}d\,(\beta_\raR({F_d^{\mathrm{Weyl}}})-2/\pi)\ge1/2$. We have no matching upper rate. The upper bound uses polynomial approximations whose degrees grow as the required error decreases. For odd $d$ there is no balanced reflection, so we consider only even $d$.

\clearpage
\section{Finite dimensions, strictness and exact simulation}\label{app:ratio-strict}

\subsection{Finite-dimensional correction for the explicit real strategy}\label{ratio:sec:haarrate}

For a Haar distributed balanced reflection $D$ let
$a_d=\raE\,\tau_d|\rareal D|$, the value in Section~\ref{ratio:sec:simple} with Haar inputs at Alice. We can compute the first correction in that example. We obtain an achievable lower bound. An upper estimate on the correction to the optimal real value remains open.

\begin{raproposition}\label{ratio:prop:haarrate}
For every even $d\ge2$,
\[
 a_d\ge\frac2\pi+\frac{2}{3\pi(d+1)},\qquad
 \left|a_d-\frac2\pi-\frac1{2d}\right|
 \le\frac{2+16\log(d+\sqrt{d^2+1})}{\pi d^2}.
\]
\end{raproposition}

\begin{raProof}
Write $D=A+X$, where $A=\rareal D$ and $X=(D-\bar D)/2$. The equations $D^2=\bar D^2=I$ give $AX=-XA$ and $X^2=I-A^2$. The spectrum of $A$ is symmetric. Indeed $X$ interchanges the eigenspaces for $a$ and $-a$ invertibly when $|a|<1$, and the multiplicities at $\pm1$ agree since $\ratr A=0$. For $t>0$ put
\[
 R=(A^2+tI)^{-1},\quad z=\raii\sqrt t,\quad P=(zI-A)^{-1}=-(zI+A)R,\quad
 \eta=t(1+t),\quad H=\ratr R,\quad h=d/\sqrt\eta .
\]
All traces in this proof except $\tau_d$ are unnormalized. We write $[B,Y]=BY-YB$. The scalar identities
\[
 \sqrt x=\frac1\pi\int_0^\infty\frac{x}{x+t}\,\frac{dt}{\sqrt t}\quad(x\ge0),
 \qquad
 \frac1\pi\int_0^\infty\left(1-\frac{t}{\sqrt\eta}\right)\frac{dt}{\sqrt t}
 =\frac2\pi
\]
follow by direct integration. Consequently, with $b=h-\raE H$,
\begin{equation}\label{ratio:eq:haarintegral}
 a_d-\frac2\pi=\frac1{\pi d}\int_0^\infty\sqrt t\, b(t)\,dt .
\end{equation}

\emph{Two differentiation identities.}
Take an orthonormal basis $B$ of the real space of Hermitian matrices for $\ratr(BB')$. Let $\partial_B$ differentiate along $D\mapsto e^{\raii uB}D e^{-\raii uB}$ at $u=0$ and let $\Delta=\sum_B\partial_B^2$. Invariance gives $\raE\partial_B g=0$ for smooth functions $g$ on the orbit. At fixed $t>0$ differentiation under the integral is justified by compactness. For $f=\log|\det(zI-A)|$ we claim
\begin{equation}\label{ratio:eq:haarderivative}
 \Delta f=\eta H^2-d^2+2t\,\ratr X^2R^2,\qquad
 \sum_B(\partial_B H)(\partial_B f)=-8\,\ratr A^2X^2R^3 .
\end{equation}

Indeed $\partial_B D=\raii[B,D]$ and $\sum_B B_{ij}B_{kl}=\delta_{il}\delta_{jk}$ by completeness. Hence $\Delta A=-2dA$ since $\ratr D=0$, and
\[
 \sum_B(\partial_B D)_{ij}(\partial_B D)_{kl}
 =2(\delta_{il}\delta_{jk}-D_{il}D_{kj}).
\]
Using $\partial_B A=(\partial_B D+(\partial_B D)^\raT)/2$ and $P^\raT=P$ in this formula gives
\[
 \sum_B(\partial_B A)P(\partial_B A)
 =(\ratr P)I-(\ratr AP)A+P-APA+XPX .
\]
Differentiating $\partial_B f=-\rareal\ratr[P\,\partial_B A]$ once more yields
\[
 \Delta f=\rareal\big[2d\,\ratr PA-(\ratr P)^2+(\ratr PA)^2
                  -\ratr P^2X^2-\ratr PXPX\big].
\]
Here $\ratr P=-zH$, $\ratr PA=z\ratr P-d$, $PXPX=-RX^2$ and $\rareal P^2=(A^2-tI)R^2$. This gives the first identity. For the second use
\[
 \partial_B f=\ratr(AR\,\partial_B A)=\raii\ratr B[D,AR],\qquad
 \partial_B H=-2\ratr(AR^2\,\partial_B A)=-2\raii\ratr B[D,AR^2].
\]
The product summed over $B$ is $2\ratr([D,AR][D,AR^2])$, and $X$ commutes with $R$ and anticommutes with $A$. This proves \eqref{ratio:eq:haarderivative}.

\emph{Uniform control of the resolvent.}
Let $L=t\,\ratr X^2R^2$ and $Z^2=\raE(H-h)^2$. Taking expectations in the first identity gives $\raE H^2\le h^2$, hence $0\le b\le h$, and
\begin{equation}\label{ratio:eq:haarexact}
 2\eta h b=\eta Z^2+2\raE L .
\end{equation}
By \eqref{ratio:eq:second}, $\raE\ratr D\bar D=d/(d+1)$, so $\raE\ratr X^2=d^2/(2(d+1))$. Since $R\succeq I/(1+t)$ we have
\[
 b\ge\frac{\raE L}{\eta h}\ge
 \frac{d\sqrt t}{2(d+1)(1+t)^{5/2}} .
\]
Using $\int_0^\infty t(1+t)^{-5/2}dt=4/3$ in \eqref{ratio:eq:haarintegral} gives the first bound of the proposition.

Apply invariance to $\partial_B[(H-h)\partial_B f]$ and sum over $B$. By \eqref{ratio:eq:haarderivative},
\[
 \eta\,\raE[(H-h)^2(H+h)]+2\raE[(H-h)L]
 =8\,\raE\ratr A^2X^2R^3 .
\]
Now $0\le L\le H$ and $\ratr A^2X^2R^3\le H/\eta$ by $x(1-x)/(x+t)^2\le1/\eta$ for $0\le x\le1$. Cauchy--Schwarz gives $\eta h Z^2\le 8h/\eta+2Zh$. Thus
\begin{equation}\label{ratio:eq:haarvariance}
 0\le b\le Z\le4/\eta,\qquad Z^2\le 2h^2 .
\end{equation}
The last bound uses $H\ge0$ and $\raE H^2\le h^2$.

\emph{The first correction.}
Primes now denote differentiation in $t$. From $L=-\eta H'-tH$ and $-\eta h'-th=h/2$, equation~\eqref{ratio:eq:haarexact} becomes
\[
 b=\frac1{2\eta}+\frac{\sqrt\eta}{d}
     \left(\frac{Z^2}2+b'+\frac b{1+t}\right).
\]
In \eqref{ratio:eq:haarintegral} the first term contributes $1/(2d)$. Integrate the derivative term by parts. The boundary terms vanish since $t\sqrt{1+t}\,b$ tends to zero at both ends by $b\le h$ and \eqref{ratio:eq:haarvariance}. We obtain
\[
 a_d-\frac2\pi-\frac1{2d}
 =\frac1{\pi d^2}\int_0^\infty\left(
      \frac{t\sqrt{1+t}}{2} Z^2-\frac{1+t/2}{\sqrt{1+t}}\,b\right)dt .
\]
For $0<t\le d^{-2}$ both nonnegative terms inside the parentheses are at most $d/\sqrt t$, using $Z^2\le2h^2$ and $b\le h$. For $t\ge d^{-2}$ both are at most $8/(t\sqrt{1+t})$ by \eqref{ratio:eq:haarvariance}. The absolute difference is at most the larger of the two nonnegative terms. Integrating the bounds on the two ranges gives $2$ and $16\log(d+\sqrt{d^2+1})$, respectively.
\end{raProof}

The lower bound transfers to \emph{every} finite input law in Section~\ref{ratio:sec:Fd}, with no mesh error. Fix a unitary $V$ and conjugate the ideal conditional operators of Proposition~\ref{ratio:prop:complex} by $V\otimes I$. Their sum is still $I/d^2$. Let Alice measure $\rasgn\rareal(VDV^\dagger)$ and keep $E^\raT$ at Charlie. By Lemma~\ref{ratio:lem:realify} this has a real implementation. For each $\ell,U,D$ the average of $(d^2-1)\tau_d(DV_\ell E V_\ell^\dagger)\,V_\ell E V_\ell^\dagger$ over Charlie's input is $D$ by \eqref{ratio:eq:orthonormal}. Applying the Bell identity therefore gives the value
\[
 \raE_{D\sim\mu_d}\,\tau_d\big|\rareal(VDV^\dagger)\big| .
\]
Its mean over Haar distributed $V$ is $a_d$, since each $D$ is balanced. Some fixed $V$ thus gives at least $a_d$. In particular
\[
 \beta_\raR({F_d^{\mathrm{Weyl}}})\ge a_d>\frac2\pi,\qquad
 \liminf_{d\to\infty} d\left(\beta_\raR({F_d^{\mathrm{Weyl}}})-\frac2\pi\right)\ge\frac12 .
\]
No finite member of this family attains the ratio $\pi/2$.

\subsection{Strict inequality for a fixed number of Alice inputs}\label{ratio:sec:strict}

\raStatement{\textbf{Strictness.} For each integer $r\ge1$ there is $\delta_r>0$ such that every finite linear witness odd in the binary outcome of Alice, with at most $r$ inputs at Alice, satisfies
\[
                        \beta_\raR(F)\ge(v+\delta_r)\,\beta_\raC(F).
\]
In particular no fixed witness of positive real bound attains the ratio $\pi/2$, even if the complex supremum has no finite-dimensional maximizer.}

The key freedom is to change the conditional operators while preserving their sum. For a sequence approaching equality, every input contributing a nonvanishing amount must have vanishing bias. In that case the first derivative of the score in each feasible direction must tend to zero. A finite list of alternating words supplies test directions. A polynomial with double roots at the resulting inner products makes these derivative conditions inconsistent. We first prove a statement about finitely many matrices at Alice. All spaces in the argument are finite-dimensional, but their dimensions may vary along a sequence.

\subsubsection{A variational problem}

Write $\rho$ for an invertible density matrix at Alice. Fix an integer $r\ge1$ and Hermitian matrices $H_0,H_1,\ldots,H_r$ with
\[
 Y_i=\rho^{-1/2}H_i\rho^{-1/2},\qquad \ranorm{Y_i}\le W,\qquad
 h_i=\ranorm{H_i}_1\quad (1\le i\le r).
\]
Here $Y_i$ and its norm bound are defined for $0\le i\le r$, while $h_i$ is needed for $1\le i\le r$. In particular $h_i\le W$ by $\ranorm{\rho^{1/2}Y_i\rho^{1/2}}_1\le\ranorm{\rho^{1/2}}_2^2\ranorm{Y_i}$. As in Sec.~\ref{app:ratio-sim} let $\nu$ be an invertible ancillary state, $\omega=\rho\otimes\nu$, and let $\raCj$ be a conjugation for which $\omega$ is real. Take arbitrary $\raCj$-real Hermitian contractions $Q_1,\ldots,Q_r$ and put $Q_0=I$. For any unitary $U$ on the enlarged space let
\[
 T=\omega^{1/2}U\omega^{-1/2},\qquad L_i=\Lambda_\nu(T^\dagger Q_i T).
\]
Thus $T\omega T^\dagger=\omega$. We only use $T$ to construct a new family of positive conditional operators with the same sum. We do not apply it as a physical channel. In general $L_0$ need not be $I$. With the usual convention of extending $Y_i$ by identity, the objective is
\[
 \mathcal S(U)=\sum_{i=0}^r\ratr(H_iL_i)
 =\sum_{i=0}^r\ratr\big(\omega^{1/2}U Y_i U^\dagger\omega^{1/2}Q_i\big).
\]
Write $S_\rho(H)$ for its supremum over all the choices of $\nu,\raCj,Q_i,U$. This supremum is bounded by $(r+1)W$ by Hilbert--Schmidt Cauchy--Schwarz. Choosing $U=I$ and applying Proposition~\ref{ratio:prop:observables} to reflections $D_i$ with $\ratr(H_iD_i)=h_i$ gives
\[
 S_\rho(H)\ge \ratr H_0+v\sum_{i=1}^r h_i.
\]

\textbf{Claim.} For fixed $r,W$ and $\eta>0$, the difference between the two sides is bounded below by a strictly positive constant depending only on $r,W,\eta$ whenever $\sum_{i=1}^r h_i\ge\eta$.

\begin{raProof}
Suppose this difference tends to zero along a sequence indexed by $n$. We suppress the index $n$ on the matrices, whose sizes may depend on $n$. We can change the signs of $H_i,D_i$ together, since $Q_i$ can be negated, so assume $t_i=\ratr(\rho D_i)\ge0$. Pass to a subsequence on which $h_i\to h_i^*$ and $t_i\to t_i^*$ for every $i\ge1$. The set $I_*=\{i\ge1:h_i^*>0\}$ is nonempty. We may set $Q_i=0$ outside $I_*$ for $i\ge1$ in all trials below, losing a vanishing part of the lower bound.

\subsubsection{Only zero limiting biases can occur}

We first show $t_i^*=0$ on $I_*$. Suppose $t_i^*=1$. The bound $\ranorm{Y_i}\le W$ implies $-W\rho\preceq H_i\preceq W\rho$ by congruence with $\rho^{1/2}$. Since $I-D_i\succeq0$, the lower bound gives
\[
  \ratr H_i-h_i=\ratr[H_i(I-D_i)]\ge -W\ratr[\rho(I-D_i)]=-W(1-t_i).
\]
Thus with $U=I$ and $Q_i=I$ the gain over $vh_i$ tends to $(1-v)h_i^*>0$. For the other inputs we use Proposition~\ref{ratio:prop:observables} at visibility $v$ with vanishing error. This contradicts the assumed vanishing gap.

For a fixed $0<t<1$ we can increase the visibility in Lemma~\ref{ratio:lem:rounding} strictly above $v$. First keep the first integral equal to $vt$ and make the second integral $v+\delta$ for some $\delta>0$. For $t<v$ use the shifted sign before the final mixing step of that proof. The loss is strictly less than $t^2/\pi$ because $(\pi-2)^2/(2s)<1$. For $t\ge v$ add a small positive multiple of $\lambda$ to the constant $-v$ on the continuous part of the law, leaving the value at the atom unchanged. The density is even with positive second moment. The altered function can be kept bounded by one. Now mix the resulting function with the constant $t$, assigning weight $\alpha=\delta/(1-t^2+\delta)$ to the constant. The two integrals become $Vt$ and $V$ for $V=v+\alpha(1-v)>v$.

Approximate this function by a polynomial bounded by one as in Lemma~\ref{ratio:lem:polynomial}. The coefficients $c_1,c_0$ of \eqref{ratio:eq:Phi} for a fixed polynomial are continuous in $t$ on $[0,1)$, by the tridiagonal recurrence. Thus if $t_i^*=t$ the polynomial can be fixed so that $c_1-|c_0|>v$ by a fixed margin near $t$. Proposition~\ref{ratio:prop:limit} then improves the contribution of input $i$ by a positive amount in the limit, since $|\ratr H_i|\le h_i$. The other inputs can be treated simultaneously at visibility $v$ by the construction of Sec.~\ref{app:ratio-sim}, choosing the degree bound and then the number of copies large enough for each $n$. We use $U=I$ during this step, so the zeroth term stays $\ratr H_0$. This contradicts the assumed vanishing gap.
\subsubsection{Two copies of the matrix algebra}

Fix $n$ temporarily. Use the construction of Section~\ref{ratio:sec:conjugation}. An unprimed letter is any matrix $P$ on the first factor, extended by identities, and a primed letter is $P'=\raCj P\raCj$. Write $\phi_\omega(Z)=\ratr(\omega Z)$ and $\phi(P)=\ratr(\rho P)$, so $\phi_\omega(P')=\overline{\phi(P)}$. A letter is centered if its expectation is zero. A reduced word is a product of centered letters alternating between the two copies.

For each fixed length and sufficiently large $L$, the expectation of every nonempty reduced word tends to zero as $m\to\infty$. The proof of Lemma~\ref{ratio:lem:altwords} applies to different letters, also non-Hermitian ones. For each centered $P$, the diagonal removed in the flat basis has squared norm in the state bounded by $\ranorm P^2/m$ by the same variance calculation with absolute squares. The primed diagonal is its conjugate. All other factors in the telescoping estimate are bounded at fixed $n$, and the off-diagonal group argument uses only alternation. A single unprimed letter has mean zero directly.

We need the inner product
\[
  (P,Q)_\omega=\ratr(\omega^{1/2}P^\dagger\omega^{1/2}Q),
  \qquad
  (P,Q)_\rho=\ratr(\rho^{1/2}P^\dagger\rho^{1/2}Q).
\]
In the limit $m\to\infty$ the inner product of reduced words vanishes unless both length and sequence of copies agree. When they agree, it is the product of the letter inner products, given by $(P,Q)_\rho$ for two unprimed letters and its conjugate for their primed images. Indeed
\[
 (P,Q)_\omega=\phi_\omega\big((\omega^{1/2}P\omega^{-1/2})^\dagger Q\big).
\]
The similarity on the first word preserves the copy and the centring of each letter, because $\omega=\rho\otimes\nu$ and $\raCj\omega\raCj=\omega$. At the meeting point of the two words, if the copies differ the whole product is reduced. Otherwise split the product of the two meeting letters into its mean and a centered letter. The centered term gives zero in the limit, and the mean gives the first letter inner product. Iterate. This proof includes the empty word. We need no bound uniform in $n$ for the similarity, since the limit in $m$ is taken first.

\subsubsection{First variation}

For $i\in I_*$ put
\[
 A_i=D_i-t_i I,\qquad B_i=\raCj A_i\raCj,\qquad
 Q_i=f\big((D_i+\raCj D_i\raCj)/2\big),
\]
where $f$ is a real odd polynomial bounded by one on $[-1,1]$. Choose a sequence of such polynomials approaching $\rasgn$ in $L^1(\mu_0)$ by the continuous approximation in Lemma~\ref{ratio:lem:polynomial} and taking odd parts. The order of limits below is always $m\to\infty$ first at fixed $n,f$ and word length, then $n\to\infty$, then $f\to\rasgn$ along this sequence. For a word test of length $2k$ below, $L\ge 2k+1+\deg f$ suffices for all the inner products.

Expand $Q_i$ in reduced words in $A_i,B_i$ by $A_i^2=(1-t_i^2)I-2t_i A_i$ and the same rule for $B_i$. At fixed $f$, the coefficients are continuous in $t_i$, so in the limit $n\to\infty$ we use their values at $t_i=0$. There only odd lengths occur. The coefficient of each of the two words of length $2l+1$ is
\[
 b_l(f)=\frac1\pi\int_0^\pi f(\cos\theta)\cos((2l+1)\theta)\,d\theta
 \ \longrightarrow\ b_l=\frac{2}{\pi}\frac{(-1)^l}{2l+1}.
\]
Indeed for two formal involutions $A,B$, the Chebyshev polynomial $T_p((A+B)/2)$, $p\ge1$, equals half the sum of the two alternating words of length $p$. This follows from $T_0=1$, $T_1(x)=x$ and $T_{p+1}(x)=2xT_p(x)-T_{p-1}(x)$. The cosine expansion of $f(\cos\theta)$ proves the formula. Its limit follows by integrating the sign.

The score at $U=I$ is close to the supremum in this order of limits. More precisely, for each fixed $f$, Proposition~\ref{ratio:prop:limit} and the vanishing biases give
\[
 \lim_{n\to\infty}\lim_{m\to\infty}
 \big[S_\rho(H)-\mathcal S(I)\big]=(v-b_0(f))\sum_{i\in I_*}h_i^* .
\]
Indeed the term $\ratr H_0$ cancels before taking limits. For $i\in I_*$ the limiting coefficients in \eqref{ratio:eq:Phi} are $c_1(f)=b_0(f)$ and $c_0(f)=0$ at zero bias. The displayed limit tends to zero as $f$ approaches the sign. For a Hermitian $X$ consider $U=\exp(\raii uX)$, $u\in\raR$. The derivative at zero is
\[
 \raii\sum_{i=0}^r\big(Y_i X^\dagger-X^\dagger Y_i,Q_i\big)_\omega .
\]
Indeed the derivative of $U Y_i U^\dagger$ at zero is $\raii[X,Y_i]$. The absolute second derivative at every $u$ is bounded by $4(r+1)W\ranorm X^2$ by the double commutator and Hilbert--Schmidt Cauchy--Schwarz. For $\lambda>0$, Taylor's theorem at $\pm\lambda$ therefore bounds the absolute first derivative by
\[
 \frac{S_\rho(H)-\mathcal S(I)}{\lambda}
       +2(r+1)W\ranorm X^2\lambda .
\]
Taking the three limits and then $\lambda\downarrow0$ shows that the iterated upper limit of the absolute value of this sum is zero for every uniformly bounded choice of $X$. For a general matrix $X$, apply this conclusion separately to its Hermitian real and imaginary parts. The sum is complex linear in $X$ since the first argument of the inner product is conjugate linear.
\subsubsection{Testing the variation against alternating words}

Choose $j\in I_*$. Passing to a further subsequence of $n$, put
\[
 z_i=\lim_n |(A_j,A_i)_\rho|^2,\qquad
 e_i=\lim_n \overline{\phi(A_jY_i)}\,\overline{(A_j,A_i)_\rho}
 \qquad(i\in I_*).
\]
The quantities are bounded because $|(P,Q)_\rho|\le\ranorm P\,\ranorm Q$. In particular $z_i\ge0$. Also
\[
 (Y_i,A_i)_\rho=h_i-t_i\ratr H_i\longrightarrow h_i^* .
\]
Thus $z_j>0$, since $(Y_j,Y_j)_\rho\le W^2$ and $h_j^*>0$.

For an integer $k\ge1$ take $X^\dagger=(B_j A_j)^k$. Its norm is at most $4^k$, independently of $n,m$. In the first variation the $i=0$ term tends to zero already as $m\to\infty$, since multiplication by $Y_0$ at either end leaves only reduced lengths at least $2k-1$, whereas $Q_0=I$. For $i\in I_*$, write $Y_i^\circ=Y_i-\phi(Y_i)I$. The scalar part cancels in $Y_iX^\dagger-X^\dagger Y_i$. The remaining terms are
\[
 \begin{aligned}
 &Y_i^\circ(B_j A_j)^k\\
 &\quad -(B_j A_j)^{k-1}B_j\big(A_jY_i^\circ-\phi(A_jY_i)I\big)\\
 &\quad -\phi(A_jY_i)(B_j A_j)^{k-1}B_j .
 \end{aligned}
\]
Their reduced lengths are $2k+1,2k,2k-1$ respectively. For fixed $f$, once the limit in $m$ has been taken, the middle term has vanishing contribution as $n\to\infty$ because all even coefficients tend to zero and the letter inner products are uniformly bounded. The first term matches only the word starting with $A_i$ of length $2k+1$, giving $b_k(f) h_i^* z_i^k$. The last term matches only the word starting with $B_i$ of length $2k-1$, giving $-b_{k-1}(f)e_i z_i^{k-1}$. Here a matched pair $B_j A_j$ contributes $|(A_j,A_i)_\rho|^2$, and the scalar in the last term is conjugated in the first slot of the inner product. Taking the polynomial limit now gives
\[
 \sum_{i\in I_*}\big(b_k h_i^* z_i^k-b_{k-1}e_i z_i^{k-1}\big)=0\qquad(k\ge1).
\]
We use $z^0=1$ also for $z=0$.

Take the nonnegative polynomial $P(z)=\prod_{i\in I_*}(z-z_i)^2=\sum_{l=0}^{2|I_*|}a_l z^l$. Multiply the identity for $k=l+1$ by $a_l/b_l$ and sum over $l$. The terms with $e_i$ vanish because $P(z_i)=0$. Since $b_{l+1}/b_l=-1+2/(2l+3)$, the remaining identity reads
\[
                   0=2\sum_{i\in I_*}h_i^* z_i
                           \int_0^1 x^2 P(z_i x^2)\,dx .
\]
Every summand is nonnegative, and the term $i=j$ is positive since $z_j>0$ and $P$ has only finitely many roots. This contradiction proves the claim. Only the tests for $1\le k\le 2|I_*|+1$ were needed.
\end{raProof}

\subsubsection{Application to witnesses}

Normalise $\beta_\raC(F)=1$ by a positive rescaling, dropping the trivial case of zero complex bound. Write the coefficients of the odd witness as $w_{iyzbc}$, padding with zero coefficients if necessary. Fix a complex strategy, compress Alice to the support of her marginal $\rho$ and put
\[
 H_0=0,\qquad
 H_i=\sum_{y,z,b,c} w_{iyzbc}\,
       \ratr_C\big[\sigma_{b|y}(I\otimes C_{c|z})\big]\qquad (1\le i\le r).
\]
Holding the other data fixed, maximizing over Alice's observables gives $\sum_i h_i$. We can therefore choose strategies with $\sum_i h_i\to1$.

Crucially $\ranorm{Y_i}\le1$ for every input, regardless of the other alphabets. For a unit vector $\xi$ at Alice the positive operators on Charlie
\[
 \sigma^\xi_{b|y}=(\rabra{\xi}\rho^{-1/2}\otimes I)
                  \sigma_{b|y}(\rho^{-1/2}\raket{\xi}\otimes I)
\]
sum over $b$ to $\rho_C$. By Lemma~\ref{ratio:lem:assemblage} they are feasible with a one-dimensional Alice. On input $i$ let her output a fixed sign, with a fair coin on every other input. The two sign choices give the values $\pm\rabra{\xi}Y_i\raket{\xi}$, both bounded by one.

For every trial in the variational problem replace the original conditional operators by
\[
 \widetilde\sigma_{b|y}=(T\otimes I)(\sigma_{b|y}\otimes\nu)(T^\dagger\otimes I)
\]
with factors ordered as needed. They are positive and sum to $\omega\otimes\rho_C$ since $T\omega T^\dagger=\omega$. This is a new assemblage, allowed by Lemma~\ref{ratio:lem:assemblage}. Applying Lemma~\ref{ratio:lem:realify} to the enlarged Alice with the $Q_i$ gives a real strategy whose value is precisely $\mathcal S(U)$. Thus $\beta_\raR(F)\ge S_\rho(H)$. Apply the claim with $W=1$ and $\eta=1/2$ and let $\sum_i h_i\to1$. The positive constant in the claim then depends only on $r$, proving strictness.

\subsection{Exact simulation of a fixed strategy}\label{ratio:sec:interior}

\raStatement{\textbf{Individual visibility.} For each finite-dimensional complex strategy in Theorem~\ref{ratio:thm:simulation} there is a number $V>v$ for which its noisy behavior $p_V$ is realized \emph{exactly} by a finite-dimensional real strategy. By additional local randomisation this holds for every smaller nonnegative visibility, including $v$.}

\begin{raProof}
Compress Alice to the support of her marginal $\rho$ and denote her compressed Hermitian contractions by $A_1,\ldots,A_r$. Write $\mathcal L$ for the set of tuples $(L_0,L_1,\ldots,L_r)$ in the variational problem of Sec.~\ref{ratio:sec:strict} for this fixed $\rho$. These tuples satisfy
\[
          \ratr(\rho L_0)=1,\qquad -L_0\preceq L_i\preceq L_0\quad (i\ge1).
\]
In particular $\mathcal L$ is bounded since $\rho$ is invertible. It is convex. For a mixture of two trials with weights $p,1-p$ strictly between zero and one, use the direct sum of the two ancillary spaces, the state $p\nu_1\oplus(1-p)\nu_2$, and block direct sums of the conjugations, unitaries and contractions. The scalings in $T$ cancel within each block and $\Lambda_\nu$ gives the required mixture. The endpoints of the segment require just one trial.

We show that $a_*=(I,vA_1,\ldots,vA_r)$ is interior to the closure of $\mathcal L$ in the affine space of Hermitian tuples with $\ratr(\rho L_0)=1$. Every real affine functional there is, up to a constant, of the form $\sum_i\ratr(H_iL_i)$ with Hermitian $H_i$. If some $H_i$ with $i\ge1$ is nonzero, its value at $a_*$ is at most
\[
                  \ratr H_0+v\sum_{i=1}^r\ranorm{H_i}_1 < S_\rho(H),
\]
where the strict inequality is the claim of Sec.~\ref{ratio:sec:strict}, using finite $W$ and positive $\eta$ chosen for this particular functional.

If only $H_0$ occurs, every positive definite $L_0$ with $\ratr(\rho L_0)=1$ is attainable. Indeed take an ancillary copy of Alice with $\nu=\rho^{1/2}L_0\rho^{1/2}$, let $U$ swap the two spaces and take $Q_i=0$ for $i\ge1$ with any conjugation making $\omega$ real. Then
\[
 \rho^{1/2}\Lambda_\nu(T^\dagger T)\rho^{1/2}
    =\ratr_{A'}(U^\dagger\omega U)=\nu .
\]
Thus every nonconstant functional of this kind can also be increased from its value at $a_*$.

The separation and supporting hyperplane theorems in finite dimensions now put $a_*$ in the stated interior. This interior is contained in $\mathcal L$ itself. Indeed enclose any interior point strictly inside a small simplex in the closure, approximate its vertices by points of $\mathcal L$, and use convexity. Hence $(I,VA_1,\ldots,VA_r)$ is in $\mathcal L$ for some $v<V\le1$.

Use the same transformed assemblage and realification as at the end of Sec.~\ref{ratio:sec:strict}, applying Lemma~\ref{ratio:lem:realify} to the enlarged Alice with a trivial further ancilla. For every input and outcome the resulting probability is
\[
 \ratr\big[\sigma_{b|y}\big(\tfrac12(L_0+aL_i)\otimes C_{c|z}\big)\big]
 =V\,p(a,b,c|i,y,z)+\tfrac{1-V}{2}p(b,c|y,z),
\]
where $a=\pm1$ is Alice's outcome. In particular the zeroth coordinate $L_0=I$ preserves the entire Bob--Charlie distribution exactly. The argument gives no common improvement over $v$ for all choices of the alphabets and strategies.
\end{raProof}

\clearpage
\section{An explicit sequence from a single Clifford orbit}\label{app:clifford-orbit}

\subsection{Settings and statement}\label{ratio:sec:orbitsettings}

The observable at each end is a rotation of one fixed reflection. To specify that reflection, number the qubits by the nonzero binary strings of length $r$, in increasing order of the integers they represent. Put
\[
 r=1,2,\ldots,\qquad n=2^r-1,\qquad d=2^n,\qquad N=d^2-1 .
\]
Thus the successive numbers of qubits at an ideal endpoint are $1,3,7,15,\ldots$. The dimensions of competing strategies are unrestricted.

Use the Hermitian Pauli strings $P_v=\raii^{\sum_j x_jz_j}\bigotimes_j X^{x_j}Z^{z_j}$ for $v=(x,z)\in L=\mathbb F_2^{2n}$. Write $[v,v']=x\cdot z'+z\cdot x'$ and $\chi_b(v)=(-1)^{[b,v]}$. The exponent of $\raii$ is an integer sum. Dot products of binary vectors are evaluated modulo two. For each site $a$ let
\begin{equation}\label{ratio:eq:orbitseed}
 Q_a=X_a\!\!\prod_{\substack{c<a\\a\cdot c=1}} Z_c=P_{q_a},\qquad
 H_0=\frac1{\sqrt n}\sum_a Q_a,\qquad D_*=\rasgn H_0,\qquad D_R=RD_*R^\dagger .
\end{equation}
The sign acts on the eigenvalues. In fact $(\sum_aQ_a)^2$ is the identity modulo two as an integer matrix. The diagonal terms give $nI$ with $n$ odd, anticommuting cross terms cancel and commuting cross terms are even. Thus $\det(\sum_aQ_a)$ is odd and $H_0$ is invertible. Conjugation by the product of all $Z_a$ negates $H_0$, so $D_*$ has $d/2$ eigenvalues of each sign. The $X$ components of $q_a$ show that the labels are linearly independent. The $Z$ components give
\begin{equation}\label{ratio:eq:orbitbrackets}
 [q_a,q_c]=a\cdot c\qquad (a\ne c).
\end{equation}

For $g\in\operatorname{Sp}(2n,2)$ choose a Clifford unitary $U_g$ with $U_gP_jU_g^\dagger=\mu_g(j)P_{gj}$, $\mu_g(j)=\pm1$. To construct a lift, start with the Pauli images of the generator pairs. The images of the $Z$ generators commute, and the images of the $X$ generators flip the corresponding eigenvalues. All $2^n$ joint sign eigenspaces thus have dimension one. Starting from a unit vector in the all-positive eigenspace, the products of the $X$ images give the columns of the desired unitary. Two lifts of the same $g$ differ up to phase by a Pauli on the right. Indeed the ratio of their signs is multiplicative under addition of labels, hence is a character $\chi_b$, and a matrix commuting with all Paulis is scalar. Thus $U_gP_b$ with independent uniform $g,b$ samples the Clifford group modulo phases uniformly.

Alice and Charlie receive independent uniform Clifford elements $R,S$ modulo phases. Bob receives an independent uniform $g$ and reports $b\in L$. Define $V_b=U_gP_b$ and
\begin{equation}\label{ratio:eq:orbit}
 \mathcal O_r=N\,\raE_{R,S,g}\sum_{b\in L}
 \tau_d\big(D_R V_b D_S V_b^\dagger\big)
 \racorr{A_R B_{b|g} C_S}.
\end{equation}
Bob's outcome probability is included in the correlator. Changing a lift only permutes his outcomes. Each distinct element of the orbit occurs equally often, so one can instead use independent uniform draws from the orbit. Averaging the binary observables over duplicate inputs gives contractions, and any measurement for a single orbit point can be used at all its duplicates.

\begin{ratheorem}[One Clifford orbit]\label{ratio:thm:orbit}
The witness \eqref{ratio:eq:orbit} has
\begin{equation}\label{ratio:eq:orbitresult}
 \beta_{\raC}(\mathcal O_r)=1,\qquad
 \lim_{r\to\infty}\beta_{\raR}(\mathcal O_r)=\frac2\pi .
\end{equation}
\end{ratheorem}

% BEGIN SM comparison
A short implementation in \texttt{anc/clifford\_orbit.py} of archive 08 generates individual coefficients for $r=1,2,3$ and checks every coefficient of the first member. The proof below applies to all $r$.

\emph{The first member.} For $r=1$ the seed is $X$ and its orbit comprises the six signed Pauli axes. Absorb the signs into the binary outcomes and merge the two copies of each axis, averaging the corresponding contractions. Conversely the merged measurements lift to the full input list. The overlap is then $\delta_{i,gj}\mu_g(j)\chi_b(j)$ for the unsigned axes $i,j$. The prefactor $3$ and two averages over three axes give $\mathcal F_1/3$. The signs for each $g$ have product $\operatorname{sgn}(g)$ by $XYZ=\raii I$. Flipping Alice's output and relabeling Bob's four outcomes therefore give $F_3/18$ in the convention of Eq.~\othereqref{eq:f3}. Section~\ref{app:f3} gives $\beta_{\raR}(\mathcal O_1)=\sqrt{2/3}$.
% END SM comparison

The Pauli list and the orbit have the same second moment, and both fail the full Haar hypotheses of Sec.~\ref{app:ratio-weyl}. We first explain this point. We then prove the two estimates needed in place of the Haar comparisons, one for Bob and one for the endpoints. All errors in these estimates are uniform in the Hilbert space dimensions of the devices.

\subsection{Second moments and the role of the Haar hypotheses}\label{ratio:sec:orbitmoments}

Use $D=D_R$, $E=D_S$ and label the coordinates in \eqref{ratio:eq:orthonormal} by nonzero Pauli labels. Conditional on the symplectic part of $R$, a uniform Pauli translation multiplies the coefficients of two different input labels by distinct characters. Their product averages to zero. The symplectic group is transitive on nonzero labels, and $\sum_{i\ne0}\tau_d(P_iD)^2=1$. Hence
\begin{equation}\label{ratio:eq:orbitsecond}
 \raE_R\,\tau_d(P_iD_R)\tau_d(P_jD_R)=\frac{\delta_{ij}}{N}\qquad(i,j\ne0).
\end{equation}
The same identity holds for uniform nonidentity Pauli settings. It is equivalent to \eqref{ratio:eq:second}.

By \eqref{ratio:eq:orbitsecond} the Bessel argument of Lemma~\ref{ratio:lem:operator} applies. With $\hat A_i,\hat C_j$ as in \eqref{ratio:eq:coefficients}, put $Z_{ij}=\hat A_i\otimes\hat C_j$. Then
\[
 \sum_{ij} Z_{ij}^2\preceq I,\qquad
 S(V_b)=\sum_{j\ne0}\mu_g(j)\chi_b(j) Z_{gj,j},\qquad
 \ranorm{S(V_b)}\le1,\qquad
 \mathcal O_r=\raE_g\sum_b\ratr[\sigma_{b|g}S(V_b)] .
\]
This gives the complex upper bound. For equality use the two maximally entangled pairs of Proposition~\ref{ratio:prop:complex}, with measurements $D_R,D_S^\raT$ and the maximally entangled basis specified by $V_b$. The $V_b$ are orthonormal in normalized trace for each $g$. Each outcome has probability $1/d^2$, the conditional correlation is the overlap in \eqref{ratio:eq:orbit}, and its square averages to $1/N$ over $R$ by \eqref{ratio:eq:orbitsecond}. This proves the first assertion of Theorem~\ref{ratio:thm:orbit}.

For Bob, summing over $b$ forces equal incoming labels and the common label has uniform image under $g$. Thus for nonzero indices
\begin{equation}\label{ratio:eq:orbitbobsecond}
 \raE_g\sum_b O_{ij}(V_b)O_{kl}(V_b)=\frac{d^2}{N}\delta_{ik}\delta_{jl},\qquad
 \raE_g\sum_b S(V_b)^2=\frac{d^2}{N}\sum_{ij} Z_{ij}^2\preceq\frac43 I .
\end{equation}
In particular the proof of Lemma~\ref{ratio:lem:bounded} carries over. Its estimate for deleting off-diagonal blocks uses only the first identity summed over Bob's outcomes and the Bessel bounds at the endpoints.

\emph{Why (W1) and (W2) cannot be used directly.}
Let $\mathcal D$ be either the Pauli list or the orbit. The distance $f(D)=\min_{P\in\mathcal D}\ranorm{D-P}$ in operator norm is 1-Lipschitz and vanishes on the list. If $\ranorm{D-P}<1$, then $\tau_d((D-P)^2)<1$ and $\tau_d(DP)>1/2$. Generate a Haar balanced reflection by assigning uniform balanced signs to a Haar basis. For a fixed basis the last trace is $d^{-1}\sum_j\epsilon_j p_j$, where $p_j$ are the diagonal entries of $P$ in that basis, $|p_j|\le1$. With independent fair signs the probability of exceeding $1/2$ is at most $e^{-d/8}$ by the exponential moment bound $\prod_j\cosh(tp_j)\le e^{dt^2/2}$ at $t=1/2$. Conditioning on balance costs a factor at most $d+1$. The group size is bounded by $2^{4n^2+2n}$ by counting binary matrices and translations. Therefore
\[
 \raE_{\mathrm{Haar}} f(D)\ \ge\ 1-|\mathcal D|(d+1)e^{-d/8}=1-o(1).
\]
Both lists fail the Lipschitz requirement for large $n$. Also $u=\tau_d(P_iUP_jU^\dagger)$ satisfies $u^4=u^2$ for every Clifford $U$. For Haar $U$ there is positive probability of $0<|u|<1$ by continuity and transitivity on balanced reflections. The fourth and second moments then differ, which rules out (W2) for Clifford inputs when $d\ge4$. The proof below uses specific trace averages that allow arbitrary device matrices between successive factors.

\subsection{Eliminating Bob by averaging over symplectic maps}\label{ratio:sec:orbitbob}

For the rest of the proof the strategy is real. Use the response matrices \eqref{ratio:eq:response}, $\mathcal J=J_A\otimes J_C$, and the normalized traces $\tau,\tilde\tau$ of Sec.~\ref{app:ratio-weyl}, subsection~\ref{ratio:sec:modelproof}. In particular $\tilde B$ extends a matrix on both devices by the identity on the auxiliary spaces.

\begin{ralemma}[Clifford average of a word]\label{ratio:lem:orbitword}
For fixed $k\ge3$ and arbitrary real contractions $B_1,\ldots,B_k$ on $\raHH_A\otimes\raHH_C$,
\begin{equation}\label{ratio:eq:orbitword}
 \raE_g\sum_b \tau\big[S(V_b)B_1\cdots S(V_b)B_k\big]
 =2d^4\,\rareal\tilde\tau\big[\mathcal J\tilde B_1\cdots\mathcal J\tilde B_k\big]+O_k(d^{-1}).
\end{equation}
\end{ralemma}

\begin{raProof}
\emph{Relations and commutation signs.}
For a tuple $i=(i_1,\ldots,i_k)$ of nonzero labels let $K_i$ be the kernel of the map $\mathbb F_2^k\to L$ with columns $i_s$. Write $\zeta(i)=\tau_d(P_{i_1}\cdots P_{i_k})$. Summing the product of the $k$ characters over $b$ gives zero unless $\sum_s j_s=0$ for the incoming tuple $j$, and $d^2$ otherwise. Call such tuples closed. On these tuples the Pauli product is a scalar of modulus one. If $i=gj$, conjugating the product by $U_g$ gives
\[
 \prod_s\mu_g(j_s)=\zeta(j)\overline{\zeta(i)}
 =\zeta(i)\overline{\zeta(j)},
\]
since the product of signs is real.

For each possible kernel $K$ containing the all-ones vector fix $h=k-\dim K$ positions forming a basis modulo $K$. Write $G(i)$ for the $\binom h2$ brackets between labels at these positions. Two tuples lie in the same symplectic orbit exactly when they have the same $K$ and $G$. Indeed the induced map of spans is a well-defined isometry for the alternating form. To extend it, split off symplectic pairs in the span until its remaining basis spans the radical. In the orthogonal complement of the pairs, choose a partner for the first radical vector with bracket one against it and zero against the others. Such a partner exists by nondegeneracy and independence. Split off this pair and continue. Complete the resulting pairs to symplectic bases on both sides. Mapping one completed basis to the other gives the extension, including when the original span is degenerate.

For fixed $k$ and sufficiently large $n$ every binary choice of the $\binom h2$ brackets is possible. After choosing $a$ independent vectors, the next vector must solve $a$ independent binary equations. There are $d^2/2^a$ solutions, of which at most $2^a$ are in the span. All dependent positions are determined by $K$. Hence the size of the orbit with data $(K,G)$ is
\begin{equation}\label{ratio:eq:orbitcount}
 \mathfrak n(K,G)=d^{2h}2^{-\binom h2}\big(1+O_k(d^{-2})\big).
\end{equation}

\emph{Expansion in characters.}
In the expansion of \eqref{ratio:eq:orbitword}, the coefficient of $\tau(Z_{i_1j_1}B_1\cdots Z_{i_kj_k}B_k)$ vanishes unless both tuples are closed with the same orbit data. In that case the coefficient is $d^2\zeta(i)\overline{\zeta(j)}/\mathfrak n(K,G)$. For a binary array $m$ on the basis pairs define
\begin{equation}\label{ratio:eq:orbittensor}
 T_{K,m}(i)=d^{1-h}\raones_{\{K_i=K\}}\zeta(i)(-1)^{m\cdot G(i)} .
\end{equation}
The character identity
\[
  \raones_{\{G(i)=G(j)\}}=2^{-\binom h2}\sum_m(-1)^{m\cdot(G(i)+G(j))}
\]
gives the leading coefficient
$\sum_{K,m}T_{K,m}(i)\overline{T_{K,m}(j)}$. The relative error in the reciprocal of \eqref{ratio:eq:orbitcount} is a function of $G(i)$ bounded by $O_k(d^{-2})$. Its character expansion adds products with possibly different arrays on the two sides, each with coefficient $O_k(d^{-2})$. The number of products depends only on $k$.

\emph{Cuts and extra relations.}
For brevity put $T=T_{K,m}$. For a cyclic arc $I$ let $h_I,h_{I^c}$ be the ranks of the labels on the two sides, fixed by $K$. For any row of the matrix in Lemma~\ref{ratio:lem:cut} there are at most $d^{2(h-h_I)}$ completions, obtained by specifying the remaining independent labels. For a column the bound is $d^{2(h-h_{I^c})}$. Taking the geometric mean of the maximum absolute row and column sums gives
\begin{equation}\label{ratio:eq:orbitcut}
 \ranorm{T}_I\le d^{1-\rho_I},\qquad \rho_I=h_I+h_{I^c}-h .
\end{equation}
Here $\rho_I$ is the dimension of the intersection of the two spans. A singleton has $\rho_I=1$ by closure and nonzero labels. The cut norm of a product of the two tensors on the same arc is the product of their norms, by the tensor product of the two matrices. Since $\sum_{ij}Z_{ij}^2\preceq I$, Lemma~\ref{ratio:lem:cut} bounds the normalized trace contraction by this product. The counting errors above therefore contribute $O_k(d^{-2})$ in total.

Suppose $1<h<k-1$. There is an adjacent pair of distinct labels with $\rho_I=2$. To see this, project $K$ onto the coordinates of any adjacent distinct pair. Its image has dimension $\rho_I$ because the pair is independent and a combination belongs to the opposite span exactly when it extends to a relation. It contains $(1,1)$ by closure. If no such pair had $\rho_I=2$, all relations would have equal bits across every adjacent distinct pair. An adjacent repetition would contradict this at the boundary of its run, using the relation between the last two identical labels in that run. Without adjacent repetitions all relations would be constant, contradicting $h<k-1$. Cutting at the indicated pair bounds the contribution by $O_k(d^{-2})$.

When $h=1$ all labels in each tuple are equal, and $k$ is even with $k\ge4$. Here we use a feature of the seed. Products of the $Q_a$ have labels in an $n$-dimensional binary space. The sign of $H_0$ is a polynomial in $H_0$ by interpolation on its finite spectrum. Since its trace vanishes, at most $2^n-1=d-1$ nonidentity Pauli coefficients are nonzero. A given coordinate of $D_R$ is thus present with probability at most $(d-1)/N$. Its scaled second moment in \eqref{ratio:eq:orthonormal} is one. Cauchy--Schwarz in \eqref{ratio:eq:coefficients} yields
\[
 \ranorm{\hat A_i},\,\ranorm{\hat C_j}\le\sqrt{(d-1)/N}=1/\sqrt{d+1}.
\]
Using two factors in Hilbert--Schmidt norm and the rest in operator norm gives
\[
 \sum_{ij}|\tau(Z_{ij}B_1\cdots Z_{ij}B_k)|
 \le\sum_{ij}\tau(Z_{ij}^2)\ranorm{Z_{ij}}^{k-2}
 \le(d+1)^{2-k}.
\]
This bounds the rank-one contribution.

\emph{Tuples with only the closure relation.}
Take $h=k-1$ and the first $k-1$ positions as the basis. In \eqref{ratio:eq:orbittensor} retain only the closure condition, allowing additional relations. This changes each tensor by $O_k(d^{-1})$ in singleton cut norm. Indeed for a kernel with tuple rank $h'<k-1$ the same row and column estimate has the extra factor $d^{h'-(k-1)}$ from the normalization. There are only finitely many kernels for fixed $k$. Applying the singleton bound to both sides shows that the total change in the trace is $O_k(d^{-1})$.

Extend the array symmetrically, $m_{ac}=m_{ca}$. If its off-diagonal bits are not constant, there are adjacent $a,a+1$ among the first $k-1$ positions with $m_{ac}\ne m_{a+1,c}$ for some $c$ outside the pair. Otherwise the array would be invariant under all adjacent transpositions and hence all permutations. Cut at this pair. Closure splits the matrix into blocks of fixed $y=i_a+i_{a+1}=\sum_{s\ne a,a+1}i_s$. The phase $\zeta(i)$ factors into a row phase and a column phase in each block, since $P_{i_a}P_{i_{a+1}}$ is a scalar times $P_y$. The bracket $[i_a,i_{a+1}]=[i_a,y]$ is also a row term. Up to such phases the block is
\[
 d^{2-k}(-1)^{[i_a,w]},\qquad
 w=\sum_{\substack{c\le k-1\\c\ne a,a+1}}(m_{ac}+m_{a+1,c})i_c .
\]
Allow zero labels for this norm bound. Rows are indexed by $i_a$, columns by the $k-3$ freely chosen opposite labels among the first $k-1$, with $i_k$ determined by closure. The sum defining $w$ is nonempty, so as the columns vary, $w$ runs uniformly over $L$. Orthogonality of characters gives orthogonal rows, each of Euclidean norm $d^{2-k}d^{k-3}=1/d$. Deleting rows and columns restores nonzero labels and cannot increase the operator norm. This deals with every nonconstant array by \eqref{ratio:eq:cut}.

For the all-zero array the tensor is $d^{2-k}\zeta(i)$, since $\zeta$ vanishes off the closed tuples. For the all-ones array it is $d^{2-k}\overline{\zeta(i)}$. Indeed its character reverses the order of the first $k-1$ Pauli factors and cyclicity of trace gives the reversal of the whole word. Inserting
$\mathcal J=d^{-2}\sum_{ij}Z_{ij}\otimes P_i\otimes\bar P_j$
shows that the first product contributes $d^4\tilde\tau[\mathcal J\tilde B_1\cdots\mathcal J\tilde B_k]$. Reality of $Z_{ij},B_s$ makes the second product its conjugate. This proves \eqref{ratio:eq:orbitword}.
\end{raProof}

The duality in Lemma~\ref{ratio:lem:dual} applies separately to the outcomes for each $g$. The comparison of Lemma~\ref{ratio:lem:compare} uses the quadratic bound for truncating the integral and then only words of fixed degree at least three, with arbitrary real matrices between them. Equations~\eqref{ratio:eq:orbitbobsecond} and \eqref{ratio:eq:orbitword} supply both estimates uniformly. Thus Proposition~\ref{ratio:prop:model} holds with $\mathcal O_r$ in \eqref{ratio:eq:model} and the same marginal condition \eqref{ratio:eq:marginal}.

\subsection{Trace averages at one endpoint}\label{ratio:sec:orbitendpoint}

The circle bound \eqref{ratio:eq:circle} compares the observable seen by a real device with a random phase. To prove it directly for our settings we first work with the sum $Y=RH_0R^\dagger$, then take its sign. The relevant tests are normalized traces of fixed products. Throughout this subsection a letter $X$ in a product means $I_p\otimes X$ for any ancillary dimension $p$, and $\tau$ is the normalized trace on this enlarged space. For deterministic complex contractions $B_s$ write
\[
 W(X_1,\ldots,X_k)=\tau(X_1 B_1\cdots X_k B_k).
\]

\begin{ralemma}[Two comparisons for the orbit]\label{ratio:lem:orbitlocal}
Let $D=D_R$ and $E=D_S$ be independent. For fixed $k$ the following changes in $\raE W$ are $o(1)$ as $r\to\infty$, uniformly in $p$, the contractions and the indicated unitary.
\begin{enumerate}
\item In a word with all letters $D$, replace them all by $UDU^\dagger$ for the same fixed unitary $U$ on $\raC^d$.
\item In a word with letters $D$ and $D^\raT$, replace all transposed letters together by $E^\raT$, leaving the other letters unchanged.
\end{enumerate}
\end{ralemma}

\begin{raProof}
\emph{The signed sum.}
We first prove the comparisons for $Y$ in place of $D$. Conditional on the symplectic part $g$ of $R$,
\[
 Y=n^{-1/2}\sum_a\epsilon_a P_{gq_a},
\]
where the $\epsilon_a$ are independent fair signs. Indeed the map $b\mapsto([b,q_a])_a$ has rank $n$ by independence of the $q_a$ and nondegeneracy of the bracket. The fixed signs of a lift do not change this distribution.

Expand the word and average the signs. Each site must occur an even number of times. Each individual trace in the expansion, before the factor $n^{-k/2}$, has absolute value at most one since the Pauli factors and their transposes are unitary. If any site occurs at least four times there are at most $k/2-1$ distinct sites, giving a total $O_k(1/n)$. For a pairing of $k=2h$ positions, assign $h$ distinct sites uniformly without replacement, one to each pair. The coefficient of this average is
\[
 n^{-h}n(n-1)\cdots(n-h+1)=1+O_k(1/n).
\]
For two independent copies the same rule applies within each copy separately. If a copy occurs an odd number of times its sign average is zero.

\emph{Distribution of the paired labels.}
For a uniformly sampled ordered list of $h$ distinct sites $a_1,\ldots,a_h$ and independent uniform $g$, the joint distribution of $(gq_{a_1},\ldots,gq_{a_h})$ differs from $h$ independent uniform labels in $L$ by $O_h(1/n)$ in total variation. Here the averaging over the sites matters, since fixed sites have fixed brackets.

To prove this claim, first sample $h$ independent uniform vectors in $\mathbb F_2^r$. Before conditioning on distinct nonzero vectors, expose them successively. Whenever the preceding $a$ vectors are linearly independent the $a$ dot products with the next vector are independent uniform bits. The probability of encountering any dependence is at most $\sum_{a=0}^{h-1}2^{a-r}$. Equivalently, one can couple the entire array of dot products above the diagonal to independent bits until the first dependence. Conditioning on distinct nonzero vectors changes the distribution by $O_h(2^{-r})$. By \eqref{ratio:eq:orbitbrackets} the resulting bracket array is within $O_h(2^{-r})$ of uniform. The analogous argument with the symplectic form on $L$ gives error $O_h(d^{-2})$ for independent uniform labels in $L$, including the probability of a dependence. The $q_{a_i}$ themselves are linearly independent for distinct sites. Conditional on linear independence and a given bracket array, both lists of images are uniform on the same symplectic orbit by the extension argument in Lemma~\ref{ratio:lem:orbitword}. This proves the total variation bound since $2^r=n+1$.

We may therefore use independent uniform Pauli labels for the different pairs at cost $O_k(1/n)$ in each trace average. This estimate is independent of the ancillary space since each trace being averaged has magnitude at most one.

\emph{The two comparisons for $Y$.}
For a uniform Pauli $P$ including the identity, completeness of the Hermitian orthonormal basis gives
\begin{equation}\label{ratio:eq:orbitpair}
 \raE(P\otimes P)=\frac{\raSwap}{d},\qquad
 \raE\big[(I_p\otimes P)B(I_p\otimes P^\raT)\big]=\frac{B^\Gamma}{d},
\end{equation}
where $\Gamma$ transposes just the $d$-dimensional factor. The second formula follows from the first by writing out the indices. The first is invariant under simultaneous conjugation by $U\otimes U$. Averaging each pair separately therefore proves comparison 1 for $Y$.

In a pair joining an ordinary and a transposed letter, condition on all the other Pauli labels and cyclically order the trace starting at the ordinary letter. The products between and after the paired letters are contractions $B,B'$. By \eqref{ratio:eq:orbitpair} the magnitude of the conditional mean of this trace is
\[
 d^{-1}|\tau(B^\Gamma B')|\le d^{-1}\ranorm{B^\Gamma}_\tau\ranorm{B'}_\tau\le d^{-1}
\]
because partial transpose preserves the Hilbert--Schmidt norm. Thus pairings that contain a mixed pair contribute $O_k(1/d)$. The remaining pairings give exactly the independent-label calculation for two independent copies. This proves comparison 2 for $Y$.

\emph{Spectral distribution of the seed.}
Taking all insertions equal to $I$ and all letters equal to $Y$ gives the moments of $H_0$, since conjugation preserves the spectrum. In the independent-label calculation a noncrossing pairing contributes one by successively cancelling adjacent equal factors. For a crossing pairing, commuting identical factors together gives the phase
\[
 (-1)^{\sum_{\{\alpha,\beta\}\ \mathrm{crossing}}[v_\alpha,v_\beta]},
\]
where $v_\alpha$ is the label of pair $\alpha$. Each pair crossing $\alpha$ contributes exactly one commutation sign, and each pair nested inside $\alpha$ contributes two that cancel. Averaging a label belonging to a crossing forces the sum of the labels crossing it to vanish. This has probability $d^{-2}$. The surviving limit of the $2h$th moment is the number of noncrossing pairings, $\binom{2h}{h}/(h+1)$, by the recursion obtained by pairing the first position and splitting the interval there. Odd moments vanish. These are the moments of the probability measure
\begin{equation}\label{ratio:eq:orbitlaw}
 \nu(dx)=\frac{\sqrt{4-x^2}}{2\pi}\raones_{\{|x|\le2\}}\,dx ,
\end{equation}
as follows by putting $x=2\cos\theta$ in the integral. The normalized eigenvalue measures of $H_0$ therefore converge weakly to $\nu$. Indeed the second moments give tightness, higher even moments give convergence of each moment along weakly convergent subsequences, and the compactly supported limit is determined by its moments.

\emph{Passing to the sign.}
Fix an even integer $s\ge k$ and use the normalized Schatten norm $\ranorm X_{s,\tau}=\tau(|X|^s)^{1/s}$. Given $\varepsilon>0$, approximate the sign in $L^s(\nu)$ within $\varepsilon$ by an odd real polynomial $p_0$. One may first smooth the jump on a small interval around zero and then use uniform polynomial approximation and take the odd part. For this fixed polynomial,
\[
 \lim_{r\to\infty}\ranorm{\rasgn Y-p_0(Y)}_{s,\tau}^{\,s}
 =\int|\rasgn x-p_0(x)|^s\,\nu(dx)<\varepsilon^s .
\]
In fact the integrand is continuous except at zero, which has zero limiting mass, and a higher even moment controls its polynomial growth outside a compact interval. The same norm bounds hold after transposition, unitary conjugation or tensoring with an ancillary identity. Hence for large $r$ the error in replacing all signs by $p_0$ in any of the words is at most $k\varepsilon(1+\varepsilon)^{k-1}$ by telescoping and H\"older's inequality for normalized traces. For the polynomial words apply the comparisons already proved for $Y$ at each fixed degree. Let $r\to\infty$ first and then $\varepsilon\to0$. This proves both uniform statements.
\end{raProof}

\subsection{The circle bound and the real optimum}\label{ratio:sec:orbitend}

\begin{raproposition}[Circle bound on the orbit]\label{ratio:prop:orbitcircle}
For $D=D_R$ and $\Phi(D)=K(I_l\otimes D)K^\dagger$ as in \eqref{ratio:eq:Kraus}, with $\omega=KK^\dagger$ and $\ratr\omega=1$,
\begin{equation}\label{ratio:eq:orbitcircle}
 \raE_R\ranorm{\rareal\Phi(D)}_1\le\racircnorm\omega+o(1)
\end{equation}
uniformly in $l$, the output dimension and $K$.
\end{raproposition}

\begin{raProof}
First assume $2ld\,\ranorm{\rareal\omega}\le c$ for fixed $c$. As in Lemma~\ref{ratio:lem:boundedcase}, put
\[
 W=\frac1{\sqrt2}\begin{pmatrix} K^\dagger\\ K^\raT\end{pmatrix},
 \qquad T=2ld\,WW^\dagger,\qquad
 \Delta(D,E)=(I_l\otimes D)\oplus(I_l\otimes E^\raT).
\]
Then $\ranorm T=2ld\ranorm{W^\dagger W}\le c$ and
\begin{equation}\label{ratio:eq:orbitabsolute}
 \ranorm{\tfrac12\big(\Phi(D)+\overline{\Phi(E)}\big)}_1
 =\tau_{2ld}\big|T^{1/2}\Delta(D,E)T^{1/2}\big| .
\end{equation}
For $E=D$ the left side equals $\ranorm{\rareal\Phi(D)}_1$. Approximate the absolute value on $[-c,c]$ uniformly within $\varepsilon$ by a polynomial. Expansion of each positive degree $j$ gives $\tau_{2ld}[(\Delta T)^j]$, a sum over two block indices at each position. After extracting $c^j$ each insertion is a block of $T/c$, hence a contraction.

By comparison 2 of Lemma~\ref{ratio:lem:orbitlocal} we can first take $E$ to be an independent orbit reflection in the polynomial average. Next fix $E$. Absorb its letters into the adjacent contractions, and apply comparison 1 to all $D$ letters. Words with no $D$ are unchanged. The error is uniform in $E$ and in the conjugating unitary, so we can average this unitary over Haar measure. Since the spectrum of $D$ is fixed, the resulting first reflection $D'$ is Haar balanced and independent of $E$. Thus the mean of \eqref{ratio:eq:orbitabsolute} at $(D,D)$ differs from that at $(D',E)$ by at most $2\varepsilon+o(1)$ for fixed $c,\varepsilon$. The proof of Corollary~\ref{ratio:cor:independent} applies with any fixed second reflection. It bounds the latter mean by $\racircnorm\omega+d^{-1/2}$. Sending $\varepsilon$ to zero after the dimension limit proves the assertion at fixed $c$.

To remove the bound on $c$ use the proof of Proposition~\ref{ratio:prop:circle} in Sec.~\ref{app:ratio-weyl}, subsection~\ref{ratio:sec:majorant}. The logarithmic bins require only $\ranorm D\le1$. The compression of the ancillary space uses just $\raE(DFD)=(d\,\ratr(F)I-F)/(d^2-1)$ for a fixed matrix $F$, which follows from \eqref{ratio:eq:orbitsecond}. The added terms restoring the marginal average to zero under independent Pauli conjugations because $\ratr D=0$. Thus for bin width $s>0$ and compression parameter $0<\delta<1$ the loss is at most $2/s+\sqrt{4\delta/3}$ and the remaining maps satisfy $c=2e^s(1+2/\delta)$ as a common bound. Choose $s,\delta$ first and then take $r\to\infty$. This proves \eqref{ratio:eq:orbitcircle}.
\end{raProof}

\clearpage
\begin{raProof}[Completion of the proof of Theorem~\ref{ratio:thm:orbit}]
The distribution of $D_R$ is unchanged by complex conjugation since $D_*$ is real and the Clifford group is closed under conjugation. In particular $D_R^\raT$ has the same distribution. Thus \eqref{ratio:eq:Kraus} and Proposition~\ref{ratio:prop:orbitcircle} give \eqref{ratio:eq:circle} directly for the orbit. To see the consequence for $J_A$, take a density matrix $\Omega$ on the device and auxiliary spaces and $\omega=\ratraux\Omega$. Reality of $A_R$ and \eqref{ratio:eq:response} give
\[
 \ratr(\Omega J_A)\le
 \raE_R\ranorm{\rareal\ratraux[\Omega(I\otimes D_R)]}_1
 \le\racircnorm\omega+o(1).
\]
The same estimate holds for $-J_A$ and for $\pm J_C$. Lemma~\ref{ratio:lem:secant} and the minimax step of Proposition~\ref{ratio:prop:majorant} now give the four majorants \eqref{ratio:eq:majorant}. This step needs no Lipschitz comparison. The proof of the spectral budget \eqref{ratio:eq:budget} uses the response matrix representation, reality and \eqref{ratio:eq:rowbound}, all unchanged by \eqref{ratio:eq:orbitsecond}.

We have thus obtained the hypotheses of Sec.~\ref{app:ratio-cert} for every fixed marginal bound $M$. By \eqref{ratio:eq:orbitword} and the ensuing reduction to \eqref{ratio:eq:model}, it suffices to bound $\ratr[\Theta(J_A\otimes J_C)]$ with \eqref{ratio:eq:marginal}. The three cases in Lemma~\ref{ratio:lem:square} and Corollaries~\ref{ratio:cor:case2} and \ref{ratio:cor:case3} give the common bound $2/\pi+o(1)$ as in subsection~\ref{ratio:sec:end} of that section. The same rational certificates apply. Taking $M=e^s$ and using the marginal reduction following \eqref{ratio:eq:orbitbobsecond} gives
\[
 \limsup_{r\to\infty}\beta_{\raR}(\mathcal O_r)\le \frac2\pi+\frac4{\sqrt{3s}}\qquad(s>0).
\]
Letting $s\to\infty$ gives the upper limit. Equation~\eqref{ratio:eq:universal} and the complex value one give the reverse bound at every $r$.
\end{raProof}

\clearpage
\twocolumngrid
% Entries in order of first citation. Journal records reviewed 26 December 2026.